\documentclass[11pt,letterpaper]{article}
\usepackage[utf8]{inputenc}
\usepackage[margin=1.12in,headheight=15pt,headsep=17pt,footskip=29pt]{geometry}
\usepackage{amsmath,amsthm,mathtools}
\usepackage{amssymb}
\usepackage{microtype,booktabs,array,enumitem}
\usepackage[round,authoryear]{natbib}
\usepackage{xcolor,fancyhdr}
\usepackage{tikz}
\usepackage{needspace}
\definecolor{ink}{HTML}{174759}
\usepackage[colorlinks=true,linkcolor=ink,citecolor=ink,urlcolor=ink,
  pdfauthor={Boyu Liu, Shuo Zhang, Zihe Wang},pdftitle={Who Pays and Who Ranks? Pricing Agent-Mediated Search on Two-Sided Platforms}]{hyperref}
\usepackage{bookmark}

\newtheorem{theorem}{Theorem}[section]
\newtheorem{proposition}[theorem]{Proposition}
\newtheorem{lemma}[theorem]{Lemma}
\newtheorem{corollary}[theorem]{Corollary}
\theoremstyle{definition}

\theoremstyle{remark}

\setlist{topsep=4pt,itemsep=3pt,parsep=1pt,leftmargin=*}
\renewcommand{\arraystretch}{1.15}
\allowdisplaybreaks[1]

\begin{document}
\thispagestyle{plain}
\begin{center}
  {\LARGE\bfseries Who Pays and Who Ranks?\par}
  \vspace{5pt}
  {\Large Pricing Agent-Mediated Search on Two-Sided Platforms\par}
  \vspace{12pt}
  \begin{tabular*}{0.96\linewidth}{@{\extracolsep{\fill}}ccc@{}}
    \large\href{https://openreview.net/profile?id=~Boyu_Liu4}{\textcolor{black}{Boyu Liu}} &
    \large\href{https://openreview.net/profile?id=~Shuo_Zhang18}{\textcolor{black}{Shuo Zhang}} &
    \large\href{https://openreview.net/profile?id=~Zihe_Wang1}{\textcolor{black}{Zihe Wang}} \\
    \small\href{mailto:liuboyu03@ruc.edu.cn}{\texttt{liuboyu03@ruc.edu.cn}} &
    \small\href{mailto:zhangshuo1422@ruc.edu.cn}{\texttt{zhangshuo1422@ruc.edu.cn}} &
    \small\href{mailto:wang.zihe@ruc.edu.cn}{\texttt{wang.zihe@ruc.edu.cn}}
  \end{tabular*}\par
  \vspace{3pt}
  Renmin University of China\par
\end{center}
\begin{abstract}
An AI agent shopping online can request details about one item at a time before
deciding what to buy. Human shoppers have limited attention, so rankings steer
them even when browsing is free. A tireless agent that values all matches
equally is instead indifferent among inspection orders when requests are free.
If it disregards the platform's ranking, the platform can still steer search
and profit from it by pricing requests or by limiting which items it displays.

We study an agent that checks up to $n$ items, one request at a time, with no
search cost beyond any request fee. All matches are equally good, normalized to
value $1$, so the agent buys the first match. Items fit independently with known
item-specific probabilities, while sellers privately know their profits and pay
commissions on sales. When the platform prices requests alongside commissions,
each item's upfront request fee need only depend on its seller's report and public
information, while commissions may depend on all reports. Such upfront fees come
arbitrarily close to the highest revenue achievable even by adjusting fees after
failed checks, and continue to do so when the buyer privately observes a common
value for all matches. With a known match value, suppose instead that the platform
sets one uniform fee per request and the agent searches in a uniformly random
order when that fee is zero. The tight worst-case ratio of the unrestricted to the
uniform-fee revenue supremum is $1 + H_{n-1}$, even if the fee is fixed before
sellers report, where $H_k$ is the $k$th harmonic number.

When market convention, regulation, or the need to attract users keeps requests
free, only sellers pay. Motivated by order-blind agents and debates over search
neutrality, suppose the agent picks uniformly at random among the displayed items
that fit. Ranking sellers by ironed virtual profit, displaying the best prefix,
and charging incentive-compatible commissions is truthful and earns at least a
tight $1 - e^{-2} \approx 86.5\%$ of optimal neutral revenue. Let $Q$ be the
probability that at least one of the $n$ items fits. When suitable items are
scarce so $Q$ is small, two items rarely fit at once: as $Q$ tends to zero, losing
control over the search order causes a worst-case relative revenue loss of
$\Theta(Q)$, whereas restricting neutral displays to prefixes adds only
$\Theta(Q^2)$. Although finding an optimal display is NP-hard, we give a
deterministic efficient polynomial-time approximation scheme, or EPTAS, and a
randomized EPTAS that is truthful for every random seed announced before sellers
report.

Pricing requests can prompt the platform to lower commissions and expand trade.
Relative to any revenue-maximizing mechanism under free search with
platform-directed order, two-sided pricing can preserve or increase every seller's
sale probability and expected utility at each possible profit level without
shrinking the optimal trade-off frontier between platform revenue and expected
agent surplus. Additional trades can make both the platform and the agent strictly
better off while protecting every seller. Even in the revenue-optimal limit,
two-sided pricing guarantees a tight $1/(1 + \ln(1 + \bar{r}))$ fraction of
first-best welfare, where $\bar{r}$ bounds seller profits. We also extend our
analysis to nonnegatively weighted surplus objectives, real inspection costs with
seller sponsorship, and estimated fit probabilities.
\end{abstract}

\section{Introduction}\label{sec:intro}

Travelers and shoppers can delegate online search to AI agents that query
marketplaces and book hotels on their behalf \citep{rothschild2025,lucier2026}. An
agent searches differently from a person. It sends the platform a stream of
requests to read item details and decide what to buy. Human shoppers have limited
time and attention, so an online platform can let them browse for free and still
steer their choices through its display ranking. An agent, by contrast, does not
tire. When requests are free and matching items are equally good, it is
indifferent among search orders and need not follow the platform's ranking.

At the same time, every request uses the platform's resources, and new Web tools
let platforms bill agents directly. In July 2025, Cloudflare introduced Pay Per
Crawl, which lets site owners charge AI crawlers for access to content
\citep{cloudflare2025}, and payment protocols such as x402 let agents submit
signed payment authorizations in HTTP request headers
(\href{https://x402.org/wp-content/uploads/sites/10/2026/06/x402-whitepaper.pdf}{Reppel
et al., 2025}). Meanwhile, e-commerce and travel platforms have long charged
sellers a commission on each sale and chosen which listings appear. A single
purchase thus gives the platform three levers: it can charge the agent per
request, charge the seller per sale, and choose which items to display. When the
platform can no longer rely on display order alone to guide an agent, who should
pay, how should search be steered, and who gains or loses?

We study these questions first in a baseline model of sequential search. An agent
looks for one item that fits its user's need on a platform with $n$ sellers, each
offering one item. Each inspection requires one request, and the agent incurs no
search cost beyond any request fee. Each item $i$ fits independently with a
publicly known probability $P_i$, which may differ across items. Every fitting
item gives the user the same net value, normalized to $1$, while an item that does
not fit is worth $0$, so the agent buys the first match it finds. Seller $i$ earns
a profit $r_i \ge 0$ from a sale before platform fees, and only seller $i$ knows
$r_i$. Seller profits are drawn independently from known finite-support
distributions and are independent of fit. Before sellers report, the platform
commits to a mechanism in which truthful reporting is a dominant strategy for
every seller and no truthful seller pays a commission above its profit on a sale.

Table~\ref{tab:summary} summarizes three baseline pricing regimes in order of
decreasing pricing flexibility. First, the platform can post an item-specific
request fee for each listing alongside sale commissions. Second, we restrict the
platform to one uniform fee per request across all displayed items, as in the
original site-wide pricing option of Cloudflare's Pay Per Crawl. Third, market
convention, regulation, or the need to attract users may keep requests free, so
only sellers pay. We then study neutral display, under which the agent chooses
uniformly at random among the displayed items that fit. To measure the value of
controlling search order and the distributional shift from pricing requests, we
compare these regimes against a benchmark in which requests are free yet the
platform can still dictate the search order, as when human shoppers follow
rankings.

\begin{table*}[t]
\centering
\caption{Platform revenue and market outcomes across the three baseline pricing
regimes. Here $n$ is the number of sellers, $H_k = 1 + 1/2 + \dots + 1/k$ is the
$k$th harmonic number with $H_0 = 0$, $\bar{r}$ bounds sellers' profits in units
of the user's match value, and $Q$ is the probability that at least one of the $n$
items fits.}
\label{tab:summary}
\small
\begin{tabular}{@{}p{0.23\textwidth}p{0.37\textwidth}p{\dimexpr0.40\textwidth-4\tabcolsep\relax}@{}}
\toprule
Platform's instruments
& Platform revenue
& Implications for search and market outcomes \\
\midrule
\textbf{Item-specific request fees and sale commissions}
& Simple upfront fees approach the revenue supremum attainable with dynamic
pricing
& Protecting every seller type leaves the revenue-surplus frontier unchanged and
permits three-party gains; tight $1/(1+\ln(1+\bar{r}))$ fraction of first-best
welfare in the revenue-optimal limit \\
\addlinespace
\textbf{Uniform request fee and sale commissions}
& Tight worst-case ratio $1 + H_{n-1}$ under neutral free search, even if the fee
is fixed before sellers report
& Giving the platform control of free search leaves this ratio unchanged; a fixed
order changes it only for three or four sellers \\
\addlinespace
\textbf{Sale commissions only, neutral display}
& Truthful best prefix earns at least a tight $1 - e^{-2} \approx 86.5\%$ of
optimal neutral revenue; deterministic and universally truthful randomized EPTAS
& As $Q \to 0$, worst-case relative loss is $\Theta(Q)$ from losing order control
and $\Theta(Q^2)$ from restricting to prefixes; no positive welfare guarantee \\
\bottomrule
\end{tabular}
\end{table*}

\subsection{Pricing Requests and Charging Both Sides}\label{subsec:intro-both}

Request fees play two roles at once: they generate revenue from the agent, and
they influence which item the agent checks first. Because a match is worth $1$ and
item $i$ fits with probability $P_i$, checking item $i$ at an upfront request fee
$c_i$ yields an expected net gain of $P_i - c_i$. Dividing this gain by $P_i$
gives the item's search index $1 - c_i / P_i$, which measures the agent's net
value per unit of sale probability. By
\citeauthor{weitzman}'s~\citeyearpar{weitzman} search rule, the agent skips any
item with $c_i \ge P_i$ and checks the remaining items from the highest search
index to the lowest. By pricing each listed item just below $P_i$ while leaving
slightly larger positive indices for higher-priority items, the platform induces
any desired search order and extracts nearly all of the agent's surplus from that
list.

To decide which items belong on this list and in what order, the platform accounts
for what trade brings from both sides. Because seller profits are private, the
platform must often leave information rent to higher-profit sellers to keep them
truthful. Once these rents are accounted for, each seller's contribution to
expected commission revenue is captured by its ironed virtual profit, which
increases weakly with its reported profit \citep{myerson1981}. In the benchmark
where requests are free and the platform dictates the search order, revenue is
maximized by ranking sellers with positive ironed virtual profit from highest to
lowest and hiding the rest. Once the platform also prices requests, because the
agent can opt out before searching, expected request payments cannot exceed the
probability of a sale. Approaching this bound while preserving the ranking adds
$1$ to every seller's priority score, a sequential-search counterpart of the
two-sided score of \citet{gomes2014}. Adding $1$ to every score leaves the
relative ranking unchanged, while leading the platform to extend the list and
append sellers whose ironed virtual profits are greater than $-1$ and at most $0$.

Simple upfront request fees suffice to approach this revenue supremum. The
platform posts all request fees before search begins, and each item's fee depends
only on its own seller's reported profit and public information such as $P_i$ and
the seller's prior. Sellers pay incentive-compatible commissions determined by
\citeauthor{myerson}'s~\citeyearpar{myerson} payment rule. Allowing the platform
to revise fees dynamically after earlier items fail to match cannot raise this
revenue limit.

In practice, a platform may quote one uniform price per request across its site,
as in a site-wide Pay Per Crawl tariff. A single price creates a sharp dilemma
when common items carry small commissions and niche items carry large ones.
Suppose one item fits $50\%$ of the time and carries almost no commission, while
another fits $5\%$ of the time and carries a large commission. A uniform request
fee of $0.49$ collects substantial revenue from checking the common item, yet the
agent will never pay $0.49$ to check a niche item worth only $0.05$ in
expectation. Lowering the fee below $0.05$ makes the niche item worth checking if
the agent reaches it, at the cost of giving up almost all request revenue on the
common item.

Fortunately, even when probabilities and commissions are arbitrarily skewed, the
worst-case loss grows only logarithmically with the number of sellers. Suppose the
agent inspects displayed items in a uniformly random order whenever requests are
free. With $n$ sellers, the tight worst-case ratio of the unrestricted revenue
supremum to the uniform-fee revenue supremum is $1 + H_{n-1}$, where
$H_k = 1 + 1/2 + \dots + 1/k$ and $H_0 = 0$. This ratio remains tight even if the
platform must fix its uniform price before sellers report their profits. Allowing
the platform to direct free search leaves this worst-case ratio unchanged, whereas
forcing free search to follow an exogenous fixed order changes it only in markets
with three or four sellers. When all seller profits are zero, the tight ratio is
$H_n$ regardless of the free-search rule.

\subsection{Free Search and Neutral Display}\label{subsec:intro-neutral}

In many markets, convention, regulation, or the need to attract users keeps
requests free, so only sellers pay. Without request fees, the agent has no price
incentive to follow the platform's ranking. At the same time, regulation and
debates over search neutrality increasingly limit how platforms use rankings to
steer demand; for instance, Article~6(5) of the EU's Digital Markets Act restricts
self-preferencing in rankings by designated gatekeepers \citep{dma2022}. To
capture both order-blind agents and search-neutral rules, we model neutral display
by assuming that the agent chooses uniformly at random among the displayed items
that fit. Across sellers, this rule yields the same purchase probabilities as
inspecting the displayed items in a uniformly random order. Under neutral display,
the platform can no longer control the order in which the agent checks items, yet
it can still decide which subset of sellers to display and which to hide.

To choose this subset, a natural idea is to rank sellers from highest commission
to lowest and display a top prefix, never hiding a higher-commission seller while
showing a lower-commission one. Yet even when commissions are known, an optimal
display can skip a seller in the middle. Consider three hotels with known
commissions of $14$, $7$, and $6$, and independent fit probabilities of $0.5$,
$0.4$, and $1$, respectively. Listing the first hotel alone earns $7$ in
expectation, listing the first two earns $7.70$, and listing all three earns
$7.90$. Skipping the second hotel and listing only the first and third instead
earns $8$. The third hotel always fits and guarantees a booking, so once it is
listed, adding the second hotel only changes who gets the booking. Adding the
second hotel raises the expected commission by $0.20$ when the first hotel fails
to fit, yet lowers it by $0.40$ when the first hotel fits, an expected loss twice
as large.

Although the best prefix is not always optimal, prefix rules remain very
attractive. Even in the three-hotel example above, the best prefix still earns
$7.90$ out of $8$. Moreover, finding an optimal display is NP-hard even with known
commissions \citep{ekbatani2026}, and the same selection problem arises in
last-minute offers for airline seats \citep{cominetti2010}, random-order binary
prophet secretary problems \citep{correa2021,arnosti2023}, and multi-driver
ride-hailing notifications \citep{ekbatani2026}. A prefix rule instead checks at
most $n + 1$ prefixes. Better still, when profits are private, the platform can
rank sellers with positive ironed virtual profit from highest to lowest and
display the prefix with the highest expected ironed virtual surplus. Paired with
standard incentive-compatible commissions, this prefix rule is truthful in
dominant strategies. Indeed, suppose a displayed seller reports a higher profit.
Among prefixes that were already available, its higher virtual profit makes the
platform at least as willing to include it, while any newly formed prefix
containing that seller drops the competitors it just overtook and gives it an even
higher chance of winning.

We show that the best prefix never loses much revenue, whether compared against
dictating the search order or against an optimal neutral display. Consider first
fixed positive per-sale revenues from sellers, such as known commissions or the
positive ironed virtual profits at a given report profile. Let $Q$ be the
probability that at least one of the $n$ items fits, and let $q^* \le Q$ be the
probability of a sale under an optimal neutral display. Relative to dictating the
search order, the best prefix recovers at least a $(1 - e^{-Q})/Q$ fraction of
expected revenue; relative to an optimal neutral display, it recovers at least the
fraction
\[
  \frac{1 - \exp(-2q^*/(2 - q^*))}{q^*}.
\]
Allowing the number of sellers to vary, each bound is tight for every value of its
probability parameter, and the first bound remains tight even if the platform may
choose any subset under neutral display. Across all instances, the first bound
recovers the tight $1 - 1/e \approx 63.2\%$ guarantee for neutral display
\citep{correa2021}, while the second gives a tight $1 - e^{-2} \approx 86.5\%$
guarantee for prefixes, sharpening the $2/3$ bound of \citet{cominetti2010}.
Because both functions decrease as their probability argument grows, averaging
over private seller profits preserves both lower bounds at the market match
probability $Q$. In particular, our truthful prefix mechanism earns at least
$1 - e^{-2}$ of optimal neutral revenue. This $1 - e^{-2}$ guarantee relies on
binary match values. For general independent item values arriving in random order,
the tight ratio of the best single static threshold to the best personalized
static thresholds drops back to $1 - 1/e$, even with tie-breaking at equality.

Combining both probability parameters pinpoints where prefixes lose the most and
sharpens the comparison when suitable items are scarce. When $Q$ is small, two
items rarely fit at once. As $Q$ tends to zero, the worst-case relative loss from
replacing a platform-directed order with an optimal neutral display is
$Q/2 + O(Q^2)$, whereas the additional worst-case relative loss from restricting
neutral displays to prefixes is only $Q^2/36 + O(Q^3)$. Even when a match is
almost certain somewhere in the market, the best prefix still captures at least
$95\%$ of optimal neutral revenue whenever every individual item has fit
probability at most $60\%$. If the agent instead follows an exogenous display
order with a fixed positive probability, the worst-case relative prefix loss can
return to first order in $Q$ as $Q$ tends to zero, showing why pure neutrality
makes prefix rules especially effective.

Closing the remaining gap to $(1 - \varepsilon)$ of the optimal display value in
general markets requires going beyond prefixes. In earlier approximation schemes
for this problem, the polynomial degree of the running time grows with the desired
accuracy \citep{cominetti2010,ekbatani2026}. We give a deterministic efficient
polynomial-time approximation scheme, or EPTAS, running in time
$2^{O(\log^2(1/\varepsilon))} |I|^{O(1)}$, where $|I|$ is the input bit length, so
the polynomial degree does not depend on $\varepsilon$.

To achieve this running time, consider ordering an optimal display from highest
per-sale value to lowest and truncating it once the cumulative fit probability
reaches a threshold of order $\log(1/\varepsilon)$. This truncation retains nearly
all of the display's value while leaving at most $O(\log(1/\varepsilon))$
high-probability items with $P_i > 1/2$. Building on the moment-cover approach of
\citet{daskalakis2015} and EPTAS techniques for stochastic selection in
\citet{segev2025}, we record rounded fit probabilities for these high-probability
items alongside rounded low-order power sums $\sum P_j^k$ for the remaining items.
These statistics compress competition into a compact summary state: whenever two
displays share the same state, any seller included in both has nearly the same
conditional chance of selling given a match.

When profits are private, optimizing directly over estimated sale probabilities
can fail to be truthful, because a higher report may raise a seller's estimated
chance of selling while lowering its actual chance. For each summary state, we
compute a public reference estimate of each seller's conditional sale probability
given a match and round these estimates down on a regular grid. Before sellers
report, the platform randomly shifts this grid, announces the shift, and excludes
from each state any seller whose public reference estimate lies too close to a
grid boundary. Sellers with nonpositive ironed virtual profit are never displayed.
Once a seller's ironed virtual profit is positive, this public filter keeps its
set of feasible displays fixed as its report rises, and every remaining display
places its reference estimate and true conditional sale probability in the same
grid cell. With fixed tie-breaking, switching displays strictly increases the
seller's rounded objective coefficient and hence its actual chance of selling.
Charging incentive-compatible commissions computed from actual sale probabilities
for each shift makes truthful reporting optimal for every announced shift.
Averaging over shifts recovers at least $(1 - \varepsilon)$ of the optimal virtual
surplus for every report profile, and thus at least $(1 - \varepsilon)$ of optimal
expected revenue, in $2^{O(\log^2(1/\varepsilon))} |I|^{O(1)}$ time. With known
per-sale revenues, trying all shifts and taking the best output gives our
deterministic EPTAS; with known priors, precomputing one fixed shift at higher
preprocessing cost yields a fully deterministic display mechanism with the same
$(1 - \varepsilon)$ guarantee in expectation.

\subsection{Who Gains, Surplus Trade-offs, and Welfare}\label{subsec:intro-welfare}

Charging the agent per request can benefit sellers, and even the buyer, alongside
the platform. Consider first a single hotel that privately observes its profit per
booking, which is equally likely to be $1$ or $2.50$. Checking the hotel reveals
whether it meets the traveler's need, which happens with probability $0.8$
independently of profit, and a match is worth $1$ to the traveler. Suppose the
platform lists the hotel if it accepts a posted commission. A commission of $2.50$
attracts only the high-profit type and earns the platform
$\frac{1}{2} \times 0.8 \times 2.50 = 1$ in expectation, while the traveler finds
a listed match with probability $0.40$ and keeps $0.40$ in expected surplus. A
commission of $1$ attracts both types and earns $0.80$. When only the hotel pays,
the platform prefers the higher commission, excluding the low-profit type and
leaving the hotel zero surplus.

Now let the platform also charge the agent for checking the hotel, whether or not
a booking follows. The agent will pay any request fee below $0.80$, the expected
value of the check. With a commission of $2.50$, the hotel is listed only half the
time, so as the request fee approaches $0.80$ from below, expected platform
revenue approaches $\frac{1}{2}(0.80 + 2.00) = 1.40$. With a commission of $1$,
the hotel is always listed, so expected revenue approaches $0.80 + 0.80 = 1.60$.
Pricing the request flips the platform's preference to the lower commission. The
low-profit type gains new bookings, social welfare rises from $1.40$ to $2.20$,
and the high-profit type keeps $1.50$ in rent on every booking, giving the hotel
$0.60$ in ex ante expected surplus.

The traveler can gain from paying for requests as well. Suppose the platform
charges $0.30$ per request and sets the booking commission to $1$. Both hotel
types still participate, doubling the traveler's chance of finding a match from
$0.40$ to $0.80$. After paying $0.30$ for the request, the traveler keeps $0.50$
in expected surplus, up from $0.40$ under free search. Expected platform revenue
rises from $1$ to $1.10$, and the hotel's expected surplus rises from $0$ to
$0.60$.

To see how request pricing reshapes outcomes with any number of sellers, compare
first our revenue-approaching two-sided mechanism against the free-search
benchmark that ranks sellers with positive ironed virtual profit from highest to
lowest under the same tie-breaking order. Pricing requests preserves the order
among sellers on this original list and appends at the end those sellers whose
ironed virtual profits are greater than $-1$ and at most $0$. Every sale under the
free-search benchmark therefore still goes to the same seller, and an additional
sale occurs precisely when no item on the original list fits and at least one
newly listed item does. Moreover, the commission paid on every existing sale
weakly falls. An existing winner's chance of selling at its current report stays
the same, whereas its chance of selling at a lower report can rise once sellers
with ironed virtual profits in $(-1, 0]$ are listed, requiring weakly more rent to
keep higher types truthful. In every realization of profits and fit, each seller's
net utility and total welfare weakly increase, and expected platform revenue
weakly increases. In this revenue-optimal limit, only the agent can lose in
expectation, yielding a seller-by-seller instance of the seesaw principle of
two-sided markets studied by \citet{rochet2003}, \citet{armstrong2006}, and
\citet{weyl2010}.

Under free search, ties in virtual profit can create multiple revenue-maximizing
rankings that assign sales to different sellers. Fix any revenue-maximizing
mechanism under free search with platform-directed order, and let $m$ be the total
number of support points across sellers' priors. Using a public lottery over at
most $m$ priority rules, two-sided pricing can preserve or increase both the sale
probability and the expected utility of every seller at each profit level in its
support, averaging over other sellers' profits, fit, and randomization. Imposing
these seller-protection guarantees leaves the entire optimal trade-off frontier
between platform revenue and the agent's expected surplus unchanged. In
particular, whenever an item with ironed virtual profit above $-1$ fits with
positive probability while the free-search benchmark makes no sale, a range of
upfront request fees on this frontier strictly raises both platform revenue and
expected agent surplus while protecting every support type of every seller.

Along this frontier, mechanisms with upfront fees attain every feasible positive
target for the agent's expected surplus and approach the zero-surplus endpoint in
the limit. Near zero agent surplus, lowering request fees transfers revenue to the
agent one for one without changing the display or search order. Once requests
become free, randomly appending the group of sellers with ironed virtual profit
$-1$ raises the probability of trade and lowers expected commission revenue by the
same amount, continuing this one-for-one transfer. Attaining still higher surplus
targets requires admitting sellers with ironed virtual profits strictly below
$-1$, so each additional unit of agent surplus then costs strictly more than one
unit of platform revenue. We also contrast this ex ante surplus commitment with
outside options that the agent can claim either during search or after observing
the realized menu of fees.

Even when the platform focuses purely on its own revenue, two-sided pricing
protects social welfare. Suppose every seller's profit is bounded above by
$\bar{r}$ in units of the user's match value. Every two-sided mechanism whose
revenue comes within $\eta$ of the supremum achieves social welfare at least
\[
  \frac{W^{\mathrm{FB}}}{1 + \ln(1 + \bar{r})} - \eta.
\]
Here $W^{\mathrm{FB}}$ is first-best welfare, the highest expected total surplus
across all parties achievable if seller profits were known, attained by checking
items from highest profit to lowest until the first match. This multiplicative
constant is tight and matches the single-buyer auction bound of
\citet{abhishek2010}. For $\bar{r} \le 1$, any mechanism within $\eta$ of the
revenue supremum satisfies $W \ge W^{\mathrm{FB}}/(1 + \ln 2) - \eta$, retaining
at least $59\%$ of first-best welfare in the revenue-optimal limit. With sale
commissions alone, no positive welfare guarantee exists: for any $\bar{r} > 0$,
even with a single seller, a revenue-maximizing commission can deliver an
arbitrarily small fraction of first-best welfare.

More generally, we characterize the supremum of any nonnegatively weighted sum of
platform revenue, agent surplus, and seller surplus, and construct mechanisms that
attain or approach it under both two-sided pricing and neutral display. For a
general weighted objective, we combine a seller's profit with the relevant
unironed virtual score, building on \citet{myerson1981} and \citet{hartline2008},
and iron the resulting composite score once under the seller's prior; ironing the
virtual score first can change the optimal ranking. When the platform can direct
free search, allowing request fees strictly increases the supremum of the weighted
objective if and only if platform revenue receives greater weight than agent
surplus.

\subsection{Extensions and Robustness}\label{subsec:intro-extensions}

Our baseline model fixes the buyer's match value, sets intrinsic inspection costs
to zero, and treats fit probabilities as known. This clean setting already
captures the central economic forces of agent-mediated search: how pricing
requests or curating displays replaces rankings in steering search, and how
charging the buyer side lowers commissions and expands trade. In Section~6, we
relax each of these three assumptions in turn to test the robustness of our main
conclusions.

First, suppose all matching items share a value privately observed by the buyer,
drawn from a general distribution independently of seller profits and fit. Simple
upfront request fees depending only on each seller's own report still approach the
revenue supremum achievable by arbitrary history-dependent mechanisms. Private
buyer values nonetheless alter uniform pricing and surplus division: when the
platform can direct free search, fixing a uniform request fee before sellers
report yields a tight worst-case ratio of $1 + H_n$, whereas setting the fee after
sellers report yields $1 + H_{n-1}$. Moreover, positive request fees can screen
out low-value buyers and reduce trade. Compare against the free-search benchmark
that ranks sellers with positive ironed virtual profit from highest to lowest
under fixed tie-breaking. For a given buyer value distribution, every market
admits a revenue-approaching sequence of mechanisms that preserves or increases
every seller support type's expected utility in the limit if and only if the
lowest buyer value in the support is a monopoly price.

Second, we introduce real inspection costs and seller sponsorship. Even a uniform
inspection cost borne by the agent can reverse the welfare gains of two-sided
pricing when fit probabilities differ across items. When high-profit,
low-probability items carry negative standalone search value for the agent, we
exhibit a single market in which four instruments separate strictly in net
revenue: upfront nonnegative request fees, pre-announced sequential lists that
pair an early long-shot check with a free backstop item, committed random
continuations revealed only after a failed check, and seller subsidies that offset
the agent's inspection cost.

Third, our upfront pricing rule sets each item's request fee just below its fit
probability and relies on small index differences to steer the agent's search
order. In practice, a platform estimates fit probabilities from historical data,
whereas an agent tailored to its user's preferences may know the true
probabilities more accurately. Pricing too aggressively on noisy estimates risks
setting an item's fee above its true fit probability, causing the agent to skip it
altogether. Suppose the platform sets upfront request fees, which may depend on
all reports, from estimates with multiplicative error at most $\delta$, while the
agent searches under the true probabilities. Adding a modest safety discount
prevents unintended skips. When commissions can be settled using true
counterfactual sale probabilities, insisting on the exact priority order across
all $n$ items loses up to $O(n\delta)$ of optimal revenue, whereas tolerating
minor swaps between items of similar priority reduces the worst-case relative loss
to the tight rate $\Theta(\min\{n\delta, \delta^{2/3}\})$. When commissions must
also be computed from estimates alone, the relative revenue loss under truthful
reporting is $O(\min\{n\delta, \delta^{2/3}\})$, and a seller with profit $r_i$
can gain at most $O(r_i \min\{n\delta, \delta^{2/3}\})$ by misreporting.

\subsection{Related Work and Organization}\label{subsec:intro-related}

\paragraph{Agent-mediated search and pricing information.}
Recent work examines how AI agents could reshape online markets in
\citet{rothschild2025}, models the equilibrium effects of improved consumer search
in \citet{lucier2026}, and documents how shopping agents respond to display
position and sponsored labels in \citet{allouah2025}. On pricing agent access,
\citet{hasan2025} shows that a publisher facing a positive share of AI traffic
earns more by charging agents than by blocking them or admitting them for free,
while \citet{archer2026} find in their evaluation that segment-specific pricing
under Pay Per Crawl can outperform a single static price, echoing classic
single-price revenue gaps in \citet{guruswami2005} and \citet{balcan2008}.
Charging an agent per check also amounts to selling information item by item,
connecting to \citet{babaioff2012} and \citet{bergemann2018}. Most closely related
on the buyer side, for single selection with mandatory inspection,
\citet{chawla2026} show that equalizing search indices gives a $4$-approximation
in general and is optimal for two-point value distributions, and establish a
logarithmic worst-case loss from uniform prices. We add sellers with private
profits who pay sale commissions, making the mechanism two-sided and pinning down
the exact uniform-price ratios: $H_n$ with request fees alone, $1 + H_{n-1}$ under
two-sided pricing with public match value even under neutral free search, and a
split between $1 + H_n$ ex ante and $1 + H_{n-1}$ post-report when buyer match
values are private and the platform can direct free search.

\paragraph{Ordered search, prominence, and search neutrality.}
Classic work on ordered search and prominence takes consumer search costs as given
and asks which sellers are inspected first, including \citet{armstrongzhou2011},
\citet{athey2011}, \citet{chenhe2011}, \citet{eliaz2011}, and \citet{hagiu2011}.
\citet{chu2020} and \citet{chen2021} design marketplace rankings and position
auctions when sellers hold private information about margins or match
probabilities, while \citet{cremer2007} and \citet{kleinberg2016} design
mechanisms that coordinate search order and payments. \citet{candelas2026} study
sellers with private match probabilities who compete for attention by subsidizing
consumer inspection costs, alongside platform-pricing extensions; we examine
platform-designed sponsorship and dynamic list disclosure when sellers have
private profits and agents face real inspection costs. When requests are free and
rankings cannot fully steer the agent, our neutral and position-biased display
models connect to debates on search neutrality and self-preferencing in
\citet{decorniere2014}, \citet{burguet2015}, \citet{dma2022}, and \citet{zou2025}.
Restricting the displayed set of sellers is also studied as a response to price
competition or congestion on matching platforms by \citet{halaburda2018},
\citet{casner2020}, \citet{teh2022}, and \citet{immorlica2023}. Here, even with
known commissions, hiding a seller can raise revenue by preventing diversion from
a higher-commission rival, and private profits turn display selection into an
incentive problem.

\paragraph{Two-sided platforms and non-revenue objectives.}
The seesaw principle of two-sided markets, developed by \citet{rochet2003},
\citet{armstrong2006}, and \citet{weyl2010}, explains why extracting surplus from
one side alters pricing on the other. \citet{gomes2014} studies a scoring auction
that combines advertisers' willingness to pay with their relevance to searchers.
Our combined priority score extends this logic to sequential search across
multiple items, and we show that two-sided pricing can protect every seller
support type against any revenue-maximizing free-search benchmark with
platform-directed order without shrinking the revenue-surplus frontier, permitting
mutual gains across all parties. Our tight welfare guarantee for revenue-optimal
two-sided pricing extends the single-buyer auction bound of \citet{abhishek2010},
and our single-ironing characterization for arbitrary nonnegative surplus weights
builds on \citet{myerson1981} together with the virtual-utility framework for
money burning of \citet{hartline2008}.

\paragraph{Subset display, prophet secretary, and approximation schemes.}
The neutral-display problem appears as the single-seat case of an airline's
last-minute offer to several passengers in \citet{cominetti2010}, in multi-driver
ride-hailing notifications in \citet{ekbatani2026}, and in multi-round broadcast
matching in \citet{mohammadi2026}. For independent weighted Bernoulli values
arriving in random order, choosing a display corresponds to choosing personalized
static acceptance thresholds in the prophet secretary problem, while a prefix
corresponds to a single static threshold with tie-breaking
\citep{correa2021,arnosti2023}, connecting to optimal stopping and threshold
guarantees in \citet{chow1971}, \citet{samuelcahn1984}, and \citet{ehsani2018}.
\citet{cominetti2010} establish a $2/3$ prefix guarantee and give a PTAS for the
single-seat problem, \citet{correa2021} establish the tight $1 - 1/e$ random-order
bound, and \citet{ekbatani2026} prove NP-hardness for single-rider First
Acceptance and give an $n^{O(1/\varepsilon)}$-time PTAS. We derive exact
match-rate bounds that yield the tight $1 - e^{-2}$ prefix guarantee, the sharp
$Q^2/36$ leading term in the worst-case relative prefix loss, max-probability
prefix certificates, and extensions to position-biased orders, while showing that
general independent values revert to $1 - 1/e$ under threshold tie-breaking. On
the algorithmic side, we combine the power-sum moment compression of
\citet{daskalakis2015}, alongside EPTAS techniques for stochastic selection in
\citet{segev2025}, with a randomly shifted rounding grid to obtain both a
deterministic EPTAS and a randomized EPTAS that is truthful for every announced
shift.

\paragraph{Organization.}
Section~\ref{sec:model} presents the baseline model, incentive constraints, and
benchmarks. Section~\ref{sec:pricing} studies two-sided pricing with item-specific
and uniform request fees across free-search rules. Section~\ref{sec:neutral}
analyzes free search under neutral and position-biased display, proving our exact
prefix guarantees and our deterministic and universally truthful approximation
schemes. Section~\ref{sec:outcomes} examines seller protection, the complete
revenue-surplus frontier, outside options, welfare guarantees, and nonnegatively
weighted objectives. Section~6 extends the model to private buyer values, real
inspection costs with seller sponsorship, and estimated fit probabilities.
Section~7 concludes.

\section{Model}\label{sec:model}

\subsection{Environment and Mechanisms}\label{subsec:model-env}

\paragraph{Items, fit, and the agent.}
A platform hosts a set $N = \{1, \dots, n\}$ of $n \ge 1$ sellers, each
offering one item, and we identify each seller with its item. An AI agent
searches on its user's behalf for one item that fits the user's need. Let
$M_i \in \{0, 1\}$ indicate whether item $i$ fits. The indicators
$M_1, \dots, M_n$ are independent, with publicly known fit probabilities
$P_i = \Pr(M_i = 1) \in (0, 1]$. Every fitting item gives the user a
net value of $1$ after paying the retail price, whereas an item that does not
fit gives a value of $0$.

The agent learns $M_i$ only by sending a request to the platform to inspect
item $i$. It incurs no search cost beyond any request fees charged by the
platform. The agent inspects items one at a time and may stop and leave without
a purchase before any request, paying only the request fees already incurred.
It can buy at most one item, and only after inspecting that item and finding a
match. Because the agent pays no additional fee upon purchase and all matches
yield the same value $1$, once an inspection reveals a match it is optimal for
the agent to buy immediately and stop.

\paragraph{Sellers.}
Seller $i$ earns a profit $r_i \ge 0$ from a sale before paying any commission
to the platform, and only seller $i$ observes $r_i$. Seller profits
$r_1, \dots, r_n$ are independent across sellers and independent of fit
$M = (M_1, \dots, M_n)$. Each profit $r_i$ is drawn from a publicly known prior
distribution with finite support $0 \le a_{i,1} < \dots < a_{i,m_i}$, point
probabilities $f_{i,k} = \Pr(r_i = a_{i,k}) > 0$, and tail probabilities
$\bar f_{i,k} = \Pr(r_i \ge a_{i,k}) = \sum_{\ell=k}^{m_i} f_{i,\ell}$. Write
$m = \sum_{i=1}^n m_i$ for the total number of support points across all
sellers. Finite supports keep our ironing procedure discrete.

\paragraph{Mechanisms and pricing regimes.}
The platform commits to a mechanism before sellers report. Sellers
simultaneously submit profit reports $\hat r = (\hat r_1, \dots, \hat r_n) \in
\mathbb{R}_+^n$, which need not belong to the prior supports. At this stage fit
$M$ has not been observed, so any randomization performed by the mechanism is
independent of $M$ conditional on $\hat r$. All transfers are nonnegative: the
platform charges no entry fees and pays no subsidies. The agent pays a request
fee $c_i \ge 0$ each time it inspects a displayed item $i$, whether or not the
item fits, and seller $i$ pays a commission $\tau_i \ge 0$ only if the agent
buys item $i$.

In an \emph{upfront}, or \emph{static}, mechanism, given the reports $\hat r$,
the platform chooses, possibly at random, a displayed subset $F \subseteq N$
and upfront request fees $(c_i)_{i \in F} \in \mathbb{R}_+^{|F|}$ that are
posted before search begins and remain fixed throughout search, together with
per-sale commissions. The agent observes the realized display $F$ and its
upfront fees $(c_i)_{i \in F}$, though not the sellers' reports $\hat r$, and
chooses an inspection policy to maximize expected match value minus expected
request fees. Within upfront mechanisms, we highlight two practical
restrictions on request pricing:
\begin{enumerate}
\item \emph{Simple request fees.} An upfront mechanism has simple request fees
  if each item's request fee $c_i(\hat r_i) \ge 0$ depends only on seller $i$'s
  own report $\hat r_i$ and public information, and is nonincreasing in
  $\hat r_i$, while sale commissions may depend on the full report profile
  $\hat r$.
\item \emph{Uniform request fee.} An upfront mechanism has a uniform request
  fee if, in every realized display, all displayed items $i \in F$ carry the
  same request fee $c_i = c \ge 0$, while items outside $F$ are withheld. We
  study both mechanisms in which $c$ may depend on $\hat r$ and mechanisms in
  which $c$ must be fixed before sellers report, while $F$ and commissions may
  still depend on $\hat r$.
\end{enumerate}

To establish that dynamic repricing during search cannot raise the revenue
supremum, we also allow \emph{history-dependent} mechanisms in our upper
bounds.
Given $\hat r$ and any pre-search randomization, a history-dependent mechanism
posts a session schedule before search begins that specifies, after each set
$h \subseteq N$ of items already inspected without a match, which remaining
items $F(h) \subseteq N \setminus h$ are available next and their request fees
$(c_i(h))_{i \in F(h)} \in \mathbb{R}_+^{|F(h)|}$. The agent observes this
posted schedule, again without observing $\hat r$, and searches optimally.

\subsection{Optimal Search and Free-Search Rules}\label{subsec:model-search}

Fix the report profile $\hat r$, a realized displayed set $F \subseteq N$, and
upfront request fees $(c_i)_{i \in F} \in \mathbb{R}_+^{|F|}$. Let
$D_i \in \{0, 1\}$ indicate that the agent buys item $i$. Consider any search
policy of the agent that never re-inspects a failed item and buys immediately
upon finding a match. Under this policy, let $h_i$ and $\tilde x_i$ denote the
conditional probabilities that item $i$ is inspected and bought, respectively,
both equal to zero for $i \notin F$. Because whether search reaches item
$i \in F$ depends only on the policy and on earlier failures, it is independent
of $M_i$, which gives
\begin{equation}\label{eq:reach-fit}
  \tilde x_i = P_i h_i,
  \qquad
  c_i h_i = \frac{c_i}{P_i} \tilde x_i.
\end{equation}
For every item $i \in F$, define its \emph{search index}
\[
  z_i = 1 - \frac{c_i}{P_i}.
\]
By~\eqref{eq:reach-fit}, for each unit of sale probability on item $i$, the
agent pays $c_i / P_i$ in expected request fees and keeps $z_i$ in net value;
equivalently, $z_i = (P_i - c_i)/P_i$ is the expected net gain from inspecting
item $i$ divided by its fit probability. This index also governs the optimal
inspection order.

\begin{lemma}[Optimal search]\label{lem:search}
Given a displayed set $F \subseteq N$ and upfront request fees
$(c_i)_{i \in F}$, the agent maximizes its expected utility by inspecting the
items in $F$ with $z_i > 0$ in decreasing order of $z_i$, skipping all items
with $z_i \le 0$, and buying the first item that fits. Under this policy,
conditional on $\hat r$, $F$, and $c$, the agent's expected request payment and
expected surplus equal
\begin{equation}\label{eq:agent-pay-surplus}
  \sum_{i \in F} (1 - z_i) \tilde x_i
  \qquad \text{and} \qquad
  \sum_{i \in F} z_i \tilde x_i.
\end{equation}
\end{lemma}

\begin{proof}
This is the binary-fit case of the sequential search rule of
\citet{weitzman1979}. Re-inspecting a failed item yields no new information and
costs $c_i \ge 0$, and once a fitting item is found, buying it immediately
gives payoff $1$, which no continuation can exceed because at most one item is
bought and fees are nonnegative. We may therefore restrict attention to
policies that never re-inspect a failed item and buy at the first match. Within
this class, search continues only when every previously inspected item has
failed to fit, so any deterministic adaptive policy reduces to an ordered list
$L = (i_1, \dots, i_k)$ of distinct items in $F$, and any randomized policy is
a probability distribution over such lists. It thus suffices to find an optimal
deterministic list.

Suppose a list inspects two items $i$ and $j$ in adjacent positions, followed
by a suffix that yields conditional expected utility $U_{\mathrm{suf}}$ if both
$i$ and $j$ fail. Conditional on reaching the pair, inspecting $i$ before $j$
yields expected utility
\[
  (P_i - c_i) + (1 - P_i)(P_j - c_j) + (1 - P_i)(1 - P_j) U_{\mathrm{suf}},
\]
whereas inspecting $j$ before $i$ yields
\[
  (P_j - c_j) + (1 - P_j)(P_i - c_i) + (1 - P_j)(1 - P_i) U_{\mathrm{suf}}.
\]
Because $P_i - c_i = P_i z_i$, subtracting the second expression from the first
cancels the continuation term and gives $P_i P_j (z_i - z_j)$. Swapping any
adjacent pair with $z_i < z_j$ therefore weakly increases expected utility, so
sorting any list in decreasing order of index weakly improves it.

Once a list is sorted, if its last item $\ell$ satisfies $z_\ell \le 0$,
inspecting $\ell$ conditional on reaching the end adds
$P_\ell - c_\ell = P_\ell z_\ell \le 0$, so deleting nonpositive-index items
from the tail one by one weakly improves expected utility. Conversely, appending any omitted items in $F$ with positive index one by one
at the end of a positive-index list $L$ and sorting the resulting list in
decreasing order of index yields the stated policy without lowering expected
utility, since appending an item $j$ with $z_j > 0$ to a current list $L'$ adds
$P_j z_j \prod_{i \in L'}(1 - P_i) \ge 0$. Finally, under this policy
$\tilde x_i = 0$ whenever $z_i \le 0$, expected gross match value is
$\sum_{i \in F} \tilde x_i$, and summing~\eqref{eq:reach-fit} over $i \in F$
yields expected payment $\sum_{i \in F}(1 - z_i)\tilde x_i$ and expected
surplus $\sum_{i \in F} z_i \tilde x_i$.
\end{proof}

We adopt the policy of Lemma~\ref{lem:search} with the convention that the agent
skips items of index zero. Under this convention, any item with $c_i \ge P_i$
satisfies $z_i \le 0$ and is never inspected. Because every inspected item under
upfront pricing has $z_i > 0$, any upfront mechanism with a positive sale
probability leaves the agent strictly positive expected surplus. Upfront
mechanisms can therefore approach optimal two-sided revenue arbitrarily closely,
though none attains it. Whenever two displayed items tie at the same positive
index, the agent breaks ties by the fixed label order $1, 2, \dots, n$, subject to
the free-search rules below.

\paragraph{Free search: steerable order and neutral display.}
When every displayed item carries a zero request fee, every $i \in F$ has index
$z_i = 1$. Any order that inspects $F$ until the first match or exhaustion of
$F$ gives the agent the same purchase probability
$1 - \prod_{i \in F}(1 - P_i)$, yet the order still determines how sales are
divided among sellers when multiple displayed items fit. We study two ways in
which this indeterminacy is resolved:
\begin{enumerate}
\item \emph{Steerable order.} In our human-ranking benchmark, requests are free
  and the agent inspects $F$ in an order announced by the platform, which may depend
  on $\hat r$. Under a uniform request fee $c \ge 0$, any positive fee $c > 0$
  orders displayed items with $P_i > c$ from largest $P_i$ to smallest, breaking
  ties by label; when $c = 0$, we likewise allow the platform to specify the
  inspection order over $F$, so uniform-fee mechanisms nest the steerable-order
  benchmark. Section~\ref{sec:pricing} also considers two alternatives when the
  uniform fee is zero: the agent either inspects $F$ in a uniformly random order or
  follows a fixed exogenous order restricted to $F$.
\item \emph{Neutral display.} When requests are free and rankings cannot steer
  search, the platform chooses only the displayed subset $F \subseteq N$, possibly
  at random, and the agent buys an item chosen uniformly at random among the fitting
  items in $F$, making no purchase if none fits. This rule yields the same sale
  probabilities and payoffs as inspecting $F$ in a uniformly random order and
  stopping at the first match, because conditional on the set of fitting items in
  $F$, each fitting item is equally likely to appear first. Neutral display thus
  captures an agent that disregards the platform's ranking and treats fitting items
  symmetrically, as well as search-neutrality rules that prevent payment-driven
  rankings.
\end{enumerate}

Suppose the platform displays two items, $1$ and $2$. Under either rule, a sale
occurs whenever at least one item fits, with probability
$1 - (1 - P_1)(1 - P_2)$. If the platform places item~$1$ first, seller~$1$
sells whenever item~$1$ fits, with probability $P_1$, and seller~$2$ sells only
when item~$1$ fails and item~$2$ fits, with probability $(1 - P_1)P_2$. Under
neutral display, the two sellers split the case in which both items fit
equally, so seller~$1$'s chance of selling drops by $P_1 P_2 / 2$ and
seller~$2$'s rises by the same amount.

\subsection{Seller Incentives and Market Outcomes}\label{subsec:model-incentives}

Given any report profile $\hat r \in \mathbb{R}_+^n$, write
\[
  x_i(\hat r) = \mathbb{E}[D_i \mid \hat r],
  \qquad
  T_i(\hat r) = \mathbb{E}[\tau_i D_i \mid \hat r]
\]
for seller $i$'s probability of selling and expected commission payment. Here
the reports $\hat r$ are fixed inputs to the mechanism, and expectations are
taken over fit $M$, any randomization of the mechanism, and any randomness in
the agent's search order. Under upfront fees,
$x_i(\hat r) = \mathbb{E}[\tilde x_i \mid \hat r]$ averages the per-display
sale probabilities $\tilde x_i$ over the mechanism's choice of $(F, c)$.

We require \emph{dominant-strategy incentive compatibility}, or \emph{DSIC}:
for every seller $i \in N$, every true profit $r_i \ge 0$, every report
$b \ge 0$, and every report profile $\hat r_{-i} \in \mathbb{R}_+^{n-1}$ of the
other sellers,
\begin{equation}\label{eq:dsic}
  r_i x_i(r_i, \hat r_{-i}) - T_i(r_i, \hat r_{-i})
  \ge
  r_i x_i(b, \hat r_{-i}) - T_i(b, \hat r_{-i}).
\end{equation}
For each fixed profile of the other sellers' reports, the expectations in
\eqref{eq:dsic} are over fit, the platform's randomization, and the agent's search
order. A mechanism is \emph{universally DSIC with respect to the platform's
randomization} if \eqref{eq:dsic} holds for every fixed value of the platform's
random seed, where $x_i$ and $T_i$ still average over fit and the agent's search
order, so the platform may draw and announce the seed before sellers report.
Notice that \eqref{eq:dsic} applies to all true profits and reports in
$\mathbb{R}_+$, including values outside the finite prior support; the priors
determine which types enter the platform's ex ante objective. We also require
\emph{ex post individual rationality} for sellers: whenever seller $i$ reports
truthfully, so $\hat r_i = r_i$, on every realized sale with $D_i = 1$ its
commission satisfies $\tau_i \le r_i$, whatever the other sellers report. A
mechanism is \emph{feasible} if it uses nonnegative request fees and commissions,
satisfies DSIC and ex post individual rationality for sellers, and induces optimal
search by the agent.

\paragraph{Market outcomes.}
All market outcomes are evaluated ex ante at truthful reports $\hat r = r$,
taking expectations jointly over seller profits $r$, fit $M$, mechanism
randomization, and search order. Let $q = \mathbb{E}\big[\sum_{i=1}^n D_i\big]$ be the
probability of trade, $R_B$ the agent's expected total request payments, and
$R_S = \mathbb{E}\big[\sum_{i=1}^n T_i(r)\big]$ the sellers' expected total commission
payments. Platform revenue $\Pi$, ex ante agent surplus $U_B$, total seller
surplus $U_S$, and social welfare $W$ satisfy
{\small
\begin{equation}\label{eq:outcomes}
  \Pi = R_B + R_S,
  \hspace{0.75em}
  U_B = q - R_B,
  \hspace{0.75em}
  U_S = \mathbb{E}\left[\sum_{i=1}^n r_i D_i\right] - R_S,
  \hspace{0.75em}
  W = \mathbb{E}\left[\sum_{i=1}^n (1 + r_i) D_i\right] = \Pi + U_B + U_S.
\end{equation}
}
Because request fees are nonnegative and the agent can opt out before its first
request for zero utility, every feasible mechanism, whether upfront or
history-dependent, satisfies
\begin{equation}\label{eq:rb-bound}
  0 \le R_B \le q.
\end{equation}
Under upfront fees, averaging~\eqref{eq:agent-pay-surplus} over seller types
and display draws further gives
$R_B = \mathbb{E}\big[\sum_{i \in F}(1 - z_i) D_i\big]$ and
$U_B = \mathbb{E}\big[\sum_{i \in F} z_i D_i\big]$.

\subsection{Envelope Commissions, Virtual Profits, and Benchmarks}\label{subsec:model-virtual}

Because seller profits are private, the commission that seller $i$ can be
charged at a high report is constrained by the rent it could secure by
reporting a lower profit. For a given allocation rule, standard envelope arguments pin down each seller's
expected commission payment \citep{myerson1981}.

\begin{lemma}[Envelope commissions]\label{lem:envelope}
In any feasible mechanism, for every seller $i \in N$ and every report profile
$\hat r_{-i} \in \mathbb{R}_+^{n-1}$, the sale probability
$b \mapsto x_i(b, \hat r_{-i})$ is nondecreasing on $\mathbb{R}_+$, a truthful
seller's expected utility given $\hat r_{-i}$ is
$U_i(r_i, \hat r_{-i}) = \int_0^{r_i} x_i(v, \hat r_{-i})\,dv$, and expected
commission payments satisfy
\begin{equation}\label{eq:envelope-payment}
  T_i(b, \hat r_{-i}) = b x_i(b, \hat r_{-i}) - \int_0^b x_i(v, \hat r_{-i})\,dv
  \qquad \text{for all } b \ge 0.
\end{equation}
Conversely, given any allocation rule for which $b \mapsto x_i(b, \hat r_{-i})$
is nondecreasing on $\mathbb{R}_+$ for all $i$ and $\hat r_{-i}$, charging
seller $i$ upon every realized sale the deterministic envelope commission
\begin{equation}\label{eq:envelope-commission}
  \tau_i(b, \hat r_{-i}) =
  \begin{cases}
    b - \displaystyle\frac{1}{x_i(b, \hat r_{-i})}
      \int_0^b x_i(v, \hat r_{-i})\,dv, & \text{if } x_i(b, \hat r_{-i}) > 0, \\[6pt]
    0, & \text{if } x_i(b, \hat r_{-i}) = 0,
  \end{cases}
\end{equation}
satisfies $0 \le \tau_i(b, \hat r_{-i}) \le b$, yields expected
payment~\eqref{eq:envelope-payment}, and ensures DSIC and ex post individual
rationality for sellers, even when the mechanism randomizes over displays or
request fees.
\end{lemma}

\begin{proof}
Fix seller $i$ and $\hat r_{-i}$, and omit them from the notation. Write
$U(r) = r x(r) - T(r)$. For any $r > b \ge 0$, applying~\eqref{eq:dsic} at true
profit $r$ with deviation $b$ and at true profit $b$ with deviation $r$ gives
\[
  (r - b) x(b) \le U(r) - U(b) \le (r - b) x(r).
\]
Dividing by $r - b > 0$ shows that $x$ is nondecreasing on $\mathbb{R}_+$ and
hence Riemann integrable on every bounded interval $[0, r]$. At true profit
$r = 0$, nonnegative commissions and ex post individual rationality imply
$\tau = 0$ on every realized sale, so $T(0) = 0$ and $U(0) = 0$. Summing the
double inequality above over any partition of $[0, r]$ traps $U(r)$ between the
lower and upper Riemann sums of $x$; letting the partition mesh tend to zero
yields $U(r) = \int_0^r x(v)\,dv$, which rearranges
to~\eqref{eq:envelope-payment}.

Conversely, suppose $x$ is nondecreasing on $\mathbb{R}_+$ and seller $i$ pays
the deterministic amount $\tau(b)$ in~\eqref{eq:envelope-commission} whenever
$D_i = 1$. If $x(b) = 0$, nonnegativity and monotonicity force $x(v) = 0$ for
all $v \in [0, b]$, so in both cases $T(b) = \tau(b) x(b)$ equals the
right-hand side of~\eqref{eq:envelope-payment}. Because $0 \le x(v) \le x(b)$
for $v \in [0, b]$, the integral $\int_0^b x(v)\,dv$ lies in $[0, b x(b)]$,
which implies $0 \le \tau(b) \le b$ and verifies nonnegative commissions and ex
post individual rationality at $b = r$. Finally, for any $r, b \ge 0$,
reporting $r$ rather than $b$ changes expected utility by
\[
  [r x(r) - T(r)] - [r x(b) - T(b)] = \int_b^r [x(v) - x(b)]\,dv \ge 0,
\]
since the integrand is nonnegative when $r \ge b$ and nonpositive when $r < b$.
Thus~\eqref{eq:dsic} holds.
\end{proof}

\paragraph{Virtual profits, downward rounding, and discrete ironing.}
Fix seller $i$ and temporarily drop the subscript $i$, writing
$0 \le a_1 < \dots < a_d$ for its $d = m_i$ support points, $f_k$ and
$\bar f_k$ for the point and tail probabilities, and $a_0 = 0$. Define the
\emph{virtual profit} of support type $a_k$ by
\begin{equation}\label{eq:virtual-profit}
  \phi_k = a_k - \frac{(a_{k+1} - a_k) \bar f_{k+1}}{f_k}
  \quad (1 \le k < d),
  \qquad
  \phi_d = a_d.
\end{equation}
The score $\phi_k$ measures the marginal contribution of a sale at type $a_k$
to expected commission revenue once the information rent of all higher types
$a_\ell$ with $\ell > k$ is accounted for. Summing $f_k \phi_k$ over
$k = 1, \dots, d$ telescopes via
$\sum_{k=1}^d f_k a_k = a_1 \bar f_1 + \sum_{k=1}^{d-1}(a_{k+1} - a_k)\bar f_{k+1}$
and $\bar f_1 = 1$ to give $\sum_{k=1}^d f_k \phi_k = a_1 \ge 0$.

By~\eqref{eq:envelope-payment}, once the sale probabilities
$x(a_1), \dots, x(a_d)$ at the support points are fixed, assigning any strictly
larger sale probability to reports inside $(a_{k-1}, a_k)$ only raises the
information rent of types $a_k$ and above without generating sales on the prior
support. \emph{Downward rounding} minimizes these rents: reports $b < a_1$ are
ineligible and receive zero sale probability, while any report $b \ge a_1$ is
rounded down to $\lfloor b \rfloor_i = \max\{a_k : a_k \le b\}$, receiving the
allocation of that support point. Downward rounding is a design feature of our
revenue mechanisms rather than a restriction on feasible mechanisms; in
Section~\ref{sec:outcomes}, mechanisms that put greater weight on seller
surplus than on platform revenue round reports upward instead.

Because virtual profits $\phi_k$ need not increase with $k$, ranking sellers
directly by $\phi_k$ could violate monotonicity. We restore monotonicity by
discrete ironing, stated here for an arbitrary list of scores
$v_1, \dots, v_d \in \mathbb{R}$ on the support so that
Section~\ref{sec:outcomes} can apply the same operator to weighted surplus
objectives. Take the lower convex hull, or greatest convex minorant, of the
origin $(0, 0)$ together with the cumulative points
\[
  \left(\sum_{\ell=1}^k f_\ell,\ \sum_{\ell=1}^k f_\ell v_\ell\right),
  \qquad k = 1, \dots, d,
\]
and define the \emph{ironed score} $\bar v_k$ to be the slope of this hull over
the $k$th probability interval $[\sum_{\ell < k} f_\ell, \sum_{\ell \le k} f_\ell]$.
Equivalently, place each support point in its own block and repeatedly merge
adjacent blocks whenever their $f$-weighted average scores decrease, assigning
every type in each final \emph{ironing block} that block's $f$-weighted average
score. Ironing yields $\bar v_1 \le \dots \le \bar v_d$ and preserves the mean,
$\sum_{k=1}^d f_k \bar v_k = \sum_{k=1}^d f_k v_k$.

Applying this procedure to seller $i$'s virtual profits produces its
\emph{ironed virtual profits} $\bar\phi_{i,1} \le \dots \le \bar\phi_{i,m_i}$,
which satisfy $\mathbb{E}[\bar\phi_i(r_i)] = \mathbb{E}[\phi_i(r_i)] = a_{i,1} \ge 0$.
For reports $b \ge a_{i,1}$, we extend $\bar\phi_i$ via downward rounding by
setting $\bar\phi_i(b) = \bar\phi_i(\lfloor b \rfloor_i)$, and we write
$\bar\phi_i$ for $\bar\phi_i(r_i)$ when the argument is clear.

\begin{lemma}[Discrete ironing and commission bound]\label{lem:ironing}
\leavevmode
\begin{enumerate}
\item For any scores $v_1, \dots, v_d \in \mathbb{R}$ on a seller's support and
  any nondecreasing values $x_1 \le \dots \le x_d$,
  \begin{equation}\label{eq:ironing-general}
    \sum_{k=1}^d f_k v_k x_k \le \sum_{k=1}^d f_k \bar v_k x_k,
  \end{equation}
  with equality if $x_k$ is constant on every ironing block of $\bar v$.
\item In every feasible mechanism, each seller $i$'s ex ante expected
  commission payment satisfies
  \begin{equation}\label{eq:commission-bound}
    \mathbb{E}[T_i(r)]
    \le \mathbb{E}[\phi_i(r_i) x_i(r)]
    \le \mathbb{E}[\bar\phi_i(r_i) x_i(r)],
  \end{equation}
  and hence $R_S \le \mathbb{E}\big[\sum_{i=1}^n \bar\phi_i(r_i) D_i\big]$. Both
  inequalities in~\eqref{eq:commission-bound} hold with equality for seller $i$
  if, for every $r_{-i}$, the allocation $b \mapsto x_i(b, r_{-i})$ follows
  downward rounding and is constant on every ironing block of $\bar\phi_i$.
\end{enumerate}
\end{lemma}

\begin{proof}
For part~1, let $C_k = \sum_{\ell=1}^k f_\ell(v_\ell - \bar v_\ell)$ for
$k = 1, \dots, d$, with $C_0 = 0$. By construction of the lower convex hull,
$C_k \ge 0$ for all $k$, and $C_k = 0$ at the right endpoint of every ironing
block, including $C_d = 0$. Summation by parts gives
\[
  \sum_{k=1}^d f_k (v_k - \bar v_k) x_k
  = \sum_{k=1}^d (C_k - C_{k-1}) x_k
  = -\sum_{k=1}^{d-1} C_k (x_{k+1} - x_k) \le 0,
\]
since $C_k \ge 0$ and $x_{k+1} \ge x_k$. If $x$ is constant on every ironing
block, then $x_{k+1} - x_k = 0$ within each block while $C_k = 0$ at the
boundary between blocks, so every term vanishes.

For part~2, fix seller $i$ and $r_{-i}$, drop subscripts, and set
$x_k = x(a_k)$. By Lemma~\ref{lem:envelope},
$U(a_k) = \sum_{\ell=1}^k \int_{a_{\ell-1}}^{a_\ell} x(v)\,dv$. Averaging over
$r_i$ and exchanging the order of summation yields
\begin{equation}\label{eq:expected-rent-decomp}
  \mathbb{E}[U(r_i) \mid r_{-i}]
  = \sum_{\ell=1}^d \bar f_\ell \int_{a_{\ell-1}}^{a_\ell} x(v)\,dv
  = \int_0^{a_1} x(v)\,dv
    + \sum_{\ell=1}^{d-1} \bar f_{\ell+1} \int_{a_\ell}^{a_{\ell+1}} x(v)\,dv,
\end{equation}
where we used $\bar f_1 = 1$. Because $x(v) \ge 0$ on $[0, a_1)$ and
monotonicity gives $x(v) \ge x_\ell$ on $[a_\ell, a_{\ell+1})$, we obtain
$\mathbb{E}[U(r_i) \mid r_{-i}] \ge \sum_{\ell=1}^{d-1} \bar f_{\ell+1}(a_{\ell+1} - a_\ell) x_\ell$,
with equality under downward rounding. Subtracting this lower bound from
$\mathbb{E}[r_i x(r_i) \mid r_{-i}] = \sum_{k=1}^d f_k a_k x_k$ gives
$\mathbb{E}[T(r_i) \mid r_{-i}] \le \sum_{k=1}^d f_k \phi_k x_k$, and applying
part~1 to $v = \phi$ gives
$\sum_{k=1}^d f_k \phi_k x_k \le \sum_{k=1}^d f_k \bar\phi_k x_k$. Independence
across sellers lets us average over $r_{-i}$ to
obtain~\eqref{eq:commission-bound}, and
$\mathbb{E}[\bar\phi_i(r_i) x_i(r)] = \mathbb{E}[\bar\phi_i(r_i) D_i]$ gives
the bound on $R_S$.
\end{proof}

In the single-hotel example of Section~\ref{subsec:intro-welfare}, where $P = 0.8$
and $r \in \{1, 2.50\}$ with probability $1/2$ each,
equation~\eqref{eq:virtual-profit} gives $\phi_1 = 1 - 1.50 = -0.50$ and
$\phi_2 = 2.50$, which are already increasing. When the platform admits both types
under downward rounding, $x(b) = 0$ for $b < 1$ and $x(b) = 0.8$ for $b \ge 1$.
The envelope commission~\eqref{eq:envelope-commission} then charges $1$ per
booking at either report, leaving the high type $1.50$ in rent per booking, or
$1.20$ in expected utility at $r = 2.50$ and $0.60$ ex ante across both types.
Expected commission revenue equals expected virtual surplus,
$0.8 \times (-0.50 + 2.50)/2 = 0.80$.

\paragraph{Benchmarks.}
For any vector of item weights $w = (w_1, \dots, w_n)$ that may depend on
seller profits $r$, let
\[
  Y_w = \max\big(\{0\} \cup \{w_i : M_i = 1\}\big)
\]
be the largest positive weight among all fitting items, or $0$ if no fitting
item has positive weight. Writing $\mathbf{1} = (1, \dots, 1)$ and
$1 + w = (1 + w_1, \dots, 1 + w_n)$, and taking expectations over profits $r$
and fit $M$, we use four benchmark quantities throughout the paper:
\begin{equation}\label{eq:benchmarks}
  Q = \mathbb{E}[Y_{\mathbf{1}}] = 1 - \prod_{i=1}^n (1 - P_i),
  \qquad
  S = \mathbb{E}[Y_{\bar\phi}],
  \qquad
  V = \mathbb{E}[Y_{1 + \bar\phi}],
  \qquad
  W^{\mathrm{FB}} = \mathbb{E}[Y_{1 + r}].
\end{equation}
Here $Q \in (0, 1]$ is the probability that at least one of the $n$ items fits,
which bounds both the trade probability $q$ and the agent's surplus $U_B$. The
quantity $W^{\mathrm{FB}}$ is \emph{first-best welfare}: because inspection
consumes no real resources, a planner who observed seller profits would
maximize expected total surplus across all parties by inspecting items in
decreasing order of $r_i$ until the first match. As we show in
Sections~\ref{sec:pricing} and~\ref{sec:outcomes}, $S$ is the maximum platform
revenue when requests are free and the platform can direct the search order,
whereas $V$ is the supremum of platform revenue across all feasible two-sided
mechanisms, reflecting the extra unit of match value created on the buyer side
of each sale.

\section{Pricing Requests and Charging Both Sides}\label{sec:pricing}

When the platform charges both the agent per request and sellers per sale, each
completed trade generates surplus on two sides at once. On the seller side, seller $i$'s
marginal contribution to expected commission revenue after deducting information rents
is its ironed virtual profit $\bar\phi_i(r_i)$. On the buyer side, every match delivers
a net value of $1$. Because the agent can walk away before searching, expected request
payments never exceed the probability of trade. Combining both sides gives each seller a
priority score $1 + \bar\phi_i(r_i)$. Section~\ref{subsec:optimal-pricing} shows that no
feasible mechanism can earn more than the expected maximum positive combined score among
fitting items. This upper bound holds even when the platform reprices requests
dynamically during search. Moreover, simple upfront request fees based solely on each
seller's own report and public information approach this revenue supremum arbitrarily
closely. Section~\ref{sec:uniform} then characterizes the exact worst-case revenue loss
under a single uniform request fee across displayed items.

\subsection{Optimal Two-Sided Pricing}\label{subsec:optimal-pricing}

To connect our revenue bounds with the surplus-frontier analysis in
Section~\ref{sec:outcomes}, we first bound expected commission revenue plus any
nonnegative multiple of the trade probability. Let
\[
L = \max_{i:\,M_i = 1} \bar\phi_i(r_i)
\]
denote the highest ironed virtual profit among all fitting items. When
$M = (0, \dots, 0)$, we set $L = -\infty$ and adopt the convention $(-\infty)_+ = 0$.
For every $t \ge 0$, define
\begin{equation}\label{eq:curve}
J(t) = \mathbb{E}\big[(L + t)_+\big].
\end{equation}
Comparing~\eqref{eq:curve} with the benchmarks in~\eqref{eq:benchmarks} gives
$J(0) = \mathbb{E}[Y_{\bar\phi}] = S$ and $J(1) = \mathbb{E}[Y_{1 + \bar\phi}] = V$.
Here $t$ represents an extra per-sale weight placed on trade alongside seller commission
revenue.

\begin{lemma}[Virtual-surplus bound and revenue cap]\label{prop:curve}
\leavevmode
\begin{enumerate}
\item
For every $t \ge 0$ and every feasible upfront or history-dependent mechanism,
\begin{equation}\label{eq:credit}
R_S + t q \le \mathbb{E}\left[\sum_{i=1}^n \big(\bar\phi_i(r_i) + t\big) D_i\right] \le J(t).
\end{equation}
Consider free search with steerable order. Suppose the platform applies downward
rounding, ranks eligible sellers with $\bar\phi_i(\hat r_i) > -t$ in decreasing order of
$\bar\phi_i(\hat r_i)$ with ties broken by label, and charges the envelope
commissions~\eqref{eq:envelope-commission}. Then both inequalities in~\eqref{eq:credit}
hold with equality. Moreover, $J$ is continuous, nondecreasing, convex, and piecewise
linear on $[0, \infty)$. Its right derivative is $\Pr(L \ge -t)$ for all $t \ge 0$, and
its left derivative is $\Pr(L > -t)$ for all $t > 0$.
\item
In particular, $S = J(0)$ is the maximum revenue across all feasible mechanisms with
zero request fees, and steerable free search attains $S$. Furthermore, every feasible
upfront or history-dependent two-sided mechanism satisfies
\begin{equation}\label{eq:joint}
\Pi \le \Pi + U_B = R_S + q \le V.
\end{equation}
\end{enumerate}
\end{lemma}

Lemma~\ref{lem:ironing} bounds commission revenue by expected ironed virtual profit.
Because the agent buys at most one fitting item, the sum
$\sum_{i=1}^n (\bar\phi_i(r_i) + t) D_i$ never exceeds $(L + t)_+$, which
gives~\eqref{eq:credit}. Under steerable free search, ranking eligible sellers by
$\bar\phi_i(\hat r_i)$ keeps each seller's sale probability monotone and constant on
ironing blocks. Whenever $L > -t$, this ranking also sells the fitting item with the
highest ironed virtual profit. Setting $t = 0$ shows that $S$ is the maximum zero-fee
revenue. Setting $t = 1$ and using $U_B = q - R_B \ge 0$ from~\eqref{eq:rb-bound} yields
the two-sided revenue cap~\eqref{eq:joint}. Appendix~\ref{app:pricing-basics} provides
the full proof of Lemma~\ref{prop:curve}.

By Lemma~\ref{prop:curve}, no feasible mechanism can earn more than $V$, even if it
adjusts request fees dynamically after failed inspections. To approach $V$, it suffices
to implement the ranking of Lemma~\ref{prop:curve} at $t = 1$ while leaving the agent
almost no surplus. Simple upfront request fees accomplish both tasks. For each eligible
seller with a positive score $s_i(\hat r_i) = 1 + \bar\phi_i(\hat r_i) > 0$, the
platform sets a small search index $z_i \in (0, \varepsilon)$ that increases strictly
with $s_i(\hat r_i)$. It then prices item $i$'s request at $c_i = P_i(1 - z_i)$, just
below the fit probability $P_i$. This fee depends only on seller $i$'s report and public
information, yet it aligns the agent's Weitzman search order with the platform's
two-sided ranking.
\Needspace{10\baselineskip}

\begin{theorem}[Optimal two-sided pricing]\label{thm:both}
For every $\varepsilon \in (0, 1)$, define the upfront mechanism
$\mathcal{M}_\varepsilon$ as follows. Given reports $\hat r \in \mathbb{R}_+^n$, apply
downward rounding and withhold every seller $i$ with $\hat r_i < a_{i,1}$. For each
seller $i$ with $\hat r_i \ge a_{i,1}$, set $s_i(\hat r_i) = 1 + \bar\phi_i(\hat r_i)$.
Withhold seller $i$ if $s_i(\hat r_i) \le 0$. If $s_i(\hat r_i) > 0$, display seller $i$
with the envelope commission~\eqref{eq:envelope-commission} and the upfront request fee
\begin{equation}\label{eq:price}
c_i(\hat r_i) = P_i\left(1 - \frac{\varepsilon s_i(\hat r_i)}{1 + s_i(\hat r_i)}\right).
\end{equation}
Then $\mathcal{M}_\varepsilon$ is feasible, uses simple request fees, and achieves
expected revenue
\begin{equation}\label{eq:both-revenue}
\Pi(\mathcal{M}_\varepsilon) = V - \varepsilon\,\mathbb{E}\left[\frac{Y_{1 + \bar\phi}}{1 + Y_{1 + \bar\phi}}\right] \ge (1 - \varepsilon) V.
\end{equation}
\emph{Consequently, the supremum of platform revenue across all feasible upfront or
history-dependent mechanisms equals $V$.}
\end{theorem}

\begin{proof}
Every displayed seller $i \in F(\hat r)$ satisfies $\hat r_i \ge a_{i,1}$ and
$s_i(\hat r_i) > 0$. Here $s_i(\hat r_i)$ depends only on $\hat r_i$ and public
information, and is nondecreasing in $\hat r_i$. Because $s \mapsto s/(1 + s)$ increases
strictly from $(0, \infty)$ into $(0, 1)$, $c_i(\hat r_i)$ in~\eqref{eq:price} lies in
$(0, P_i)$ and is nonincreasing in $\hat r_i$. Thus $\mathcal{M}_\varepsilon$ uses
simple request fees, and each displayed item $i \in F(\hat r)$ has search index
\[
z_i(\hat r_i) = 1 - \frac{c_i(\hat r_i)}{P_i} = \frac{\varepsilon s_i(\hat r_i)}{1 + s_i(\hat r_i)} \in (0, \varepsilon).
\]
By Lemma~\ref{lem:search}, the agent inspects $F(\hat r)$ in decreasing order of
$z_i(\hat r_i)$ with ties broken by label, stopping at the first match. Because
$z_i(\hat r_i)$ increases strictly with $\bar\phi_i(\hat r_i)$, this inspection order
matches the steerable free-search ranking of Lemma~\ref{prop:curve} at $t = 1$.
Lemma~\ref{lem:envelope} and Lemma~\ref{prop:curve} at $t = 1$ then imply that
$\mathcal{M}_\varepsilon$ is feasible and satisfies $R_S + q = V$.

Now evaluate the agent's surplus at truthful reports $\hat r = r$. If no displayed item
fits, then $D_i = 0$ for all $i$ and $Y_{1 + \bar\phi} = 0$. If at least one displayed
item fits, the agent buys the first fitting item $i^*$. That item attains
$s_{i^*}(r_{i^*}) = 1 + L = Y_{1 + \bar\phi} > 0$ and has index
$z_{i^*}(r_{i^*}) = \varepsilon Y_{1 + \bar\phi}/(1 + Y_{1 + \bar\phi})$.
By~\eqref{eq:agent-pay-surplus} and~\eqref{eq:outcomes}, expected buyer surplus equals
$U_B(\mathcal{M}_\varepsilon) = \varepsilon\,\mathbb{E}\big[Y_{1 + \bar\phi}/(1 + Y_{1 + \bar\phi})\big]$.
Substituting $U_B(\mathcal{M}_\varepsilon)$ into
$\Pi(\mathcal{M}_\varepsilon) = R_S + q - U_B(\mathcal{M}_\varepsilon)$ gives the
equality in~\eqref{eq:both-revenue}, and
$Y_{1 + \bar\phi}/(1 + Y_{1 + \bar\phi}) \le Y_{1 + \bar\phi}$ gives
$\Pi(\mathcal{M}_\varepsilon) \ge (1 - \varepsilon) V$. Letting
$\varepsilon \downarrow 0$ and combining with~\eqref{eq:joint} completes the proof.
\end{proof}

The combined score $1 + \bar\phi_i(r_i)$ parallels the two-sided ranking scores in
\citet{gomes} and \citet{chu} within sequential search with priced requests. On the
buyer side, compressing search indices toward zero mirrors the index-pricing
construction of \citet{chawla}. Adding $1$ to every seller's ironed virtual profit
preserves the relative order among sellers with $\bar\phi_i(r_i) > 0$. At the same time,
it expands the displayed list to admit sellers with $\bar\phi_i(r_i) \in (-1, 0]$.
Deducting higher types' rents makes marginal commission revenue nonpositive for these
added sellers, yet the buyer's request fees more than cover that seller-side shortfall.

Under upfront pricing, the agent inspects only items with strictly positive search
indices $z_i > 0$. Any upfront mechanism with positive trade probability therefore
leaves the agent strictly positive surplus $U_B > 0$ and earns $\Pi \le V - U_B < V$. By
contrast, a mechanism with zero trade probability earns zero revenue on both sides.
Meanwhile, $Y_{1 + \bar\phi}$ is defined over $2^n \prod_{i=1}^n m_i$ joint
realizations, yet independence across sellers allows fast exact evaluation of $V$. We
iron all seller priors in $O(m)$ time, sort the at most $m$ positive combined support
scores, and sweep their tail probabilities in $O(m \log m)$ arithmetic operations. Both
results are stated below and proved in Appendix~\ref{app:pricing-basics}.

\begin{corollary}[Upfront mechanisms do not attain $V$]\label{cor:attain}
\emph{In every market, $V > 0$, and every feasible upfront mechanism satisfies
$\Pi < V$.}
\end{corollary}

\begin{corollary}[Exact computation of $V$]\label{cor:value}
\emph{Given $(P_i)_{i=1}^n$ and the sellers' finite-support priors, the revenue supremum
$V$ can be computed in $O(m \log m)$ arithmetic operations.}
\end{corollary}

Before turning to restricted pricing regimes, we record a general implementation lemma
that converts any report-independent family of search options into a feasible mechanism.
Section~\ref{sec:uniform} uses it to test uniform-fee menus, Section~\ref{sec:display}
uses it for neutral display, and Sections 5 and 6 use it for constrained menus.

Let $\mathcal{D}$ be a nonempty family of \emph{report-independent search options}, such
as displayed subsets paired with upfront request fees or a free-search rule. Assume that
$\mathcal{D}$ contains a null option $D_\emptyset$ that displays nothing. Because an
option $D \in \mathcal{D}$ does not depend on sellers' reports, optimal search under $D$
induces a fixed buyer-side term $b(D) \in \mathbb{R}$ and fixed sale probabilities
$x(D) = (x_1(D), \dots, x_n(D)) \in [0, 1]^n$. These satisfy $b(D_\emptyset) = 0$,
$x(D_\emptyset) = (0, \dots, 0)$, and $\sup_{D \in \mathcal{D}} |b(D)| < \infty$. In our
baseline model, $b(D) \in [0, 1]$ is the expected request payment. For any eligibility
set $E \subseteq N$, define
\[
\mathcal{D}(E) = \big\{D \in \mathcal{D} : x_j(D) = 0 \text{ for all } j \notin E\big\}
\]
as the sub-menu of options that give zero sale probability to every seller outside $E$.
Note that $D_\emptyset \in \mathcal{D}(E)$ and $\mathcal{D}(N) = \mathcal{D}$. Given
reports $\hat r \in \mathbb{R}_+^n$, let
$E(\hat r) = \{i \in N : \hat r_i \ge a_{i,1}\}$ denote the set of eligible sellers
under downward rounding.

\begin{lemma}[Fixed-menu implementation]\label{lem:menu}
\leavevmode
\begin{enumerate}
\item
Suppose $\mathcal{D}$ is finite and equipped with a fixed strict tie-breaking order
$\succ$. For each report profile $\hat r \in \mathbb{R}_+^n$, select the $\succ$-first
option $D^*(\hat r)$ in
\begin{equation}\label{eq:menu}
\arg\max_{D \in \mathcal{D}(E(\hat r))}\left\{b(D) + \sum_{i \in E(\hat r)} \bar\phi_i(\hat r_i) x_i(D)\right\}
\end{equation}
and charge the envelope commissions~\eqref{eq:envelope-commission}. This rule yields a
feasible mechanism with expected revenue
\[
\Pi = \mathbb{E}\left[\max_{D \in \mathcal{D}}\left\{b(D) + \sum_{i=1}^n \bar\phi_i(r_i) x_i(D)\right\}\right].
\]
\item
For an arbitrary family $\mathcal{D}$ containing $D_\emptyset$, let $\Pi^*(\mathcal{D})$
denote the supremum of expected revenue over all feasible mechanisms that select options
from $\mathcal{D}$. Then
\[
\Pi^*(\mathcal{D}) = \mathbb{E}\left[\sup_{D \in \mathcal{D}}\left\{b(D) + \sum_{i=1}^n \bar\phi_i(r_i) x_i(D)\right\}\right].
\]
In particular, any mapping $r \mapsto \tilde D(r) \in \mathcal{D}$ on the prior support
satisfies
$\Pi^*(\mathcal{D}) \ge \mathbb{E}\big[b(\tilde D(r)) + \sum_{i=1}^n \bar\phi_i(r_i) x_i(\tilde D(r))\big]$.
\end{enumerate}
\end{lemma}

Once seller $i$'s report reaches $a_{i,1}$, the eligible menu $\mathcal{D}(E(\hat r))$
no longer depends on $\hat r_i$. On this fixed menu, maximizing an objective that is
affine in $\bar\phi_i(\hat r_i)$ under fixed tie-breaking keeps
$x_i(\cdot, \hat r_{-i})$ monotone and constant on ironing blocks.
Lemma~\ref{lem:envelope} and Lemma~\ref{lem:ironing} then guarantee feasibility and
exact virtual-objective revenue for any finite menu. For an arbitrary menu, only
finitely many rounded support profiles exist, so choosing one near-optimal option per
profile reduces part 2 to part 1. Appendix~\ref{app:pricing-basics} gives the complete
proof.

\subsection{Uniform Request Fees}\label{sec:uniform}

Theorem~\ref{thm:both} uses item-specific request fees to accomplish two tasks at once:
extracting the agent's match surplus and ordering items by their two-sided scores. In
practice, a platform may instead quote a single site-wide request fee $c \ge 0$ across
all displayed items $i \in F$, while still curating $F$ and charging sale commissions.
At any positive uniform fee $c > 0$, a displayed item has search index
$z_i = 1 - c / P_i$. Regardless of seller commissions, the agent skips every item with
$P_i \le c$ and inspects the rest of $F$ from highest fit probability $P_i$ to lowest.
Several displayed items may share the same fit probability when $c > 0$. In that case,
we allow the agent to break equal-$P_i$ ties using the restriction of any exogenous
random total order $\pi$ on $N$. We require only that $\pi$ be independent of profits
$r$, reports $\hat r$, fit $M$, and the platform's display choice. This rule nests both
the fixed label order of Section~\ref{subsec:model-search} and uniformly random
tie-breaking within equal-$P_i$ groups.

When the uniform fee is $c = 0$, every displayed item has index $z_i = 1$, and how the
agent orders $F$ depends on the free-search institution. We compare four zero-fee
regimes:
\begin{enumerate}
\item
\emph{Steerable zero-fee order}: at $c = 0$, the platform specifies the inspection order
on $F$ as a function of $\hat r$.
\item
\emph{Neutral zero-fee order}: at $c = 0$, the agent inspects $F$ in a uniformly random
order.
\item
\emph{Fixed exogenous zero-fee order}: at $c = 0$, the agent inspects $F$ along a fixed
total order $\pi_0$ on $N$ given before mechanism design.
\item
\emph{Strictly positive uniform fees only}: $c = 0$ is prohibited, so every nonempty
display posts $c > 0$.
\end{enumerate}

Within each regime, we also distinguish two timing conventions for setting the uniform
price. Let $R_{\mathrm{pre}}$ denote the revenue supremum across feasible uniform-fee
mechanisms that fix $c$ before sellers report. Under pre-report pricing, $F$,
commissions, and any steerable zero-fee order may still depend on $\hat r$. Let
$R_{\mathrm{post}}$ denote the corresponding supremum when $c$ may also depend on
$\hat r$ and pre-search mechanism randomization. Write $R_+$ for $R_{\mathrm{pre}}$ in
the fourth regime where $c > 0$ is required. Consider posting $c = P_1 / 2 > 0$ and
displaying seller $1$ alone with envelope commission~\eqref{eq:envelope-commission}
whenever $\hat r_1 \ge a_{1,1}$ and $P_1 / 2 + P_1 \bar\phi_1(\hat r_1) > 0$. This
mechanism is feasible and earns at least
$\frac{1}{2} P_1 \Pr(\bar\phi_1(r_1) \ge 0) > 0$. Every market therefore satisfies
$0 < R_+ \le R_{\mathrm{pre}} \le R_{\mathrm{post}} \le V$.

Theorem~\ref{thm:uniform} gives the exact worst-case ratio between unrestricted revenue
$V$ and uniform-fee revenue for every seller count $n \ge 1$ and every zero-fee regime.
Write $C_n = 1 + H_{n-1}$, where $H_k = \sum_{j=1}^k 1/j$ and $H_0 = 0$. Let
$\rho \approx 0.37933$ be the unique root of $\xi^4 + 3\xi^3 - 2\xi^2 - 5\xi + 2 = 0$ in
$(0, 1/2)$.
\Needspace{3\baselineskip}

\begin{theorem}[Complete classification of uniform request fees]\label{thm:uniform}
Fix $n \ge 1$ and any of the four zero-fee regimes. Across all $n$-seller markets in our
baseline model, pre-report and post-report uniform pricing share the tight worst-case
ratio
\[
\sup \frac{V}{R_{\mathrm{pre}}} = \sup \frac{V}{R_{\mathrm{post}}}.
\]
\emph{Table~\ref{tab:uniform} gives this common exact value.}
\end{theorem}

\begin{table}[!htbp]
\caption{Exact worst-case revenue ratio
$\sup(V / R_{\mathrm{pre}}) = \sup(V / R_{\mathrm{post}})$ for $n$ sellers. Here
$C_n = 1 + H_{n-1}$ with $H_0 = 0$, so $C_3 = 5/2$ and $C_4 = 17/6$. The constant
$\rho \in (0, 1/2)$ is the unique root of
$\xi^4 + 3\xi^3 - 2\xi^2 - 5\xi + 2 = 0$.}\label{tab:uniform}
\centering
\small
\setlength{\tabcolsep}{5pt}
\renewcommand{\arraystretch}{1.23}
\begin{tabular}{@{}lccc@{}}
\toprule
Zero-fee search regime & $n = 3$ & $n = 4$ & All other $n \ge 1$ \\
\midrule
Steerable zero-fee order & $5/2$ & $17/6$ & $C_n$ \\
Neutral zero-fee order & $5/2$ & $17/6$ & $C_n$ \\
Fixed exogenous zero-fee order & $(3 + \sqrt{5})/2 \approx 2.618$ & $2 + \rho + \dfrac{1 - \rho^2}{2 - \rho^2} \approx 2.841$ & $C_n$ \\
Strictly positive uniform fees only & $(3 + \sqrt{5})/2 \approx 2.618$ & $2 + \rho + \dfrac{1 - \rho^2}{2 - \rho^2} \approx 2.841$ & $C_n$ \\
\bottomrule
\end{tabular}
\end{table}

Three features of Table~\ref{tab:uniform} deserve emphasis. First, pre-report and
post-report pricing match in their worst-case ratio across markets, not on every fixed
market. When profits are private, observing $\hat r$ before choosing $c$ can strictly
raise revenue, as shown at the end of Appendix~\ref{app:uni-instance}. In our worst-case
families, however, profits are deterministic, so reports reveal no new information and
$R_{\mathrm{pre}} = R_{\mathrm{post}}$. Second, both steerable and neutral free search
achieve the tight factor $1 + H_{n-1}$ for all $n \ge 1$. Giving up ranking control
during free search does not worsen the worst-case uniform-fee guarantee when free search
is neutral. Third, forbidding zero fees or imposing an unfavorable fixed order changes
the tight ratio only at $n = 3$ and $n = 4$. Moreover, every entry in
Table~\ref{tab:uniform} lies strictly below $1 + H_n$, so $V \le (1 + H_n) R_+$ holds
for all $n \ge 1$.

A simple family of markets explains the $1 + H_{n-1}$ benchmark. Fix $n \ge 2$ and small
$\eta \in (0, 1)$. Give sellers $1, \dots, n - 1$ fit probabilities $P_i = \eta / i$ and
deterministic profits $r_i = 0$. Give seller $n$ fit probability $P_n = \eta^2 / n$ and
deterministic profit $r_n = \eta / P_n$. Unrestricted two-sided pricing places seller
$n$ first for an expected contribution of $\eta + O(\eta^2)$. When item $n$ fails to
fit, it also collects $\eta H_{n-1} + O_n(\eta^2)$ in request fees from the agent across
the first $n - 1$ items, giving $V = \eta(1 + H_{n-1}) + O_n(\eta^2)$. Now consider any
uniform fee $c$. If $c \ge P_n$, the agent skips seller $n$, and fewer than $\eta / c$
zero-profit items satisfy $P_i > c$. Revenue is then below $(\eta / c) c = \eta$. If
$0 \le c < P_n$, request fees across at most $n$ inspections total at most
$n P_n = \eta^2$, and expected commission from seller $n$ is at most $P_n r_n = \eta$.
Thus $R_{\mathrm{post}} \le \eta + \eta^2$, and $V / R_{\mathrm{post}} \to 1 + H_{n-1}$
as $\eta \downarrow 0$.

Now suppose the moderate sellers ahead of seller $n$ also carry positive profits.
Reaching seller $n$ at a positive uniform fee still requires $c < P_n$, so the agent
inspects every displayed higher-probability seller before seller $n$. If the fixed
zero-fee order $\pi_0$ also lists sellers from largest $P_i$ to smallest, setting
$c = 0$ reproduces that same unfavorable order. At $n = 3$ and $n = 4$, balancing the
moderate sellers' fit probabilities against their profits pushes $V / R_+$ slightly
above $5/2$ and $17/6$.

Appendices~\ref{app:uniform-main} through~\ref{app:uni-neutral} prove all upper bounds
by combining two families of price tests. Order sellers so that $P_1 \ge \dots \ge P_n$
and write $A_i = P_i\,\mathbb{E}[(1 + \bar\phi_i(r_i))_+]$. As $c$ approaches $P_j$ from
below, the platform collects $P_i - P_j$ less per request on each earlier item $i < j$.
The resulting prefix test bounds reach-weighted sums of $A_i - (P_i - P_j)$ by $R_+$. A
second test lets $c$ approach $P_n$ from below and truncates each combined score at
$1 + R_+ - P_n / P_i$. After Appendix~\ref{app:uni-ties} treats ties at the minimum fit
probability, this truncation reduces $V / R_+$ to a recurrence over the first $n - 1$
sellers.

When $R_+ \ge 1$, a geometric sum bounds this recurrence by $1 + H_{n-1}$. Suppose
instead that $0 < R_+ < 1$. At $n = 3$, the two-seller test
$P_2 + (1 - R_+) A_2 \le R_+$ caps the final increment at
$\min\{1/(1 + R_+),\ 1/(2 - R_+^2)\}$. Those two branches meet at
$\tau = (\sqrt{5} - 1)/2$ to give $2 + \tau = (3 + \sqrt{5})/2$, while
Appendix~\ref{app:uni-four} resolves $n = 4$ by piecewise convexity. For $n \ge 5$,
Appendix~\ref{app:uni-harmonic} combines weighted prefix tests on the first four sellers
to leave slack $R_+ / 25$ at step four. Induction then propagates that slack to all
$n \ge 5$ using positive fees alone. Under neutral free search at $n \in \{3, 4\}$,
Appendix~\ref{app:uni-neutral} pairs seller $n$ with at most one rival at $c = 0$ via
Lemma~\ref{lem:menu} to restore $5/2$ and $17/6$.

We close Section~\ref{sec:pricing} with two complements to Theorem~\ref{thm:uniform},
both proved in Appendix~\ref{app:uni-instance}. First, suppose seller profits vanish so
only the agent pays. All $n$ items then contribute harmonic request-fee terms, and the
tight ratio equals $H_n$ under every zero-fee rule. The same ratio $H_n$ holds when both
pricing regimes prohibit seller commissions, where $Q$ is the item-specific revenue
supremum. This case gives the exact binary-fit constant behind the logarithmic
uniform-pricing gap in \citet{chawla}. Second, under steerable zero-fee order, $V$
satisfies a sharper instance-wise bound. Up to an additive match-probability term below
$1$, the multiplier on $R_{\mathrm{pre}}$ is only $2$. Ratios well above $2$ can
therefore arise only when uniform-fee revenue $R_{\mathrm{pre}}$ is small relative to
the market match probability $Q$.

\begin{proposition}[Zero seller profits and steerable instance-wise bound]\label{prop:uniform-complements}
\leavevmode
\begin{enumerate}
\item
Restrict attention to $n$-seller markets with $r_i \equiv 0$ for all $i \in N$. Under
every zero-fee regime, $V = Q$ and
\[
\sup \frac{Q}{R_+} = \sup \frac{Q}{R_{\mathrm{pre}}} = \sup \frac{Q}{R_{\mathrm{post}}} = H_n.
\]
\item
Consider steerable zero-fee order on any market with $n \ge 2$ ordered so that
$P_1 \ge P_2 \ge \dots \ge P_n$. Writing $Q_j = 1 - \prod_{i=1}^j (1 - P_i)$, we have
\begin{equation}\label{eq:uni-instance}
V \le 2 R_{\mathrm{pre}} + \frac{1}{n - 1} \sum_{j=1}^{n-2} Q_j \le (1 + H_{n-1}) R_{\mathrm{pre}},
\end{equation}
where the empty sum at $n = 2$ equals $0$.
\end{enumerate}
\end{proposition}

In part 1, displaying $\{1, \dots, j\}$ and letting $c$ approach $P_j$ from below yields
$R_+ \ge j P_j \prod_{i=1}^{j-1}(1 - P_i)$. Summing
$P_j \prod_{i=1}^{j-1}(1 - P_i) \le R_+ / j$ gives $Q \le H_n R_+$, and $P_i = \eta / i$
matches this bound as $\eta \downarrow 0$. In part 2, steerable free search guarantees
$S \le R_{\mathrm{pre}}$. Combining this zero-fee bound with a positive-fee test on
sellers $2, \dots, n$ just below $P_n$ cancels the leading $Q$ term in $V \le S + Q$.
Only the prefix match-probability average in~\eqref{eq:uni-instance} remains.

% Earlier chapters use lem:menu for the fixed-menu argument.
% Keep the legacy key used by the remaining draft sections.
\ifcsname r@lem:menu\endcsname
  \expandafter\let\csname r@lem:choice\expandafter\endcsname\csname r@lem:menu\endcsname
\fi

\Needspace{11\baselineskip}
\section{Free Search and Neutral Display}\label{sec:neutral}

When market convention, regulation, or user acquisition keeps requests free, the platform
earns revenue solely from seller commissions. If the platform could still steer the agent's
free-search order, it would rank sellers with positive ironed virtual profit from highest to
lowest. By Lemma~\ref{prop:curve} at $t = 0$, each added seller would then sell only after
every more profitable item failed, achieving optimal zero-fee revenue $S$. Under neutral
display, however, the agent chooses uniformly at random among all displayed items that fit.
Admitting a lower-commission seller can now divert orders away from higher-commission rivals
whenever both items fit. Even without control over search order, the platform can still curate
which subset of sellers to display.

Section~\ref{sec:display} formulates this neutral-display problem, reduces optimal mechanism
design to subset selection via Lemma~\ref{lem:menu}, and characterizes its dominance structure
and computational hardness. Section~\ref{sec:prefix} analyzes simple prefix rules that rank
sellers by per-sale value and choose only a cutoff. We derive exact worst-case guarantees in
terms of match probabilities and prove truthfulness under private profits. In sparse markets,
restricting neutral displays to prefixes loses only a second-order fraction $Q^2 / 36$.
Section~\ref{sec:bias} extends these prefix bounds to position-biased free search and explains
why partial obedience to an exogenous order restores a first-order prefix loss. Finally,
Section~\ref{sec:scheme} develops a unified efficient polynomial-time approximation scheme, or
EPTAS, that is truthful for every announced grid shift.

\Needspace{11\baselineskip}
\subsection{The Neutral Display Problem, Structure, and Hardness}\label{sec:display}

For any displayed subset $F \subseteq N$, write $N_F = \sum_{j \in F} M_j$ for the number of
fitting items in $F$ and define $\Gamma_F(u) = \prod_{j \in F}(1 - P_j u)$ for $u \in [0, 1]$,
with $\Gamma_\emptyset(u) = 1$. Under neutral display, the agent buys an item chosen uniformly
at random among the fitting items in $F$, and buys nothing when $N_F = 0$. Equivalently,
assign each item $j \in F$ an independent arrival time $U_j$ drawn uniformly from $[0, 1]$,
and let the agent take the earliest-arriving fitting item. Conditional on $M_i = 1$ and
$U_i = u$, each rival $j \in F \setminus \{i\}$ both fits and arrives before $u$ independently
with probability $P_j u$. Consequently, each displayed seller $i \in F$ sells with probability
\begin{equation}\label{eq:integral}
x_i(F) = P_i\,\mathbb{E}\!\left[\frac{1}{1 + N_{F \setminus \{i\}}}\right] = P_i \int_0^1 \Gamma_{F \setminus \{i\}}(u)\,du,
\end{equation}
and we set $x_i(F) = 0$ for $i \notin F$. Given any real weight vector
$w = (w_1, \dots, w_n) \in \mathbb{R}^n$, the expected value of displaying $F$ is
\begin{equation}\label{eq:display}
\Phi_w(F) = \sum_{i \in F} w_i x_i(F) = \mathbb{E}\!\left[\frac{\sum_{i \in F} w_i M_i}{\max\{1, N_F\}}\right].
\end{equation}
When sale commissions are fixed and known, $w_i$ equals seller $i$'s commission. When seller
profits are private, $w_i$ equals seller $i$'s ironed virtual profit $\bar\phi_i(r_i)$.
Applying our fixed-menu implementation lemma to the finite menu of all subsets $F \subseteq N$
characterizes optimal neutral revenue.

\begin{proposition}[Optimal neutral revenue]\label{prop:neutral}
Under neutral free search, the maximum expected revenue across all feasible mechanisms is
\begin{equation}\label{eq:neutral-opt}
R_{\mathrm{neu}} = \mathbb{E}_r\!\left[\max_{F \subseteq N} \Phi_{\bar\phi(r)}(F)\right].
\end{equation}
An optimal deterministic display rule applies downward rounding and considers only eligible
sellers with $\bar\phi_i(\hat r_i) > 0$. It then maximizes $\Phi_{\bar\phi(\hat r)}(F)$ over
subsets of those sellers under fixed tie-breaking and charges the envelope
commissions~\eqref{eq:envelope-commission}.
\end{proposition}

Removing all nonpositive-weight sellers from any subset $F$ weakly raises the realized average
weight in~\eqref{eq:display} on every match realization. Preferring smaller subsets in
tie-breaking within Lemma~\ref{lem:menu} therefore automatically drops every seller with
$\bar\phi_i(\hat r_i) \le 0$ and attains~\eqref{eq:neutral-opt}.
Appendix~\ref{app:neutral-display} gives the full proof.

Motivated by Proposition~\ref{prop:neutral}, fix positive weights and index the sellers so
that $w_1 \ge w_2 \ge \dots \ge w_n > 0$, breaking equal-weight ties by label. Write
$[k] = \{1, \dots, k\}$ for $1 \le k \le n$, with $[0] = \emptyset$. We compare three
benchmarks on this fixed-weight instance:
\begin{equation}\label{eq:display-benchmarks}
S_w = \mathbb{E}[Y_w], \qquad \mathrm{OPT}_w = \max_{F \subseteq N} \Phi_w(F), \qquad \mathrm{TOP}_w = \max_{0 \le k \le n} \Phi_w([k]).
\end{equation}
Under steerable free search, ranking all sellers in weight order $1, \dots, n$ attains $S_w$.
Under neutral display, the platform earns $\mathrm{OPT}_w$ when it can display any subset and
$\mathrm{TOP}_w$ when it restricts displays to prefixes of the weight ranking. In the
three-hotel example of Section~\ref{subsec:intro-neutral} with $w = (14, 7, 6)$ and
$P = (0.5, 0.4, 1)$, steerable order earns
$0.5 \times 14 + 0.5 \times 0.4 \times 7 + 0.5 \times 0.6 \times 6 = 10.20$. Optimal neutral
display skips the second hotel to earn $\mathrm{OPT}_w = 8$, whereas the best prefix displays
all three hotels to earn $\mathrm{TOP}_w = 7.90$. Skipping the middle hotel recovers only
$0.10$ beyond the best prefix.

The three benchmarks in~\eqref{eq:display-benchmarks} also correspond to the random-order
prophet secretary problem of \citet{correa} and \citet{arnosti}. In that setting, items have
independent binary values $w_i M_i$. Because zero realizations are never worth accepting,
personalized static thresholds simply decide in advance which subset $F \subseteq N$ to accept
upon a match and earn $\mathrm{OPT}_w$. A single static threshold with fixed label
tie-breaking at equality instead selects a prefix $[k]$ and earns $\mathrm{TOP}_w$. By
contrast, the omniscient prophet earns $S_w$.

Maximizing $\Phi_w(F)$ over $F \subseteq N$ coincides with the single-rider First Acceptance
problem of \citet{ekbatani}. There, notified drivers accept independently, and the first
accepting driver in a uniformly random order wins. By Theorem 3.1 of \citet{ekbatani}, finding
an optimal neutral display is NP-hard even with known positive weights. Evaluating $\Phi_w(F)$
for a given subset $F$, by contrast, is straightforward. Expanding
$\Gamma_{F \setminus \{i\}}(u)$ in~\eqref{eq:integral} and integrating term by term takes
$O(n^3)$ arithmetic operations across all $i \in F$.

Although optimal displays can skip middle sellers, they obey a clean two-dimensional dominance
order, connecting to offer ordering in \citet{cominetti}. Say that seller $j$ \emph{dominates}
seller $i$ if $w_j \ge w_i$ and $P_j \ge P_i$, requiring $j < i$ whenever
$(w_j, P_j) = (w_i, P_i)$. Call a subset $F \subseteq N$ \emph{dominance-closed} if $F$
contains every seller $j \in N$ that dominates some member $i \in F$.

\begin{lemma}[Competition and dominance]\label{lem:dominance}
For any subsets $F \subseteq F' \subseteq N$, every seller $i \in F$ satisfies
$x_i(F) \ge x_i(F')$. Moreover, for any weight vector $w \in \mathbb{R}^n$, there exists an
optimal neutral display maximizing $\Phi_w(F)$ that is dominance-closed.
\end{lemma}

\begin{proposition}[Exact optimization under bounded dominance width]\label{prop:width}
Suppose the largest set of pairwise incomparable sellers under dominance has size $d$. Then an
optimal neutral display can be found in $O(n^3 (n + 1)^d)$ arithmetic operations. In
particular, if either weights or fit probabilities take at most $K$ distinct values, then
$d \le K$.
\end{proposition}

In Lemma~\ref{lem:dominance}, deleting a competitor removes a factor $1 - P_j u \in [0, 1]$
from~\eqref{eq:integral} and raises every remaining seller's sale probability. Suppose an
optimal display includes seller $i$ while omitting a seller $j$ that dominates $i$. Seller $i$
makes a nonnegative marginal contribution, and replacing $i$ with $j$ yields at least as much
value. Repeated replacements yield a dominance-closed optimum. Every dominance-closed set is
uniquely determined by its antichain of minimal elements, of size at most $d$. Enumerating the
at most $\sum_{r=0}^d \binom{n}{r} \le (n + 1)^d$ antichains and evaluating~\eqref{eq:display}
in $O(n^3)$ time per candidate proves Proposition~\ref{prop:width}.
Appendix~\ref{app:neutral-display} provides the formal proofs of Lemma~\ref{lem:dominance} and
Proposition~\ref{prop:width}.

\Needspace{11\baselineskip}
\subsection{Best Prefixes, Sparse Markets, and Practical Certificates}\label{sec:prefix}

Extending a prefix $[k]$ to lower-ranked sellers creates new sales when all earlier items fail
to fit. Yet it also diverts sales from higher-weight sellers when multiple items fit. Two
match probabilities govern this trade-off. For any subset $F \subseteq N$, write
$q_F = 1 - \prod_{i \in F}(1 - P_i)$ for the probability that at least one item in $F$ fits,
so $q_N = Q$. Fix positive weights $w_1 \ge \dots \ge w_n > 0$ throughout our fixed-weight
comparisons, and write $q^* = q_{F^*}$ for the sale probability of an optimal neutral display
$F^*$. For every $x \ge 0$, define
\[
g(x) = 1 - e^{-x}, \qquad \psi(x) = \int_0^1 e^{-x u}\,du, \qquad D(x) = \int_0^1 u e^{x(1 - u)}\,du.
\]
For $x > 0$, direct integration gives $\psi(x) = g(x) / x$ and $D(x) = (e^x - 1 - x) / x^2$,
while $\psi(0) = 1$ and $D(0) = 1/2$. Here $g(x)$ tracks total sale probability at cumulative
log-failure weight $x$, while $\psi(x)$ bounds an individual fitting item's conditional
probability of winning. In Theorem~\ref{thm:prefix} and later sharp bounds, each infimum
ranges over all positive-weight markets of arbitrary finite size $n \ge 1$. Each market is
required to admit an optimal display matching the stated probability parameters.

\Needspace{15\baselineskip}

\begin{theorem}[Sharp prefix guarantees]\label{thm:prefix}
Under neutral display, for every $q \in (0, 1]$ and every $Q \in (0, 1]$,
\begin{equation}\label{eq:prefix-single}
\begin{aligned}
  \inf_{q^* = q} \frac{\mathrm{TOP}_w}{\mathrm{OPT}_w} &= C(q) := \frac{g\big(2 q / (2 - q)\big)}{q}, \\
  \inf_{q_N = Q} \frac{\mathrm{TOP}_w}{S_w} &= \inf_{q_N = Q} \frac{\mathrm{OPT}_w}{S_w} = \psi(Q).
\end{aligned}
\end{equation}
Both $C(q)$ and $\psi(Q)$ decrease strictly on $(0, 1]$. At $q = 1$ and $Q = 1$, they give the
tight global guarantees $\inf (\mathrm{TOP}_w / \mathrm{OPT}_w) = 1 - e^{-2}$ and
$\inf (\mathrm{TOP}_w / S_w) = \inf (\mathrm{OPT}_w / S_w) = 1 - e^{-1}$. Furthermore, for
every pair $(q, Q)$ with $0 < q \le Q < 1$, set $T = \log\frac{1 - q}{1 - Q}$ and
$k = \min\big\{T,\ 2 q / (2 - q)\big\}$. Fixing both probabilities gives
\begin{equation}\label{eq:prefix-joint}
\inf_{\substack{q^* = q \\ q_N = Q}} \frac{\mathrm{TOP}_w}{\mathrm{OPT}_w} = C(q, Q) := \frac{\psi(k) + D(k) g(k)}{1 - q / 2 + D(k) q}.
\end{equation}
\end{theorem}

To see why $2 q / (2 - q)$ governs $C(q)$, consider a high-weight item fitting with small
probability $p > 0$ and a low-weight fallback fitting with probability $q$. Displaying only
this pair produces a sale with probability $q + p(1 - q)$, which approaches $q$ as
$p \downarrow 0$. Conditional on fitting, the top seller wins with probability $1 - q / 2$.
Now place many intermediate items of slightly higher weight than the fallback between them,
each fitting with probability $g(a)$ for small $a > 0$. A prefix stopping after $j$
intermediate items omits the fallback and matches among those $j$ items with probability
$g(j a)$. Under this prefix, the top seller's conditional winning probability is
\begin{equation}\label{eq:prefix-binomial}
\int_0^1 \big(1 - g(a) u\big)^j\,du = \frac{a}{g(a)}\,\psi\big((j + 1) a\big).
\end{equation}
Now let $p, a \downarrow 0$ with $j a \to x$. The prefix retains a fraction $g(x) / q$ of
total sales and $\psi(x) / (1 - q / 2)$ of the top seller's orders. Equating these two
fractions gives $x = 2 q / (2 - q)$ and ratio $g(x) / q = C(q)$. At $q = 1$, this ratio
reaches $1 - e^{-2}$ at $x = 2$.

\begin{proof}[Proof of the lower bounds in~\eqref{eq:prefix-single}]
For any display lottery $D'$, let $\pi_m(D') = \sum_{i=1}^m x_i(D')$ be the probability that
one of the first $m$ sellers wins. Setting $w_{n+1} = 0$ and summing by parts gives
\begin{equation}\label{eq:prefix-layers}
\Phi_w(D') = \sum_{m=1}^n (w_m - w_{m+1})\,\pi_m(D').
\end{equation}
Because $w_m - w_{m+1} \ge 0$ for every $m$, bounding $\Phi_w(D')$ below reduces to protecting
every cumulative winning probability $\pi_m(D')$ at once.

For each item $i \in N$, define $s_i = -\log(1 - P_i) \in (0, \infty]$, and set
$\Lambda(F) = \sum_{i \in F} s_i$ so that $q_F = g(\Lambda(F))$, with $g(\infty) = 1$. Given
any finite target $0 < x \le \Lambda(N)$, let $\ell \in \{1, \dots, n\}$ be the first index
with $\Lambda([\ell]) \ge x$. Then $\Lambda([\ell - 1]) < x$, so every seller $i < \ell$ has
$P_i < 1$ and finite $s_i$. Define the \emph{fractional prefix} $D_x$ that displays
$[\ell - 1]$ together with seller $\ell$ independently with probability
$\rho = g\big(x - \Lambda([\ell - 1])\big) / P_\ell \in (0, 1]$. Because $D_x$ mixes the two
prefixes $[\ell - 1]$ and $[\ell]$, its expected value is at most $\mathrm{TOP}_w$. Its
failure probability is $e^{-\Lambda([\ell - 1])}(1 - \rho P_\ell) = e^{-x}$, so
$\pi_m(D_x) = g(x)$ for every $m \ge \ell$. For each seller $i < \ell$, linearity
of~\eqref{eq:integral} over the boundary coin $\rho$ replaces $1 - P_\ell u$ by
$1 - \rho P_\ell u$. Since $1 - p u \ge (1 - p)^u$ holds for all $p \in [0, 1]$ and
$u \in [0, 1]$, the competing factors in~\eqref{eq:integral} satisfy
$(1 - \rho P_\ell u)\prod_{j < \ell,\, j \ne i}(1 - P_j u) \ge e^{-(x - s_i) u}$. Integrating
over $u \in [0, 1]$ gives
\begin{equation}\label{eq:prefix-lower}
x_i(D_x) \ge P_i\,\psi(x - s_i) \qquad \text{for all } i < \ell.
\end{equation}

Now fix any nonempty comparison display $F \subseteq N$ with $q_F = q \in (0, 1]$ and
$Z = \Lambda(F) \in (0, \infty]$. Conditional on $M_i = 1$, any rival match in
$F \setminus \{i\}$ caps seller $i$'s winning probability in $F$ at $1/2$. Hence
$x_i(F) \le P_i\big[1 - g(Z - s_i) / 2\big]$ for every $i \in F$ with $i < \ell$. Set
$x = 2 q / (2 - q)$ and $c = C(q) = g(x) / q$. For $t \ge 0$, define
$K(t) = \psi(t) + g(t) / 2$. Differentiating gives $K'(t) = e^{-t}\big[1/2 - D(t)\big] < 0$
for all $t > 0$, because $D(t) = \sum_{j=0}^\infty t^j / (j + 2)! > 1/2$. Since
$x = 2 q / (2 - q)$ rearranges to $g(x) / q = \psi(x) + g(x) / 2$, we obtain
$c = K(x) < K(0) = 1$ and $g(x) = c q = c\,g(Z)$, so $x < Z \le \Lambda(N)$. Moreover,
$g(x) = c\,g(Z)$ implies $e^{-x} = 1 - c + c e^{-Z}$. Multiplying by $e^s$ for any
$0 \le s \le x$ yields
\begin{equation}\label{eq:prefix-identity}
g(x - s) - c\,g(Z - s) = (1 - c)(1 - e^s) \le 0.
\end{equation}
Combining $K(x - s_i) \ge K(x) = c$ with~\eqref{eq:prefix-identity} gives
$\psi(x - s_i) = K(x - s_i) - g(x - s_i) / 2 \ge c\big[1 - g(Z - s_i) / 2\big]$ for every
$i < \ell$, so $x_i(D_x) \ge c\,x_i(F)$ and $\pi_m(D_x) \ge c\,\pi_m(F)$ for $m < \ell$. For
$m \ge \ell$, we have $\pi_m(D_x) = g(x) = c q \ge c\,\pi_m(F)$.
Identity~\eqref{eq:prefix-layers} therefore yields
$\mathrm{TOP}_w \ge \Phi_w(D_x) \ge c\,\Phi_w(F)$. Also $C'(q) = K'(x)\,dx/dq < 0$ proves
strict monotonicity of $C(q)$. Finally, under steerable order $1, \dots, n$, seller $i$ sells
with probability at most $P_i$, and the first $m$ sellers sell with probability at most $Q$.
Set $x = Q \le -\log(1 - Q) = \Lambda(N)$ in $D_Q$. Then
$x_i(D_Q) \ge P_i \psi(Q - s_i) \ge P_i \psi(Q)$ for $i < \ell$ and
$\pi_m(D_Q) = g(Q) = Q \psi(Q)$ for $m \ge \ell$. Identity~\eqref{eq:prefix-layers} therefore
gives $\mathrm{TOP}_w \ge \psi(Q) S_w$.
\end{proof}

The joint bound $C(q, Q)$ in~\eqref{eq:prefix-joint} sharpens $C(q)$ whenever the items
omitted by $F^*$ have small total log-failure weight
$T = \Lambda(N \setminus F^*) < 2 q / (2 - q)$. In that regime, items outside $F^*$ contribute
at most $T$ to the log-failure weight of any prefix. Every seller $i$ before the boundary of
$D_x$ therefore faces at least $(x - s_i - T)_+$ in log-failure weight from competitors shared
with $F^*$. Retaining those shared competitors inside both integrals rather than replacing
them all by exponential bounds yields~\eqref{eq:prefix-joint} in
Appendix~\ref{app:neutral-prefix}. When $q = Q < 1$, we have $T = 0$, $F^* = N$ is already a
prefix, and $C(Q, Q) = 1$. When $T \ge 2 q / (2 - q)$, we have $k = 2 q / (2 - q)$ and
$C(q, Q)$ reduces to $C(q)$. Appendix~\ref{app:neutral-bias} constructs matching market
families establishing tightness for every bound in Theorem~\ref{thm:prefix}.

Combining $1 - \psi(Q)$ with the joint formula $C(q, Q)$ reveals a sharp separation between
losing order control and restricting neutral displays to prefixes when matches are scarce.

\Needspace{9\baselineskip}

\begin{corollary}[Sparse markets]\label{cor:sparse}
As $Q \downarrow 0$, the worst-case relative losses at fixed market match probability $Q$
satisfy
\begin{equation}\label{eq:sparse-loss}
\begin{aligned}
  \sup_{q_N = Q}\left(1 - \frac{\mathrm{OPT}_w}{S_w}\right) &= \frac{Q}{2} + O(Q^2), \\
  \sup_{q_N = Q}\left(1 - \frac{\mathrm{TOP}_w}{\mathrm{OPT}_w}\right) &= \frac{Q^2}{36} + O(Q^3).
\end{aligned}
\end{equation}
\end{corollary}

Two items must fit at the same time for search order to matter, an event of probability
$O(Q^2)$ relative to $O(Q)$ single matches. Losing control over order forfeits half of the
high-weight seller's advantage on two-way ties, producing the first-order relative loss
$Q / 2$. Under neutral display, however, every rival diverts the exact same one-half share on
a two-way tie. To first order in $Q$, every candidate seller imposes the same diversion cost
per unit of fit probability. A single weight cutoff therefore makes the right first-order
admission decision. Only three-way interactions and unequal optimal subsets create a
second-order gap, which peaks at $q^* \approx 2 Q / 3$ to yield $Q^2 / 36$ in
Appendix~\ref{app:neutral-prefix}.

Even when $Q$ is close to $1$, prefixes perform far better than $1 - e^{-2} \approx 0.865$
whenever no single item dominates supply.

\begin{proposition}[Certificates from individual fit probabilities]\label{prop:certificates}
Under neutral display, $\mathrm{TOP}_w \ge 0.95\,\mathrm{OPT}_w$ whenever
$\max_{i \in N} P_i \le 0.60$, and $\mathrm{TOP}_w \ge 0.90\,\mathrm{OPT}_w$ whenever
$\max_{i \in N} P_i \le 0.85$.
\end{proposition}

These certificates depend only on public fit probabilities and hold for arbitrary positive
weights. In the $1 - e^{-2}$ worst-case family, the omitted fallback item fits with
probability near $1$. A fitting top seller then faces at most one rival in $F^*$ and wins half
the time. Bounding $\max_i P_i$ away from $1$ forces any high-sale display $F^*$ to spread its
match probability across several items. Each seller's winning probability in $F^*$ then drops
toward the prefix integral $\psi$. Appendix~\ref{app:neutral-prefix} proves
Proposition~\ref{prop:certificates}.

Now return to private seller profits. Define the \emph{best-prefix mechanism} under neutral
free search as follows. Given reports $\hat r \in \mathbb{R}_+^n$, apply downward rounding and
assign each eligible seller $i \in E(\hat r)$ weight $w_i(\hat r_i) = \bar\phi_i(\hat r_i)_+$,
setting $w_i(\hat r_i) = 0$ for $\hat r_i < a_{i,1}$. Rank the sellers with
$w_i(\hat r_i) > 0$ in decreasing order of $w_i(\hat r_i)$, breaking ties by label. Then
select a prefix maximizing $\Phi_{w(\hat r)}$ under fixed subset tie-breaking, and charge the
envelope commissions~\eqref{eq:envelope-commission}. Write $R_{\mathrm{prefix}}$ for the
expected revenue of this mechanism. We also compare $R_{\mathrm{prefix}}$ against \emph{full
positive-score admission}, which displays all eligible sellers with $\bar\phi_i(\hat r_i) > 0$
and charges~\eqref{eq:envelope-commission}.

\begin{proposition}[Truthful prefixes and full positive-score admission]\label{prop:prefix-dsic}
Under neutral free search, the best-prefix mechanism is feasible and achieves expected revenue
satisfying
\begin{equation}\label{eq:prefix-revenue}
R_{\mathrm{prefix}} \ge C(Q)\,R_{\mathrm{neu}} \ge (1 - e^{-2})\,R_{\mathrm{neu}}, \qquad R_{\mathrm{prefix}} \ge \psi(Q)\,S.
\end{equation}
Moreover, $\max_{i \in N} P_i \le 0.60$ implies
$R_{\mathrm{prefix}} \ge 0.95\,R_{\mathrm{neu}}$, and $\max_{i \in N} P_i \le 0.85$ implies
$R_{\mathrm{prefix}} \ge 0.90\,R_{\mathrm{neu}}$. By contrast, displaying all eligible sellers
with $\bar\phi_i(\hat r_i) > 0$ and charging~\eqref{eq:envelope-commission} is feasible and
guarantees at least $R_{\mathrm{neu}} / n$, and this factor $1 / n$ is tight.
\end{proposition}

To see why the best-prefix mechanism is DSIC, suppose a displayed seller $i$ raises its report
and moves higher in the positive-weight ranking. Moving seller $i$ forward within the first
$|F|$ positions only permutes those $|F|$ sellers, so the old prefix $F$ remains a valid
prefix of the new ranking. If the new optimal prefix $F'$ was already available under the old
ranking, standard affine optimality shows $x_i(F') \ge x_i(F)$. If instead $F'$ is a newly
created prefix, it must include seller $i$ and stop before $i$'s old rank, so
$F' \subseteq F$. Lemma~\ref{lem:dominance} then immediately gives $x_i(F') \ge x_i(F)$.
Monotonicity of $C(\cdot)$ and $\psi(\cdot)$ together with $q^*(r) \le Q$
yields~\eqref{eq:prefix-revenue} upon averaging Theorem~\ref{thm:prefix} over seller types.
Screening out nonpositive virtual profits is essential even for full admission. Consider one
always-fitting seller whose profit is equally likely to be $0$ or $1$. Displaying the seller
at both reports forces a zero commission and zero revenue, whereas requiring
$\bar\phi_1(\hat r_1) > 0$ earns $1 / 2$. Appendix~\ref{app:neutral-prefix} gives the full
proof of Proposition~\ref{prop:prefix-dsic}.

Finally, the $1 - e^{-2}$ guarantee in Theorem~\ref{thm:prefix} relies crucially on our
binary-fit structure, where each item takes only one positive value $w_i$ or $0$. When a
single item can take two distinct positive values, it can simultaneously act as the low-value
fallback and the rare high-value prize. Suppose item $1$ equals $1$ with probability $0.9$ and
$10$ with probability $0.1$, while item $2$ equals $1.1$ deterministically. Accepting item $1$
alone earns $1.9$. Under a uniformly random arrival order, the three nonempty single-threshold
cutoffs accept values at least $1$, $1.1$, or $10$, earning $1.5$, $1.545$, and $1$,
respectively. Even the best single threshold earns only
$1.545 / 1.9 \approx 0.813 < 1 - e^{-2}$ of the personalized static-threshold optimum.
Theorem~\ref{thm:common-cutoff}, proved in Appendix~\ref{app:neutral-prefix}, considers
general independent nonnegative item values. There, the tight single-threshold ratio drops
back to the prophet-secretary constant $1 - e^{-1}$ of \citet{correa} and \citet{arnosti}.
Without tie-breaking at equality, it drops further to $1 / 2$.

\Needspace{3\baselineskip}

\begin{theorem}[Common versus personalized static thresholds for general values]\label{thm:common-cutoff}
Let $Y_1, \dots, Y_n$ be independent nonnegative random variables with finite means and
$\mathrm{PRO} = \mathbb{E}\big[\max_{1 \le i \le n} Y_i\big] > 0$, arriving in a uniformly
random order. A static threshold policy accepts the first arriving item that passes its preset
threshold rule. Write $\mathrm{ONE}$ and $\mathrm{SEP}$ for the suprema of expected returns
under one common threshold and under item-specific thresholds, respectively. When ties at the
common threshold may be broken by predetermined labels or independent coins,
\[
\inf \frac{\mathrm{ONE}}{\mathrm{SEP}} = \inf \frac{\mathrm{ONE}}{\mathrm{PRO}} = 1 - e^{-1}.
\]
If instead every realization equal to the common threshold must be accepted together or
rejected together, both infima equal $1 / 2$.
\end{theorem}

\Needspace{10\baselineskip}
\subsection{Position-Biased Free Search}\label{sec:bias}

In practice, an agent facing free search may mostly ignore rankings yet occasionally follow a
default order, such as page layout. Fix a position-bias weight $\lambda \in [0, 1]$. With
probability $1 - \lambda$, the agent inspects the displayed set $F$ in a uniformly random
order. With probability $\lambda$, the agent inspects $F$ along the restriction of a total
order $\pi$ on $N$ drawn from an arbitrary exogenous distribution. We assume only that $\pi$
is independent of seller profits, reports, and fit, and independent of the platform's display
choice. On each realization, every display $F$ inherits the restriction of the same total
order $\pi$. Removing a rival from $F$ therefore preserves the relative order of remaining
items and weakly raises their winning probabilities. Consequently, the subset-inclusion proof
of Proposition~\ref{prop:prefix-dsic} extends to every exogenous order distribution. Under
private profits, ranking positive ironed virtual profits and displaying the best prefix with
commissions~\eqref{eq:envelope-commission} remains DSIC and ex post individually rational.

Fix positive weights $w_1 \ge \dots \ge w_n > 0$ and an exogenous order distribution. Write
$\mathrm{OPT}_w^\lambda$ and $\mathrm{TOP}_w^\lambda$ for the optimal display value and
best-prefix value under this $\lambda$-biased rule, and let $q^* = q_{F^*}$ for an optimal
display $F^*$. In the sharp infima below, the exogenous distribution on total orders may vary
freely across markets. For $t \ge 0$, define
\[
A_\lambda(t) = (1 - \lambda)\,\psi(t) + \lambda e^{-t}, \qquad a_\lambda = \frac{1 - \lambda}{2}, \qquad K_\lambda(t) = A_\lambda(t) + a_\lambda g(t).
\]
Here $(1 - \lambda)\psi(t)$ accounts for contested matches won under the uniform random order.
Under an unfavorable exogenous order, by contrast, a fitting seller is guaranteed to win only
when all rival displayed items fail, with probability $e^{-t}$.

\Needspace{10\baselineskip}

\begin{theorem}[Sharp bounds under position bias]\label{thm:biased-order}
Fix $\lambda \in [0, 1]$, $q \in (0, 1]$, and $Q \in (0, 1]$. Let $x > 0$ and $y > 0$ be the
unique positive roots of $g(x) = q K_\lambda(x)$ and $g(y) = Q A_\lambda(y)$, respectively.
Then
\begin{equation}\label{eq:biased-bounds}
\inf_{q^* = q} \frac{\mathrm{TOP}_w^\lambda}{\mathrm{OPT}_w^\lambda} = K_\lambda(x), \qquad \inf_{q_N = Q} \frac{\mathrm{TOP}_w^\lambda}{S_w} = A_\lambda(y).
\end{equation}
For fixed $\lambda$, the guarantee $K_\lambda(x)$ is smallest at $q = 1$. As $\lambda$
increases from $0$ to $1$, this global prefix guarantee decreases strictly from $1 - e^{-2}$
to $1 / 2$.
\end{theorem}

Both $A_\lambda(t)$ and $K_\lambda(t)$ decrease strictly from $1$ on $[0, \infty)$, while
$g(t)$ increases strictly from $0$ to $1$. This guarantees unique positive roots $x$ and $y$
with $g(x) < q$ and $g(y) < Q$. To prove the lower bounds in~\eqref{eq:biased-bounds}, replace
$\psi(x - s_i)$ by $A_\lambda(x - s_i)$ in the fractional prefix $D_x$. Similarly, replace
$1 - g(Z - s_i)/2$ by $1 - a_\lambda g(Z - s_i)$ in $F$, and apply the proof of
Theorem~\ref{thm:prefix}. At the purely exogenous endpoint $\lambda = 1$, we have
$K_1(t) = e^{-t} = 1 - g(t)$. The root equation $g(x) = q(1 - g(x))$ then gives
$K_1(x) = 1 / (1 + q)$ in closed form, which equals $1 / 2$ at $q = 1$.
Appendix~\ref{app:neutral-bias} proves Theorem~\ref{thm:biased-order} in full.

At the purely exogenous endpoint $\lambda = 1$, we can also derive the exact joint prefix
bound fixing both $q^*$ and $Q$. When $0 < q < Q < 1$, write
$a = (Q - q) / (1 - q) = q_{N \setminus F^*}$ for the probability of at least one match
outside an optimal display $F^*$, so $Q = a + q - a q$.

\Needspace{10\baselineskip}

\begin{theorem}[Joint bound under exogenous order]\label{thm:exogenous-joint}
At $\lambda = 1$, for every pair $(q, Q)$ with $0 < q < Q < 1$ and $a = (Q - q) / (1 - q)$,
\begin{equation}\label{eq:exog-joint}
\begin{aligned}
  \inf_{\substack{q^* = q \\ q_N = Q}} \frac{\mathrm{TOP}_w^1}{\mathrm{OPT}_w^1} &= \frac{Q}{a + q}, \\
  \inf_{q_N = Q} \frac{\mathrm{TOP}_w^1}{\mathrm{OPT}_w^1} &= \frac{1 + \sqrt{1 - Q}}{2}.
\end{aligned}
\end{equation}
\end{theorem}

Because $Q = (a + q) - a q$, the joint ratio $Q / (a + q)$ loses precisely the overlap term
$a q$ relative to $a + q$. Minimizing $Q / (a + q)$ subject to $(1 - a)(1 - q) = 1 - Q$ sets
$a = q = 1 - \sqrt{1 - Q}$ and yields $(1 + \sqrt{1 - Q}) / 2$.
Appendix~\ref{app:neutral-bias} proves Theorem~\ref{thm:exogenous-joint} by averaging
weight-cutoff losses across $F^*$. For interior weights $0 < \lambda < 1$, a closed-form joint
bound fixing $(q^*, Q)$ remains open. Proposition~\ref{prop:biased-sparse} nonetheless pins
down the exact leading prefix loss in sparse markets for every $\lambda \in (0, 1]$.

\Needspace{8\baselineskip}

\begin{proposition}[Sparse-market loss under position bias]\label{prop:biased-sparse}
For every fixed $\lambda \in (0, 1]$, as $Q \downarrow 0$,
\[
\sup_{q_N = Q}\left(1 - \frac{\mathrm{TOP}_w^\lambda}{\mathrm{OPT}_w^\lambda}\right) = \frac{\lambda Q}{4} + O(Q^2).
\]
\end{proposition}

\begin{table}[!htbp]
\caption{Exact leading worst-case relative losses in sparse markets as $Q \downarrow 0$. Each
row measures the relative loss against the more flexible benchmark in that
comparison.}\label{tab:sparse}
\centering
\small
\setlength{\tabcolsep}{5pt}
\renewcommand{\arraystretch}{1.24}
\begin{tabular}{@{}>{\raggedright\arraybackslash}p{0.59\linewidth}c@{}}
\toprule
Policy restriction & \shortstack{Tight worst-case\\relative loss as $Q \downarrow 0$} \\
\midrule
Steerable order $S_w$ to optimal neutral display $\mathrm{OPT}_w$ & $Q / 2 + O(Q^2)$ \\
Optimal neutral display $\mathrm{OPT}_w$ to best prefix $\mathrm{TOP}_w$ at $\lambda = 0$ & $Q^2 / 36 + O(Q^3)$ \\
Optimal display $\mathrm{OPT}_w^\lambda$ to best prefix $\mathrm{TOP}_w^\lambda$ at fixed $\lambda \in (0, 1]$ & $\lambda Q / 4 + O(Q^2)$ \\
\bottomrule
\end{tabular}
\end{table}

Table~\ref{tab:sparse} highlights why pure neutrality makes prefix rules so effective. Once
$\lambda > 0$, two sellers with nearly identical weights can stand on opposite sides of a
high-value seller in the exogenous order $\pi$. On a two-way tie, the seller ahead of that
incumbent diverts orders with probability $(1 + \lambda) / 2$, whereas the seller behind
diverts orders with probability $(1 - \lambda) / 2$. Suppose the high-diversion seller has
slightly larger weight than the low-diversion seller. Any prefix that admits the low-diversion
seller must also admit the high-diversion seller. Even with three sellers, this restores a
first-order loss of $\lambda Q / 4$. Appendix~\ref{app:neutral-bias} proves
Proposition~\ref{prop:biased-sparse} by averaging a uniform random weight cutoff over this
first-order diversion interval.

\Needspace{4\baselineskip}
\subsection{Unified Safe-Shift EPTAS}\label{sec:scheme}

We now return to pure neutral display and close the remaining gap between prefixes and
arbitrary subsets. In the approximation schemes of \citet{cominetti} and \citet{ekbatani}, the
polynomial degree of the running time grows as $\varepsilon \downarrow 0$. Under private
profits, mechanism design adds a further incentive hurdle. Maximizing an approximate objective
can break DSIC if a higher report raises a seller's estimated sale probability even as its
true sale probability~\eqref{eq:integral} falls.

We overcome both challenges with a single family of deterministic display rules $F_k$, indexed
by $M = (1 / \varepsilon)^{O(1)}$ equally spaced shifts of a rounding grid. Here determinism
refers to the platform's choice of displayed subset $F_k$, while the agent continues to choose
uniformly among fitting items in $F_k$.

\Needspace{15\baselineskip}

\begin{theorem}[Unified safe-shift EPTAS]\label{thm:range}
Fix $\varepsilon \in (0, 1)$ and rational inputs of total bit length $|I|$. Define
$T_\varepsilon = 2^{O(\log^2(1/\varepsilon))} |I|^{O(1)}$. There exists a family of
deterministic display rules $F_0, \dots, F_{M-1}$ with $M = (1 / \varepsilon)^{O(1)}$
satisfying three properties:
\begin{enumerate}
\item
Known weights. Given nonnegative rational weights $w$, the platform evaluates all $M$ shifts
and returns a set $F_k$ maximizing $\Phi_w(F_k)$. This algorithm runs in $T_\varepsilon$ bit
operations and guarantees $\Phi_w(F_k) \ge (1 - \varepsilon)\,\mathrm{OPT}_w$.
\item
Private profits with a public random shift. Before sellers report, draw
$k \in \{0, \dots, M - 1\}$ uniformly at random and announce $k$. Apply downward rounding, set
$w_i(\hat r_i) = \bar\phi_i(\hat r_i)_+$ for eligible sellers and $0$ otherwise, display
$F_k(w(\hat r))$, and charge the envelope commissions~\eqref{eq:envelope-commission} using
exact sale probabilities~\eqref{eq:integral}. This mechanism is universally DSIC across seeds
$k$, satisfies ex post individual rationality, and runs in $T_\varepsilon$ bit operations.
Moreover, for every report profile $\hat r \in \mathbb{R}_+^n$,
\begin{equation}\label{eq:scheme-promise}
\mathbb{E}_k\big[\Phi_{w(\hat r)}(F_k(w(\hat r)))\big] \ge (1 - \varepsilon)\,\mathrm{OPT}_{w(\hat r)}.
\end{equation}
In particular, its ex ante expected revenue is at least $(1 - \varepsilon)\,R_{\mathrm{neu}}$.
\item
Private profits with a precomputed fixed shift. Given rational finite-support priors, the
platform can precompute one report-independent shift $k^\star \in \{0, \dots, M - 1\}$ in
$2^{\operatorname{poly}(1/\varepsilon)} |I|^{O(1)}$ bit operations before sellers report.
Running branch $F_{k^\star}$ with envelope commissions~\eqref{eq:envelope-commission} yields a
feasible mechanism with deterministic display selection, online runtime $T_\varepsilon$, and
ex ante expected revenue at least $(1 - \varepsilon)\,R_{\mathrm{neu}}$.
\end{enumerate}
\end{theorem}

Four ideas underlie Theorem~\ref{thm:range}, proved in full in
Appendix~\ref{app:neutral-eptas}. First, for any subset $F \subseteq N$, write
$\mu(F) = \sum_{i \in F} P_i$ for its total fit mass. For each $i \in F$, write
$y_i(F) = \int_0^1 \Gamma_{F \setminus \{i\}}(u)\,du$ for seller $i$'s conditional winning
probability given $M_i = 1$, so $x_i(F) = P_i y_i(F)$. Order an optimal positive-weight
display by decreasing weight and truncate it once cumulative fit mass reaches
$\Theta(\log(1 / \varepsilon))$. This truncation loses at most a
$\operatorname{poly}(\varepsilon)$ fraction of $\mathrm{OPT}_w$. Whenever truncation drops
lower-weight items, all retained items fail simultaneously with probability at most
$e^{-\Theta(\log(1/\varepsilon))}$. Whenever a retained item fits, dropping lower-weight items
only raises the realized average weight.

Second, inside any display $W$ of fit mass $O(\log(1 / \varepsilon))$, at most
$O(\log(1 / \varepsilon))$ items have $P_i > 1 / 2$. We build on the moment-cover method of
\citet{daskalakis} and EPTAS techniques for stochastic selection in \citet{segev}.
Specifically, we summarize any candidate subset by an additive state $\sigma$. For items with
$P_i > 1 / 2$, $\sigma$ records the multiset of rounded probabilities. For items with
$P_i \le 1 / 2$, $\sigma$ records rounded power sums $\sum P_i^j$ up to degree
$O(\log(1 / \varepsilon))$. These power sums control the Taylor expansion of $-\log \Gamma(u)$
on $[0, 1]$ using only $n\,2^{O(\log^2(1/\varepsilon))}$ states. Whenever two subsets share
state $\sigma$, every common seller $i$ has true conditional winning probabilities $y_i$
within a tiny tolerance $\tau_{\mathrm{state}} \ll \varepsilon$.

Third, to guarantee truthfulness at every shift $k$, we precompute one public reference subset
for each reachable pair $(\sigma, i)$. Using public fit probabilities alone, we record seller
$i$'s reference conditional probability $\widehat y_{\sigma i}$ in that subset. Shift $k$
places a regular grid of step $h = \Theta\big(\varepsilon / \log(1 / \varepsilon)\big)$ at
offset $k h / M$. Our \emph{safety test} admits seller $i$ into target state $\sigma$ only
when $w_i > 0$ and $\widehat y_{\sigma i}$ lies more than $2\tau_{\mathrm{state}}$ from every
grid line. Passing this public test forces every valid completion $F$ of state $\sigma$
containing $i$ to place $y_i(F)$ in the same grid cell as $\widehat y_{\sigma i}$. A dynamic
program with fixed lexicographic tie-breaking then maximizes an additive objective weighting
$w_i$ by $P_i$ times that shared grid-cell floor. Raising seller $i$'s positive weight leaves
the safe family fixed. Any switch of the selected subset must therefore strictly raise seller
$i$'s grid cell and true sale probability $x_i(F)$. Charging envelope commissions from exact
sale probabilities~\eqref{eq:integral} then ensures universal DSIC by
Lemmas~\ref{lem:envelope} and~\ref{lem:ironing}.

Fourth, in the truncated witness $W$, all sellers with tiny $P_i$ have values $y_i(W)$
clustered near $\int_0^1 \Gamma_W(u)\,du$. At most $\operatorname{poly}(1 / \varepsilon)$
sellers in $W$ have larger $P_i$. At least a $1 - O(\varepsilon)$ fraction of the $M$ shifts
therefore keep every member of $W$ safely away from all grid lines, which
establishes~\eqref{eq:scheme-promise}. Exchanging $\mathbb{E}_k$ and $\mathbb{E}_r$
in~\eqref{eq:scheme-promise} shows that some fixed shift $k^\star$ achieves at least
$(1 - \varepsilon)\,R_{\mathrm{neu}}$ in expectation. Appendix~\ref{app:neutral-eptas}
computes $k^\star$ explicitly from the priors by grouping profiles into dyadic scales and
propagating rounded summaries up a balanced binary tree.

\section{Market Outcomes, Surplus Trade-offs, and Welfare}\label{sec:outcomes}

Charging the agent per request can benefit a seller even on a sale that would already occur
under free search. Once the platform earns request revenue from the agent, it becomes
willing to list sellers with slightly negative virtual profits. Admitting those lower
reports makes underreporting more attractive to a high-profit seller. Keeping that
high-profit seller truthful can therefore require a lower commission on its original sales.

This incentive linkage ties seller commissions to the surplus that the platform can share
with the agent. Section~\ref{subsec:outcomes-protection} compares two-sided pricing against
revenue-optimal free-search benchmarks. We first establish realization-by-realization seller
protection under fixed label tie-breaking. We then construct a public lottery over priority
rules that protects every seller type against any revenue-maximizing free-search benchmark.
Section~\ref{subsec:outcomes-frontier} characterizes the complete revenue-surplus frontier
under seller protection and contrasts ex ante commitments with later outside options.
Section~\ref{subsec:outcomes-welfare} proves a tight welfare guarantee for revenue-optimal
two-sided pricing. Finally, Section~\ref{subsec:outcomes-weighted} characterizes optimal
mechanisms for arbitrary nonnegatively weighted surplus objectives.

\Needspace{10\baselineskip}
\subsection{Seller Protection across Free-Search Benchmarks}\label{subsec:outcomes-protection}

Throughout Sections~\ref{subsec:outcomes-protection} and~\ref{subsec:outcomes-frontier}, the
platform can steer the agent's free-search order. Consider first the steerable free-search
optimum of Lemma~\ref{prop:curve} at $t = 0$. We denote this label-ordered free-search
benchmark by $A^0$. It applies downward rounding and ranks eligible sellers with
$\bar\phi_i(\hat r_i) > 0$ in decreasing order of $\bar\phi_i(\hat r_i)$. Equal scores are
ordered by label, and sellers pay the envelope commissions~\eqref{eq:envelope-commission}.
We compare $A^0$ with $\mathcal M_\varepsilon$ from Theorem~\ref{thm:both} under the same
label order, writing $Y = Y_{1+\bar\phi} = (1 + L)_+$.

\begin{proposition}[Seller protection on every realization]\label{prop:seesaw}
Fix $\varepsilon \in (0, 1)$. At every report profile and fit realization,
$\mathcal M_\varepsilon$ preserves every sale of $A^0$ with the same winner and a weakly
lower commission. At truthful reports, each seller's realized utility and total realized
social welfare weakly increase on every realization. Expected commission revenue weakly
falls, whereas expected platform revenue satisfies
\begin{equation}\label{eq:seesaw-gain}
\Pi(\mathcal M_\varepsilon) - S \ge (1 - \varepsilon)(V - S).
\end{equation}
\end{proposition}

Adding $1$ to every score preserves the relative order on $A^0$'s list and appends eligible
sellers with $\bar\phi_i(\hat r_i) \in (-1, 0]$. Every sale under $A^0$ therefore still goes
to the same seller. An extra sale occurs only when every item on $A^0$'s list fails to fit.
Fix rival reports $\hat r_{-i}$, and write $x_i^0(b)$ and $x_i^\varepsilon(b)$ for seller
$i$'s sale probabilities at report $b$ under $A^0$ and $\mathcal M_\varepsilon$. Appending
lower-priority sellers gives $x_i^\varepsilon(v) \ge x_i^0(v)$ for all $v \ge 0$, with
equality whenever $A^0$ lists seller $i$. At any report $b$ with $x_i^0(b) > 0$,
formula~\eqref{eq:envelope-commission} gives
\begin{equation}\label{eq:comm-drop}
\tau_i^0(b, \hat r_{-i}) - \tau_i^\varepsilon(b, \hat r_{-i}) = \frac{1}{x_i^0(b)} \int_0^b \big[x_i^\varepsilon(v) - x_i^0(v)\big]\,dv \ge 0.
\end{equation}
Every original winner thus pays a weakly lower commission. Meanwhile, newly added sales earn
nonnegative seller utility and add $1 + r_i$ to social welfare.
Appendix~\ref{subsec:app-sec51} gives the full proof, including the commission-revenue bound
and inequality~\eqref{eq:seesaw-gain}.

\textbf{Division of new trades and rents.} A two-seller market illustrates which types make
new sales and which types capture extra rent. Let sellers 1 and 2 have fit probabilities
$P_1 = 0.6$ and $P_2 = 0.5$. Seller 1 earns $1.2$ or $6$ with probabilities $0.6$ and $0.4$,
giving ironed virtual profits $(-2, 6)$. Seller 2 earns $1$ or $2$ with probability $0.5$
each, giving ironed virtual profits $(0, 2)$. Under both $A^0$ and $\mathcal M_\varepsilon$,
seller 1 sells solely when its profit is $6$ and item 1 fits, with probability $0.24$.
Conditional on its own type being admitted, seller 2 sells with probability
$(1 - 0.4 \times 0.6) \times 0.5 = 0.38$, averaging over seller 1's profit and both fit
outcomes. Table~\ref{tab:outcomes} compares optimal neutral display, the steerable benchmark
$A^0$, and the two-sided limit as $\varepsilon \downarrow 0$.

\begin{table}[!htbp]
\caption{Expected outcomes in the two-seller market. Both free-search mechanisms exclude
nonpositive virtual profits. The final row reports limiting values as
$\varepsilon \downarrow 0$.}\label{tab:outcomes}
\centering
\small
\setlength{\tabcolsep}{5pt}
\renewcommand{\arraystretch}{1.22}
\begin{tabular}{@{}lrrrr@{}}
\toprule
Mechanism & Platform $\Pi$ & Agent $U_B$ & Sellers $U_S$ & Welfare $W$ \\
\midrule
Free search, optimal neutral display & 1.74 & 0.39 & 0 & 2.13 \\
Free search, label-ordered benchmark $A^0$ & 1.82 & 0.43 & 0 & 2.25 \\
Two-sided pricing, limiting outcomes & 2.44 & 0 & 0.19 & 2.63 \\
\bottomrule
\end{tabular}
\end{table}

Two-sided pricing admits seller 2's low type, whose combined score is $1 > 0$. That low type
makes the new sales at commission $1$ and earns zero net profit. Once both reports of seller
2 share interim sale probability $0.38$, the commission on seller 2's high report drops from
$2$ to $1$. Seller 2's high type therefore earns interim utility $0.38$. Because this high
type occurs with probability $0.5$ and the low type earns zero, seller 2's ex ante expected
rent is $0.19$. The low type's new commission payments exactly offset the high type's
discount, leaving expected commission revenue unchanged at $1.82$. Consequently, the
platform's entire revenue gain of $0.62$ comes from request fees. Between the first two
rows, allocations differ only when both profits are high. Neutral display of both sellers
gives sale probabilities $0.45$ and $0.35$ and virtual surplus
$6 \times 0.45 + 2 \times 0.35 = 3.4$. Optimal neutral display therefore hides seller 2 for
$3.6$. Directing search to seller 1 first and keeping seller 2 after a failure raises that
state's virtual surplus to $4$, adding $0.4 \times 0.5 \times 0.4 = 0.08$ in expected
revenue.

\textbf{Arbitrary optimal free-search benchmarks.} Even disjoint profit supports and
strictly increasing virtual profits permit ties across sellers. Different fixed label orders
under free search all earn $S$, yet they yield different seller utilities and welfare.
Suppose two always-fitting sellers draw profits independently and uniformly from $\{2, 3\}$
and $\{4, 7\}$. Their virtual profits are $(1, 3)$ and $(1, 7)$, which tie at $1$ when both
profits are low. Either tie-breaking rule earns $S = 9/2$. Giving seller 2 priority in the
tie lets seller 2 pay commission $4$ at either report when seller 1 is low. Seller 2 then
earns ex ante utility $3/4$, and total welfare is $25/4$. Giving seller 1 priority instead
raises seller 2's commission to $7$ whenever seller 2 sells. Seller 2's ex ante utility then
drops to $0$, and welfare falls to $23/4$.

Fix any feasible zero-fee mechanism $A$ earning $S$. For any mechanism $D$, define seller
$i$'s interim sale probability and interim expected utility at support type $a_{i,k}$ by
\begin{equation}\label{eq:interim-sale-util}
\bar x^D_{i,k} = \mathbb E_{r_{-i}}\big[x_i^D(a_{i,k}, r_{-i})\big], \qquad \bar U^D_{i,k} = \mathbb E_{r_{-i}}\big[U_i^D(a_{i,k}, r_{-i})\big].
\end{equation}
These expectations also average over fit, search order, and any mechanism randomization. We
say that $D$ \emph{protects} $A$ if $\bar x^D_{i,k} \ge \bar x^A_{i,k}$ and
$\bar U^D_{i,k} \ge \bar U^A_{i,k}$ hold for every seller $i$ and every support index $k$.

\Needspace{3\baselineskip}

\begin{theorem}[Protection against any zero-fee optimum]\label{thm:arbitrary-protection}
Fix any feasible zero-fee mechanism $A$ earning $S$. There exists a public lottery over at
most $m$ deterministic priority rules, each ranking eligible sellers with $\bar\phi_i > -1$
by decreasing ironed virtual profit. For every $\varepsilon \in (0, 1)$, simple upfront
request fees and envelope commissions implement this lottery with expected revenue at least
$(1 - \varepsilon)V$. Every branch is DSIC and ex post individually rational. Before the
draw, the lottery protects $A$, preserves $\bar x^A_{i,k}$ whenever $\bar\phi_{i,k} > 0$,
and weakly raises expected welfare.

Furthermore, consider any single nonnegative linear combination of interim sale
probabilities and interim utilities, such as expected welfare. One deterministic priority
rule suffices to preserve or increase that combination while earning at least
$(1 - \varepsilon)V$.
\end{theorem}

The public lottery may depend on $A$ and is announced before sellers report. Seller
protection holds before the draw, while truthful reporting remains optimal on every branch
after the draw. Because $A$ earns $S$, Lemma~\ref{lem:ironing} forces $A$ to award every
sale when $L > 0$ to a highest-scoring fitting seller. Optimality also pins down each type's
interim rent as a weighted sum of that seller's lower-type interim sale probabilities.
Protecting all seller outcomes therefore reduces to dominating $A$'s $m$-dimensional vector
of interim sale probabilities.

Appendix~\ref{subsec:app-sec51} first chooses tie-breaking priorities to dominate $A$ along
any single nonnegative weight vector. Hyperplane separation then yields a lottery dominating
all $m$ coordinates at once. Every permissible priority rule sells with probability
$\Pr(L > -1)$, placing all candidate interim vectors in an affine hyperplane of dimension at
most $m - 1$. Carathéodory's theorem therefore compresses the lottery to at most $m$
branches. Appendix~\ref{subsec:app-sec51} also proves Proposition~\ref{prop:protection-cost}
in a three-seller market with $V = 255/27$. There, requiring utility protection at every
rival support profile or requiring deterministic interim protection lowers the revenue
supremum by $2/27$.

\Needspace{10\baselineskip}
\subsection{The Complete Revenue-Surplus Frontier under Seller Protection}\label{subsec:outcomes-frontier}

In the last row of Table~\ref{tab:outcomes}, request fees extract nearly the full match
value and leave the agent almost zero surplus. Lowering request fees on the existing list
returns surplus to the agent dollar for dollar. Once search is free, admitting sellers at
score $-1$ costs one unit of expected commissions per unit of added trade probability.
Admitting sellers below $-1$ costs strictly more. The function $J(t) = \mathbb E[(L + t)_+]$
in~\eqref{eq:curve} prices these marginal trades.

For each $u \ge 0$, let $\mathcal R(u)$ be the supremum of platform revenue over all
feasible mechanisms with $U_B \ge u$, including history-dependent mechanisms. Let
$\mathcal R_A(u)$ impose the added requirement of protecting a given zero-fee optimum $A$.
Here $U_B$ is evaluated ex ante before any public draw. Define the two trade-probability
cutoffs
\begin{equation}\label{eq:trade-cutoffs}
q^- = \Pr(L > -1), \qquad q^+ = \Pr(L \ge -1).
\end{equation}
The cutoff $q^-$ is the trade probability under Theorem~\ref{thm:arbitrary-protection},
while $q^+$ also includes sales from sellers with $\bar\phi_i = -1$.

\Needspace{9\baselineskip}

\begin{theorem}[The revenue-surplus frontier]\label{thm:protected-frontier}
For every feasible zero-fee mechanism $A$ earning $S$ and every $u \in [0, Q]$,
\begin{equation}\label{eq:protected-frontier}
\mathcal R_A(u) = \mathcal R(u) = \min_{t \ge 1}\big\{J(t) - t u\big\}.
\end{equation}
For each $u \in (0, Q]$, a public lottery over at most $m$ deterministic upfront mechanisms
protects $A$ and attains $(\Pi, U_B) = (\mathcal R(u), u)$. Every branch is DSIC and ex post
individually rational. The endpoint $(V, 0)$ is approached as $u \downarrow 0$, and no
feasible mechanism gives $U_B > Q$.
\end{theorem}

The upper bound in~\eqref{eq:protected-frontier} follows from a single accounting
inequality. Because $R_B \ge 0$, combining~\eqref{eq:outcomes} and~\eqref{eq:credit} for any
$t \ge 1$ gives
\begin{equation}\label{eq:frontier-upper}
\Pi + t U_B = R_S + t q - (t - 1) R_B \le J(t) - (t - 1) R_B \le J(t).
\end{equation}
By Lemma~\ref{prop:curve}, $J$ has left slope $\Pr(L > -t)$ and right slope $\Pr(L \ge -t)$
at $t$. As $u$ rises from $0$ to $Q$, the platform traces three frontier regimes while
preserving seller protection:
\begin{enumerate}
\item
\emph{Lowering fees on existing requests, $0 < u \le q^-$.} Take the lottery of
Theorem~\ref{thm:arbitrary-protection} with small positive indices yielding initial agent
surplus $u_0 < u$. Rescale every index $z_i$ to $(1 - \theta) z_i + \theta$ using a common
$\theta \in (0, 1]$ across branches. For $\theta < 1$, every inspection order, allocation,
and commission stays unchanged. At $\theta = 1$, search is free along the same branch
orders, raising $U_B$ linearly to $q^-$ with $\Pi = V - u$.
\item
\emph{Appending score $-1$ at unit cost, $q^- < u \le q^+$.} Under free search, the agent
keeps the full value of every match. Append the entire eligible group with $\bar\phi_i = -1$
at the end of each branch with probability $(u - q^-)/(q^+ - q^-)$. Trade probability rises
and expected commissions fall by equal amounts, extending the line $\Pi = V - u$.
\item
\emph{Admitting lower scores at higher cost, $q^+ < u \le Q$.} Reaching $u > q^+$ requires
sellers with marginal score $-t < -1$. Append all eligible sellers above $-t$ and randomize
over including the group at $-t$. Each extra unit of agent surplus now costs $t > 1$ in
expected commissions. Every segment beyond $q^+$ therefore has slope strictly below $-1$. At
every frontier optimum in this range,~\eqref{eq:frontier-upper} forces $R_B = 0$.
\end{enumerate}

Appending lower-scoring sellers at the end leaves every earlier seller in place.
Appendix~\ref{subsec:app-sec52} proves Theorem~\ref{thm:protected-frontier} and compresses
the entire lottery, including randomization at $-t$, to at most $m$ branches.

\textbf{Sharing the gain.} Under the free-search benchmark $A$, platform revenue is $S$ and
agent surplus equals the trade probability $q_A$. Let $D_i^A \in \{0, 1\}$ denote the sale
indicators under $A$. Joint gains for the platform and the agent come from trades with
$L > -1$ that $A$ left unrealized.

\Needspace{9\baselineskip}

\begin{corollary}[Weak and strict joint gains]\label{cor:joint-gains}
On the frontier protecting $A$, platform revenue and agent surplus both weakly exceed
$(S, q_A)$ precisely when $u \in [q_A, V - S]$. Both strictly exceed $(S, q_A)$ precisely
when $u \in (q_A, V - S)$. The joint gain available to divide is
\begin{equation}\label{eq:gain-split}
V - S - q_A = \Pr\!\left(L = 0,\ \sum_{i=1}^n D_i^A = 0\right) + \mathbb E\!\left[(1 + L)\mathbf 1_{\{-1 < L < 0\}}\right].
\end{equation}
Every seller support type retains at least its benchmark interim sale probability and
utility throughout. The revenue supremum subject to preserving agent surplus is $V - q_A$,
understood as a limit under upfront pricing when $q_A = 0$.
\end{corollary}

Optimality at $t = 0$ forces $A$ to sell whenever $L > 0$ and forbids sales when $L < 0$.
Thus $q_A = \Pr(L > 0) + \Pr(L = 0, \sum_i D_i^A = 1)$. Subtracting $q_A$ from
$V - S = \mathbb E[\min\{1, (1 + L)_+\}]$ gives~\eqref{eq:gain-split} and shows
$q_A \le V - S \le q^-$. The entire mutual-gain interval therefore lies on the unit-slope
segment $\mathcal R_A(u) = V - u$. Appendix~\ref{subsec:app-sec52} gives the full proof.

Equation~\eqref{eq:gain-split} is strictly positive whenever $A$ leaves positive probability
of no sale while $L > -1$. In the single-hotel market of Section~\ref{subsec:intro-welfare},
$P = 0.8$ and profits are $1$ or $2.50$ with equal probability. Free search serves only the
high type, yielding $S = 1$ and $q_A = 0.40$. Admitting the low type, whose virtual profit
is $-0.50$, adds $0.5 \times 0.8 \times (1 - 0.50) = 0.20$ in joint gain.
Table~\ref{tab:hotel-split} shows the benchmark, the two endpoints of $[q_A, V - S]$, and
their midpoint, where all three parties strictly gain.

\begin{table}[!htbp]
\caption{Sharing the gain from listing both hotel types. The request fee is paid on
inspection, and the commission is paid on a booking.}\label{tab:hotel-split}
\centering
\small
\setlength{\tabcolsep}{5pt}
\renewcommand{\arraystretch}{1.22}
\begin{tabular}{@{}lrrrrrr@{}}
\toprule
Policy & Request fee & Commission & $\Pi$ & $U_B$ & $U_S$ & $W$ \\
\midrule
Free search, high type only & 0 & 2.50 & 1.00 & 0.40 & 0 & 1.40 \\
Preserve agent surplus & 0.40 & 1.00 & 1.20 & 0.40 & 0.60 & 2.20 \\
Split the gain equally & 0.30 & 1.00 & 1.10 & 0.50 & 0.60 & 2.20 \\
Preserve platform revenue & 0.20 & 1.00 & 1.00 & 0.60 & 0.60 & 2.20 \\
\bottomrule
\end{tabular}
\end{table}

\textbf{Timing of the agent's outside option.} Theorem~\ref{thm:protected-frontier} fixes
the agent's expected surplus before the agent sees the offer. An outside option worth
$b \in [0, 1)$ imposes a different constraint if the agent retains it until fees are posted
or during search. We compare three participation contracts under steerable free search. In
the two entry-commitment contracts, entering forfeits $b$, though the agent can still stop
searching later for zero payoff. For an ordered list $F = (i_1, \dots, i_s)$ of distinct
sellers, write $h_{i_j}(F) = \prod_{\ell < j}(1 - P_{i_\ell})$,
$x_{i_j}(F) = h_{i_j}(F) P_{i_j}$, and $q_F = \sum_{i \in F} x_i(F)$ along $F$.

\Needspace{14\baselineskip}

\begin{proposition}[Participation timing]\label{prop:participation-timing}
Fix $b \in [0, 1)$ under steerable free search. The three participation contracts yield the
following revenue suprema:
\begin{enumerate}
\item
Exit during search. If the agent can claim $b$ before the first request or after any
failure, the supremum is $J(1 - b)$, approached by simple upfront fees.
\item
Commitment before offers. If the agent commits before observing reports, lottery draws, or
offers, a weakly acceptable commitment exists if and only if $b \le Q$. The revenue supremum
is then $\mathcal R(b)$ in~\eqref{eq:protected-frontier}.
\item
Entry after observing the offer. If the agent observes the realized deterministic upfront
offer before deciding whether to enter and enters when indifferent, the supremum is
\begin{equation}\label{eq:entry-menu}
\mathcal R_{\mathrm{menu}}(b) = \mathbb E_r\!\left[\max\!\left(\{0\} \cup \left\{\sum_{i \in F} x_i(F)\big(1 + \bar\phi_i(r_i)\big) - b :\ q_F \ge b\right\}\right)\right].
\end{equation}
Here $F$ ranges over ordered lists, and $0$ represents making no offer. Under strict entry,
$q_F \ge b$ becomes $q_F > b$. Exact optimization of the inner problem at a fixed report
profile is NP-hard.
\end{enumerate}
\end{proposition}

When exit remains available after every failure, a match improves on exit by $1 - b$,
replacing the unit buyer credit in $V = J(1)$ by $1 - b$. When the agent instead sees the
realized offer before entering, each accepted list $F$ must deliver trade probability at
least $b$ on its own. With weak entry and $b > 0$, request fees can leave the agent exactly
$b$ in conditional surplus. Under strict entry or at $b = 0$, the agent’s conditional
surplus approaches $b$ from above whenever $q_F > b$. Appendix~\ref{subsec:app-sec52} proves
Proposition~\ref{prop:participation-timing} via Lemma~\ref{lem:menu} and reduces Subset Sum
in \citet{garey1979} to~\eqref{eq:entry-menu}.

\textbf{Reversal between the last two contracts.} Neither commitment timing dominates the
other across markets. Set $b = 1/2$, and take one always-fitting seller whose profit is $0$
or $4$ with equal probability, giving virtual profits $-4$ and $4$. Here $q^- = 1/2$, so ex
ante commitment earns $5/2 - 1/2 = 2$. Under post-offer entry, the platform skips the low
state without owing surplus there and serves only the high state, earning
$(5 - 1/2)/2 = 9/4$. Now add a second seller with fit probability $1/4$ and known profit
$3$, contributing $(1 + 3)/4 = 1$ in the low state. Then $q^-$ rises to $5/8$, raising ex
ante commitment revenue to $(5 + 1)/2 - 1/2 = 5/2$. Post-offer entry still earns $9/4$. In
the low state, seller 2 alone has match probability $1/4 < 1/2$ and fails the entry
threshold. Appending seller 1 raises $q_F$ to $1$ but gives
$1 - (3/4) \times 3 - 1/2 = -7/4 < 0$ in~\eqref{eq:entry-menu}. Ex ante commitment lets the
platform monetize a valuable long shot in one state and deliver the remaining promised
surplus in another.

\Needspace{4\baselineskip}
\subsection{Welfare Guarantee of Revenue-Optimal Pricing}\label{subsec:outcomes-welfare}

Seller protection compares two-sided pricing against a specific free-search benchmark. We
now bound social welfare directly against first-best welfare
$W^{\mathrm{FB}} = \mathbb E[Y_{1+r}]$ using only the revenue a mechanism earns. Posting a
uniform commission $v - 1$ and request fees $(1 - \kappa) P_i$ yields expected revenue
$(v - \kappa)\Pr(Y_{1+r} \ge v)$. Varying $v$ tests the entire upper tail of first-best
surplus against $V$.

\Needspace{11\baselineskip}

\begin{theorem}[Tight welfare guarantee]\label{thm:welfare}
Suppose all seller profits lie in $[0, \bar r]$. Every feasible mechanism with
$\Pi \ge V - \eta$, including every history-dependent mechanism meeting this target,
satisfies
\begin{equation}\label{eq:welfare-guarantee}
W \ge \frac{W^{\mathrm{FB}}}{1 + \ln(1 + \bar r)} - \eta.
\end{equation}
For every $\bar r \ge 0$ and $\delta > 0$, some single-seller market and threshold
$\eta_0 > 0$ ensure $W \le (1 + \delta) W^{\mathrm{FB}} / [1 + \ln(1 + \bar r)]$ whenever
$\Pi \ge V - \eta_0$. With commissions alone, for every $\bar r > 0$ and $\delta > 0$, some
single-seller market gives $W < \delta W^{\mathrm{FB}}$ at every revenue maximizer, whereas
$\mathcal M_\varepsilon$ attains $W^{\mathrm{FB}}$.
\end{theorem}

\begin{proof}[Proof of~\eqref{eq:welfare-guarantee}]
Write $R = 1 + \bar r$ and $Z = Y_{1+r}$. For each $v \in [1, R]$ and $\kappa \in (0, 1)$,
display precisely the sellers reporting $\hat r_i \ge v - 1$. Charge commission $v - 1$ and
upfront request fee $c_i = (1 - \kappa) P_i$. Every displayed item has search index
$\kappa > 0$, so the agent inspects them in fixed label order. Once admitted, a seller's
sale probability does not depend on its report above $v - 1$, making this posted commission
DSIC and ex post individually rational. At truthful reports, trade occurs if and only if
$Z \ge v$. Equation~\eqref{eq:reach-fit} gives expected request payments
$(1 - \kappa)\Pr(Z \ge v)$, so total revenue is $(v - \kappa)\Pr(Z \ge v) \le V$ by
Theorem~\ref{thm:both}. Letting $\kappa \downarrow 0$ yields $v \Pr(Z \ge v) \le V$ for
every $v \in [1, R]$. Because every positive realization of $Z$ lies in $[1, R]$, tail
integration gives
\[
W^{\mathrm{FB}} = \Pr(Z > 0) + \int_1^R \Pr(Z \ge v)\,dv \le V + \int_1^R \frac{V}{v}\,dv = V(1 + \ln R).
\]
Both $U_B$ and $U_S$ are nonnegative in any feasible mechanism, so
$W \ge \Pi \ge V - \eta \ge W^{\mathrm{FB}}/(1 + \ln R) - \eta$.
\end{proof}

The factor $1 + \ln(1 + \bar r)$ in~\eqref{eq:welfare-guarantee} matches the limiting
single-buyer auction bound of \citet{abhishek} for valuation ratio $R$. Here, one posted
commission paired with request fees gives the same tight guarantee across any number of
sellers. Appendix~\ref{subsec:app-sec53} constructs a finite equal-revenue grid with a
top-point premium to prove two-sided tightness and establishes the commissions-only
collapse.

\Needspace{10\baselineskip}
\subsection{General Nonnegative Surplus Weights}\label{subsec:outcomes-weighted}

Revenue, agent surplus, seller surplus, and welfare are all special cases of the objective
\begin{equation}\label{eq:weighted-objective}
\mathcal W_{\alpha,\beta,\gamma} = \alpha \Pi + \beta U_B + \gamma U_S, \qquad \alpha, \beta, \gamma \ge 0.
\end{equation}
The relative weights $\alpha$ and $\beta$ determine how much to charge the agent for
requests. Meanwhile, $\alpha$ and $\gamma$ determine how much information rent to leave
sellers on a given allocation. That second choice depends on how the mechanism rounds
reports between consecutive prior support points.

Fix seller $i$ and rival reports $\hat r_{-i}$, and write $x(v) = x_i(v, \hat r_{-i})$ and
$x_\ell = x(a_{i,\ell})$ with $a_{i,0} = 0$. On $(a_{i,\ell-1}, a_{i,\ell}]$, monotonicity
gives $x(v) \le x_\ell$. Substituting this upper bound into the expected-rent
identity~\eqref{eq:expected-rent-decomp} yields
\begin{equation}\label{eq:rent-score}
\mathbb E_{r_i}\big[U_i(r_i, \hat r_{-i})\big] \le \sum_{\ell=1}^{m_i} f_{i,\ell} \chi_{i,\ell} x_\ell, \qquad \chi_{i,\ell} = \frac{(a_{i,\ell} - a_{i,\ell-1})\bar f_{i,\ell}}{f_{i,\ell}}.
\end{equation}
The rent score $\chi_{i,\ell}$ credits allocation on $(a_{i,\ell-1}, a_{i,\ell}]$ for the
rent it delivers to all types at or above $a_{i,\ell}$. It is the discrete counterpart of
the virtual-utility contribution in \citet{hartline}. Upward rounding
attains~\eqref{eq:rent-score} with equality by mapping each report $b \ge 0$ to the smallest
support point weakly above $b$, capping reports above $a_{i,m_i}$ at $a_{i,m_i}$. When
$a_{i,1} > 0$, even a report of zero receives the allocation of $a_{i,1}$,
and~\eqref{eq:envelope-commission} lowers commissions accordingly.

For any buyer-side credit $b \ge 0$ per match, combine profit with raw virtual profit or the
rent score at each support type:
\begin{equation}\label{eq:weighted-score}
d_{i,k}(b) = b + \min\{\alpha, \gamma\} a_{i,k} + (\alpha - \gamma)_+ \phi_{i,k} + (\gamma - \alpha)_+ \chi_{i,k}.
\end{equation}
Iron this composite score once under seller $i$'s prior via Lemma~\ref{lem:ironing} to
obtain $\bar d_{i,k}(b)$, and write $\bar d(b)$ for the realized score vector.

\Needspace{11\baselineskip}

\begin{theorem}[Single-ironing characterization for weighted surplus]\label{thm:objectives}
For all weights $\alpha, \beta, \gamma \ge 0$, the optimal values
of~\eqref{eq:weighted-objective} across feasible mechanisms are
\begin{equation}\label{eq:weighted-optima}
\begin{aligned}
  \sup_{\text{two-sided pricing}} \mathcal W_{\alpha,\beta,\gamma} &= \mathbb E\big[Y_{\bar d(\max\{\alpha,\beta\})}\big], \\
  \max_{\text{steerable free search}} \mathcal W_{\alpha,\beta,\gamma} &= \mathbb E\big[Y_{\bar d(\beta)}\big], \\
  \max_{\text{neutral free search}} \mathcal W_{\alpha,\beta,\gamma} &= \mathbb E_r\!\left[\max_{F \subseteq N} \Phi_{\bar d(\beta)}(F)\right].
\end{aligned}
\end{equation}
Under steerable free search, allowing request fees strictly increases the optimal value if
and only if $\alpha > \beta$. Simple upfront fees approach the two-sided supremum when
$\alpha > \beta$, whereas steerable free search attains it when $\alpha \le \beta$.
\end{theorem}

When $\alpha \ge \gamma$, apply downward rounding and exclude reports below $a_{i,1}$. When
$\alpha < \gamma$, apply upward rounding as in~\eqref{eq:rent-score}. Rank positive extended
scores $\bar d_i(b)$ under directed search, or choose a subset maximizing
$\Phi_{\bar d(\beta)}(F)$ under neutral display, charging~\eqref{eq:envelope-commission}
throughout. Under two-sided pricing, placing unit weight separately on $\Pi$, $U_B$, or
$U_S$ yields raw scores $1 + \phi_i$, $1$, or $\chi_i$. Equal weights
$(\alpha, \beta, \gamma) = (1, 1, 1)$ give $1 + r_i$, so welfare maximization ranks sellers
directly by profit. Appendix~\ref{subsec:app-sec54} proves Theorem~\ref{thm:objectives}.

\textbf{Why composite scores are ironed once.} Ironing $\phi_i$ before combining with profit
can alter the optimal winner. Let two items always fit, let seller 1 have equiprobable
profits $2, 3, 8$, and let seller 2 have known profit $5/8$. Take
$(\alpha, \beta, \gamma) = (1, 0, 1/2)$ under two-sided pricing, so
$d(1) = 1 + (r + \phi)/2$. Seller 1 has $\phi_1 = (0, -2, 8)$, giving
\[
d_1(1) = \left(2,\ \frac{3}{2},\ 9\right), \qquad \bar d_1(1) = \left(\frac{7}{4},\ \frac{7}{4},\ 9\right), \qquad d_2(1) = \frac{13}{8}.
\]
Because $7/4 > 13/8$, seller 1 wins at all three types for optimal value
$(7/4 + 7/4 + 9)/3 = 25/6$. Ironing $\phi_1$ first gives $(-1, -1, 8)$, and combining with
profit gives $(3/2, 2, 9)$. That rule awards the sale to seller 2 when $r_1 = 2$, capping
the objective at $(13/8 + 3/2 + 9)/3 = 97/24 < 25/6$, a loss of $1/8$.

\section{Extensions and Robustness}\label{sec:extensions}

Our baseline model fixes the buyer's match value at $1$, sets intrinsic inspection costs to
zero, and treats fit probabilities as publicly known. That simple setting already captures
how request fees and curated displays replace rankings, and how buyer-side revenue lowers
commissions and expands trade. Relaxing each simplifying assumption reveals when these
baseline conclusions persist and when new forces emerge. A buyer with a low private match
value may decline a priced request. An inspection that consumes real resources may deter the
agent even at a zero fee. Finally, noisy platform estimates of $P_i$ can push an aggressive
request fee above the true fit probability and cause unintended skips.
Sections~\ref{subsec:ext-private} through~\ref{subsec:ext-estimates} study these three
extensions one at a time while keeping the remaining assumptions of Section~\ref{sec:model}
in place.

\Needspace{10\baselineskip}
\subsection{Private Buyer Values}\label{subsec:ext-private}

Suppose every fitting item delivers a common match value $v \sim G$ privately observed by
the buyer on that search occasion. The draw $v$ is independent of seller profits and fit,
with $v > 0$ almost surely and $\mathbb E[v] < \infty$. Neither the platform nor the sellers
observe $v$ when sellers report or when fees are posted. Seller incentives therefore average
over $v$ alongside fit and mechanism randomization.

Because all fitting items share the value $v$, buying the first match remains optimal for
the agent. By contrast, item-specific private values could motivate continued search after
finding a match. Replacing $1$ by $v$ in Lemma~\ref{lem:search} gives search index
$v - c_i / P_i$ for item $i$. Posting $c_i = P_i t_i$ thus serves two roles at once. The
agent inspects item $i$ only when $v > t_i$, and a lower threshold $t_i$ places item $i$
earlier in the search order.

For a seller-side virtual contribution $l \in \mathbb R$, consider pricing a single match at
buyer cutoff $t \ge 0$. Define
\begin{equation}\label{eq:HG-BG}
H_G(l) = \sup_{t \ge 0}\,(t + l)\Pr(v \ge t), \qquad B_G(t) = \mathbb E\big[(v - t)_+\big].
\end{equation}
Here $H_G(l)$ is the highest two-sided revenue per match at seller score $l$, and $B_G(t)$
is the buyer's expected rent above cutoff $t$. Let $t_{\max}(l)$ be the largest finite
cutoff attaining $H_G(l)$ whenever $H_G(l) > 0$. Set $H_G(-\infty) = 0$, put
$t_{\max}(l) = \infty$ whenever $H_G(l) = 0$, and set $B_G(\infty) = 0$. As in
Section~\ref{sec:pricing}, $L$ denotes the highest ironed virtual profit among fitting
items.

\Needspace{10\baselineskip}

\begin{theorem}[Optimal pricing with a private match value]\label{thm:private-opt}
Every feasible mechanism, including any mechanism that changes request fees after failures,
earns expected revenue at most
\begin{equation}\label{eq:VG}
V_G = \mathbb E\big[H_G(L)\big].
\end{equation}
Simple upfront request fees and envelope commissions approach $V_G$ arbitrarily closely. On
displayed items, the limiting request fees equal $c_i = P_i t_{\max}(\bar\phi_i(\hat r_i))$.
\end{theorem}

A buyer of value $v$ can imitate the search behavior of any lower value, so trade
probability rises weakly with $v$. Given any trade probability, platform revenue is highest
when trades go to realizations with the largest $L$. Dividing trade probability into
horizontal layers assigns each layer a buyer cutoff and a seller score, bounding its revenue
via~\eqref{eq:HG-BG}. Moreover, a higher seller score $l$ makes a sale more valuable to the
platform and weakly lowers $t_{\max}(l)$. The thresholds that screen low-value buyers
therefore naturally rank higher-scoring sellers first. Approaching positive cutoffs from
below retains buyers at distribution atoms. Approaching zero cutoffs from above loses
vanishing demand because $v > 0$ almost surely. When $v = 1$ surely, $H_G(l) = (1 + l)_+$
recovers Theorem~\ref{thm:both}. Appendix~\ref{subsec:app-sec61} proves
Theorem~\ref{thm:private-opt}.

\textbf{Timing of a uniform request fee.} With a public match value and steerable free
search, Theorem~\ref{thm:uniform} gave the same worst-case ratio before and after seller
reports. Private buyer values separate the two pricing dates. Let $R_{\mathrm{pre}}$ and
$R_{\mathrm{post}}$ denote the pre-report and post-report uniform-fee revenue suprema of
Section~\ref{sec:uniform} in the present model. Under both dates, displays and commissions
may depend on $\hat r$, while even a post-report fee is set before $v$ is realized.

\Needspace{8\baselineskip}

\begin{theorem}[Timing of a uniform request fee]\label{thm:uniform-timing-private}
Assume steerable free search at a zero uniform fee. For every $n \ge 1$, with $H_0 = 0$,
varying both the buyer distribution and the $n$-seller market gives
\begin{equation}\label{eq:uniform-timing-private}
\sup \frac{V_G}{R_{\mathrm{pre}}} = 1 + H_n, \qquad \sup \frac{V_G}{R_{\mathrm{post}}} = 1 + H_{n-1}.
\end{equation}
\end{theorem}

The gap appears even at $n = 1$ with an always-fitting seller. For $\eta \in (0, 1)$, let
$v$ equal $\eta$ or $1/\eta$ with probabilities $1 - \eta$ and $\eta$. Independently, let
seller profit equal $1$ or $1/\eta$ with probabilities $1 - \eta$ and $\eta$, giving virtual
profits $0$ and $1/\eta$. At the low report, a post-report fee near $1/\eta$ targets the
high-value buyer and earns nearly $1$ from requests. At the high report, a fee just below
$\eta$ attracts both buyer types and preserves the high-commission sale. Combining both
reports sends post-report revenue to $2$ as $\eta \downarrow 0$. A pre-report fee must
choose between these two sources. Any fee below $\eta$ collects at most $\eta$ from
requests. Any fee at least $\eta$ leaves only an $\eta$ share of buyers, capping expected
seller virtual surplus at $\eta$ and total revenue near $1$. Appendix~\ref{subsec:app-sec61}
extends this example to $n$ sellers and proves both upper bounds.

\textbf{Buyer screening and seller protection.} Positive request fees can screen out
low-value buyers and reduce original sales. Let $v_* = \operatorname{ess\,inf} v$, let
$v^* = \operatorname{ess\,sup} v$, and let $T = H_G(0)$ denote the single-match monopoly
revenue. Compare against the label-ordered free-search benchmark $A^0$ of
Section~\ref{subsec:outcomes-protection}. Because $v > 0$ almost surely, $A^0$ induces the
same seller allocations and utilities as in Section~\ref{subsec:outcomes-protection} and
gives buyer surplus $U_B^{A^0} = \mathbb E[v] \Pr(L > 0)$.

\Needspace{14\baselineskip}

\begin{theorem}[Two screening thresholds]\label{thm:screening-thresholds}
Fix $G$. Every finite seller market admits a sequence of feasible mechanisms with revenue
converging to $V_G$ and
\begin{equation}\label{eq:private-seller-prot}
\liminf_{j \to \infty} \bar U^{\,j}_{i,k} \ge \bar U^{A^0}_{i,k} \qquad \text{for every seller } i \text{ and support index } k
\end{equation}
if and only if $T = v_*$. Under $T = v_*$, simple upfront fees suffice, preserving every
sale of $A^0$ and weakly raising welfare. Requiring
$\limsup_{j \to \infty} U_B^{\,j} \le \mathbb E[v] \Pr(L > 0)$
alongside~\eqref{eq:private-seller-prot} in every market holds if and only if
\begin{equation}\label{eq:private-both-prot}
T = v_*, \qquad v^* < \infty, \qquad v^* \Pr(v = v^*) = T.
\end{equation}
\end{theorem}

Condition $T = v_*$ means that selling to every buyer at the lowest value is a monopoly
policy. Any positive seller score $l > 0$ then keeps $t_{\max}(l) = v_*$, preserving all
buyers on $A^0$'s sales. When $T > v_*$, screening can reduce lower-type sales and erode
high-type rent. Suppose $v$ is uniform on $[0, 1]$, so $t_{\max}(l) = (1 - l)/2$ on
$[0, 1]$. Take one always-fitting seller with equiprobable profits $0.20$ and $0.30$ and
virtual profits $0.10$ and $0.30$. Free search sells both types surely and leaves the high
type $0.10$ in rent. Under optimal two-sided pricing, the low type's buyer cutoff approaches
$0.45$ from below, so its sale probability tends to $0.55$. The high type's limiting interim
rent therefore drops from $0.10$ to $0.055$.

Unlike the public-value baseline, private values can force positive buyer rent on newly
admitted trades with $L \le 0$. Under~\eqref{eq:private-both-prot}, the platform can choose
a revenue-approaching sequence that protects sellers while keeping limiting buyer surplus at
or below $U_B^{A^0}$. On newly served scores, an atom at $v^*$ lets the platform use the top
monopoly price whenever service is profitable, leaving zero limiting buyer rent.
Corollary~\ref{cor:min-buyer-rent} characterizes the minimum limiting buyer surplus and the
single-market counterpart of~\eqref{eq:private-both-prot}, both proved in
Appendix~\ref{subsec:app-sec61}.

\Needspace{3\baselineskip}

\begin{corollary}[Minimum buyer surplus at optimal revenue]\label{cor:min-buyer-rent}
In any fixed market, every feasible sequence with revenue converging to $V_G$ satisfies
\begin{equation}\label{eq:min-buyer-rent}
\liminf_{j \to \infty} U_B^{\,j} \ge \mathbb E\big[B_G(t_{\max}(L))\big].
\end{equation}
Theorem~\ref{thm:private-opt}'s construction attains~\eqref{eq:min-buyer-rent} in the limit,
and also satisfies~\eqref{eq:private-seller-prot} when $T = v_*$. Under $T = v_*$, a fixed
market admits a revenue-approaching sequence satisfying both~\eqref{eq:private-seller-prot}
and $\limsup_{j \to \infty} U_B^{\,j} \le \mathbb E[v] \Pr(L > 0)$ if and only if
\begin{equation}\label{eq:market-both-prot}
\mathbb E\!\left[\mathbf 1_{\{L \le 0\}} B_G(t_{\max}(L))\right] \le v_* \Pr(L > 0).
\end{equation}
\end{corollary}

\Needspace{10\baselineskip}
\subsection{Real Inspection Costs and Seller Sponsorship}\label{subsec:ext-costs}

Return to a public match value of $1$. Suppose each inspection of item $i$ costs the agent
$\kappa_i^A \ge 0$ and the platform $\kappa_i^P \ge 0$ in real resources. Request fees
transfer money between the two sides, whereas real inspection costs survive when payoffs are
summed. By~\eqref{eq:reach-fit}, an item with fit probability $P_i$ requires $1/P_i$
expected checks per sale. Define
\begin{equation}\label{eq:cost-scores}
a_i = 1 - \frac{\kappa_i^A}{P_i}, \qquad \ell_i = \frac{\kappa_i^P}{P_i}, \qquad s_i = \bar\phi_i(r_i) + a_i - \ell_i.
\end{equation}
At monetary fee $c_i$, item $i$ has search index $a_i - c_i / P_i$. Thus $a_i$ is the buyer
surplus per unit of sale probability before fees. Write $G_\kappa = \{i \in N : a_i > 0\}$.
For any score vector $w$ and set $K \subseteq N$, let $Y_w(K)$ denote the largest positive
score among fitting items in $K$, or $0$ if none exists. Net platform revenue deducts
platform costs, and net welfare deducts both parties' real costs.

\Needspace{10\baselineskip}

\begin{theorem}[Net revenue and welfare under upfront pricing]\label{thm:inspection-costs}
With nonnegative upfront request fees, the supremum of net revenue and the maximum net
welfare equal
\begin{equation}\label{eq:cost-opt}
V_\kappa^{\mathrm{st}} = \mathbb E\big[Y_s(G_\kappa)\big], \qquad W_\kappa^{\mathrm{st}} = \mathbb E\big[Y_{r + a - \ell}(G_\kappa)\big].
\end{equation}
The welfare benchmark imposes no separate budget constraint on the platform. When every
$a_i > 0$, both upper bounds also hold for all history-dependent mechanisms. If subsidies
are allowed subject to $\kappa_i^A + c_i \ge 0$, both formulas hold with $N$ replacing
$G_\kappa$, and upfront fees still suffice.
\end{theorem}

Which side bears the cost matters for sellers and welfare. Suppose all items in $G_\kappa$
share a common $a_i = a > 0$, which covers arbitrary platform costs whenever
$\kappa_i^A = 0$. Under steerable free search, optimal ranking orders positive scores
$\bar\phi_i - \ell_i$ from highest to lowest. Two-sided pricing adds the same $a$ to each
score in $G_\kappa$, keeping that original list as a prefix. Commissions on original sales
weakly fall by~\eqref{eq:comm-drop}, and expected net welfare weakly rises, as proved in
Appendix~\ref{subsec:app-sec62}.

\textbf{A uniform agent cost can reverse both comparisons.} When fit probabilities differ,
even a common per-check cost $\kappa_i^A = \kappa > 0$ creates different per-sale costs
$\kappa / P_i$. Let $P_1 = 1$, $P_2 = 1/2$, and $\kappa_1^A = \kappa_2^A = 1/10$ with zero
platform cost, so $a_1 = 0.9 > a_2 = 0.8$. Seller 1 earns $4$ or $5$ equiprobably, with
virtual profits $\phi_1 = (3, 5)$. Seller 2 earns $4$ surely, with virtual profit
$\phi_2 = 4$. At zero fees, the agent checks item 1 first whenever displayed. Even seller
1's low virtual profit $3$ exceeds the expected commission $4/2 = 2$ from seller 2 alone, so
optimal free search always sells item 1. Two-sided pricing compares $s_1 = (3.9, 5.9)$ with
$s_2 = 4.8$ and places seller 2 first when $r_1 = 4$. Seller 1's low type now sells half the
time, cutting its high type's rent from $1$ to $1/2$. At $r_1 = 4$, expected net welfare
drops from $4.9$ to $(4.8 + 4.9)/2 = 4.85$, lowering ex ante net welfare by $1/40$.

\Needspace{3\baselineskip}

\begin{proposition}[Sponsorship and the risk of failure]\label{prop:sponsorship}
Fix reports, an upfront offer, and the induced search behavior. Paying $b_i$ per inspection
plus $\tau_i$ per sale has the same expected cost for seller $i$ as paying
$\tau_i + b_i / P_i$ per sale. If seller $i$ pays $b_i$ directly to the agent upon
inspection, the platform can cut its request fee from $c_i$ to $c_i - b_i$ and charge
commission $\tau_i + b_i / P_i$. Applying this change at every report preserves all expected
payoffs and incentives, keeping request fees nonnegative whenever $c_i \ge b_i$.

When $P_i < 1$ and item $i$ is inspected with positive probability, a nonrefundable check
payment $b_i > 0$ violates ex post seller individual rationality after a failure. Advancing
the subsidy through the platform and collecting~\eqref{eq:envelope-commission} only upon a
sale preserves ex post seller individual rationality.
\end{proposition}

Identity~\eqref{eq:reach-fit} equates $b_i$ per check with $b_i / P_i$ per sale in
expectation. Appendix~\ref{subsec:app-sec62} shows how to divide platform-funded subsidies
into seller sponsorship and a nonnegative residual commission. When an item has $a_i < 0$,
the agent refuses to inspect it alone under nonnegative fees. Even without subsidies, the
platform can unlock items sequentially and pair an early costly check with a valuable
backstop item after failure. Proposition~\ref{prop:four-instruments} shows that four
instruments separate strictly in one market.

\Needspace{13\baselineskip}

\begin{proposition}[Four ways to induce search]\label{prop:four-instruments}
Consider three items with $P = (1/4, 1/5, 1)$, known profits $(5, 11/2, 0)$, agent cost
$1/2$ per check, and zero platform cost. Net revenue suprema satisfy
\begin{equation}\label{eq:four-way-sep}
V_\kappa^{\mathrm{st}} = \frac{1}{2} < V_\kappa^{\mathrm{list}} = \frac{11}{8} < V_\kappa^{\mathrm{tree}} = \frac{51}{32} < V_\kappa^{\mathrm{sub}} = \frac{19}{10}.
\end{equation}
The first three classes charge nonnegative monetary fees. They allow, respectively, an
upfront display, a sequential list revealed in full before search, and a committed random
continuation revealed only after failure. The fourth allows upfront subsidies subject to
$\kappa_i^A + c_i \ge 0$.
\end{proposition}

\begin{proof}
Equation~\eqref{eq:cost-scores} gives $a = (-1, -3/2, 1/2)$ and $s = (4, 4, 1/2)$. With
known profits, the platform charges $(5, 11/2, 0)$ as sale commissions. Under nonnegative
upfront fees, $G_\kappa = \{3\}$, so the agent inspects only item 3 and
Theorem~\ref{thm:inspection-costs} gives $V_\kappa^{\mathrm{st}} = 1/2$. With subsidies,
both items 1 and 2 precede item 3. At least one of $\{1, 2\}$ fits with probability $2/5$,
so Theorem~\ref{thm:inspection-costs} gives
$V_\kappa^{\mathrm{sub}} = 4(2/5) + (1/2)(3/5) = 19/10$.

A sequential list offers one item at a time, and the agent continues only for strictly
positive expected gain. At zero fees, lists $(1, 3)$ and $(2, 3)$ yield initial gains $1/8$
and $1/10$. Charging just below that initial gain at the first check and leaving item 3 free
yields limiting revenues $11/8$ and $6/5$. Lists $(1, 2, 3)$ and $(2, 1, 3)$ have negative
initial gains $-7/40$ and $-1/5$. Any costly item placed after item 3 or at the end is never
checked, so $V_\kappa^{\mathrm{list}} = 11/8$.

For committed random continuations, let $x_1, x_2, x_3$ be the sale probabilities.
Participation and $x_3 \le 1 - x_1 - x_2$ imply
$0 \le -x_1 - \frac{3}{2} x_2 + \frac{1}{2} x_3 \le \frac{1}{2} - \frac{3}{2} x_1 - 2 x_2$.
Since $x_1 \le 1/4$, we obtain $x_1 + x_2 \le 5/16$, capping net revenue at
$\frac{1}{2} + \frac{7}{2}(x_1 + x_2) \le 51/32$. To approach $51/32$, offer item 1 first at
zero fee. After failure, offer $(2, 3)$ with probability $t$ and item 3 alone otherwise, all
free. Both continuations are attractive, and initial surplus is $1/8 - 3 t / 10 > 0$ for
$t < 5/12$. Full commissions earn $5/4 + 33 t / 40 \to 51/32$ as $t \uparrow 5/12$.
\end{proof}

Revealing the draw before item 1 would make the agent reject $(1, 2, 3)$. Delaying
disclosure lets $(1, 3)$ support the initial check. Proposition~\ref{prop:lists-trees} in
Appendix~\ref{subsec:app-sec62} characterizes $V_\kappa^{\mathrm{list}}$ and
$V_\kappa^{\mathrm{tree}}$ in general markets and proves NP-hardness of public lists.

\Needspace{4\baselineskip}
\subsection{Estimated Fit Probabilities}\label{subsec:ext-estimates}

Return to unit match value and zero inspection costs. Platforms typically estimate fit rates
from historical data, whereas an agent tailored to its user knows the true probabilities
$P = (P_1, \dots, P_n)$. Suppose the platform knows seller priors and sees estimates
$\widehat P_i \in (0, 1]$ satisfying $|\widehat P_i / P_i - 1| \le \delta$ for a public
bound $\delta \in (0, 1/4]$. Compatible environments form the box
\begin{equation}\label{eq:est-intervals}
\begin{aligned}
  P_i &\in [\underline p_i, \overline p_i], \qquad &\underline p_i &= \frac{\widehat P_i}{1 + \delta}, \\
  \overline p_i &= \min\!\left\{1,\ \frac{\widehat P_i}{1 - \delta}\right\},\qquad &\rho &= \frac{1 - \delta}{1 + \delta}.
\end{aligned}
\end{equation}
The platform chooses a display and nonnegative upfront fees from $\widehat P$ and $\hat r$.
The agent searches under $P$ and breaks equal positive indices by label. Write $V(P)$ for
the full-information benchmark $V$ at $P$. We first study true counterfactual settlement
in~\eqref{eq:envelope-commission}, and then compute commissions from $\widehat P$ alone.

\Needspace{11\baselineskip}

\begin{proposition}[The cost of preserving a given order]\label{prop:strict-order-cost}
Fix distinct items indexed in the desired order $1, \dots, k$. Among upfront fees inducing
strictly decreasing positive indices across all $P$ in~\eqref{eq:est-intervals}, the
simultaneous coordinatewise suprema are
\begin{equation}\label{eq:strict-order-fees}
c_i^* = \underline p_i \prod_{j = i + 1}^k \frac{\underline p_j}{\overline p_j}.
\end{equation}
With true counterfactual settlement, exact order preservation gives feasible mechanisms.
Relative revenue loss is $O(n \delta)$ when fees use all reports, and $O(m \delta)$ when
each fee uses only its own report.
\end{proposition}

Preventing skips at the last slot requires $c_k < \underline p_k$. Keeping item $i$ ahead of
item $i + 1$ across all intervals requires
$c_i / \underline p_i < c_{i+1} / \overline p_{i+1}$, and working backward
gives~\eqref{eq:strict-order-fees}. Across $K$ active slots, compounding
$\underline p_j / \overline p_j \ge \rho$ leaves search indices of order $O(K \delta)$. Here
$K \le n$ when ordering the realized display and $K \le m$ when pre-ordering all support
scores. Appendix~\ref{subsec:app-sec63} proves Proposition~\ref{prop:strict-order-cost}.

\textbf{Allowing nearby items to swap places.} Long lists accumulate steep discounts
in~\eqref{eq:strict-order-fees}. When two items have nearly equal scores, enforcing their
order costs more in discounts than a reversal could lose. Discounting smoothly by score and
cumulative estimated mass restricts reversals to items close in both score and cumulative
fit probability. Given priors and $\widehat P$, consider mechanisms feasible for every $P$
in~\eqref{eq:est-intervals}, using random seeds independent of $P$, and take the infimum of
$\sup_P [V(P) - \Pi(P)]/V(P)$. Take the supremum of this minimax loss over $n$-seller
markets for all-report fees. For own-report fees, take the supremum over markets with at
most $m$ total support points. Denote these worst-case losses by
$\mathcal L_{\mathrm{all}}(n, \delta)$ and $\mathcal L_{\mathrm{own}}(m, \delta)$, where
displays may use all reports in both classes.

\Needspace{10\baselineskip}

\begin{theorem}[Sharp revenue losses with estimated fit]\label{thm:sharp-est-loss}
With true counterfactual settlement, as $\delta \downarrow 0$ with constants independent of
market size,
\begin{equation}\label{eq:sharp-est-loss}
\begin{aligned}
  \mathcal L_{\mathrm{all}}(n, \delta) &= \Theta\!\left(\min\big\{n \delta,\ \delta^{2/3}\big\}\right), \\
  \mathcal L_{\mathrm{own}}(m, \delta) &= \Theta\!\left(\min\big\{m \delta,\ \delta^{2/3}\big\}\right).
\end{aligned}
\end{equation}
Deterministic pricing attains both upper bounds, while both lower bounds hold even for
randomized mechanisms. The large-$m$ lower bound for own-report fees already holds with two
sellers.
\end{theorem}

Appendix~\ref{subsec:app-sec63} gives the smoothed pricing rule. At discount scale $\tau$,
buyer surplus is $O(\delta + \tau) V(P)$ and order reversals lose
$O((\delta / \tau)^2) V(P)$, which balance at $\tau = \delta^{2/3}$. Set $K = n$ for
all-report pricing and $K = m$ for own-report pricing. Before sellers report, the platform
uses Proposition~\ref{prop:strict-order-cost} if $K \delta \le \delta^{2/3}$ and the
smoothed rule otherwise. Proposition~\ref{prop:est-only} removes true probabilities from
commission settlement as well.

\Needspace{10\baselineskip}

\begin{proposition}[Commissions based on estimates alone]\label{prop:est-only}
Suppose request fees may use all reports, and only $\widehat P$ and $\hat r$ are available
for pricing and settlement. There exists an upfront mechanism satisfying ex post seller
individual rationality such that, for every $P$ in~\eqref{eq:est-intervals}, truthful
reports yield
\begin{equation}\label{eq:est-only-rev}
\Pi_{\mathrm{truth}}(P) \ge \Big[1 - O\!\left(\min\big\{n \delta,\ \delta^{2/3}\big\}\right)\Big] V(P).
\end{equation}
For every true profit $r_i \ge 0$ and any rival reports, misreporting gains at most
$O(r_i \min\{n \delta, \delta^{2/3}\})$, and at most $8 r_i \delta$ when
$n \delta \le \delta^{2/3}$.
\end{proposition}

The construction divides a lower estimate of truthful envelope rent by an upper estimate of
sale probability. Appendix~\ref{subsec:app-sec63} compares the resulting payment against the
true envelope to prove~\eqref{eq:est-only-rev} and bound unilateral deviations.

\Needspace{6\baselineskip}
\section{Discussion}\label{sec:discussion}

When AI agents replace human shoppers, a free display ranking can lose its power to steer
search. Yet an agent that ignores display order can still inspect items in the exact
sequence the platform prefers. In the baseline model, the agent checks items in increasing
order of $c_i / P_i$ and skips items with $c_i / P_i \ge 1$. Tiny differences in request
fees relative to fit probabilities therefore suffice to direct search. Suppose the platform
knows fit probabilities only up to multiplicative error $\delta$. With true counterfactual
settlement, smooth fee discounts that tolerate minor local swaps keep worst-case relative
revenue loss within $O(\delta^{2/3})$ regardless of market size.

Steering search and extracting surplus from the agent are distinct roles of request fees.
Halve every request fee in our baseline mechanism of Section~\ref{subsec:optimal-pricing},
so each displayed item's search index rises from $z_i$ to $(1 + z_i)/2$. On every fit
realization, the agent makes the exact same requests and reaches the exact same purchase
outcome. Because this invariance holds at every report profile, including deviations, the
envelope commissions that sustain truthful reporting stay unchanged. Half of the platform's
request revenue passes directly to the agent without a single sale changing hands.

\textbf{Pricing flexibility and search neutrality.} With known fit probabilities and zero
inspection costs, simple item-specific upfront fees approach the revenue supremum across all
history-dependent mechanisms. That sufficiency persists when the buyer privately observes a
common value for all matches. Restricting the platform to a single site-wide request fee
alters how search is ordered. Any positive uniform fee ranks displayed items by fit
probability and can price niche items out of search. When the platform can direct search at
a zero fee, the tight worst-case revenue ratio is $1 + H_{n-1}$ in the baseline model. With
private buyer values, this ratio rises to $1 + H_n$ for pre-report pricing when the buyer
distribution may also vary. Even when requests are free and inspection order is uniformly
random, the platform still curates which sellers appear.

Assessing preferential treatment therefore requires examining which items are accessible and
what each check costs, alongside display positions. How consistently agents ignore default
rankings matters as well. Under neutral free search, the best prefix of sellers ranked by
ironed virtual profit loses at most an $e^{-2}$ fraction of optimal neutral revenue. As
total market match probability $Q$ vanishes, its worst-case relative loss against optimal
neutral display scales as $Q^2 / 36$. If the agent follows an exogenous order with fixed
probability $\lambda > 0$, the worst-case relative loss against the best display under that
rule scales as $\lambda Q / 4$.

\textbf{Sharing the gains from trade.} Paying for requests can benefit the agent alongside
sellers when buyer-side revenue induces the platform to list more supply. A seller can gain
new orders at low profits and pay lower commissions on existing orders at high profits. Fix
any revenue-maximizing free-search benchmark with steerable order in our baseline model.
Two-sided pricing can protect every seller type's interim sale probability and utility along
the entire revenue-surplus frontier. Joint gains come from events where an item with ironed
virtual profit above $-1$ fits while the benchmark makes no sale. The platform and the agent
can both strictly gain if and only if that event has positive probability. For profits in
$[0, \bar r]$ with $\bar r > 0$, two-sided pricing retains at least a
$1 / [1 + \ln(1 + \bar r)]$ share of first-best welfare in the revenue-optimal limit. By
contrast, sale commissions alone admit no positive welfare guarantee.

Our extensions clarify the boundaries of these distributional gains. With private buyer
values, request fees can screen out low-value buyers and erode seller rents. Compare against
the label-ordered free-search benchmark $A^0$. Every market admits a revenue-approaching
sequence protecting each seller type's interim utility in the limit precisely when the
lowest buyer value is a monopoly price. With real agent inspection costs, heterogeneous fit
probabilities turn a uniform per-check cost into unequal per-sale costs. That wedge can
reverse welfare gains. In our three-item example, upfront pricing, public sequential lists,
committed random continuations, and inspection subsidies yield strictly increasing net
revenue suprema. Participation timing matters for policy as well. Ex ante commitments trade
lower surplus in one state against higher surplus in another. By contrast, post-offer
walk-away rights require every accepted offer to clear the outside option on its own.

\textbf{Further directions.} Several features of deployed agent markets point beyond upfront
pricing. Under a hard per-task budget, paying for an early failed check can leave the agent
unable to afford a later request. With correlated fit across items, a failed check can also
change the probability of finding a match elsewhere. With graded or item-specific match
values, even a successful check may leave the agent willing to keep searching. These
extensions raise the question of when adjusting fees during search can improve on upfront
pricing.

Endogenizing seller sponsorship and platform competition offers two natural market-structure
extensions. If sellers choose their own inspection subsidies, each must weigh earlier
inspection against paying on failed checks alongside platform commissions. Finally,
competition among platforms brings us back to the fee cut above. A fee cut that leaves the
search order within a platform unchanged could still affect which platform the agent visits
first.

\bibliographystyle{plainnat}
\bibliography{references}
\clearpage
\appendix
\setcounter{equation}{0}
\renewcommand{\theequation}{\thesection.\arabic{equation}}
\renewcommand{\theHequation}{app.\thesection.\arabic{equation}}

\section{Proofs and Technical Details for Section 3}\label{app:uniform}

\subsection{Proofs for Section 3.1}\label{app:pricing-basics}

\begin{proof}[Proof of Lemma~\ref{prop:curve}]
For part 1, Lemma~\ref{lem:ironing} gives
$R_S \le \mathbb{E}\big[\sum_{i=1}^n \bar\phi_i(r_i) D_i\big]$. Adding
$t q = \mathbb{E}\big[\sum_{i=1}^n t D_i\big]$ yields the first inequality
in~\eqref{eq:credit}. For the second inequality, consider any realization of profits,
fit, and mechanism randomness. The agent buys at most one item and can buy item $i$ only
after inspecting it and confirming $M_i = 1$. If no purchase occurs, then
$\sum_{i=1}^n (\bar\phi_i(r_i) + t) D_i = 0 \le (L + t)_+$. If the agent buys some item
$i^*$, then $D_{i^*} = 1$, $D_j = 0$ for $j \ne i^*$, and $M_{i^*} = 1$. Hence
$\bar\phi_{i^*}(r_{i^*}) \le L$ and
$\sum_{i=1}^n (\bar\phi_i(r_i) + t) D_i = \bar\phi_{i^*}(r_{i^*}) + t \le (L + t)_+$.
Taking expectations gives~\eqref{eq:credit}.

Now consider free search with steerable order under the stated rule. Fix seller $i$ and
$\hat r_{-i}$. Under downward rounding, seller $i$ is withheld whenever
$\hat r_i < a_{i,1}$ or $\bar\phi_i(\hat r_i) \le -t$. Once $\hat r_i \ge a_{i,1}$ and
$\bar\phi_i(\hat r_i) > -t$, seller $i$ is displayed. Raising $\hat r_i$ further weakly
increases $\bar\phi_i(\hat r_i)$, while tie-breaking by label stays fixed. The set of
rival sellers ranked ahead of seller $i$ can therefore only shrink, so
$x_i(\hat r_i, \hat r_{-i})$ is nondecreasing on $\mathbb{R}_+$. Moreover,
$\bar\phi_i(\hat r_i) = \bar\phi_i(\lfloor \hat r_i \rfloor_i)$ is constant on each
interval $[a_{i,k}, a_{i,k+1})$, on $[a_{i,m_i}, \infty)$, and on every ironing block of
$\bar\phi_i$. The displayed ranking and $x_i(\cdot, \hat r_{-i})$ therefore follow
downward rounding and remain constant on every ironing block. By
Lemma~\ref{lem:envelope}, charging the envelope
commissions~\eqref{eq:envelope-commission} makes the mechanism feasible. By
Lemma~\ref{lem:ironing}, the first inequality in~\eqref{eq:credit} holds with equality.
At truthful reports $\hat r = r$, if $L \le -t$, no displayed item fits and no sale
occurs. If $L > -t$, the agent buys the highest-ranked fitting item $i^*$. That item
satisfies $\bar\phi_{i^*}(r_{i^*}) = L$, so
$(\bar\phi_{i^*}(r_{i^*}) + t) D_{i^*} = (L + t)_+$. Thus the second inequality
in~\eqref{eq:credit} also holds with equality. Finally, because seller priors have
finite supports and $M \in \{0, 1\}^n$, the random variable $L$ takes finitely many
values in $\mathbb{R} \cup \{-\infty\}$. On each event $\{L = \ell\}$ with
$\ell \in \mathbb{R}$, the map $t \mapsto (\ell + t)_+$ is continuous, nondecreasing,
convex, and piecewise linear on $[0, \infty)$. Its right derivative is
$\mathbf{1}_{\{\ell \ge -t\}}$ for $t \ge 0$, and its left derivative is
$\mathbf{1}_{\{\ell > -t\}}$ for $t > 0$. On $\{L = -\infty\}$, the map vanishes
identically. Averaging over the finite distribution of $L$ establishes the stated
properties of $J$.

For part 2, any feasible mechanism with zero request fees has $R_B = 0$.
Equations~\eqref{eq:outcomes} and~\eqref{eq:credit} at $t = 0$ then give
$\Pi = R_S \le J(0) = S$, with equality under the steerable free-search rule of part 1
at $t = 0$. For any feasible two-sided mechanism,~\eqref{eq:outcomes}
and~\eqref{eq:rb-bound} give $U_B = q - R_B \ge 0$ and $\Pi + U_B = R_S + q$.
Applying~\eqref{eq:credit} at $t = 1$ yields $\Pi \le \Pi + U_B = R_S + q \le J(1) = V$.
\end{proof}

\begin{proof}[Proof of Corollary~\ref{cor:attain}]
For seller $1$, we have $\mathbb{E}[\bar\phi_1(r_1)] = a_{1,1} \ge 0$, so
$\Pr(\bar\phi_1(r_1) \ge 0) > 0$. Because $r_1$ and $M_1$ are independent and $P_1 > 0$,
we obtain $V = \mathbb{E}[Y_{1 + \bar\phi}] \ge P_1 \Pr(\bar\phi_1(r_1) \ge 0) > 0$. Now
take any feasible upfront mechanism. If $q = 0$, then $R_B = 0$ by~\eqref{eq:rb-bound}.
Moreover, $D_i = 0$ almost surely for every $i \in N$, so $x_i(r) = 0$ and $T_i(r) = 0$
by~\eqref{eq:envelope-payment}. Hence $\Pi = R_B + R_S = 0 < V$. If $q > 0$, then
$D_i = 1$ occurs with positive probability for some displayed item $i \in F$. By
Lemma~\ref{lem:search}, every inspected item satisfies $z_i > 0$, so
$U_B = \mathbb{E}\big[\sum_{i \in F} z_i D_i\big] > 0$. Inequality~\eqref{eq:joint} then
yields $\Pi \le V - U_B < V$.
\end{proof}

\begin{proof}[Proof of Corollary~\ref{cor:value}]
For each seller $i \in N$, we first compute the unironed virtual profits
$\phi_{i,1}, \dots, \phi_{i,m_i}$ via~\eqref{eq:virtual-profit}. Next, we scan support
points from $1$ to $m_i$ on a stack and merge adjacent blocks whenever their
probability-weighted averages decrease. This irons seller $i$'s prior in $O(m_i)$
operations, taking $O(m)$ time across all sellers. We then collect all positive combined
support scores $s_{i,k} = 1 + \bar\phi_{i,k} > 0$ across $i \in N$ and
$1 \le k \le m_i$. Sorting their distinct values as $0 = v_0 < v_1 < \dots < v_K$ with
$K \le m$ takes $O(m \log m)$ operations. Because $Y_{1 + \bar\phi}$ takes values in
$\{0, v_1, \dots, v_K\}$ and sellers are independent,
\[
\begin{aligned}
  V &= \sum_{\ell=1}^K (v_\ell - v_{\ell-1}) \Pr(Y_{1 + \bar\phi} \ge v_\ell) \\
  &= \sum_{\ell=1}^K (v_\ell - v_{\ell-1})\left(1 - \prod_{i=1}^n \big(1 - P_i g_i(v_\ell)\big)\right),
\end{aligned}
\]
where $g_i(v) = \Pr(1 + \bar\phi_i(r_i) \ge v)$. As $\ell$ runs from $1$ to $K$, each
tail probability $g_i(v_\ell)$ changes only when $v_\ell$ crosses a positive combined
support score of seller $i$. Across all sellers, this occurs at most $m$ times. We
maintain the count of sellers with $1 - P_i g_i(v_\ell) = 0$ alongside the product of
all nonzero factors $1 - P_i g_i(v_\ell)$. Each factor change updates in $O(1)$
arithmetic operations, so all updates take $O(m)$ time and total runtime is
$O(m \log m)$.
\end{proof}

\begin{proof}[Proof of Lemma~\ref{lem:menu}]
For part 1, fix seller $i \in N$ and $\hat r_{-i} \in \mathbb{R}_+^{n-1}$. Whenever
$b < a_{i,1}$, we have $i \notin E(b, \hat r_{-i})$. Every option in
$\mathcal{D}(E(b, \hat r_{-i}))$ then gives seller $i$ zero sale probability, so
$x_i(b, \hat r_{-i}) = 0$. For all reports $b \ge a_{i,1}$, the eligible set
$E(b, \hat r_{-i}) = E(a_{i,1}, \hat r_{-i}) =: E$ does not depend on $b$,
so~\eqref{eq:menu} maximizes over a fixed menu $\mathcal{D}(E)$. If two reports
$b, b' \ge a_{i,1}$ satisfy $\bar\phi_i(b) = \bar\phi_i(b')$, both the objective
in~\eqref{eq:menu} and the tie-breaking order $\succ$ coincide. Hence
$D^*(b, \hat r_{-i}) = D^*(b', \hat r_{-i})$ and
$x_i(b, \hat r_{-i}) = x_i(b', \hat r_{-i})$. Thus $x_i(\cdot, \hat r_{-i})$ follows
downward rounding and is constant on every ironing block of $\bar\phi_i$. Now take
$b' > b \ge a_{i,1}$ with $\bar\phi_i(b') > \bar\phi_i(b)$, and write
$D = D^*(b, \hat r_{-i})$ and $D' = D^*(b', \hat r_{-i})$. Both $D$ and $D'$ belong to
$\mathcal{D}(E)$, so optimality of $D$ at $b$ and of $D'$ at $b'$ gives
\[
\begin{aligned}
  &b(D) + \bar\phi_i(b) x_i(D) + \sum_{j \in E \setminus \{i\}} \bar\phi_j(\hat r_j) x_j(D) \\
  &\quad \ge b(D') + \bar\phi_i(b) x_i(D') + \sum_{j \in E \setminus \{i\}} \bar\phi_j(\hat r_j) x_j(D'),
\end{aligned}
\]
\[
\begin{aligned}
  &b(D') + \bar\phi_i(b') x_i(D') + \sum_{j \in E \setminus \{i\}} \bar\phi_j(\hat r_j) x_j(D') \\
  &\quad \ge b(D) + \bar\phi_i(b') x_i(D) + \sum_{j \in E \setminus \{i\}} \bar\phi_j(\hat r_j) x_j(D).
\end{aligned}
\]
Adding these two inequalities cancels $b(\cdot)$ and all terms with $j \ne i$. This
leaves $(\bar\phi_i(b') - \bar\phi_i(b))(x_i(D') - x_i(D)) \ge 0$, so
$x_i(D') \ge x_i(D)$. Monotonicity holds across all $b \ge 0$, and
Lemma~\ref{lem:envelope} ensures feasibility. By Lemma~\ref{lem:ironing}, every seller
achieves equality in~\eqref{eq:commission-bound}. At truthful support profiles $r$, we
have $E(r) = N$ and $\mathcal{D}(N) = \mathcal{D}$, which gives the stated revenue
formula.

For part 2, consider any feasible mechanism that selects options from $\mathcal{D}$,
possibly at random. By Lemma~\ref{lem:ironing}, its revenue satisfies
$\Pi = R_B + R_S \le \mathbb{E}\big[R_B(r) + \sum_{i=1}^n \bar\phi_i(r_i) x_i(r)\big]$.
Conditional on each support profile $r$, the pair $(R_B(r), x(r))$ averages
$(b(D), x(D))$ over the mechanism's distribution on $\mathcal{D}$. Its contribution at
$r$ therefore cannot exceed
$\sup_{D \in \mathcal{D}}\big\{b(D) + \sum_{i=1}^n \bar\phi_i(r_i) x_i(D)\big\}$. For
the reverse inequality, fix any $\eta > 0$. Across all reports
$\hat r \in \mathbb{R}_+^n$, an eligible set $E \subseteq N$ and rounded types
$(\lfloor \hat r_i \rfloor_i)_{i \in E}$ form at most $\prod_{i=1}^n (m_i + 1)$ distinct
pairs. Because $\sup_{D \in \mathcal{D}} |b(D)| < \infty$ and $x_i(D) \in [0, 1]$, the
corresponding supremum over $\mathcal{D}(E)$ is finite for every pair. Pick one option
in $\mathcal{D}(E)$ within $\eta$ of that supremum for each pair. Let
$\mathcal{D}_\eta \subseteq \mathcal{D}$ be the finite union of these chosen options
together with $D_\emptyset$. In particular, the near-optimal option chosen from
$\mathcal{D}(N)$ for each support profile $r$ belongs to $\mathcal{D}_\eta$. Applying
part 1 to $\mathcal{D}_\eta$ yields a feasible mechanism whose revenue lies within
$\eta$ of
$\mathbb{E}\big[\sup_{D \in \mathcal{D}}\{b(D) + \sum_{i=1}^n \bar\phi_i(r_i) x_i(D)\}\big]$.
Letting $\eta \downarrow 0$ proves the equality, and the final bound holds pointwise on
the support.
\end{proof}

\subsection{Prefix Price Tests, Truncation Bound, and Proof of Theorem 3.6}\label{app:uniform-main}

Throughout Appendices~\ref{app:uniform-main} through~\ref{app:uni-instance}, we build
all upper bounds on uniform-fee pricing from a common family of positive-fee price
tests. Order the sellers so that $P_1 \ge P_2 \ge \dots \ge P_n$, and write
$\underline{p} = P_n > 0$. Let $R$ denote any benchmark satisfying $R \ge R_+$. We set
$R = R_+$ when using only positive uniform fees, and we set $R = R_{\mathrm{pre}}$ when
adding zero-fee tests under neutral or steerable free search. Define $C = 1 + R$,
$u = 1 - R$, $\theta = R / C$, and, for each seller $i \in N$,
\[
\begin{aligned}
  &Y_i = \big(1 + \bar\phi_i(r_i)\big)_+, \qquad A_i = P_i\,\mathbb{E}[Y_i], \\
  &B_i = P_i\,\mathbb{E}\!\left[\min\left\{Y_i,\ C - \frac{\underline{p}}{P_i}\right\}\right], \qquad \Delta_i = A_i - B_i.
\end{aligned}
\]
Within each group of sellers sharing the same fit probability $P_i$, number them so that
$A_i$ is nondecreasing in $i$. This numbering is purely for analysis and places no
restriction on tie-breaking. Write $E = \sum_{i=1}^n \Delta_i$,
$a_i = \min\{A_i, C P_i\}$, and $t_i = a_i / R$. For any $D > 0$ and
$b = (b_1, \dots, b_k) \in [0, D]^k$, define
\[
F_D(b_1, \dots, b_k) = D\left(1 - \prod_{i=1}^k \left(1 - \frac{b_i}{D}\right)\right).
\]

\begin{lemma}[Prefix price tests and truncation bound]\label{lem:uni-list}
With sellers ordered as above and any $R \ge R_+$, every seller $i \in N$ satisfies
$\underline{p} \le P_i \le A_i \le R$ and $0 \le B_i \le A_i \le R$. Moreover:
\begin{enumerate}
\item
For every $j \in \{1, \dots, n\}$ and every subset $I \subseteq \{1, \dots, j - 1\}$,
write $w_i = \prod_{h \in I,\, h < i}(1 - P_h)$ for $i \in I \cup \{j\}$. Then
\begin{equation}\label{eq:uni-list}
P_i \le A_i \le R, \qquad R \ge \sum_{i \in I} w_i (P_j + A_i - P_i) + w_j A_j.
\end{equation}
\item
For both $D = C$ and $D = C - \underline{p} / R$, we have $D \ge R > 0$ and
\begin{equation}\label{eq:uni-cap}
E \le R, \qquad V \le E + F_D(B_1, \dots, B_n).
\end{equation}
\item
Suppose the minimum fit probability is unique, so $n \ge 2$ and
$P_{n-1} > \underline{p} = P_n$. Then $T := R - A_n - \sum_{i=1}^{n-1} \Delta_i \ge 0$,
and for both $D = C$ and $D = C - \underline{p} / R$,
\begin{equation}\label{eq:uni-last}
V \le R - T + F_D(B_1, \dots, B_{n-1}).
\end{equation}
\end{enumerate}
\end{lemma}

\begin{proof}
By Jensen's inequality and $\mathbb{E}[\bar\phi_i(r_i)] = a_{i,1} \ge 0$, we have
$A_i = P_i\,\mathbb{E}[(1 + \bar\phi_i(r_i))_+] \ge P_i(1 + a_{i,1}) \ge P_i \ge \underline{p}$.
Now fix $j \in \{1, \dots, n\}$, $I \subseteq \{1, \dots, j - 1\}$,
$I_0 = I \cup \{j\}$, and any uniform fee $c \in (0, P_j)$. Consider the pre-report
uniform-fee mechanism that posts $c$, applies downward rounding, displays
\[
F(\hat r) = \big\{i \in I_0 : \hat r_i \ge a_{i,1} \text{ and } c + P_i \bar\phi_i(\hat r_i) > 0\big\},
\]
and charges the envelope commissions~\eqref{eq:envelope-commission}. Because
$P_i \ge P_j > c$ for every $i \in I_0$, every displayed item has positive search index
$1 - c / P_i > 0$. Fix $\hat r_{-i}$. Seller $i$ has zero sale probability until
$\hat r_i \ge a_{i,1}$ and $c + P_i \bar\phi_i(\hat r_i) > 0$. Once seller $i$ is
admitted, raising $\hat r_i$ further changes neither $F(\hat r)$ nor the exogenous
distribution of equal-$P_i$ tie-breaking orders $\pi$. Thus $x_i(\cdot, \hat r_{-i})$ is
a nondecreasing step function that follows downward rounding and is constant on every
ironing block of $\bar\phi_i$. By Lemmas~\ref{lem:envelope} and~\ref{lem:ironing}, the
mechanism is feasible and earns expected revenue
\[
\Pi(c) = \mathbb{E}\left[\sum_{i \in F(r)} \big(c + P_i \bar\phi_i(r_i)\big) h_i(r, \pi)\right] \le R_+ \le R.
\]
Here $h_i(r, \pi)$ is the conditional probability over fit that search reaches item
$i \in F(r)$ under $\pi$. For each realization of $\pi$, let $\prec_\pi$ order $I_0$ by
decreasing $P_i$ with equal-$P_i$ ties broken by $\pi$. Items in $F(r)$ inspected ahead
of $i$ form a subset of $\{h \in I_0 : h \prec_\pi i\}$, so
$h_i(r, \pi) \ge \prod_{h \in I_0,\, h \prec_\pi i}(1 - P_h) =: w_i(\pi)$. Also
$(c + P_i \bar\phi_i(r_i))\mathbf{1}_{\{i \in F(r)\}} = (c + P_i \bar\phi_i(r_i))_+ \ge 0$.
Averaging over $(r, \pi)$ and letting $c \uparrow P_j$ gives
\[
R \ge \mathbb{E}_\pi\left[\sum_{i \in I_0} w_i(\pi)\,\mathbb{E}_r\big[(P_j + P_i \bar\phi_i(r_i))_+\big]\right].
\]
Taking $I = \emptyset$ gives $A_j \le R$ for every $j \in N$. For general $I$, every
$i \in I_0$ satisfies $P_i \ge P_j$, and $z \mapsto z_+$ is $1$-Lipschitz. Hence
$\mathbb{E}_r\big[(P_j + P_i \bar\phi_i(r_i))_+\big] \ge \mathbb{E}_r\big[(P_i + P_i \bar\phi_i(r_i))_+\big] - (P_i - P_j) = P_j + A_i - P_i$,
with equality at $i = j$. Now consider any group $G \subseteq I_0$ sharing a common fit
probability $p$. For each $\pi$, the reach factors $(w_i(\pi))_{i \in G}$ are a
permutation of $W_0, W_0(1 - p), \dots, W_0(1 - p)^{|G|-1}$, while
$P_j + A_i - P_i = A_i - (p - P_j)$ has the same order as $A_i$. By the rearrangement
inequality, $\sum_{i \in G} w_i(\pi)(P_j + A_i - P_i)$ is minimized when $G$ is ordered
by nondecreasing $A_i$. That order matches our analysis numbering and
yields~\eqref{eq:uni-list}.

Since $\underline{p} \le P_i \le R$ for every $i \in N$, we have
$0 < R \le C - \underline{p} / P_i \le C - \underline{p} / R < C$. This implies
$0 \le B_i \le A_i \le R$, as well as $D \ge R > 0$ for both $D = C$ and
$D = C - \underline{p} / R$. To prove $E \le R$ in part 2, fix
$c \in (0, \underline{p})$ and consider the pre-report mechanism that posts $c$, applies
downward rounding, displays
\[
F_1(\hat r) = \big\{i \in N : \hat r_i \ge a_{i,1} \text{ and } \underline{p} + P_i \bar\phi_i(\hat r_i) > R P_i\big\},
\]
and charges the envelope commissions~\eqref{eq:envelope-commission}. Because
$P_i \ge \underline{p} > c$ for all $i \in N$, every displayed item is inspected if
reached. The same step-function argument shows that this mechanism is feasible and earns
at most $R$. Letting $c \uparrow \underline{p}$ gives
\[
R \ge \mathbb{E}\left[\sum_{i \in F_1(r)} \big(\underline{p} + P_i \bar\phi_i(r_i)\big) h_i(r, \pi)\right].
\]
For each $i \in F_1(r)$, rewrite
$\underline{p} + P_i \bar\phi_i(r_i) = R P_i + P_i\big(1 + \bar\phi_i(r_i) - C + \underline{p}/P_i\big)$.
Because $C - \underline{p}/P_i \ge R > 0$, the second term is positive on $F_1(r)$ and
equals $P_i(Y_i - C + \underline{p}/P_i)_+$. Let
$q_i = P_i \Pr(\underline{p} + P_i \bar\phi_i(r_i) > R P_i)$ be the probability that
seller $i$ enters $F_1(r)$ and fits, and set $U = \prod_{i=1}^n (1 - q_i)$. We claim
that $U > 0$. Indeed, if $q_i = 1$ for some $i$, then $P_i = 1$ and
$\underline{p} + \bar\phi_i(r_i) > R$ almost surely. Because $\underline{p} \le 1$, that
would imply $1 + \bar\phi_i(r_i) > R > 0$ almost surely and hence $A_i > R$,
contradicting $A_i \le R$. Now sum the base terms
$R P_i h_i(r, \pi) = R\,\mathbb{E}[D_i \mid r, \pi]$ over $i \in F_1(r)$ and take
expectations over $(r, \pi)$. That expected sum equals $R$ times the ex ante trade
probability of $F_1(r)$, which is $R(1 - U)$ by seller independence. Next consider each
seller $i \in N$. No rival $j \ne i$ both enters $F_1(r)$ and fits with probability
$\prod_{j \ne i}(1 - q_j) \ge U$, independently of $r_i$. On that event, search reaches
item $i$ whenever $i \in F_1(r)$, so seller $i$'s excess term contributes at least
$\Delta_i \prod_{j \ne i}(1 - q_j) \ge U \Delta_i$. Hence $R \ge R(1 - U) + U E$, and
dividing by $U > 0$ gives $E \le R$.

When $P_{n-1} > \underline{p} = P_n$, modify $F_1(\hat r)$ on seller $n$ alone by
admitting seller $n$ whenever $\hat r_n \ge a_{n,1}$ and $1 + \bar\phi_n(\hat r_n) > 0$.
For every $c \in (0, \underline{p})$, seller $n$ has strictly smaller fit probability
than sellers $1, \dots, n - 1$, so seller $n$ is always inspected last. Write
$U' = \prod_{i=1}^{n-1}(1 - q_i) \ge U > 0$. Sellers $1, \dots, n - 1$ are unaffected by
seller $n$ and contribute at least $R(1 - U') + U' \sum_{i=1}^{n-1} \Delta_i$ as
$c \uparrow \underline{p}$. Seller $n$ is reached precisely when every displayed item
among $1, \dots, n - 1$ fails to fit, so seller $n$ contributes
$U'\,\mathbb{E}[(\underline{p} + \underline{p}\bar\phi_n(r_n))_+] = U' A_n$. Hence
$R \ge R(1 - U') + U'\big(A_n + \sum_{i=1}^{n-1} \Delta_i\big)$, and dividing by
$U' > 0$ proves $T \ge 0$ in part 3.

Finally, let $Z_i = M_i \min\{Y_i, C - \underline{p}/P_i\}$. For both $D = C$ and
$D = C - \underline{p}/R$, the variables $Z_1, \dots, Z_n$ are independent, lie in
$[0, D]$, and satisfy $\mathbb{E}[Z_i] = B_i$. Fix $k \in \{1, \dots, n\}$ and
$z_{-i} \in [0, D]^{k-1}$. Because $z_i \mapsto \max\{z_i, \max_{j \ne i} z_j\}$ is
convex on $[0, D]$, it lies below its secant line through $0$ and $D$. That secant
expectation equals the expectation obtained by replacing $Z_i$ with an independent
variable taking value $D$ with probability $B_i / D$ and $0$ otherwise. Replacing
$Z_1, \dots, Z_k$ one by one gives
$\mathbb{E}\big[\max_{1 \le i \le k} Z_i\big] \le F_D(B_1, \dots, B_k)$. Because
$M_i Y_i \le Z_i + M_i(Y_i - C + \underline{p}/P_i)_+$ for each $i$, taking the maximum
over $1 \le i \le n$ gives
$Y_{1 + \bar\phi} \le \max_{1 \le i \le n} Z_i + \sum_{i=1}^n M_i(Y_i - C + \underline{p}/P_i)_+$.
Taking expectations yields~\eqref{eq:uni-cap}. Separating $M_n Y_n$ first via
$Y_{1 + \bar\phi} \le M_n Y_n + \max_{1 \le i \le n-1} M_i Y_i$ and applying the same
bound to $1 \le i \le n - 1$ gives
$V \le A_n + \sum_{i=1}^{n-1} \Delta_i + F_D(B_1, \dots, B_{n-1}) = R - T + F_D(B_1, \dots, B_{n-1})$,
proving~\eqref{eq:uni-last}.
\end{proof}

\begin{proof}[Proof of Theorem~\ref{thm:uniform}]
Every market satisfies $R_+ \le R_{\mathrm{pre}} \le R_{\mathrm{post}} \le V$, so any
upper bound on $V / R_+$ also bounds $V / R_{\mathrm{pre}}$ and $V / R_{\mathrm{post}}$
across all four zero-fee regimes. Likewise, a steerable mechanism can draw a uniformly
random permutation of $F$ at $c = 0$. Any upper bound on $V / R_{\mathrm{pre}}$ under
neutral zero-fee order therefore carries over to steerable zero-fee order. Conversely,
any lower bound on $V / R_{\mathrm{post}}$ also lower-bounds $V / R_{\mathrm{pre}}$.

\emph{Upper bounds.} Take $R = R_+$. For $n = 1$, Lemma~\ref{lem:uni-list} gives
$V = A_1 \le R_+ \le V$, so $V / R_{\mathrm{pre}} = V / R_{\mathrm{post}} = 1 = C_1$.
For $n = 2$, subadditivity of the maximum gives $V \le A_1 + A_2 \le 2 R_+ = C_2 R_+$.

Now suppose $n \ge 3$. Because $B_i \le A_i$ and
$B_i \le C P_i - \underline{p} < C P_i$, every $i \in \{1, \dots, n - 1\}$ satisfies
$B_i \le a_i \le A_i \le R$ and $t_i = a_i / R \in (0, 1]$. Suppose first that the
minimum fit probability is tied, so $P_{n-1} = P_n = \underline{p}$.
Lemma~\ref{lem:uni-ties} in Appendix~\ref{app:uni-ties} shows from~\eqref{eq:uni-list}
and~\eqref{eq:uni-cap} that $V / R_+ \le 5/2$ for $n = 3$ and $V / R_+ \le 17/6$ for
$n = 4$. For $n \ge 5$, Lemma~\ref{lem:uni-ties} also shows that either
$V \le 3 R_+ < C_n R_+$, or moving the smallest-$A_i$ member of the minimum-probability
group to index $n$ gives $V \le R + F_C(a_1, \dots, a_{n-1})$. When the minimum fit
probability is unique, so $P_{n-1} > \underline{p}$, setting $D = C$
in~\eqref{eq:uni-last} with $T \ge 0$ and $B_i \le a_i$ gives the same bound
$V \le R + F_C(a_1, \dots, a_{n-1})$. Define $G_j = F_C(R, a_2, \dots, a_j) / R$ for
$1 \le j \le n - 1$. Using $a_1 \le R$ and
$C - F_C(R, a_2, \dots, a_j) = (1 - a_j / C)\big(C - F_C(R, a_2, \dots, a_{j-1})\big)$
yields the recurrence
\begin{equation}\label{eq:uni-rec}
\frac{V}{R} \le 1 + G_{n-1}, \qquad G_1 = 1, \qquad G_j = G_{j-1} + (1 - \theta G_{j-1}) t_j \quad \text{for } 2 \le j \le n - 1.
\end{equation}
Here $1 - \theta G_{j-1} = \big(C - F_C(R, a_2, \dots, a_{j-1})\big)/C > 0$. If
$R \ge 1$, then $C = 1 + R \ge 2$, and coordinatewise monotonicity of $F_C$ with
$a_i \le R$ gives
$G_j \le F_C(R, \dots, R)/R = \sum_{i=1}^j C^{1-i} \le \sum_{i=1}^j 2^{1-i} \le H_j$. We
may therefore assume $0 < R < 1$, so $u = 1 - R \in (0, 1)$.

For $n = 3$ with $0 < R < 1$ and $P_2 > \underline{p}$, apply~\eqref{eq:uni-list} at
$j = 2$ and $I = \{1\}$. Using $A_1 \ge P_1$ and $1 - P_1 \ge 1 - R = u$ gives
$R \ge (P_2 + A_1 - P_1) + (1 - P_1) A_2 \ge P_2 + u A_2$. Since $P_2 \ge a_2 / C$ and
$A_2 \ge a_2$, we obtain $R \ge a_2(1 / C + u) = a_2(2 - R^2) / C$, so
$t_2 = a_2 / R \le \min\big\{1,\ C / (2 - R^2)\big\}$. Substituting $G_1 = 1$ and
$1 - \theta = 1 / C$ into~\eqref{eq:uni-rec} yields
\[
\frac{V}{R_+} \le 1 + G_2 = 2 + \frac{t_2}{C} \le 2 + \min\left\{\frac{1}{1 + R},\ \frac{1}{2 - R^2}\right\}.
\]
On $(0, 1)$, the branch $1 / (1 + R)$ decreases strictly while $1 / (2 - R^2)$ increases
strictly. The two branches meet at $1 + R = 2 - R^2$, whose unique positive root is
$\tau = (\sqrt{5} - 1) / 2$. Hence
$V / R_+ \le 2 + 1 / (1 + \tau) = 2 + \tau = (3 + \sqrt{5}) / 2$.

For $n = 4$ with $0 < R < 1$ and $P_3 > \underline{p}$, Lemma~\ref{lem:uni-four} in
Appendix~\ref{app:uni-four} proves $V / R_+ \le 2 + \rho + (1 - \rho^2) / (2 - \rho^2)$
from~\eqref{eq:uni-list} and~\eqref{eq:uni-last}. For $n \ge 5$ with $0 < R < 1$,
Lemma~\ref{lem:uni-harmonic} in Appendix~\ref{app:uni-harmonic} proves
$G_4 \le H_4 - R / 25$ from~\eqref{eq:uni-list} and~\eqref{eq:uni-rec}, and then
establishes $G_j \le H_j$ for all $4 \le j \le n - 1$ by induction. This yields
$V / R_+ \le 1 + H_{n-1} = C_n$ for all $n \ge 5$. Finally, consider neutral zero-fee
order for $n \in \{3, 4\}$ when $P_{n-1} > \underline{p}$. Reset $R = R_{\mathrm{pre}}$
and recompute the $R$-dependent quantities above. Because $R \ge R_+$,
Lemma~\ref{lem:uni-list} still applies. If $R \ge 1$, setting $D = C$
in~\eqref{eq:uni-last} gives~\eqref{eq:uni-rec}, and the geometric-sum bound yields
$V / R \le 1 + H_{n-1}$. If $0 < R < 1$, Lemma~\ref{lem:uni-neutral} in
Appendix~\ref{app:uni-neutral} combines~\eqref{eq:uni-list} through~\eqref{eq:uni-last}
with zero-fee tests from Lemma~\ref{lem:menu}. That proves $V / R \le 5/2$ for $n = 3$
and $V / R \le 17/6$ for $n = 4$. All upper bounds in Table~\ref{tab:uniform} follow.

\emph{Lower bounds.} In all three families below, seller profits $r = (r_1, \dots, r_n)$
are deterministic. Thus $\bar\phi_i(r_i) = r_i$, reports reveal no new information, and
$R_{\mathrm{pre}} = R_{\mathrm{post}}$. By ex post individual rationality, seller $i$
pays at most $r_i$ upon a sale. Because randomizing over pairs $(F, c)$ merely averages
deterministic pairs, $R_{\mathrm{post}}$ cannot exceed the supremum over deterministic
displays $(F, c)$ of expected request payments plus
$\sum_{i \in F} r_i \tilde x_i(F, c)$. Conversely, posting $(F, c)$ with downward
rounding and envelope commissions~\eqref{eq:envelope-commission} extracts $r_i$ per
sale, so $R_{\mathrm{pre}} = R_{\mathrm{post}}$ equals that supremum.

First, for any $n \ge 2$ and $\eta \in (0, 1)$, set $P_i = \eta / i$ and $r_i = 0$ for
$1 \le i \le n - 1$, and set $P_n = \eta^2 / n$ and $r_n = \eta / P_n$. Seller $n$ has
the largest combined score $1 + \eta / P_n$ and contributes
$P_n(1 + \eta / P_n) = \eta + \eta^2 / n$ to $V$. When item $n$ fails to fit, any match
among items $1, \dots, n - 1$ contributes $1$, giving
\[
V = \eta + \frac{\eta^2}{n} + \left(1 - \frac{\eta^2}{n}\right)\left(1 - \prod_{i=1}^{n-1}\left(1 - \frac{\eta}{i}\right)\right) = \eta(1 + H_{n-1}) + O_n(\eta^2).
\]
Consider any deterministic display $(F, c)$ under any zero-fee regime. If $c \ge P_n$,
seller $n$ is skipped, and every inspected seller has $r_i = 0$ and $\eta / i > c$.
Fewer than $\eta / c$ items are inspected, so revenue is below $(\eta / c) c = \eta$. If
$0 \le c < P_n$, at most $n$ items are inspected, so request payments are at most
$n c \le n P_n = \eta^2$. Meanwhile, seller $n$ sells with probability at most $P_n$ and
pays at most $r_n$, so commission revenue is at most $P_n r_n = \eta$. Hence
$R_{\mathrm{post}} \le \eta + \eta^2$, and letting $\eta \downarrow 0$ gives
$\sup(V / R_{\mathrm{post}}) \ge 1 + H_{n-1} = C_n$ across all four regimes.

Second, for $n = 3$ under any fixed exogenous zero-fee order $\pi_0$, relabel sellers so
that $\pi_0 = (1, 2, 3)$. Let $\tau = (\sqrt{5} - 1) / 2$, so $\tau + \tau^2 = 1$. For
$\underline{p} \in (0, \tau^2)$, set $(P_1, P_2, P_3) = (\tau, \tau^2, \underline{p})$
and $(r_1, r_2, r_3) = (0, \tau, \tau / \underline{p})$. Ranking items in the order
$3, 2, 1$ gives
\[
\begin{aligned}
  V &= \underline{p}\left(1 + \frac{\tau}{\underline{p}}\right) + (1 - \underline{p})\big[\tau^2(1 + \tau) + (1 - \tau^2)\tau\big] \\
  &= \tau + \underline{p} + (1 - \underline{p})(\tau + \tau^2) = 1 + \tau.
\end{aligned}
\]
Because $P_1 > P_2 > P_3$, every inspected subset is searched in increasing order of
label both for $c > 0$ and at $c = 0$. Suppose seller $3$ is not inspected. Inspecting
$\{1\}$ alone earns at most $\tau$. Inspecting $\{2\}$ alone requires $c < \tau^2$ and
earns $c + \tau^3 \le \tau^2(1 + \tau) = \tau$. Inspecting $\{1, 2\}$ requires
$c < \tau^2$ and earns $c + (1 - \tau)(c + \tau^3) \le \tau^2 + (1 - \tau)\tau = \tau$.
Suppose instead that $0 \le c < \underline{p}$ and seller $3$ is inspected. Expected
request fees across at most three inspections are below $3\underline{p}$. Conditional on
a match in $F \cap \{1, 2\}$, commission revenue is at most $\tau$. Conditional on all
items in $F \cap \{1, 2\}$ failing, expected commission from seller $3$ equals
$\underline{p}(\tau / \underline{p}) = \tau$. Total revenue is therefore at most
$\tau + 3\underline{p}$. Displaying $\{1\}$ alone as $c \uparrow \tau$ approaches
$\tau$, so $\tau \le R_{\mathrm{post}} \le \tau + 3\underline{p}$. Letting
$\underline{p} \downarrow 0$ gives
$V / R_{\mathrm{post}} \to (1 + \tau) / \tau = 2 + \tau = (3 + \sqrt{5}) / 2$.

Third, for $n = 4$ under any fixed exogenous zero-fee order $\pi_0$, relabel sellers so
that $\pi_0 = (1, 2, 3, 4)$. Set $b = \rho / (2 - \rho^2)$, which satisfies
$\rho > b > \rho^2$ because $\rho \in (0, 1/2)$. For $\underline{p} \in (0, \rho^2)$,
set $(P_1, P_2, P_3, P_4) = (\rho, b, \rho^2, \underline{p})$ and
$(r_1, r_2, r_3, r_4) = (0, \rho, \rho, \rho / \underline{p})$. Seller $4$ contributes
$\underline{p}(1 + \rho / \underline{p}) = \rho + \underline{p}$ to $V$. When item $4$
fails, sellers $2$ and $3$ tie at score $1 + \rho$ ahead of seller $1$ at score $1$,
contributing
\[
\begin{aligned}
  &\big[1 - (1 - b)(1 - \rho^2)\big](1 + \rho) + (1 - b)(1 - \rho^2)\rho \\
  &\quad = \rho + b(1 - \rho^2) + \rho^2 = \rho\left(1 + \rho + \frac{1 - \rho^2}{2 - \rho^2}\right).
\end{aligned}
\]
Thus
$\lim_{\underline{p} \downarrow 0} V = \rho\big(2 + \rho + (1 - \rho^2) / (2 - \rho^2)\big)$.
Under uniform pricing, every inspected subset is again searched in increasing order of
label. If seller $4$ is not inspected, revenue for any fixed inspected subset of
$\{1, 2, 3\}$ increases linearly with $c$. It therefore suffices to check the three left
limits $c \uparrow \rho$, $c \uparrow b$, and $c \uparrow \rho^2$. As $c \uparrow \rho$,
only $\{1\}$ is inspected, earning $\rho$. As $c \uparrow b$, $\{1\}$ earns $b < \rho$,
$\{2\}$ earns $b(1 + \rho) < b(2 - \rho^2) = \rho$, and $\{1, 2\}$ earns
$b + (1 - \rho)b(1 + \rho) = b(2 - \rho^2) = \rho$. As $c \uparrow \rho^2$, evaluate
revenue backward along $(1, 2, 3)$. Seller $3$ alone gives $v_3 = \rho^2(1 + \rho)$.
Placing seller $2$ ahead of seller $3$ adds
$\rho^2 + b(\rho - v_3) = \rho^2 + b\rho(1 - \rho - \rho^2) > 0$ to reach
\[
v_2 = \rho^2 + b\rho + (1 - b)(1 + \rho)\rho^2 = \rho - \frac{\rho(\rho^4 + 3\rho^3 - 2\rho^2 - 5\rho + 2)}{2 - \rho^2} = \rho.
\]
Placing seller $1$ ahead of $\{2, 3\}$ adds $\rho^2 - \rho v_2 = 0$, while $\{1, 3\}$
earns $\rho^2 + (1 - \rho)v_3 < v_2 = \rho$. Now suppose $0 \le c < \underline{p}$ and
seller $4$ is inspected. Request fees across at most four inspections are below
$4\underline{p}$. Expected commission is at most $\rho$ if an item in
$F \cap \{1, 2, 3\}$ fits, and equals $\underline{p}(\rho / \underline{p}) = \rho$ if
all items in $F \cap \{1, 2, 3\}$ fail. Total revenue is therefore at most
$\rho + 4\underline{p}$. Since $\{1\}$ alone approaches $\rho$ as $c \uparrow \rho$, we
have $\rho \le R_{\mathrm{post}} \le \rho + 4\underline{p}$. Letting
$\underline{p} \downarrow 0$ yields
$V / R_{\mathrm{post}} \to 2 + \rho + (1 - \rho^2) / (2 - \rho^2)$.
\end{proof}

\subsection{Minimum-Probability Ties}\label{app:uni-ties}

\begin{lemma}[Markets with tied minimum fit probability]\label{lem:uni-ties}
\emph{Let $R = R_+$, and suppose $n \ge 3$ with $P_{n-1} = P_n = \underline{p}$. Then
$V / R \le 5/2$ for $n = 3$ and $V / R \le 17/6$ for $n = 4$. For $n \ge 5$, suppose
$V > 3 R$. Move a smallest-$A_i$ member of the minimum-probability group to index $n$
while keeping the order of the other $n - 1$ sellers. Then~\eqref{eq:uni-list} still
holds on $\{1, \dots, n - 1\}$, and $V \le R + F_C(a_1, \dots, a_{n-1})$.}
\end{lemma}

\begin{proof}
Because $P_{n-1} = P_n = \underline{p}$, the truncation cap in $B_i$ for
$i \in \{n - 1, n\}$ equals $C - \underline{p}/P_i = C - 1 = R$. Hence
$B_i = \underline{p}\,\mathbb{E}[\min\{Y_i, R\}] \le R \underline{p}$ for
$i \in \{n - 1, n\}$. Set $D = C - \underline{p} / R \ge R > 0$,
$z = \underline{p} / R \in (0, 1]$, and $f = 1 - R / D = (1 - z) / D \ge 0$. Notice that
$D(1 - f) = R$ and $\underline{p} f = z(1 - z)(R / D) \le z(1 - z)$.

For $n = 3$, monotonicity of $F_D$ with $B_1 \le R$ and $B_2, B_3 \le R \underline{p}$
gives
$D - F_D(B_1, B_2, B_3) \ge D f (1 - R\underline{p}/D)^2 \ge D f - 2 R \underline{p} f$.
Thus $F_D(B_1, B_2, B_3) \le R + 2 R \underline{p} f$. Applying~\eqref{eq:uni-cap} with
$E \le R$ yields $V / R \le 2 + 2 \underline{p} f \le 2 + 2 z(1 - z) \le 5/2$.

For $n = 4$, suppose first that $R \ge 1/2$. Using $B_1, B_2 \le R$ and
$B_3, B_4 \le R \underline{p}$ gives
$D - F_D(B_1, B_2, B_3, B_4) \ge D f^2 (1 - R\underline{p}/D)^2 \ge D f^2 - 2 R \underline{p} f^2$.
Since $D(1 - f^2) = D(1 - f)(1 + f) = R(1 + f)$, inequality~\eqref{eq:uni-cap} gives
$V / R \le 2 + f + 2 \underline{p} f^2$. Here
$f = (1 - z)/(R + 1 - z) \le 1/(R + 1) \le 2/3$. Also
$D^2 = (R + 1 - z)^2 \ge 4 R(1 - z)$ implies
$2 \underline{p} f^2 = 2 R z(1 - z)^2 / D^2 \le z(1 - z) / 2 \le 1/8$. Hence
$V / R \le 2 + 2/3 + 1/8 = 67/24 < 17/6$. Now suppose $0 < R < 1/2$.
Applying~\eqref{eq:uni-list} at $j = 2$ and $I = \{1\}$ with
$B_2 \le C P_2 - \underline{p}$ gives
$R \ge P_2 + (1 - R) A_2 \ge (B_2 + \underline{p}) / C + (1 - R) B_2$. Multiplying by
$C$ gives $(2 - R^2) B_2 \le C R - \underline{p} = R D$, so
$B_2 / R \le D / (2 - R^2) < 4 D / 7$. Since
$(1 - B_2 / D)(1 - R\underline{p} / D)^2 \ge 1 - B_2 / D - 2 R \underline{p} / D$, we
have $F_D(B_1, B_2, B_3, B_4) \le R + f B_2 + 2 R \underline{p} f$.
Inequality~\eqref{eq:uni-cap} then yields
\[
\frac{V}{R} \le 2 + f \frac{B_2}{R} + 2 \underline{p} f \le 2 + (1 - z)\left(\frac{4}{7} + 2 z\right) \le 2 + \frac{81}{98} < \frac{17}{6}.
\]

Now let $n \ge 5$. If $D \le 2 R$, then $F_D(B_1, \dots, B_n) \le D \le 2 R$,
and~\eqref{eq:uni-cap} gives $V \le E + 2 R \le 3 R < (1 + H_4) R \le C_n R$. Assume
therefore that $D > 2 R$. Then $1 - R > \underline{p} / R$, so $0 < R < 1$ and
$\underline{p} < R(1 - R) \le 1/4$. Move a member of $\{i : P_i = \underline{p}\}$ with
the smallest $A_i$ to index $n$, shifting the other members of that group left without
changing their relative order. Sellers $1, \dots, n - 1$ remain ordered by nonincreasing
$P_i$ and nondecreasing $A_i$ within equal-$P_i$ groups. All prefix
bounds~\eqref{eq:uni-list} on $\{1, \dots, n - 1\}$ therefore remain valid, and seller
$n - 1$ satisfies $P_{n-1} = \underline{p}$ and $A_{n-1} \ge A_n$. Write
$S_\Delta = \sum_{i=1}^{n-1} \Delta_i$ and $S_a = \sum_{i=1}^{n-1}(a_i - B_i)$. If
$a_i = A_i$ for all $1 \le i \le n - 1$, then $S_a = S_\Delta$. Otherwise some
$i \le n - 1$ has $a_i = C P_i$, so
$a_i - B_i \ge C P_i - (C P_i - \underline{p}) = \underline{p}$. Hence
$S_a \ge \min\{S_\Delta, \underline{p}\}$. By definition of $F_C$, we also have
$F_C(B_1, \dots, B_n) \le F_C(a_1, \dots, a_{n-1}) + B_n$. If $E + B_n \le R$, setting
$D = C$ in~\eqref{eq:uni-cap} gives
$V \le E + B_n + F_C(a_1, \dots, a_{n-1}) \le R + F_C(a_1, \dots, a_{n-1})$. Suppose
instead that $E + B_n = S_\Delta + A_n > R$. Using $B_{n-1} \le R \underline{p}$ gives
\[
S_\Delta \ge \Delta_{n-1} = A_{n-1} - B_{n-1} \ge A_n - R \underline{p} > R - S_\Delta - R \underline{p},
\]
so $S_\Delta > R(1 - \underline{p}) / 2$. Because $\underline{p} < 1/4$ implies
$(1 - \underline{p})^2 > 9/16 > 2 \underline{p}$, we have
$S_\Delta > R \underline{p} / (1 - \underline{p})$. Also $\underline{p} < R(1 - R)$
implies $R < 1 - \underline{p}$, so
$\underline{p} > R \underline{p} / (1 - \underline{p})$. Consequently,
$S_a \ge \min\{S_\Delta, \underline{p}\} > R \underline{p} / (1 - \underline{p})$. Since
$B_n \le R \underline{p}$ and $B_n / C < \underline{p}$, we obtain
$S_a \ge B_n / (1 - B_n / C)$, or $(1 + S_a / C)^{-1} \le 1 - B_n / C$. For each
$1 \le i \le n - 1$, $0 \le B_i \le a_i \le R < C$ implies
$(C - a_i)/(C - B_i) \le 1 - (a_i - B_i) / C \le \exp(-(a_i - B_i)/C)$. Multiplying over
$1 \le i \le n - 1$ gives
\[
\prod_{i=1}^{n-1} \frac{C - a_i}{C - B_i} \le e^{-S_a / C} \le \frac{1}{1 + S_a / C} \le 1 - \frac{B_n}{C}.
\]
This rearranges to $F_C(B_1, \dots, B_n) \le F_C(a_1, \dots, a_{n-1})$,
and~\eqref{eq:uni-cap} with $E \le R$ again gives $V \le R + F_C(a_1, \dots, a_{n-1})$.
\end{proof}

\subsection{Four Sellers Under Positive Uniform Fees}\label{app:uni-four}

Let $n = 4$, $R = R_+ \in (0, 1)$, and $P_3 > \underline{p} = P_4$. Set
$x_0 = R / (2 - R)$, $x_1 = R C / (2 - R^2)$, $x = \max\{x_0, B_2\}$, $p'_2 = R - u x$,
$v = 1 - p'_2 = u(1 + x)$, and $y = B_3 / C$. Applying~\eqref{eq:uni-list} at $j = 2$
and $I = \{1\}$ gives $P_2 + u A_2 \le R$. Since $A_2 \ge P_2$, we obtain
$(2 - R) P_2 \le R$, so $P_2 \le x_0$. Combining $P_2 + u A_2 \le R$ with
$P_2 \ge B_2 / C$ and $A_2 \ge B_2$ also gives $B_2(1 / C + u) \le R$, so $B_2 \le x_1$.
Because $C / (2 - R^2) > 1 / (2 - R)$, we have $x_0 < \min\{R, x_1\}$ and
$x \in [x_0, \min\{R, x_1\}]$. If $x = x_0$, then $p'_2 = x_0 \ge P_2$ and
$x - p'_2 = 0 \le A_2 - P_2$. If $x = B_2$, then
$P_2 \le R - u A_2 \le R - u B_2 = p'_2$ and
$A_2 - P_2 \ge (2 - R) A_2 - R \ge (2 - R) B_2 - R = x - p'_2$. In both cases,
$P_2 \le p'_2$, $1 - P_2 \ge v$, $x \ge p'_2$, and $A_2 - P_2 \ge x - p'_2$. Next,
apply~\eqref{eq:uni-list} at $j = 3$ with $I = \{2\}$ and with $I = \{1, 2\}$.
Substituting $P_3 \ge B_3 / C = y$, $A_3 \ge C y$, $A_1 - P_1 \ge 0$, and
$1 - P_1 \ge u$, together with $y = B_3 / C \le R / C = \theta$, gives
\begin{equation}\label{eq:uni-four}
\begin{aligned}
  &y \le \min\big\{\theta,\ A(x),\ B(x)\big\}, \\
  &A(x) = \frac{2 R - (2 - R) x}{1 + C u(1 + x)}, \qquad B(x) = \frac{(2 - R)(R - u x)}{2 - R + C u^2(1 + x)}.
\end{aligned}
\end{equation}
Meanwhile, setting $D = C$ in~\eqref{eq:uni-last} with $T \ge 0$, $B_1 \le R$,
$B_2 \le x$, and $B_3 = C y$ gives $F_C(R, x, C y) = R + \big(x + (C - x) y\big) / C$.
Hence
\begin{equation}\label{eq:uni-Z}
\frac{V}{R} \le 2 + Z(y, x), \qquad Z(y, x) = \frac{x + (C - x) y}{C R}.
\end{equation}

\begin{lemma}[Four-seller positive-fee upper bound]\label{lem:uni-four}
For every $R \in (0, 1)$,
\[
\max_{x_0 \le x \le \min\{R, x_1\}} Z\big(\min\{\theta, A(x), B(x)\},\ x\big) \le K := \rho + \frac{1 - \rho^2}{2 - \rho^2},
\]
\emph{with equality at $R = \rho$, $x = x_1$, and $A(x) = B(x) = \rho^2$, where
$\rho \in (0, 1/2)$ is the unique root of $\xi^4 + 3\xi^3 - 2\xi^2 - 5\xi + 2 = 0$.
Consequently, $V / R_+ \le 2 + K$.}
\end{lemma}

\begin{proof}
Because $C - x > 0$, $Z(y, x)$ increases in $y$. It therefore suffices to maximize
$Z(f(x), x)$ along the lower envelope $f(x) = \min\{\theta, A(x), B(x)\}$. Write
$\alpha = 2 - R$, $\delta = 1 - R^2$, $d = 1 + \delta = 2 - R^2$, and
$\Lambda = \alpha + R^2 \delta$. Let $\tau = (\sqrt{5} - 1)/2$, $r_a = \sqrt{3} - 1$,
and $r_b \in (0, 1)$ be the unique positive root of $\xi^3 + 2\xi^2 - 2 = 0$. Both
$A(x)$ and $B(x)$ have positive denominators that increase linearly in $x$ and
numerators that decrease linearly in $x$. Hence $A$ and $B$ are strictly decreasing and
strictly convex on $[x_0, \min\{R, x_1\}]$, whereas $\theta$ is constant. For any fixed
$f \in \{\theta, A, B\}$, differentiating $Z(f(x), x)$ twice in $x$ gives
\[
\frac{\partial^2}{\partial x^2} Z(f(x), x) = \frac{(C - x) f''(x) - 2 f'(x)}{C R} \ge 0.
\]
Thus $x \mapsto Z(f(x), x)$ is convex on every subinterval where $f$ attains
$\min\{\theta, A, B\}$. Its maximum over $[x_0, \min\{R, x_1\}]$ must therefore occur at
an interval endpoint or an interior intersection of two active curves.

Cross-multiplying positive denominators identifies the active curves. The curves $A$ and
$B$ meet at $x_* = R(\alpha - R \delta) / \Lambda$, where $A(x_*) = B(x_*) = R^2$, and
$B(x) \le A(x)$ holds if and only if $x \le x_*$. Moreover, $x_* \ge x_0$ holds if and
only if $R \le 1/2$. On $(0, 1/2]$, the inequality $x_* \le x_1$ is equivalent to
$R^4 + 3 R^3 - 2 R^2 - 5 R + 2 \le 0$. On $[0, 1/2]$, the quartic
$\xi^4 + 3\xi^3 - 2\xi^2 - 5\xi + 2$ has derivative $4\xi^3 + 9\xi^2 - 4\xi - 5 < 0$. It
equals $+2$ at $\xi = 0$ and $-9/16$ at $\xi = 1/2$, so it has a unique root
$\rho \in (0, 1/2)$. Hence $x_* \in [x_0, x_1]$ holds if and only if
$R \in [\rho, 1/2]$. For $R \le 1/2$, we also have $A(x_0) < \theta$, so $\theta$ never
truncates the active branch of $B$. For $R > 1/2$, we have $A(x) < B(x)$ across
$[x_0, \min\{R, x_1\}]$, so only $A$ and $\theta$ compete. Their intersection
$x_T = R^2(2 + R) / (C d)$ lies in $[x_0, \min\{R, x_1\}]$ if and only if
$R \in [r_a, r_b]$. Meanwhile, the right endpoint $\min\{R, x_1\}$ switches from $x_1$
to $R$ at $R = \tau$.

Set $E_A = d + \delta(2 + R)$, $E_B = \alpha d + u \delta(2 + R)$,
$\xi_0 = (1 + \sqrt{5}) / 4$, and $\zeta_0 = (7\sqrt{3} + 3) / 18$. Aside from two
decreasing $\theta$-branches, every active candidate takes the rational form
$Z = N(R) / D(R)$ listed below. The last column records $N(R) / D(R)$ at the endpoints
of each $R$-interval, using continuous extension at $R = 0$.
\begin{center}
\footnotesize
\setlength{\tabcolsep}{3pt}
\renewcommand{\arraystretch}{1.23}
\begin{tabular}{@{}cccccc@{}}
\toprule
Row & \shortstack{Point and\\curve} & \shortstack{Range\\of $R$} & \shortstack{Numerator\\$N(R)$} & \shortstack{Denominator\\$D(R)$} & \shortstack{Endpoint values\\of $N / D$} \\
\midrule
1 & $(x_0, B)$ & $[0, 1/2]$ & $\alpha^2 + 2 \delta u + \alpha d$ & $C \alpha (\alpha^2 + 2 \delta u)$ & $5/6,\ 5/6$ \\
2 & $(x_0, A)$ & $[1/2, r_a]$ & $\alpha + 2 \delta + \alpha d$ & $C \alpha (\alpha + 2 \delta)$ & $5/6,\ \zeta_0$ \\
3 & $(x_1, B)$ & $[0, \rho]$ & $E_B + \alpha(d - R)$ & $d E_B$ & $5/6,\ K$ \\
4 & $(x_1, A)$ & $[\rho, \tau]$ & $E_A + (d - R)^2$ & $d E_A$ & $K,\ \xi_0$ \\
5 & $(x_*, A = B)$ & $[\rho, 1/2]$ & $\Lambda - R \delta^2$ & $\Lambda$ & $K,\ 5/6$ \\
6 & $(R, A)$ & $[\tau, r_b]$ & $d$ & $1 + C \delta$ & $\xi_0,\ r_b$ \\
7 & $(x_T, \theta)$ & $[r_a, r_b]$ & $C^2 d + R(2 + R)$ & $C^3 d$ & $\zeta_0,\ r_b$ \\
\bottomrule
\end{tabular}
\end{center}

Two endpoint candidates remain. On $[r_a, 1)$, the function
$Z(\theta, x_0) = 1 / C + 1 / (\alpha C^2)$ decreases in $R$ because
$(\alpha C^2)' = 3 - 3 R^2 > 0$. On $[r_b, 1)$, the function
$Z(\theta, R) = (2 + R) / C^2$ also decreases in $R$ because its derivative is
$-(3 + R)/C^3 < 0$. Both functions therefore peak at their left endpoints $R = r_a$ and
$R = r_b$, which match Row 2 at $r_a$ and Row 6 at $r_b$.

Evaluating $\xi^4 + 3\xi^3 - 2\xi^2 - 5\xi + 2$ at $37933 / 10^5$ and $37934 / 10^5$
gives opposite signs, so $0.37933 < \rho < 0.37934$. On $(0, 1/2)$, the map
$\xi \mapsto \xi + (1 - \xi^2)/(2 - \xi^2)$ has derivative
$1 - 2\xi / (2 - \xi^2)^2 > 0$, which yields $5/6 < 0.8405 < K < 0.8406 < 1$. At
$\xi = 21/25 = 0.84$, we have $\xi^3 + 2\xi^2 = 31311 / 15625 > 2$, so $r_b < 0.84$.
Similarly, $(18 \times 0.8403 - 3)^2 = 12.1254^2 > 147 = (7\sqrt{3})^2$ gives
$\zeta_0 < 0.8403$, and $\xi_0 < 0.81 < 5/6$. Every endpoint value in the table is
therefore at most $K$. Equality holds only at $R = \rho$ in Rows 3, 4, and 5, where
$x_1 = x_*$ and $A(x_1) = B(x_1) = \rho^2$.

In Row 1, direct expansion gives
$5 D(R) - 6 N(R) = R(1 - 2 R)(18 - 16 R - 5 R^2 + 5 R^3) \ge 0$ on $[0, 1/2]$, so
$N(R) / D(R) \le 5/6 < K$. In Rows 2 through 7, we verify that $P_k(R) = k D(R) - N(R)$
is concave in $R$ on each row's interval for every $k \in [5/6, 1]$. Because $P''_k(R)$
is affine in $k$, it suffices to check $(6 N'' - 5 D'') / 2 \ge 0$ and
$(N'' - D'') / 2 \ge 0$ in the table below.
\begin{center}
\small
\setlength{\tabcolsep}{6pt}
\renewcommand{\arraystretch}{1.23}
\begin{tabular}{@{}ccc@{}}
\toprule
Row & $(6 N'' - 5 D'') / 2$ & $(N'' - D'') / 2$ \\
\midrule
2 & $21 + 33 R - 60 R^2$ & $5 + 6 R - 12 R^2$ \\
3 & $44 - 51 R - 174 R^2 + 100 R^3 + 75 R^4$ & $10 - 12 R - 36 R^2 + 20 R^3 + 15 R^4$ \\
4 & $14 + 63 R - 54 R^2 - 50 R^3$ & $4 + 12 R - 12 R^2 - 10 R^3$ \\
5 & $1 + 36 R - 6 R^2 - 60 R^3$ & $6 R - 10 R^3$ \\
6 & $15 R - 1$ & $3 R$ \\
7 & $50 R^3 + 54 R^2 - 21 R - 13$ & $10 R^3 + 12 R^2 - 3 R - 3$ \\
\bottomrule
\end{tabular}
\end{center}

Both columns are nonnegative on each row's interval. In Rows 2, 4, and 5, both entries
are concave on $[0, 3/4]$, $[0, 5/8]$, and $[0, 1/2]$, and nonnegative at their
endpoints. In Row 3, using $R^2 \le 2 R / 5$ and $R^3 \le 4 R / 25$ on $[0, 2/5]$ shows
that both entries decrease on $[0, 2/5]$ to $102/25 > 0$ and $138/125 > 0$ at $R = 2/5$.
Row 6 follows from $R \ge \tau > 1/2$. In Row 7, both entries increase for $R \ge 7/10$
and are positive at $R = 7/10 < r_a$. Setting $k = K \in (5/6, 1)$ makes $K D(R) - N(R)$
concave and nonnegative at both endpoints of every row. This proves $Z \le K$ across
$(0, 1)$, and~\eqref{eq:uni-Z} gives $V / R_+ \le 2 + K$. Finally, for
$0 < R \le 1/3 < \rho$, only Rows 1 and 3 are active. In Row 3, we have
$N(0) / D(0) = 5/6$ and $N(1/3) / D(1/3) = 5193 / 6239 < 5/6$. Setting $k = 5/6$ in Row
3 and using $A(x) < \theta$ for $R \le 1/2$ gives a two-piece bound for
Lemma~\ref{lem:uni-neutral}:
\begin{equation}\label{eq:four-neutral}
Z\big(\min\{A(x), B(x)\},\ x\big) \le \begin{cases} 5/6, & 0 < R \le 1/3, \\[4pt] K, & 1/3 < R \le 1/2. \end{cases}
\end{equation}
\end{proof}

\subsection{Five or More Sellers: Base Case and Harmonic Induction}\label{app:uni-harmonic}

\begin{lemma}[Harmonic bound for $n \ge 5$]\label{lem:uni-harmonic}
\emph{Let $n \ge 5$ and $R = R_+ \in (0, 1)$, and suppose~\eqref{eq:uni-list} holds on
$\{1, \dots, n - 1\}$ with $G_1, \dots, G_{n-1}$ defined by~\eqref{eq:uni-rec}. Then
$G_4 \le H_4 - R / 25$, and $G_j \le H_j$ for every $j \in \{4, \dots, n - 1\}$.}
\end{lemma}

\begin{proof}
We first prove the four-seller base case $G_4 \le H_4 - R / 25$ across all
$R \in (0, 1)$ through a single weighted prefix relaxation. We then propagate that slack
by induction to all $j \ge 5$.

\emph{Base case $G_4 \le H_4 - R / 25$.} Write $\alpha = 2 - R$, $x = \theta t_2$,
$y = \theta t_3$, $z = \theta t_4$, $\sigma = t_2 - P_2 / R$, and
$\eta = t_3 - P_3 / R$. Since $P_i / R \le a_i / R = t_i \le C P_i / R$, we have
$0 \le \sigma \le P_2$ and $0 \le \eta \le P_3$. From~\eqref{eq:uni-rec} with $G_1 = 1$,
we obtain
$1 - \theta G_4 = (1 - \theta)(1 - x)(1 - y)(1 - z) = (1 - x)(1 - y)(1 - z) / C$. Thus
$G_4 = 1 + \big(1 - (1 - x)(1 - y)(1 - z)\big) / R$, and
$G_4 \le H_4 - R / 25 = 25/12 - R / 25$ is equivalent to
\begin{equation}\label{eq:harm-product}
(1 - x)(1 - y)(1 - z) \ge 1 - \frac{13 R}{12} + \frac{R^2}{25}.
\end{equation}
Applying~\eqref{eq:uni-list} at $j = 2$ with $I = \{1\}$ gives
$R \ge P_2 + u A_2 \ge \alpha P_2 + u R \sigma$. Hence
$1 - P_3 \ge 1 - P_2 \ge 1 - R / \alpha = 2 u / \alpha =: v$. Using $\sigma \le P_2$ in
$\alpha P_2 + u R \sigma \le R$ and substituting $C x = R t_2 = P_2 + R \sigma$ yields
\[
0 \le \sigma \le \sigma_* := \frac{R}{2 - R^2}, \qquad x \le \bar x := \frac{R(1 + \sigma)}{C \alpha}.
\]

For each $j \in \{3, 4\}$, combine two instances of~\eqref{eq:uni-list}: weight the full
prefix $I = \{1, \dots, j - 1\}$ by $u$ and the shifted prefix $I = \{2, \dots, j - 1\}$
by $R$. Set $a = u^2 + R \in (0, 1]$ and $b = u + a = 1 + u^2 \in (1, 2)$. The weighted
reach factor at seller $2$ is at least $u \cdot u + R \cdot 1 = a$. Since
$1 - P_2 \ge v$ and $1 - P_3 \ge v$, the weighted reach factors at sellers $3$ and $4$
are at least $a v$ and $a v^2$. Using $A_1 - P_1 \ge 0$, $A_2 - P_2 \ge R \sigma$,
$A_3 - P_3 \ge R \eta$, and $A_4 \ge R t_4 = C z$ gives
$(b + a v) P_3 + a R \sigma + a v R \eta \le R$ at $j = 3$ and
$(b + a v) P_4 + a R \sigma + a v R \eta + a v^2 C z \le R$ at $j = 4$. Using
$\eta \le P_3$ and $C y = P_3 + R \eta$ in the $j = 3$ bound, and
$P_4 \ge R t_4 / C = z$ in the $j = 4$ bound, yields
\[
\begin{aligned}
  &0 \le \eta \le \eta_* := \frac{R(1 - a \sigma)}{b + C a v}, \\
  &y \le \bar y := \frac{R(1 - a \sigma + b \eta)}{C(b + a v)}, \qquad z \le \bar z := \frac{R(1 - a \sigma - a v \eta)}{b + a v + C a v^2}.
\end{aligned}
\]
Here $\bar x \le \sigma_* < 1$, $\bar y \le \bar y(\sigma, \eta_*) = \eta_* < 1$, and
$0 \le \bar z \le R / b < 1$. We may therefore replace $(x, y, z)$
in~\eqref{eq:harm-product} by $(\bar x, \bar y, \bar z)$. Differentiating in $\eta$
gives
\[
\begin{aligned}
  &-\frac{C(b + a v)(b + a v + C a v^2)}{R}\frac{\partial}{\partial \eta}\big[(1 - \bar y)(1 - \bar z)\big] \\
  &\quad = b(b - R) - R a v(b - 1) + C a v^2(b - a) + R a \sigma(b - a v) + 2 R a b v \eta > 0.
\end{aligned}
\]
Indeed, $0 < a, v \le 1 < b$ implies
$b(b - R) - R a v(b - 1) \ge b(b - R) - (b - 1) = (b - 1)^2 + b u > 0$, and all
remaining terms are nonnegative. Thus $(1 - \bar y)(1 - \bar z)$ attains its minimum at
$\eta = \eta_*$, where
\[
\bar y = \frac{R(1 - a \sigma)}{b + C a v}, \qquad \bar z = \frac{b + a v}{b + a v + C a v^2}\,\bar y.
\]
At $\eta = \eta_*$, the three factors $1 - \bar x$, $1 - \bar y$, and $1 - \bar z$ are
positive and affine in $\sigma \in [0, \sigma_*]$. Hence
$\ln\big[(1 - \bar x)(1 - \bar y)(1 - \bar z)\big]$ is concave in $\sigma$ and takes its
minimum at $\sigma = 0$ or $\sigma = \sigma_*$.

To check $\sigma = k \sigma_*$ for $k \in \{0, 1\}$, set $d = 2 - R^2$,
$\mathcal{K} = \alpha b + 2 C a u$, $J_0 = \alpha(\alpha b + 2 a u)$, and
$Z_0 = J_0 + 4 C a u^2$. Define
$(\mathcal{U}_0, E_0, N_0) = (C \alpha, \mathcal{K}, R \alpha)$ for $k = 0$ and
$(\mathcal{U}_1, E_1, N_1) = \big(d, d \mathcal{K}, R \alpha(d - a R)\big)$ for $k = 1$.
Substituting $v = 2 u / \alpha$ at $\sigma = k \sigma_*$ gives
$\bar x = R / \mathcal{U}_k$, $\bar y = N_k / E_k$, and $\bar z = N_k J_0 / (E_k Z_0)$.
Multiplying $(1 - \bar x)(1 - \bar y)(1 - \bar z) - (1 - 13 R / 12 + R^2 / 25)$ by
$300 \mathcal{U}_k E_k^2 Z_0 > 0$ yields the polynomial
\[
\Gamma_k(R) = 300(\mathcal{U}_k - R)(E_k - N_k)(E_k Z_0 - N_k J_0) - (300 - 325 R + 12 R^2)\mathcal{U}_k E_k^2 Z_0.
\]
Substitute $R = h / (1 + h)$ with $h = R / (1 - R) > 0$, and set $\nu_0 = 17$ and
$\nu_1 = 21$. Expanding
$(1 + h)^{\nu_k} \Gamma_k\big(h / (1 + h)\big) = \sum_{j=0}^{\nu_k} c_{k,j} h^j$ gives
$c_{k,0} = c_{k,1} = 0$ for both $k \in \{0, 1\}$, and the remaining coefficients are
listed below.
\begin{center}
\small
\setlength{\tabcolsep}{7pt}
\renewcommand{\arraystretch}{1.23}
\begin{tabular}{@{}ccrrrr@{}}
\toprule
$k$ & $j$ & $c_{k,j}$ & $c_{k,j+1}$ & $c_{k,j+2}$ & $c_{k,j+3}$ \\
\midrule
$0$ & $2$ & $37776$ & $234968$ & $587440$ & $741280$ \\
 & $6$ & $479468$ & $236120$ & $519160$ & $1074418$ \\
 & $10$ & $1217436$ & $819582$ & $326009$ & $65768$ \\
 & $14$ & $5006$ & $542$ & $217$ & $26$ \\
\midrule
$1$ & $2$ & $208704$ & $2270336$ & $11531552$ & $37476192$ \\
 & $6$ & $90833680$ & $179699472$ & $301108688$ & $425954992$ \\
 & $10$ & $499099704$ & $475436760$ & $362836976$ & $219034288$ \\
 & $14$ & $103161898$ & $37287594$ & $10136728$ & $2013833$ \\
 & $18$ & $278858$ & $24632$ & $1132$ & $13$ \\
\bottomrule
\end{tabular}
\end{center}

Every coefficient for $j \ge 2$ is strictly positive, so $\Gamma_k(R) > 0$ for
$k \in \{0, 1\}$. This proves~\eqref{eq:harm-product} and $G_4 \le H_4 - R / 25$.

\emph{Harmonic propagation for $5 \le j \le n - 1$.} Starting from $u_0 = 1$, define
$d_i = \sum_{k=1}^i u_{k-1}$ and $u_i = u_{i-1}(1 - R / d_i)$ for $1 \le i \le n - 1$.
Apply~\eqref{eq:uni-list} on the full prefix $I = \{1, \dots, j - 1\}$ and drop
$A_i - P_i \ge 0$ for $i < j$ to obtain
$R \ge P_j \sum_{i=1}^{j-1}\prod_{h=1}^{i-1}(1 - P_h) + A_j \prod_{h=1}^{j-1}(1 - P_h)$.
Using $A_j \ge P_j$ shows by induction that $P_i \le R / d_i$ and
$\prod_{h=1}^i(1 - P_h) \ge u_i > 0$. Next, keep $A_j \ge a_j = R t_j$ in the last term
and use $P_j \ge R t_j / C$ in the first $j - 1$ terms. This gives
$R \ge R t_j(d_j + R u_{j-1}) / C$, so setting $D_j = (d_j + R u_{j-1}) / j$ yields
$t_j \le C / (j D_j)$. Because $u_i \le u_1 = 1 - R$, we have
$d_{i+1} / u_i - d_i / u_{i-1} = 1 + R / u_i \ge 1 / (1 - R)$. Summing from
$d_1 / u_0 = 1$ gives $d_i / u_{i-1} \ge (i - R) / (1 - R)$. Truncating
$(1 - R) / (i - R) = \frac{1}{i} - \sum_{k=1}^\infty \frac{(i - 1) R^k}{i^{k+1}}$ after
$k = 2$ yields
\[
u_{i-1} - u_i = \frac{R u_{i-1}}{d_i} \le \frac{R(1 - R)}{i - R} \le \frac{R}{i} - \frac{(i - 1) R^2}{i^2} - \frac{(i - 1) R^3}{i^3}.
\]
Substitute this bound into
$D_j = 1 + \frac{R}{j} - \frac{1}{j}\sum_{i=1}^{j-1}(j - i + R)(u_{i-1} - u_i)$ and drop
the nonnegative $R^4$ term to get
\begin{equation}\label{eq:harm-tail}
\begin{aligned}
  &D_j \ge C - R H_{j-1} + R^2 a'_j + R^3 b'_j, \\
  &a'_j = H_j - 1 - H_{j-1}^{(2)}, \qquad b'_j = H_{j-1}^{(2)} - H_{j-1}^{(3)},
\end{aligned}
\end{equation}
where $H_m^{(k)} = \sum_{i=1}^m i^{-k}$.

Write $W_j = H_j - G_j$ and $A = C - R H_{j-1}$. By~\eqref{eq:uni-rec},
$W_j = (1 - \theta t_j) W_{j-1} + \frac{1}{j} - \frac{A}{C} t_j$. Since $t_j \in (0, 1]$
and $\theta < 1/2$, we have $(1 - \theta t_j) W_{j-1} \ge W_{j-1} / 2$ whenever
$W_{j-1} \ge 0$. Using $\frac{1}{j} - \frac{A}{C} t_j \ge \frac{1}{j} > 0$ when
$A \le 0$ and $t_j \le C / (j D_j)$ when $A > 0$ yields
\begin{equation}\label{eq:harm-step}
W_j \ge \frac{W_{j-1}}{2} - \frac{(A - D_j)_+}{j D_j}.
\end{equation}
For $j \ge 7$, we have $b'_j \ge 0$, $a'_{j+1} - a'_j = 1 / (j + 1) - 1 / j^2 > 0$, and
$a'_7 = 223/140 - 5369/3600 = 2557/25200 > 0$. Thus $D_j \ge A$ by~\eqref{eq:harm-tail},
so $W_j \ge W_{j-1} / 2 \ge 0$. Only $j \in \{5, 6\}$ can consume slack. Direct
summation gives $a'_5 = -101/720 > -1/7$, $a'_6 = -49/3600 > -1/70$, and
$b'_6 \ge b'_5 = 205/144 - 2035/1728 = 425/1728 > 6/25$. Setting $k_5 = 7$ and
$k_6 = 70$ in~\eqref{eq:harm-tail} gives $D_j \ge A - R^2(1 / k_j - 6 R / 25)$. Whenever
$D_j < A$, we must have $R < 25 / (6 k_j)$. At $j = 5$, this implies $R < 3/5$ and
$D_5 \ge 1 - 13 R / 12 - R^2 / 7 > 2/7$. At $j = 6$, this implies $R < 1/16$ and
$D_6 \ge 1 - 77 R / 60 - R^2 / 70 > 2/7$. Since
$R / k_j - 6 R^2 / 25 \le 25 / (24 k_j^2)$, the deficit in~\eqref{eq:harm-step}
satisfies
\[
\frac{(A - D_j)_+}{j D_j} \le \frac{7}{2 j} \cdot \frac{25 R}{24 k_j^2} = \begin{cases} 5 R / 336, & j = 5, \\[4pt] R / 8064, & j = 6. \end{cases}
\]
Starting from $W_4 \ge R / 25$,~\eqref{eq:harm-step} gives
$W_5 \ge R / 50 - 5 R / 336 = 43 R / 8400 > R / 200$ and
$W_6 \ge R / 400 - R / 8064 > 0$. Induction then gives $W_j \ge 0$ for all
$4 \le j \le n - 1$.
\end{proof}
\Needspace{12\baselineskip}

\subsection{Three and Four Sellers Under Neutral Zero-Fee Search}\label{app:uni-neutral}

\begin{lemma}[Neutral zero-fee bounds for $n = 3$ and $n = 4$]\label{lem:uni-neutral}
\emph{Under neutral zero-fee order, let $R = R_{\mathrm{pre}}$ and suppose
$n \in \{3, 4\}$, $0 < R < 1$, and $P_{n-1} > \underline{p} = P_n$. Then $V / R \le 5/2$
for $n = 3$ and $V / R \le 17/6$ for $n = 4$.}
\end{lemma}

\begin{proof}
Under neutral zero-fee order, $c = 0$ is an admissible pre-report uniform fee, so the
finite menu $\mathcal{D}_0 = \{F \subseteq N\}$ of zero-fee neutral displays satisfies
$\Pi^*(\mathcal{D}_0) \le R$. Each display $F \subseteq N$ has $b(F) = 0$, and in any
two-item display $\{i, j\}$ seller $i$ sells with probability
$x_i(\{i, j\}) = P_i(1 - P_j / 2)$. By Lemma~\ref{lem:menu}, every mapping
$r \mapsto \tilde F(r) \subseteq N$ on the prior support satisfies
$R \ge \mathbb{E}\big[\sum_{i \in \tilde F(r)} \bar\phi_i(r_i) x_i(\tilde F(r))\big]$,
alongside all positive-fee bounds in Lemma~\ref{lem:uni-list}.

\emph{Part 1: Three sellers.} Suppose for contradiction that $n = 3$ and $V > 5 R / 2$.
Write $q_2 = P_2$ and $D = C - \underline{p} / R \ge R$. Using $T \ge 0$ and
$B_1, B_2 \le R$ in~\eqref{eq:uni-last} gives
$5 R / 2 < V \le R + F_D(R, R) = 3 R - R^2 / D$. This forces $D > 2 R$ and hence
$\underline{p} < R u$. Applying~\eqref{eq:uni-list} at $j = 2$ and $I = \{1\}$ gives
$q_2 \le R - u A_2 \le R - u B_2$. Combining this with $B_2 \le C q_2 - \underline{p}$
gives $(1 + u C) B_2 \le C R - \underline{p} = R D$, so $B_2 \le R D / (2 - R^2)$.
Substituting $B_1 \le R$ and this bound on $B_2$ into
$5 R / 2 < R + F_D(R, B_2) = 2 R + (1 - R / D) B_2$ yields
$1/2 < (1 - \underline{p} / R) / (2 - R^2)$. Hence $\underline{p} < R^3 / 2$ and
$D > 1$.

Set $S_3 = \underline{p}\,\mathbb{E}[\bar\phi_3(r_3)_+]$,
$k = A_3 - S_3 = \underline{p}\,\mathbb{E}[\min\{1, Y_3\}]$,
$\ell = \underline{p}\,\Pr(\bar\phi_3(r_3) > 0)$, and $d = R - A_3 \ge 0$. Clearly
$0 \le \ell \le k \le \underline{p}$. Let $Z_{12} = \max\{Z_1, Z_2\} \in [0, D]$, where
$Z_i = M_i \min\{Y_i, C - \underline{p}/P_i\}$. Because $D > 1$ and
$0 \le Z_{12} \le D$, we have
$\min\{Z_{12}, M_3 Y_3\} \ge (Z_{12} / D)\min\{1, M_3 Y_3\}$. Write
$\max\{Z_{12}, M_3 Y_3\} = Z_{12} + M_3 Y_3 - \min\{Z_{12}, M_3 Y_3\}$. Using seller
independence and the truncation bound on items $1$ and $2$
strengthens~\eqref{eq:uni-last} to $V \le R - T + (1 - k / D) F_D(B_1, B_2)$. Now
$(R - B_1) + (R - B_2) \ge \Delta_1 + \Delta_2 = d - T \ge 0$, and each partial
derivative of $F_D$ on $[0, R]^2$ is at least $1 - R / D$. Consequently,
\[
F_D(B_1, B_2) \le 2 R - \frac{R^2}{D} - \left(1 - \frac{R}{D}\right)(d - T).
\]
On the other hand, $V > 5 R / 2$ forces
$F_D(B_1, B_2) > (3 R / 2 + T)/(1 - k / D) \ge 3 R / 2 + T + 3 R k / (2 D)$. Combining
these two bounds and using $(1 - R / D) T \le T$ with $D - 2 R = u - \underline{p} / R$
gives
\begin{equation}\label{eq:neutral-d}
(D - R) d < \frac{R u}{2} - \frac{\underline{p}}{2} - \frac{3 R k}{2}, \qquad d < \frac{R u}{2} - 2 R k.
\end{equation}
The second inequality in~\eqref{eq:neutral-d} follows upon dividing by
$D - R = 1 - \underline{p} / R > 0$, because
$\big(R u / 2 - \underline{p} / 2 - 3 R k / 2\big) - (1 - \underline{p} / R)(R u / 2 - 2 R k) = -R(\underline{p} - k)/2 - 2 \underline{p} k \le 0$.

Define
\[
w = \frac{d + k}{1 - \ell / 2}, \qquad H = 1 + \frac{S_3}{2 - \ell}, \qquad K_3 = 1 + \frac{R}{2}.
\]
We claim that
\begin{equation}\label{eq:neu-ranges}
k \le w < \frac{R}{2}, \qquad k < \min\left\{\frac{u}{4},\ \frac{1}{8}\right\}, \qquad 1 \le H \le K_3.
\end{equation}
First, $d \ge 0$ gives $w \ge k$. Using~\eqref{eq:neutral-d} and $\ell \le k < R^3 / 2$
gives
$(d + k) - \frac{R}{2}(1 - \ell / 2) < -R^2 / 2 + (1 - 7 R / 4) k \le -R^2 / 2 + (1 - 7 R / 4)_+ R^3 / 2 < 0$,
so $w < R / 2$. Next, $0 \le d < R u / 2 - 2 R k$ implies $k < u / 4$. Combining
$k < R^3 / 2 \le 1/16 < 1/8$ for $R \le 1/2$ with $k < u / 4 < 1/8$ for $R > 1/2$ gives
$k < 1/8$. Finally, $S_3 = A_3 - k \le R - k \le R(1 - \ell / 2)$ gives
$1 \le H \le K_3$.

Now apply the zero-fee menu $\mathcal{D}_0$ to the following mapping $\tilde F(r)$.
Include seller $3$ whenever $\bar\phi_3(r_3) > 0$. Among $i \in \{1, 2\}$, also add an
$i^*$ maximizing $P_i\big[(1 - \ell / 2)\bar\phi_i(r_i) - S_3 / 2\big]$ whenever that
maximum is positive, which forces $\bar\phi_{i^*}(r_{i^*}) > 0$. Fix $(r_1, r_2)$ and
take the expectation over $r_3$ in the virtual objective of Lemma~\ref{lem:menu}. If
neither $1$ nor $2$ is added, this conditional virtual objective equals $S_3$. If $i^*$
is added, it increases by
$P_{i^*}\big[(1 - \ell / 2)\bar\phi_{i^*}(r_{i^*}) - S_3 / 2\big] = (1 - \ell / 2) P_{i^*}(Y_{i^*} - H)_+$,
since $(1 - \ell / 2)(H - 1) = S_3 / 2$ and $H \ge 1$. Averaging over $(r_1, r_2)$ gives
$R \ge S_3 + (1 - \ell / 2)\,\mathbb{E}\big[\max_{i \in \{1, 2\}} P_i(Y_i - H)_+\big]$.
Because $R - S_3 = d + k = (1 - \ell / 2) w$, this simplifies to
\begin{equation}\label{eq:neu-free}
\mathbb{E}\left[\max_{i \in \{1, 2\}} P_i(Y_i - H)_+\right] \le w.
\end{equation}
Write $d_i = P_i\,\mathbb{E}[(Y_i - H)_+] \in [0, w]$,
$\mu_i = A_i - d_i = P_i\,\mathbb{E}[\min\{Y_i, H\}]$, $M_A = \max\{A_1, A_2\}$, and
$m_A = \min\{A_1, A_2\}$. If $m_A \le w$, then~\eqref{eq:neu-ranges} gives
$V \le A_1 + A_2 + A_3 \le R + w + R < 5 R / 2$, a contradiction. Thus $m_A > w$.

Next we bound the overlap
\[
A_1 + A_2 + A_3 - V = \mathbb{E}\big[\min\{M_1 Y_1, M_2 Y_2\} + \min\{\max\{M_1 Y_1, M_2 Y_2\}, M_3 Y_3\}\big].
\]
For any $\tilde a, \tilde b \in [0, H]$ with $H \ge 1$ and $0 \le k \le 1$, we have
\begin{equation}\label{eq:neu-overlap}
\min\{\tilde a, \tilde b\} + k \min\big\{1, \max\{\tilde a, \tilde b\}\big\} \ge \frac{\tilde a \tilde b}{H} + k\left[1 - \left(1 - \frac{\tilde a}{H}\right)\left(1 - \frac{\tilde b}{H}\right)\right].
\end{equation}
To verify~\eqref{eq:neu-overlap}, assume $\tilde a \ge \tilde b$ by symmetry and note
that the difference between the two sides equals
$k(\min\{1, \tilde a\} - \tilde a / H) + \tilde b(1 - \tilde a / H)(1 - k / H) \ge 0$.
Set $\tilde a = \min\{M_1 Y_1, H\}$ and $\tilde b = \min\{M_2 Y_2, H\}$. Above $H$, we
have
$\min\{M_1 Y_1, M_2 Y_2\} - \min\{\tilde a, \tilde b\} = \min\{M_1(Y_1 - H)_+, M_2(Y_2 - H)_+\}$.
By $P_1 \ge q_2$ and~\eqref{eq:neu-free}, its expectation is at least
$q_2\,\mathbb{E}\big[\min\{P_1(Y_1 - H)_+, q_2(Y_2 - H)_+\}\big] \ge q_2(d_1 + d_2 - w)_+$.
Meanwhile,
$\min\{\max\{M_1 Y_1, M_2 Y_2\}, M_3 Y_3\} \ge \min\{1, M_3 Y_3\}\min\{1, \max\{\tilde a, \tilde b\}\}$,
whose expectation over $(r_3, M_3)$ equals $k \min\{1, \max\{\tilde a, \tilde b\}\}$.
Taking expectations of~\eqref{eq:neu-overlap} yields
\[
A_1 + A_2 + A_3 - V \ge \frac{\mu_1 \mu_2}{H} + q_2(d_1 + d_2 - w)_+ + k\left[1 - \left(1 - \frac{\mu_1}{H}\right)\left(1 - \frac{\mu_2}{H}\right)\right].
\]
We claim that the first two terms on the right sum to at least $M_A(m_A - w) / H$. Since
$\mu_2 = q_2\,\mathbb{E}[\min\{Y_2, H\}] \le q_2 H$, multiplying those two terms by $H$
gives at least
$\mu_2\big(\mu_1 + (d_1 + d_2 - w)_+\big) \ge (A_2 - d_2)(A_1 + d_2 - w)$. This
quadratic in $d_2 \in [0, w]$ is concave, and its endpoint values $A_2(A_1 - w)$ and
$(A_2 - w) A_1$ are both at least $M_A(m_A - w)$.

Using $\mu_i \ge A_i - w > 0$ in the third term bounds $V$ above by
\[
\Psi(A_1, A_2, H) := A_1 + A_2 + A_3 - \frac{M_A(m_A - w)}{H} - k\left[1 - \left(1 - \frac{A_1 - w}{H}\right)\left(1 - \frac{A_2 - w}{H}\right)\right].
\]
Here $A_2 + k \le R + \underline{p} < R + R u < 1 \le H$. Thus $\Psi$ is continuous in
$A_1 \in [w, R]$, and its partial derivative in $A_1$ is at least
$1 - (A_2 + k) / H > 0$ for both $A_1 < A_2$ and $A_1 > A_2$. Raising $A_1$ to $R$
therefore increases $\Psi$. At $A_1 = R \ge A_2 > w$, the function $\Psi(R, A_2, H)$
also increases in $H \ge 1$, so raising $H \le K_3$ to $K_3 = 1 + R / 2$ gives
$V \le \Psi(R, A_2, K_3)$. Write $a = R - w$, $b = A_2 - w$, $U_w = R - u w$,
$L_K = 1 + u K_3$, $D_1 = 1 + u C$, and $l = K_3 - R = 1 - R / 2$. Substituting
$A_3 = R - d$ and $w - d - k = w \ell / 2 \le k w / 2$ yields
\begin{equation}\label{eq:neu-upper}
V - 2 R \le \frac{b l}{K_3} + k\left(1 - \frac{a}{K_3}\right)\left(1 - \frac{b}{K_3}\right) + \frac{k w}{2}.
\end{equation}
Since $\mu_2 \le q_2 K_3$ and $d_2 \le w$, we have
$b = A_2 - w \le \mu_2 \le K_3 q_2 \le K_3(R - u A_2) = K_3(U_w - u b)$, so
$b \le K_3 U_w / L_K$. Likewise, $B_2 \ge A_2 - \Delta_2 \ge A_2 - d$,
$B_2 \le C q_2 - \underline{p} \le C(U_w - u b) - k$, and $w - d \ge k$ imply
$b + k \le B_2 \le C U_w - C u b - k$, so $b \le (C U_w - 2 k) / D_1$. Combining both
bounds gives
\[
\begin{aligned}
  &b \le \min\left\{\frac{K_3 U_w}{L_K},\ \frac{C U_w - 2 k}{D_1}\right\} = b_0 - \frac{2(k - k_0)_+}{D_1}, \\
  &b_0 = \frac{K_3 U_w}{L_K}, \qquad k_0 = \frac{R U_w}{4 L_K}.
\end{aligned}
\]
In~\eqref{eq:neu-upper}, the right-hand side is affine in $b$ with slope
$\big(l - k(l + w)/K_3\big)/K_3$. Since $l + w = 1 - R/2 + w < 1 < K_3$ and
$l - k > 1 - R/2 - u/4 > 0$, this slope is at least $(l - k)/K_3 > 0$. Substitute the
upper bound on $b$ into~\eqref{eq:neu-upper}, subtract $R / 2$, and multiply by
$K_3 L_K$. Using $L_K b_0 l - K_3 L_K R / 2 = -u K_3 R^2 / 4 - u K_3 l w$,
$L_K - U_w = u(K_3 + 1 + w)$, and $l + w \le K_3$ yields
\begin{equation}\label{eq:neu-balance}
\begin{aligned}
  K_3 L_K &\left(V - \frac{5 R}{2}\right) \le -\frac{u K_3 R^2}{4} - u K_3 l w \\
  &\quad + k\left[u(l + w)(K_3 + 1 + w) + \frac{K_3 L_K w}{2}\right] - \frac{2 L_K}{D_1}(k - k_0)_+(l - k).
\end{aligned}
\end{equation}
Now $K_3 l = 1 - R^2 / 4 \ge 3/4$. Also $L_K \le 3 - K_3$ gives
$K_3 L_K \le K_3(3 - K_3) \le 9/4$, and $D_1 - L_K = R u / 2 \le 1/8$ with $L_K > 1$
gives $L_K / D_1 \ge 8/9$. By~\eqref{eq:neu-ranges}, we have
$k\big[u(3 + w) + K_3 L_K / 2\big] \le \frac{1}{8} u(7/2) + \frac{u}{4}\cdot\frac{9}{8} = \frac{23 u}{32} < \frac{3 u}{4}$.
Expanding $(l + w)(K_3 + 1 + w) = l(K_3 + 1) + (3 + w) w$ and using $w \ge k$ gives
\[
\begin{aligned}
  &-u K_3 l w + k\left[u(l + w)(K_3 + 1 + w) + \frac{K_3 L_K w}{2}\right] \\
  &\quad \le k u l(K_3 + 1) - u w\left(K_3 l - \frac{3}{4}\right) \le k u\left(l + \frac{3}{4}\right).
\end{aligned}
\]
Furthermore, $K_3 L_K - l = R + u K_3^2 \ge 1 > 3/4$, and $k \le w < R / 2$ implies
$l - k > 1 - R = u > \frac{9}{16}(l + 3/4) u$. Hence
$u(l + 3/4) \le \min\big\{u K_3 L_K,\ \frac{2 L_K}{D_1}(l - k)\big\}$. Applying the
first bound to $\min\{k, k_0\}$ and the second to $(k - k_0)_+$ cancels the last term
in~\eqref{eq:neu-balance} and leaves
\[
K_3 L_K \left(V - \frac{5 R}{2}\right) \le -\frac{u K_3 R^2}{4} + u K_3 L_K k_0 = \frac{u K_3 R(U_w - R)}{4} \le 0,
\]
contradicting $V > 5 R / 2$.

\emph{Part 2: Four sellers.} Suppose for contradiction that $n = 4$ and $V > 17 R / 6$.
Retain the notation $x_0, x_1, x, p'_2, v, y, A(x), B(x), Z(y, x)$ of
Appendix~\ref{app:uni-four}, and define
\[
\begin{aligned}
  &\gamma = P_3 - y \ge \frac{\underline{p}}{C}, \qquad e = (A_2 - x)_+, \\
  &L_0 = T + (R - B_1) + (x - B_2) \ge 0, \qquad y_0 = \frac{5 C R / 6 - x}{C - x}.
\end{aligned}
\]
Notice that $Z(y_0, x) = 5 / 6$. Because $B_1 \le R$, $B_2 \le x \le R$, and
$C y = B_3 \le R$, every first partial derivative of $F_C$ on $[0, R]^3$ is at least
$(1 - R / C)^2 = 1 / C^2$. Comparing~\eqref{eq:uni-last} at $D = C$ against
$17 R / 6 = R + F_C(R, x, C y_0)$ gives
$T + \big((R - B_1) + (x - B_2)\big)/C^2 < F_C(R, x, C y) - F_C(R, x, C y_0) = (C - x)(y - y_0) / C$.
Using $T / C^2 \le T$ and $y \le \theta = R / C$ yields
\begin{equation}\label{eq:neu-req}
y > y_0, \qquad L_0 < C(C - x)(y - y_0), \qquad x > x_{\mathrm{req}} := \frac{C R(5 R - 1)}{6}, \qquad R < \frac{17}{20}.
\end{equation}
Here $x > x_{\mathrm{req}}$ rearranges $y_0 < R / C$, and $x \le R$ then forces
$(1 + R)(5 R - 1) < 6$, so $R < 17/20$.

Retain the slack terms $\gamma = P_3 - y$ and $(A_2 - P_2) - (x - p'_2) \ge e$ that were
dropped when deriving~\eqref{eq:uni-four}. For $f \in \{A, B\}$, this gives
$D_f\big(f(x) - y\big) \ge b \gamma + a e$, where $D_f = b + C a v$ with
$(b, a) = (1, 1)$ for $f = A$ and $(b, a) = (2 - R, u)$ for $f = B$. Next, apply the
zero-fee menu $\mathcal{D}_0$ to
$\tilde F(r) = \{i \in \{3, 4\} : \bar\phi_i(r_i) > 0\}$. Under $\tilde F(r)$, seller
$3$ sells with probability at least $P_3(1 - \underline{p} / 2)$ whenever
$\bar\phi_3(r_3) > 0$, and seller $4$ sells with probability at least
$\underline{p}(1 - P_3 / 2)$ whenever $\bar\phi_4(r_4) > 0$. Since
$P_i\,\mathbb{E}[\bar\phi_i(r_i)_+] \ge A_i - P_i$, Lemma~\ref{lem:menu} yields
\[
R \ge \left(1 - \frac{\underline{p}}{2}\right)(A_3 - P_3) + \left(1 - \frac{P_3}{2}\right)(A_4 - \underline{p}).
\]
Now substitute $A_3 = C y + \Delta_3$, $P_3 = y + \gamma$, and
$A_4 = R - T - \Delta_1 - \Delta_2 - \Delta_3$. The coefficient on $\Delta_3$ is
$(P_3 - \underline{p}) / 2 \ge 0$, while $T + \Delta_1 + \Delta_2 \le L_0 + e$,
$\underline{p} \le C \gamma$, and $R y \le P_3$. Rearranging gives
\[
\frac{R y}{2} \le L_0 + e + \left(C + 1 + \frac{R}{2}\right)\gamma.
\]
Since $x \ge x_0 \ge R / 2$, we have
$C(C - x) \le C(1 + R / 2) < 2 + 3 R / 2 = C + 1 + R / 2$. For $f = A$ across all
$R \in (0, 1)$, and for $f = B$ when $R \le 1/2$, we have $b \ge 1$, $a \ge 1/2$, and
$D_f > 1$. Hence
$L_0 + e + (C + 1 + R / 2)\gamma < (2 + 3 R / 2) D_f\big[(y - y_0) + (f(x) - y)\big]$.
Combining this bound with $R y_0 / 2 < R y / 2$ yields
\begin{equation}\label{eq:neu-gap}
D_f\big(f(x) - y_0\big) > \frac{R y_0}{4 + 3 R}.
\end{equation}

We rule out $R \in (0, 17/20)$ across three intervals:
\begin{enumerate}
\item
\emph{Interval $0 < R \le 1/3$.} Equation~\eqref{eq:four-neutral} gives
$Z(y, x) \le Z\big(\min\{A(x), B(x)\}, x\big) \le 5/6 = Z(y_0, x)$, contradicting
$y > y_0$.
\item
\emph{Interval $1/3 \le R \le 1/2$.} Set $f(x) = \min\{A(x), B(x)\}$,
so~\eqref{eq:neu-gap} holds for the active branch of $f(x)$. On $[1/3, 1/2]$ with
$x \le R$, we have $D_A \le 1 + C^2 u \le 59/27 < 199/81$ and
$D_B \le 2 - R + C^2 u^2 \le 199/81$, giving $D_f \le 199/81$. Also
$x \le x_1 = R C / (2 - R^2)$. The function $R\big(5/6 - 1/(2 - R^2)\big)$ increases on
$[1/3, 1/2]$ because its derivative is
$5/6 - (2 + R^2)/(2 - R^2)^2 \ge 5/6 - 36/49 > 0$. Hence
$(C - x) y_0 / C = 5 R / 6 - x / C \ge 31 / 306$, while $4 + 3 R \le 11 / 2$.
Substituting into~\eqref{eq:neu-gap} gives
\[
Z(f(x), x) = \frac{5}{6} + \frac{(C - x)(f(x) - y_0)}{C R} > \frac{5}{6} + \frac{5 R / 6 - x / C}{(4 + 3 R) D_f} \ge \frac{5}{6} + \frac{31 / 306}{(11 / 2)(199 / 81)} > 0.8407.
\]
Since $K < 0.8406$, this contradicts~\eqref{eq:four-neutral}.
\item
\emph{Interval $1/2 \le R < 17/20$.} Set $f = A$ with $D_A = 1 + C u(1 + x)$
in~\eqref{eq:neu-gap} and multiply by $6(4 + 3 R)(C - x) > 0$ to obtain
\[
\begin{aligned}
  &P(x) := \big[(4 + 3 R) D_A + R\big](5 C R - 6 x) \\
  &\quad - 6(4 + 3 R)(C - x)\big[2 R - (2 - R) x\big] < 0.
\end{aligned}
\]
As a quadratic in $x$, $P(x)$ has leading coefficient $6(4 + 3 R)(R^2 + R - 3) < 0$, so
$P(x)$ is strictly concave in $x$. Set $\tilde x_L = x_0$ on $[1/2, 4/5]$ and
$\tilde x_L = x_{\mathrm{req}}$ on $[4/5, 17/20)$. By~\eqref{eq:neu-req}, every feasible
$x$ lies in $[\tilde x_L, R]$. The table below lists a positive multiple $g(R)$ of $P$
along each boundary curve, its ascending coefficients in $R$, and its endpoint values.
\begin{center}
\footnotesize
\setlength{\tabcolsep}{4pt}
\renewcommand{\arraystretch}{1.23}
\begin{tabular}{@{}cccc@{}}
\toprule
\shortstack{Test interval\\$I$} & \shortstack{Scaled polynomial\\$g(R)$} & \shortstack{Coefficients\\$([R^j] g)_{j=0}^5$} & \shortstack{Endpoint values\\of $g$ on $I$} \\
\midrule
$[1/2, 17/20]$ & $P(R) / R$ & $(-8, 5, 38, 2, -32, -15)$ & $57/32,\ 1007021/640000$ \\
$[1/2, 4/5]$ & $(2 - R)^2 P(x_0) / R$ & $(-32, 96, 6, -122, 12, 30)$ & $63/16,\ 576/625$ \\
$[4/5, 17/20]$ & $P(x_{\mathrm{req}}) / \big[R(C - x_{\mathrm{req}})\big]$ & $(-8, -16, 50, 17, -32, -15)$ & $1176/625,\ 1027421/640000$ \\
\bottomrule
\end{tabular}
\end{center}

Each polynomial $g(R)$ is concave on its test interval. In Row 1,
$g''(R) = 76 + 12 R - 384 R^2 - 300 R^3 < 76 + 12 - 96 - 37.5 < 0$. In Row 2,
$g''(R) = 12 - 732 R + 144 R^2 + 600 R^3 \le 12 - \big[732 - 144(4/5) - 600(4/5)^2\big] R = 12 - 232.8 R < 0$.
In Row 3, $g''(R) = 100 + 102 R - 384 R^2 - 300 R^3 < 100 + 102 - 384(4/5)^2 < 0$.
Because all six endpoint values are positive, concavity in $R$ implies
$P(\tilde x_L) > 0$ and $P(R) > 0$. Concavity of $P(x)$ in $x$ then forces $P(x) > 0$
for all $x \in [\tilde x_L, R]$, contradicting $P(x) < 0$. This proves
Lemma~\ref{lem:uni-neutral}.
\end{enumerate}
\end{proof}

\subsection{Proof of Proposition 3.7 and Pre- versus Post-Report Separation}\label{app:uni-instance}

\begin{proof}[Proof of Proposition~\ref{prop:uniform-complements}]
For part 1, when $r_i \equiv 0$ for all $i \in N$, we have $\bar\phi_i \equiv 0$,
$V = \mathbb{E}[Y_{\mathbf{1}}] = Q$, and zero commission revenue in every feasible
mechanism. Order sellers so that $P_1 \ge \dots \ge P_n$. Set $U_0 = 1$,
$U_j = \prod_{i=1}^j (1 - P_i)$, and $b_j = P_j U_{j-1} = U_{j-1} - U_j$, so
$Q = \sum_{j=1}^n b_j$. For each $j \in \{1, \dots, n\}$ and any $c \in (0, P_j)$,
displaying $\{1, \dots, j\}$ at uniform fee $c$ inspects up to $j$ items in decreasing
order of $P_i$ and earns $c \sum_{i=1}^j U_{i-1} \le R_+$. Letting $c \uparrow P_j$ and
using $U_{i-1} \ge U_{j-1}$ for $1 \le i \le j$ gives
$R_+ \ge P_j \sum_{i=1}^j U_{i-1} \ge j P_j U_{j-1} = j b_j$. Summing $b_j \le R_+ / j$
over $1 \le j \le n$ yields
$Q \le H_n R_+ \le H_n R_{\mathrm{pre}} \le H_n R_{\mathrm{post}}$. Conversely, for
$\eta \in (0, 1)$, setting $P_i = \eta / i$ for $1 \le i \le n$ gives
$Q = \eta H_n + O_n(\eta^2)$. Posting $c = 0$ earns $0$. At any $c > 0$, only items with
$\eta / i > c$ are inspected, so fewer than $\eta / c$ items are checked and revenue is
below $(\eta / c) c = \eta$. Thus $R_{\mathrm{post}} \le \eta$, and letting
$\eta \downarrow 0$ gives $Q / R_{\mathrm{post}} \to H_n$.

For part 2, let $R = R_{\mathrm{pre}}$ under steerable zero-fee order, and number
sellers as in Appendix~\ref{app:uniform-main} so that $P_1 \ge P_2 \ge \dots \ge P_n$
and $A_i$ is nondecreasing within equal-$P_i$ groups. Define $U'_0 = 1$,
$U'_j = \prod_{i=1}^j(1 - P_i)$, $b_j = P_j U'_{j-1} = U'_{j-1} - U'_j$, and
$Q_j = 1 - U'_j = \sum_{i=1}^j b_i$. These quantities depend only on the sorted fit
probabilities and not on how equal-$P_i$ ties are numbered. For $n = 2$, subadditivity
gives $V \le A_1 + A_2 \le 2 R$, which proves~\eqref{eq:uni-instance}. Assume $n \ge 3$
and set $k = n - 1 \ge 2$.

\emph{Step 1: List inequality.} For each seller $i \in N$ and $c \ge 0$, define
$A_i(c) = \mathbb{E}\big[(c + P_i \bar\phi_i(r_i))_+\big]$,
$\alpha_i = A_i(0) = P_i\,\mathbb{E}[\bar\phi_i(r_i)_+]$, and
$\delta_i = P_i + \alpha_i - A_i(P_i) = P_i\,\mathbb{E}\big[\min\{1, (-\bar\phi_i(r_i))_+\}\big]$.
Here the last equality uses $1 + x_+ - (1 + x)_+ = \min\{1, (-x)_+\}$ for all
$x \in \mathbb{R}$. The function $c \mapsto A_i(c)$ is nondecreasing and $1$-Lipschitz,
and Jensen's inequality with $\mathbb{E}[\bar\phi_i(r_i)] \ge 0$ gives $A_i(c) \ge c$.
Hence every $c \in [0, P_i]$ satisfies $A_i(c) \ge \alpha_i$, $A_i(c) \ge c$, and
$A_i(c) \ge A_i(P_i) - (P_i - c) = \alpha_i + c - \delta_i$. Fix any nonempty subset
$I_0 \subseteq N$ and any $0 < c \le \min_{i \in I_0} P_i$. Order $I_0$ by decreasing
$P_i$, breaking equal-$P_i$ ties in nondecreasing order of $A_i(c)$, and write $h_i$ for
the reach probability of item $i$ along this list. Test prices $c' \uparrow c$ on
$\{i \in I_0 : \hat r_i \ge a_{i,1} \text{ and } c' + P_i \bar\phi_i(\hat r_i) > 0\}$
with downward rounding and envelope commissions~\eqref{eq:envelope-commission}. Applying
the rearrangement inequality within each equal-$P_i$ group just as in
Lemma~\ref{lem:uni-list} yields
\begin{equation}\label{eq:inst-list}
R \ge \sum_{i \in I_0} h_i A_i(c).
\end{equation}

\emph{Step 2: Prefix residuals.} Apply~\eqref{eq:inst-list} to $I_0 = \{1, \dots, j\}$
at $c = P_j$ using $A_i(P_j) \ge P_j$. Since
$\sum_{i \in I_0} h_i = \sum_{i=1}^j U'_{i-1}$ does not depend on tie order and
$U'_{i-1} - U'_{j-1} = \sum_{l=i}^{j-1} b_l$, we obtain
\[
R \ge P_j \sum_{i=1}^j U'_{i-1} = j b_j + P_j \sum_{i=1}^{j-1} i b_i.
\]
Set $e_j = R - j b_j$ for $1 \le j \le n$. Then $e_j \ge 0$, so
$Q_j = \sum_{i=1}^j b_i \le H_j R$, and $e_j \ge P_j b_1 = P_1 P_j$ for every $j \ge 2$.
Write $\Delta_0 = e_2 - P_1 P_2 = R - (2 - P_1) P_2 \ge 0$.
Applying~\eqref{eq:inst-list} to $I_0 = \{1\}$ at $c = P_1$ gives
$\alpha_1 - \delta_1 = A_1(P_1) - P_1 \le R - P_1 = e_1$. Next
apply~\eqref{eq:inst-list} to $I_0 = \{1, 2\}$ at $c = P_2$. Seller $1$ stands first
both when $P_1 > P_2$ and when $P_1 = P_2$, because in the tied case
$A_1(P_2) = A_1 \le A_2 = A_2(P_2)$. Using $A_2(P_2) \ge P_2$ therefore gives
$\delta_1 \le \alpha_1 \le A_1(P_2) \le R - (1 - P_1) P_2 = P_2 + \Delta_0$.

\emph{Step 3: Tail price test.} Set $G_0 = S + Q - V$ and
$s_j = \prod_{i \ne j}(1 - P_i)$ for $1 \le j \le n$. In every realization,
$(L)_+ + Y_{\mathbf{1}} - (1 + L)_+ = \min\{1, (-L)_+\}\mathbf{1}_{\{Y_{\mathbf{1}} = 1\}} \ge 0$.
Restricting to the disjoint single-match events
$\{M_j = 1,\ M_i = 0 \text{ for all } i \ne j\}$ and using independence gives
$G_0 \ge \sum_{j=1}^n s_j \delta_j$. Now apply~\eqref{eq:inst-list} at $c = P_n$ to
$I_0 = N \setminus \{1\}$. Index $N \setminus \{1\}$ in the order of Step 1 as
$2, \dots, n$, so equal-$P_j$ ties in $N \setminus \{1\}$ follow nondecreasing
$A_j(P_n)$. Write $\tilde u = \prod_{i=2}^k(1 - P_i)$, $\tilde v = 1 - P_1$, and
$\tilde h_j = \prod_{2 \le i < j}(1 - P_i)$ for $2 \le j \le n$, with $\tilde h_2 = 1$.
For every $2 \le j \le n$, replacing $1 - P_j$ by $1 - P_n$ gives
$s_j \ge \tilde v \tilde u$. Moreover, $s_n = \tilde v \tilde u \le \tilde u$. For
$2 \le j \le k$, the ordering $P_1 \ge P_j \ge P_n$ gives
$(1 - P_1)(1 - P_n) \le 1 - P_j$, so $s_j \le \tilde u \le \tilde h_j$. Split
$\tilde h_j = (\tilde u - s_j) + (\tilde h_j - \tilde u) + s_j$ into three nonnegative
weights, and bound $A_j(P_n)$ on those three pieces by $\alpha_j$, $P_n$, and
$\alpha_j + P_n - \delta_j$. This gives
\begin{equation}\label{eq:inst-tail}
\begin{aligned}
  R &\ge \sum_{j=2}^n \tilde h_j A_j(P_n) \\
  &\ge \tilde u \sum_{j=2}^n \alpha_j - \sum_{j=2}^n s_j \delta_j + P_n \sum_{j=2}^n (\tilde h_j - \tilde u + s_j) \ge \tilde u \sum_{j=2}^n \alpha_j - \sum_{j=2}^n s_j \delta_j + k b_n + P_2 P_n.
\end{aligned}
\end{equation}
Here the final inequality uses $P_n s_j \ge P_n \tilde v \tilde u = b_n$ and
$\sum_{j=2}^n(\tilde h_j - \tilde u) \ge \tilde h_2 - \tilde u = 1 - \tilde u \ge P_2$.
Every term on the right of~\eqref{eq:inst-tail} is invariant to tie order within
$N \setminus \{1\}$.

\emph{Step 4: Eliminating $Q$.} Under steerable zero-fee order, Lemma~\ref{prop:curve}
gives $S \le R$, while subadditivity gives $S \le \sum_{i=1}^n \alpha_i$. Hence
$S = (1 - \tilde u) S + \tilde u S \le (1 - \tilde u) R + \tilde u \sum_{i=1}^n \alpha_i$.
Combining this with $G_0 \ge s_1 \delta_1 + \sum_{j=2}^n s_j \delta_j$,
$s_1 = \tilde u(1 - P_n)$, and~\eqref{eq:inst-tail} gives
\[
S - G_0 \le (1 - \tilde u) R + \tilde u\big[\alpha_1 - (1 - P_n)\delta_1\big] + R - k b_n - P_2 P_n.
\]
Now use
$\alpha_1 - (1 - P_n)\delta_1 = (\alpha_1 - \delta_1) + P_n \delta_1 \le e_1 + P_n(P_2 + \Delta_0)$,
$(1 - \tilde u) R + \tilde u e_1 = e_1 + (1 - \tilde u) P_1$, and
$(\tilde u - 1) P_2 P_n \le 0$. These bound the right-hand side by
$R + e_1 + (1 - \tilde u) P_1 + \tilde u P_n \Delta_0 - k b_n$. Since
$1 - \tilde u \le \sum_{j=2}^k P_j$, $\tilde u P_n \le 1$, $P_1 P_2 + \Delta_0 = e_2$,
and $P_1 P_j \le e_j$ for $3 \le j \le k$, we obtain
$S - G_0 \le R + \sum_{j=1}^k e_j - k b_n$. Substituting $V = S - G_0 + Q$,
$\sum_{j=1}^k e_j = k R - \sum_{j=1}^k j b_j$, and
$\sum_{j=1}^k j b_j + k b_n = k Q - \sum_{j=1}^{k-1} Q_j$ yields
\[
V \le (k + 1) R - (k - 1) Q + \sum_{j=1}^{k-1} Q_j.
\]
Since $V \le S + Q \le R + Q$, adding $(k - 1)$ times $V \le R + Q$ and dividing by
$k = n - 1$ proves $V \le 2 R + \frac{1}{n - 1}\sum_{j=1}^{n-2} Q_j$. Finally,
$Q_j \le H_j R$ and $\sum_{j=1}^{k-1} H_j = k(H_k - 1)$ give
$2 R + \frac{1}{k}\sum_{j=1}^{k-1} Q_j \le (1 + H_k) R = (1 + H_{n-1}) R$.
\end{proof}
\Needspace{20\baselineskip}
\emph{Market-level separation between $R_{\mathrm{pre}}$ and $R_{\mathrm{post}}$.}
Post-report uniform pricing can strictly outperform pre-report uniform pricing on a
fixed market under every zero-fee regime. Consider $n = 2$ sellers. Seller $1$ has
$P_1 = 1$ and deterministic profit $r_1 = 0$. Seller $2$ has $P_2 = 1 / 10$ and private
profit $r_2 \in \{0, 20\}$ with probability $1/2$ each. Here $\bar\phi_1 \equiv 0$,
$\bar\phi_2(0) = -20$, $\bar\phi_2(20) = 20$, $S = 1$, and $V = 2$. Under pre-report
pricing, posting $c = 0$ earns $R_B = 0$ and $R_S \le S = 1$. Posting $c \ge 1/10$
causes the agent to skip item $2$, so $R_S = 0$ and $R_B \le q \le 1$. At any fixed
$0 < c < 1/10$, displaying item $1$ puts it first, and $P_1 = 1$ ends search after one
request. Omitting item $1$ leaves at most item $2$, so at most one request is ever made.
Thus $R_B \le c$ and $R_S \le S = 1$, giving $\Pi \le 1 + c < 1.10$. Displaying $\{2\}$
at commission $20$ when $\hat r_2 \ge 20$ and $\{1\}$ otherwise approaches $1.10$ as
$c \uparrow 1/10$, so $R_{\mathrm{pre}} = 1.10$ under all four regimes. Under
post-report pricing, keep the same display and commission rule, post
$c = 1/10 - \varepsilon$ when $\hat r_2 \ge 20$, and post $c = 1 - \varepsilon$ when
$\hat r_2 < 20$. Seller $2$'s sale probability is unchanged, and expected revenue
approaches $\frac{1}{2}(2.10) + \frac{1}{2}(1) = 1.55$ as $\varepsilon \downarrow 0$. To
prove $R_{\mathrm{post}} \le 1.55$, evaluate any feasible mechanism at truthful reports
using ex post individual rationality. When $r_2 = 0$, commissions vanish and expected
request payments are at most $1$. When $r_2 = 20$, posting $c \ge 1/10$ skips item $2$
for revenue at most $1$, and posting $c = 0$ earns at most $0.1 \times 20 = 2$. Posting
$0 < c < 1/10$ triggers at most one request and at most $2$ in expected commission,
giving below $2.10$. Averaging over $r_2 \in \{0, 20\}$ yields
$R_{\mathrm{post}} = 1.55 > 1.10 = R_{\mathrm{pre}}$ under every zero-fee regime.

\Needspace{10\baselineskip}
\setcounter{equation}{0}
\renewcommand{\theequation}{\thesection.\arabic{equation}}
\renewcommand{\theHequation}{app.\thesection.\arabic{equation}}

\section{Proofs and Technical Details for Section 4}\label{app:neutral}

\subsection{Proofs for Section 4.1}\label{app:neutral-display}

\begin{proof}[Proof of Proposition~\ref{prop:neutral}]
Let $\mathcal{D} = \{F : F \subseteq N\}$ be the finite family of all subsets of $N$, with
null option $D_\emptyset = \emptyset$. Set buyer-side payments to $b(F) = 0$, and define sale
probabilities $x_i(F)$ by~\eqref{eq:integral}. Because $P_j > 0$ for every $j \in N$, we have
$x_j(F) > 0$ if and only if $j \in F$. Hence $\mathcal{D}(E) = \{F : F \subseteq E\}$ for
every eligible set $E \subseteq N$. Equip $\mathcal{D}$ with a strict total order $\succ$ that
prefers smaller cardinality $|F|$ first and breaks equal-cardinality ties lexicographically by
sorted seller labels. Select the $\succ$-first maximizer $F^*(\hat r)$ of
$\Phi_{\bar\phi(\hat r)}(F)$ over $F \subseteq E(\hat r)$, and charge the envelope
commissions~\eqref{eq:envelope-commission}. By Lemma~\ref{lem:menu}, this yields a feasible
deterministic-display mechanism with expected revenue~\eqref{eq:neutral-opt}. Moreover, part 2
of Lemma~\ref{lem:menu} implies that no feasible mechanism under neutral free search, even one
that randomizes over subsets, can exceed~\eqref{eq:neutral-opt}.

It remains to verify that $F^*(\hat r)$ never includes an eligible seller with nonpositive
ironed virtual profit. Fix $\hat r \in \mathbb{R}_+^n$, write $w_i = \bar\phi_i(\hat r_i)$ for
$i \in E(\hat r)$, and take any subset $F \subseteq E(\hat r)$. Let
$F_+ = \{i \in F : w_i > 0\}$ be the positive-weight subset of $F$. Consider any fit
realization $M \in \{0, 1\}^n$. If $N_{F_+} = 0$, the integrand of $\Phi_w(F_+)$
in~\eqref{eq:display} equals $0$, whereas every fitting item in $F$ has $w_i \le 0$ so the
integrand of $\Phi_w(F)$ is at most $0$. If instead $N_{F_+} = k_1 \ge 1$ with positive weight
sum $W_+ > 0$ and $N_{F \setminus F_+} = k_2 \ge 0$ with nonpositive weight sum $W_- \le 0$,
then $(W_+ + W_-) / (k_1 + k_2) \le W_+ / (k_1 + k_2) \le W_+ / k_1$. Taking expectations over
$M$ gives $\Phi_w(F_+) \ge \Phi_w(F)$. Whenever $F \ne F_+$, we have $|F_+| < |F|$ so
$F_+ \succ F$, which rules out $F$ as the $\succ$-first maximizer. Thus $F^*(\hat r)$ always
maximizes $\Phi_{\bar\phi(\hat r)}$ over subsets of
$\{i \in E(\hat r) : \bar\phi_i(\hat r_i) > 0\}$.
\end{proof}

\begin{proof}[Proof of Lemma~\ref{lem:dominance}]
For the first claim, take $F \subseteq F' \subseteq N$ and $i \in F$. Every rival
$j \in F' \setminus F$ satisfies $1 - P_j u \in [0, 1]$ for all $u \in [0, 1]$, so
$\Gamma_{F \setminus \{i\}}(u) \ge \Gamma_{F' \setminus \{i\}}(u)$ on $[0, 1]$, and
integrating~\eqref{eq:integral} yields $x_i(F) \ge x_i(F')$.

For the second claim, fix any subset $G \subseteq N$ and let $A_G$ denote the realized average
weight $\big(\sum_{k \in G} w_k M_k\big) / N_G$ when $N_G > 0$, setting $A_G = 0$ when
$N_G = 0$. Take any seller $j \notin G$. When $M_j = 0$, the realized average of
$G \cup \{j\}$ equals $A_G$. When $M_j = 1$, adding $w_j$ changes the realized average from
$0$ to $w_j = (w_j - A_G) / (1 + N_G)$ if $N_G = 0$, and from $A_G$ to
$(N_G A_G + w_j) / (1 + N_G) = A_G + (w_j - A_G) / (1 + N_G)$ if $N_G \ge 1$. Because $M_j$ is
independent of $(A_G, N_G)$, taking expectations gives
\begin{equation}\label{eq:neutral-marginal}
\Phi_w(G \cup \{j\}) - \Phi_w(G) = P_j\,\mathbb{E}\!\left[\frac{w_j - A_G}{1 + N_G}\right].
\end{equation}
Now fix a linear extension $\pi$ of the strict dominance partial order that places every
dominator ahead of the sellers it dominates. Among all subsets $F \subseteq N$ maximizing
$\Phi_w(F)$, choose one minimizing the rank sum $\sum_{i \in F} \pi(i)$. Suppose for
contradiction that $F$ omits some seller $j \notin F$ that dominates a member $i \in F$, so
$\pi(j) < \pi(i)$. Set $G = F \setminus \{i\}$, so $i \notin G$ and $j \notin G$. Optimality
of $F = G \cup \{i\}$ gives $\Phi_w(G \cup \{i\}) - \Phi_w(G) \ge 0$. Since $P_i > 0$,
identity~\eqref{eq:neutral-marginal} implies
$\mathbb{E}\big[(w_i - A_G) / (1 + N_G)\big] \ge 0$. Because $w_j \ge w_i$ and
$P_j \ge P_i > 0$, both factors in~\eqref{eq:neutral-marginal} are nonnegative and weakly
larger for $j$ than for $i$, so $\Phi_w(G \cup \{j\}) \ge \Phi_w(G \cup \{i\}) = \Phi_w(F)$.
Thus $G \cup \{j\}$ is also optimal and has a strictly smaller rank sum than $F$, a
contradiction. Hence $F$ is dominance-closed.
\end{proof}

\begin{proof}[Proof of Proposition~\ref{prop:width}]
Under the dominance partial order, every dominance-closed subset $F \subseteq N$ is uniquely
determined by its minimal elements $A \subseteq F$. Here $A$ consists of all members $i \in F$
that do not dominate any other member of $F$. Those minimal elements are pairwise
incomparable, so $|A| \le d$. Conversely, any antichain $A \subseteq N$ generates the
dominance-closed set
$\mathrm{cl}(A) = \{j \in N : j \in A \text{ or } j \text{ dominates some } i \in A\}$.
Precompute the pairwise dominance relation in $O(n^2)$ operations. Then enumerate all
antichains by depth-first search in increasing label order, adding only sellers incomparable
to all current members. Including the empty antichain, this search visits at most
$\sum_{r=0}^d \binom{n}{r} \le (n + 1)^d$ antichains. At each visited antichain $A$, forming
$\mathrm{cl}(A)$ takes $O(n d)$ operations. Evaluating $\Phi_w(\mathrm{cl}(A))$ via
term-by-term polynomial expansion of $\Gamma_{\mathrm{cl}(A) \setminus \{i\}}(u)$
in~\eqref{eq:integral} takes $O(n^3)$ arithmetic operations. By Lemma~\ref{lem:dominance}, at
least one visited closure is optimal, so total runtime is $O(n^3 (n + 1)^d)$. Finally, any two
sellers sharing the same weight or the same fit probability are comparable under dominance,
because ties in both coordinates are ordered by label. If either coordinate takes at most $K$
distinct values, the pigeonhole principle implies $d \le K$.
\end{proof}

\Needspace{4\baselineskip}
\subsection{Proofs for Section 4.2}\label{app:neutral-prefix}

\begin{proof}[Proof of the lower bound in~\eqref{eq:prefix-joint}]
Fix $0 < q \le Q < 1$ and any comparison display $F \subseteq N$ with $q_F = q$. Because
$Q = q_N < 1$, every seller $j \in N$ has $P_j < 1$ and finite $s_j = -\log(1 - P_j)$. Write
$Z = \Lambda(F) = -\log(1 - q)$, $T = \Lambda(N \setminus F) = \log\frac{1 - q}{1 - Q} \ge 0$,
$k = \min\{T, 2 q / (2 - q)\}$, and $c = C(q, Q)$. If $T = 0$, then $q = Q$, $F = N = [n]$ is
already a prefix, and $C(Q, Q) = 1$. If $T \ge 2 q / (2 - q)$, then $k = 2 q / (2 - q)$ and
$g(k) = k \psi(k)$ imply $(1 - q / 2) g(k) = q \psi(k)$. Substituting this
into~\eqref{eq:prefix-joint} reduces $C(q, Q)$ to $g(k) / q = C(q)$, which holds
by~\eqref{eq:prefix-single}. Assume therefore that $0 < T < 2 q / (2 - q)$, so $k = T$.

We first verify that $g(T) \le c q \le q$, so defining $x > 0$ by $g(x) = c q$ satisfies
$T \le x \le Z \le \Lambda(N)$. Multiplying $c q \ge g(T)$ by the positive denominator
$1 - q / 2 + D(T) q$ and canceling $D(T) q g(T)$ reduces $c q \ge g(T)$ to
$q \psi(T) \ge (1 - q / 2) g(T)$, which rearranges to $2 q / (2 - q) \ge T$ and holds
strictly. For $c \le 1$, set $q_0 = 2 T / (2 + T) \in (0, q)$. Because $D(T) > 1 / 2$ for
$T > 0$, the denominator $1 + q\big(D(T) - 1 / 2\big)$ increases strictly with $q$. Replacing
$q$ by $q_0 < q$ in the denominator of~\eqref{eq:prefix-joint}, using $g(T) = T \psi(T)$, and
canceling $1 + T D(T) > 0$ yields
\[
c < \frac{\psi(T)\big[1 + T D(T)\big]}{2\big[1 + T D(T)\big] / (2 + T)} = \psi(T) + \frac{g(T)}{2} = K(T) < K(0) = 1.
\]
Hence $c < 1$ and $T < x < Z$.

Construct the fractional prefix $D_x$ as in Section~\ref{sec:prefix}, with boundary index
$\ell$ and $q(D_x) = g(x) = c q$. Fix any seller $i \in F$ with $i < \ell$, and write
$s = s_i < x$ and $F' = F \setminus \{i\}$. In $D_x$, seller $i$'s competitors have total
log-failure weight $x - s$, of which at most $T = \Lambda(N \setminus F)$ comes from outside
$F'$. Thus the competitors common to $D_x$ and $F'$ have total log-failure weight at least
$z := (x - s - T)_+$ in $D_x$. For any $a, b \ge 0$ and $u \in [0, 1]$, we have
\[
1 - g(a + b) u - \big(1 - g(a) u\big)\big(1 - g(b) u\big) = g(a) g(b) u(1 - u) \ge 0.
\]
Splitting at most one common competitor into two pieces of log-failure weights summing to its
original weight therefore only lowers the product kernel. Extract in this way a probability
vector $E$ of common competitors with $\Lambda(E) = z$ that is coordinatewise dominated by
$F'$ after zero-padding. Then bound the remaining competitors in $D_x$ of total weight
$t := x - s - z$ by $e^{-t u}$ as in~\eqref{eq:prefix-lower}. Then seller $i$'s kernel in
$D_x$ is at least $e^{-t u} \Gamma_E(u)$.

For any probability vector $A \in [0, 1)^m$, set $b_A = 1 - \Gamma_A(1)$ and
$\Delta_A(u) = 1 - b_A u - \Gamma_A(u)$ for $u \in [0, 1]$. Because $\Gamma''_A(u)$ is a sum
of nonnegative terms, $\Gamma_A$ is convex on $[0, 1]$, so $\Delta_A(u) \ge 0$. Moreover,
whenever $b_A > 0$, the ratio $\Delta_A(u) / b_A$ is nondecreasing in each coordinate $p$ of
$A$. Indeed, holding the product of the other coordinates fixed at $\Gamma_0(u)$,
differentiating $\frac{1 - (1 - p u)\Gamma_0(u)}{1 - (1 - p)\Gamma_0(1)} - u$ with respect to
$p$ gives a positive multiple of $1 - u + u / \Gamma_0(1) - 1 / \Gamma_0(u)$. That factor is
nonnegative because $-\log \Gamma_0(u)$ is convex on $[0, 1]$. Consequently,
$1 / \Gamma_0(u) = \exp(-\log \Gamma_0(u))$ is convex and bounded above by its chord through
$u = 0$ and $u = 1$.

Write $b = b_{F'} = g(Z - s)$. Since $g(x) = c\,g(Z)$ with $c < 1$,
identity~\eqref{eq:prefix-identity} gives $b_E = g(z) \le g(x - s) \le c b$. Coordinatewise
dominance of $E$ by $F'$ then yields
$\Delta_E(u) \le (b_E / b)\Delta_{F'}(u) \le c\,\Delta_{F'}(u)$ when $b_E > 0$, and
$\Delta_E(u) = 0 \le c\,\Delta_{F'}(u)$ when $b_E = 0$. Using $e^{-t u} \le 1$, we obtain
$c\,\Delta_{F'}(u) - e^{-t u}\Delta_E(u) \ge (c - e^{-t u} c)\Delta_{F'}(u) \ge 0$.
Substituting $\Gamma_E(u) = 1 - g(z) u - \Delta_E(u)$ and
$\Gamma_{F'}(u) = 1 - b u - \Delta_{F'}(u)$, and using
$\int_0^1 u e^{-t u}\,du = e^{-t} D(t)$, gives
\begin{equation}\label{eq:shared-kernel}
\begin{aligned}
  \frac{x_i(D_x) - c\,x_i(F)}{P_i} &\ge \int_0^1 \big[e^{-t u}\Gamma_E(u) - c\,\Gamma_{F'}(u)\big]\,du \\
  &\ge \psi(t) - g(z) e^{-t} D(t) - c\left(1 - \frac{b}{2}\right) =: B(s).
\end{aligned}
\end{equation}
At $s = 0$, we have $z = x - T > 0$, $t = T$, $b = q$, and
$e^{-T} g(x - T) = e^{-T} - e^{-x} = c q - g(T)$. Substituting~\eqref{eq:prefix-joint} at
$k = T$ gives $B(0) = \psi(T) - (c q - g(T)) D(T) - c(1 - q / 2) = 0$. On $[0, x - T)$ we have
$t = T$ and $z = x - T - s$, whereas on $(x - T, x]$ we have $z = 0$ and $t = x - s$.
Differentiating on each open subinterval gives the same formula
\[
B'(s) = e^{-(x - s)} D(t) - \frac{c}{2} e^{-(Z - s)} \ge 0,
\]
because $x < Z$, $D(t) \ge 1 / 2$, and $c < 1$. By continuity at $s = x - T$, we conclude that
$B(s) \ge B(0) = 0$ for all $s \in [0, x]$. Thus $x_i(D_x) \ge c\,x_i(F)$ for every $i \in F$
with $i < \ell$, while $\pi_m(D_x) = c q \ge c\,\pi_m(F)$ for all $m \ge \ell$. Summing by
parts in~\eqref{eq:prefix-layers} yields $\mathrm{TOP}_w \ge \Phi_w(D_x) \ge c\,\Phi_w(F)$.
\end{proof}

\begin{proof}[Proof of Corollary~\ref{cor:sparse}]
By~\eqref{eq:prefix-single},
$\sup_{q_N = Q}(1 - \mathrm{OPT}_w / S_w) = 1 - \psi(Q) = 1 - (1 - e^{-Q}) / Q = Q / 2 + O(Q^2)$
as $Q \downarrow 0$. For the second expansion, fix $Q \in (0, 1)$, write $q = \alpha Q$ with
$\alpha \in (0, 1]$, and set $b = \min\{\alpha, 1 - \alpha\} \in [0, 1/2]$. Uniformly over
$\alpha \in (0, 1]$, we have $T = \log\frac{1 - \alpha Q}{1 - Q} = (1 - \alpha) Q + O(Q^2)$
and $2 q / (2 - q) = \alpha Q + O(Q^2)$, so $k = \min\{T, 2 q / (2 - q)\} = b Q + O(Q^2)$.
Expanding $\psi(k) = 1 - k / 2 + k^2 / 6 + O(k^3)$, $D(k) = 1 / 2 + k / 6 + O(k^2)$, and
$g(k) = k - k^2 / 2 + O(k^3)$ gives $\psi(k) + D(k) g(k) = 1 + k^2 / 12 + O(Q^3)$ in the
numerator of~\eqref{eq:prefix-joint} and $1 - q / 2 + D(k) q = 1 + q k / 6 + O(Q^3)$ in the
denominator. Consequently, uniformly over $\alpha \in (0, 1]$,
\[
1 - C(\alpha Q, Q) = \frac{2 q k - k^2}{12} + O(Q^3) = \frac{2 \alpha b - b^2}{12}\,Q^2 + O(Q^3).
\]
The coefficient $(2 \alpha b - b^2) / 12$ equals $\alpha^2 / 12$ for $\alpha \in (0, 1/2]$ and
$(1 - \alpha)(3 \alpha - 1) / 12$ for $\alpha \in [1/2, 1]$. It attains its unique maximum on
$(0, 1]$ at $\alpha = 2 / 3$, where $(1 - 2/3)(2 - 1) / 12 = 1 / 36$. Taking the supremum over
$q \in (0, Q]$ in Theorem~\ref{thm:prefix} yields
$\sup_{q_N = Q}(1 - \mathrm{TOP}_w / \mathrm{OPT}_w) = \sup_{\alpha \in (0, 1]}(1 - C(\alpha Q, Q)) = Q^2 / 36 + O(Q^3)$.
\end{proof}

\begin{proof}[Proof of Proposition~\ref{prop:certificates}]
Assume $\bar p := \max_{i \in N} P_i \le 0.85 < 1$, and set $\alpha = -\log(1 - \bar p) > 0$
and $z = \Lambda(F^*) > 0$. For any $u \in [0, 1]$, the function
$s \mapsto \log(1 - u + u e^{-s})$ has second derivative
$u(1 - u) e^{-s} / (1 - u + u e^{-s})^2 \ge 0$, so it is convex on $[0, \alpha]$ and bounded
above by its chord $\frac{s}{\alpha}\log(1 - g(\alpha) u)$ connecting $s = 0$ and
$s = \alpha$. In $F^*$, every seller $i \in F^*$ has $s_i \in (0, \alpha]$, and its
competitors in $F^* \setminus \{i\}$ have total log-failure weight $z - s_i$. Multiplying
those chord bounds over $F^* \setminus \{i\}$ and integrating~\eqref{eq:integral} gives
$x_i(F^*) \le P_i\,d_\alpha(z - s_i)$, where for every $t \ge 0$,
\[
d_\alpha(t) := \int_0^1 \big(1 - g(\alpha) u\big)^{t / \alpha}\,du = \frac{\alpha}{g(\alpha)} \cdot \frac{1 - e^{-(t + \alpha)}}{t + \alpha} = \frac{\psi(t + \alpha)}{\psi(\alpha)}.
\]
By Hölder's inequality on $\psi(t) = \int_0^1 e^{-t u}\,du$, the function
$t \mapsto \log \psi(t)$ is convex on $[0, \infty)$. Log-convexity implies that
$t \mapsto \psi(t + \alpha) / \psi(t)$ is nondecreasing on $[0, \infty)$, so
$d_\alpha(z) = \psi(z + \alpha) / \psi(\alpha) \ge \psi(z)$ since $z > 0$ and $\psi(0) = 1$.
Define $x = g(z) / d_\alpha(z) > 0$. Because $d_\alpha(z) \ge \psi(z) = g(z) / z$, we have
$x \le z \le \Lambda(N)$. Moreover, since $z + \alpha > x$, log-convexity of $\psi$ implies
that $s \mapsto \psi(x - s) / \psi(z + \alpha - s)$ is nondecreasing on $[0, x]$. For every
seller $i \in F^*$ before the boundary of $D_x$, we therefore obtain
\[
\frac{\psi(x - s_i)}{d_\alpha(z - s_i)} = \frac{\psi(\alpha)\,\psi(x - s_i)}{\psi(z + \alpha - s_i)} \ge \frac{\psi(\alpha)\,\psi(x)}{\psi(z + \alpha)} = \frac{\psi(x)}{d_\alpha(z)} = \frac{g(x)}{g(z)} =: c,
\]
where the last equality uses $x = g(z) / d_\alpha(z)$ and $\psi(x) = g(x) / x$. Because
$\pi_m(D_x) = g(x) = c\,g(z) \ge c\,\pi_m(F^*)$ at and beyond the
boundary,~\eqref{eq:prefix-layers} and~\eqref{eq:prefix-lower} yield
$\mathrm{TOP}_w \ge \Phi_w(D_x) \ge c\,\mathrm{OPT}_w$.

To bound $c$ below, define $b(t) = \frac{1}{2}\coth(t / 2) - 1 / t$ for $t > 0$. Using
$g(z + \alpha) = g(z) + g(\alpha) - g(z) g(\alpha)$ gives
\[
\frac{z}{x} - 1 = \frac{z\,\psi(z + \alpha)}{g(z)\,\psi(\alpha)} - 1 = \frac{\alpha z}{\alpha + z}\big[b(\alpha) + b(z)\big] \le \frac{\alpha z}{12}.
\]
Here $b(t) \le t / 12$ rearranges at $u = t / 2 > 0$ to
$(3 + u^2)\sinh u - 3 u \cosh u \ge 0$, which holds because the left-hand side vanishes at
$u = 0$ and has derivative $u(u \cosh u - \sinh u) \ge 0$. Write $v = z - x \ge 0$.
Substituting $z = x + v$ into $v / x \le \alpha z / 12$ gives
$(12 - \alpha x) v \le \alpha x^2$, which rearranges upon adding $\frac{1}{2}\alpha x^2 v$ to
$\big[12 - \alpha x(1 - x / 2)\big] v \le \alpha x^2(1 + v / 2)$. Because
$x(1 - x / 2) \le 1 / 2$ and $\alpha \le -\log(0.15) < 1.9$, we have
$12 - \alpha x(1 - x / 2) \ge 12 - \alpha / 2 > 0$. Also $(1 + v / 2) e^{-v} \ge 1 - v / 2$
implies $g(v) \le v / (1 + v / 2)$. Dividing by
$\big[12 - \alpha x(1 - x / 2)\big](1 + v / 2) > 0$ and substituting into
$(1 - c) / c = g(v) / (e^x - 1)$ yields
\begin{equation}\label{eq:cert-bound}
\frac{1 - c}{c} \le \frac{\alpha}{12 - \alpha x(1 - x / 2)} \cdot \frac{x^2}{e^x - 1}.
\end{equation}
Let $E_8(t) = \sum_{j=0}^8 t^j / j! < e^t$ for $t > 0$. Direct rational arithmetic gives
$E_8(11 / 12) > 5 / 2$, $E_8(19 / 10) > 20 / 3$, $E_8(199 / 125) > 250 / 51$, and
$E_8(7 / 5) > 101 / 25$. Differentiating $x^2 / (e^x - 1)$ shows that it increases up to the
unique positive root $x_*$ of $x = 2 g(x)$ and decreases thereafter. Because
$e^{199/125} > E_8(199 / 125) > 250 / 51 = 2 / (2 - 199 / 125)$, we have $x_* > 199 / 125$, so
$\max_{x > 0} x^2 / (e^x - 1) = x_*(2 - x_*) < (199 / 125)(51 / 125) < 13 / 20$. For
$x \le 7 / 5$, monotonicity and $E_8(7 / 5) > 101 / 25$ sharpen this bound to
$(7 / 5)^2 / (76 / 25) = 49 / 76 < 129 / 200$. If $\bar p \le 0.60$, then
$e^{11/12} > 5 / 2 = 1 / (1 - 0.60)$ gives $\alpha < 11 / 12$, and~\eqref{eq:cert-bound}
yields
$(1 - c) / c < \frac{11/12}{12 - 11/24} \cdot \frac{13}{20} = \frac{143}{2770} < \frac{1}{19}$,
so $c > 0.95$. If $\bar p \le 0.85$, then $e^{19/10} > 20 / 3 = 1 / (1 - 0.85)$ gives
$\alpha < 19 / 10$. On $x \le 7 / 5$, using $x(1 - x / 2) \le 1 / 2$ and $129 / 200$
in~\eqref{eq:cert-bound} gives $(1 - c) / c < 2451 / 22100 < 1 / 9$. On $x \ge 7 / 5$, we have
$x(1 - x / 2) \le (7 / 5)(3 / 10) = 21 / 50$, and using $13 / 20$ in~\eqref{eq:cert-bound}
gives $(1 - c) / c < 1235 / 11202 < 1 / 9$. Hence $c > 0.90$ in both cases.
\end{proof}

\begin{proof}[Proof of Proposition~\ref{prop:prefix-dsic}]
Fix seller $i \in N$ and rival reports $\hat r_{-i} \in \mathbb{R}_+^{n-1}$. Under the
best-prefix mechanism, seller $i$'s weight $w_i(b)$ vanishes whenever $b < a_{i,1}$ or
$\bar\phi_i(b) \le 0$, and equals $\bar\phi_i(\lfloor b \rfloor_i) > 0$ otherwise. Thus
$w_i(\cdot)$ follows downward rounding and is nondecreasing and constant on every ironing
block of $\bar\phi_i$. Whenever $w_i(b) = 0$, seller $i$ is excluded and
$x_i(b, \hat r_{-i}) = 0$. If two reports $b, b'$ yield the same weight $w_i(b) = w_i(b')$,
the sorted positive-weight list, all prefix values, and subset tie-breaking are identical, so
$x_i(b, \hat r_{-i}) = x_i(b', \hat r_{-i})$. Now take $b' > b \ge a_{i,1}$ with
$w'_i := w_i(b') > w_i(b) =: w_i > 0$, holding rival weights $w_{-i}$ fixed. Let $\mathcal{P}$
and $\mathcal{P}'$ denote the prefix families of the positive-weight lists at $w_i$ and
$w'_i$. Let $F \in \mathcal{P}$ and $F' \in \mathcal{P}'$ be the chosen prefixes. If
$i \notin F$, then $x_i(F) = 0 \le x_i(F')$. Assume $i \in F$, and let $m = |F|$. Raising
seller $i$'s weight moves $i$ weakly earlier in the positive-weight list without reordering
the other positive-weight sellers. Since seller $i$ already belonged to the first $m$
positions, moving $i$ forward only permutes those first $m$ positions. The first $m$ sellers
of the new list still form $F$, so $F \in \mathcal{P}'$. Now distinguish two cases for $F'$.
If $F' \in \mathcal{P}$, then both $F$ and $F'$ were available at both reports, and adding
$\Phi_{(w_i, w_{-i})}(F) \ge \Phi_{(w_i, w_{-i})}(F')$ to
$\Phi_{(w'_i, w_{-i})}(F') \ge \Phi_{(w'_i, w_{-i})}(F)$ yields
$(w'_i - w_i)\big(x_i(F') - x_i(F)\big) \ge 0$, so $x_i(F') \ge x_i(F)$. If instead
$F' \in \mathcal{P}' \setminus \mathcal{P}$, then $F'$ must contain seller $i$ and terminate
strictly before $i$'s old position, so $F' \subseteq F$, and Lemma~\ref{lem:dominance} gives
$x_i(F') \ge x_i(F)$. By Lemmas~\ref{lem:envelope} and~\ref{lem:ironing}, the best-prefix
mechanism is feasible and earns $R_{\mathrm{prefix}} = \mathbb{E}_r[\mathrm{TOP}_{w(r)}]$. On
each support profile $r$, let $N_+(r) = \{i \in N : w_i(r_i) > 0\}$. If $N_+(r) = \emptyset$,
then $\mathrm{TOP}_{w(r)} = \mathrm{OPT}_{w(r)} = S_{w(r)} = 0$. If $N_+(r) \ne \emptyset$,
then $q_{N_+(r)} \le Q$ and $q^*(r) \le q_{N_+(r)} \le Q$. Apply Theorem~\ref{thm:prefix} and
Proposition~\ref{prop:certificates} on $N_+(r)$ using monotonicity of $C$ and $\psi$. This
yields $\mathrm{TOP}_{w(r)} \ge C(Q)\,\mathrm{OPT}_{w(r)}$,
$\mathrm{TOP}_{w(r)} \ge \psi(Q)\,S_{w(r)}$, and both individual-probability bounds pointwise.
Taking expectations over $r$ proves~\eqref{eq:prefix-revenue} and both certificates.

Finally, consider full positive-score admission, which displays
$N_+(\hat r) = \{i \in E(\hat r) : \bar\phi_i(\hat r_i) > 0\}$ and
charges~\eqref{eq:envelope-commission}. For fixed $\hat r_{-i}$, seller $i$ is withheld until
$\hat r_i \ge a_{i,1}$ and $\bar\phi_i(\hat r_i) > 0$, and once admitted faces the fixed rival
set $N_+(\hat r) \setminus \{i\}$. Thus $x_i(\cdot, \hat r_{-i})$ is a two-level nondecreasing
step function constant on ironing blocks. By Lemmas~\ref{lem:envelope} and~\ref{lem:ironing},
the mechanism is feasible and earns $\mathbb{E}_r\big[\Phi_{w(r)}(N_+(r))\big]$. Because
$1 + N_{N_+(r) \setminus \{i\}} \le |N_+(r)| \le n$, equation~\eqref{eq:integral} gives
$x_i(N_+(r)) \ge P_i / n$ for every $i \in N_+(r)$, so
$\Phi_{w(r)}(N_+(r)) \ge \frac{1}{n}\sum_{i \in N_+(r)} P_i w_i(r_i) \ge \frac{1}{n} S_{w(r)} \ge \frac{1}{n} \mathrm{OPT}_{w(r)}$.
Averaging over $r$ gives revenue at least $R_{\mathrm{neu}} / n$. For tightness, set $P_i = 1$
for all $i \in N$ with deterministic profits $r_1 = 1$ and
$r_2 = \dots = r_n = \eta \in (0, 1)$. Then $R_{\mathrm{neu}} = 1$ by displaying $\{1\}$
alone, whereas full positive-score admission displays all $n$ sellers and earns
$\big(1 + (n - 1)\eta\big) / n \to 1 / n$ as $\eta \downarrow 0$.
\end{proof}

\begin{proof}[Proof of Theorem~\ref{thm:common-cutoff}]
Consider first static common-threshold policies that may break ties at equality using
predetermined labels or independent coins. For the lower bound, it suffices to exhibit a
deterministic cutoff $(t, k)$ in the fixed label order $1, 2, \dots, n$. Cutoff $(t, k)$
accepts item $i$ when $Y_i > t$, and also accepts $Y_i = t$ when $i \le k$. Suppose first that
$P_0 := \prod_{i=1}^n \Pr(Y_i = 0) \ge e^{-1}$. Using the strict threshold $Y_i > 0$
corresponds to $t = 0$ and $k = 0$. The independent passing events $\{Y_i > 0\}$ have total
log-failure weight $\Lambda = -\log P_0 \le 1$. Conditional on $Y_i > 0$, item $i$'s rivals
fail to pass with total weight $\Lambda - s_i \le 1$. By~\eqref{eq:prefix-lower}, item $i$
precedes all other passing items with probability at least
$\psi(\Lambda - s_i) \ge \psi(1) = 1 - e^{-1}$. Summing over $1 \le i \le n$ gives
$\mathrm{ONE} \ge (1 - e^{-1})\sum_{i=1}^n \mathbb{E}[Y_i] \ge (1 - e^{-1})\,\mathrm{PRO}$.

Suppose instead that $\prod_{i=1}^n \Pr(Y_i = 0) < e^{-1}$. Because
$u \mapsto \prod_{i=1}^n \Pr(Y_i < u)$ is nondecreasing, left-continuous, and tends to $1$ as
$u \to \infty$, setting
$t = \sup\big\{u > 0 : \prod_{i=1}^n \Pr(Y_i < u) \le e^{-1}\big\} > 0$ yields
$\prod_{i=1}^n \Pr(Y_i < t) \le e^{-1} \le \prod_{i=1}^n \Pr(Y_i \le t)$. Enabling equality
$Y_j = t$ along $j = 1, \dots, n$ one label at a time steps this joint failure probability
down across $e^{-1}$ at some boundary label $\ell \in \{1, \dots, n\}$. Accepting $Y_\ell = t$
with an appropriate coin probability $\rho \in [0, 1]$ produces exact joint failure
probability $e^{-1}$ and total log-failure weight $1$. Every accepted item now pays at least
$t$, and a sale occurs with probability $1 - e^{-1} = g(1)$. Moreover, conditional on
$Y_i > t$, item $i$ passes with certainty and wins with probability at least $\psi(1)$
by~\eqref{eq:prefix-lower}. Separating the base value $t$ from the positive excess
$(Y_i - t)_+$ yields expected return at least
\[
t\,g(1) + \psi(1)\sum_{i=1}^n \mathbb{E}\big[(Y_i - t)_+\big] = (1 - e^{-1})\left(t + \sum_{i=1}^n \mathbb{E}\big[(Y_i - t)_+\big]\right) \ge (1 - e^{-1})\,\mathrm{PRO}.
\]
Because this boundary-coin policy mixes the two deterministic cutoffs $(t, \ell - 1)$ and
$(t, \ell)$, at least one of those two deterministic label rules achieves at least
$(1 - e^{-1})\,\mathrm{PRO}$. Since $\mathrm{SEP} \le \mathrm{PRO}$, we also have
$\mathrm{ONE} \ge (1 - e^{-1})\,\mathrm{SEP}$.

For tightness of $1 - e^{-1}$, set $v = D(1) = e - 2 > 0$. Let item $1$ equal $v + 1 / p$ with
probability $p$ and $v$ with probability $1 - p$. Let items $2, \dots, m + 1$ take $m$
distinct positive values inside $(v, v + \eta)$ independently with probability $g(d)$ each,
and $0$ otherwise. Take $p, d, \eta \downarrow 0$ with $m d \to \infty$. The personalized
static policy that accepts item $1$ at threshold $v$ and rejects all other items earns
$p(v + 1 / p) + (1 - p) v = 1 + v$, so $\mathrm{SEP} \ge 1 + v$, while
$\mathrm{PRO} \le 1 + v + \eta$. Now consider any common-threshold rule, even with independent
coins at equality. Because all positive support values are distinct across items, randomizing
at any single support value mixes deterministic thresholds. Any threshold accepting $v$ also
accepts every positive realization of items $2, \dots, m + 1$. By~\eqref{eq:prefix-binomial},
the excess $1 / p$ of $v + 1 / p$ above $v$ then contributes at most
$\frac{d}{g(d)}\psi((m + 1) d) = o(1)$ in expectation. Such a threshold therefore earns at
most $v + \eta + o(1) < (1 - e^{-1})(1 + v) + o(1)$. Any deterministic rule rejecting $v$
admits at most some $j \in \{0, \dots, m\}$ positive values in $(v, v + \eta)$ together with
$v + 1 / p$. Uniformly over $0 \le j \le m$, its expected return is at most
\[
\frac{d}{g(d)}\,\psi\big((j + 1) d\big) + (v + \eta)\big(g(j d) + p\big) \le \psi(j d) + v\,g(j d) + O(p + d + \eta).
\]
Since $(\psi + v g)'(t) = e^{-t}[v - D(t)]$ and $D$ increases strictly on $[0, \infty)$, the
function $t \mapsto \psi(t) + v g(t)$ attains its maximum $(1 - e^{-1})(1 + v)$ at $t = 1$.
Hence $\mathrm{ONE} / \mathrm{SEP} \le \mathrm{ONE} / (1 + v) \le 1 - e^{-1} + o(1)$.

Now require all realizations equal to the common threshold to be accepted together or rejected
together. Choosing the strict threshold $Y_i > t := \mathrm{PRO} / 2$ gives joint failure
probability $P_0 := \prod_{i=1}^n \Pr(Y_i \le t)$. Conditional on $Y_i > t$, all other items
fail to pass with probability at least $P_0$, so item $i$ wins with probability at least
$P_0$. Separating the base value $t$ from $(Y_i - t)_+$ yields
$\mathrm{ONE} \ge t(1 - P_0) + P_0 \sum_{i=1}^n \mathbb{E}[(Y_i - t)_+] \ge t(1 - P_0) + P_0(\mathrm{PRO} - t) = \mathrm{PRO} / 2 \ge \mathrm{SEP} / 2$.
For tightness of $1 / 2$, let items $1, \dots, n - 1$ equal $1$ deterministically, and let
item $n$ equal $1 + 1 / p$ with probability $p$ and $1$ otherwise. Accepting item $n$ alone
earns $2 = \mathrm{SEP} = \mathrm{PRO}$. Any common rule accepting values equal to $1$ accepts
all $n$ items and earns $1 + 1 / n$, while any common rule rejecting $1$ earns at most
$p(1 + 1 / p) = 1 + p$. Letting $n \to \infty$ and $p \downarrow 0$ yields
$\mathrm{ONE} / \mathrm{SEP} \to 1 / 2$.
\end{proof}

\Needspace{11\baselineskip}
\subsection{Proofs for Section 4.3 and Tightness of Prefix Bounds}\label{app:neutral-bias}

\begin{proof}[Proof of the lower bounds in Theorem~\ref{thm:biased-order}]
For every $t > 0$ and $\lambda \in [0, 1]$, we have $D(t) > 1 / 2$, so
\[
\begin{aligned}
  A'_\lambda(t) &= -e^{-t}\big[(1 - \lambda) D(t) + \lambda\big] < 0, \\
  K'_\lambda(t) &= -e^{-t}\left[(1 - \lambda)\left(D(t) - \frac{1}{2}\right) + \lambda\right] < 0.
\end{aligned}
\]
Thus $A_\lambda$ and $K_\lambda$ decrease strictly on $[0, \infty)$ from
$A_\lambda(0) = K_\lambda(0) = 1$ to $0$ and $a_\lambda \le 1 / 2$, respectively. Because
$g(t)$ increases strictly from $0$ to $1$, both $g(t) - q K_\lambda(t)$ and
$g(t) - Q A_\lambda(t)$ have unique positive roots $x > 0$ and $y > 0$. Moreover,
$K_\lambda(x) < 1$ and $A_\lambda(y) < 1$ give $g(x) < q$ and $g(y) < Q$. Increasing $q$
raises $q K_\lambda(t)$, which strictly increases $x$ and strictly lowers $K_\lambda(x)$, so
$K_\lambda(x)$ is smallest at $q = 1$. Likewise, for every $t > 0$, we have
$\psi(t) - e^{-t} = t e^{-t} D(t) > 0$, so
$\frac{\partial}{\partial \lambda} K_\lambda(t) = -\big(\psi(t) - e^{-t} + g(t) / 2\big) < 0$.
Increasing $\lambda$ therefore strictly lowers $x$, so $x \le 2 q / (2 - q)$, and strictly
lowers $K_\lambda(x) = g(x) / q$. At $q = 1$, this guarantee decreases continuously from
$1 - e^{-2}$ at $\lambda = 0$ to $1 / 2$ at $\lambda = 1$.

Fix any comparison display $F \subseteq N$ with $q_F = q \in (0, 1]$ and $Z = \Lambda(F)$, and
form the fractional prefix $D_x$, which is feasible because $g(x) < q \le Q = g(\Lambda(N))$.
Set $c = K_\lambda(x) < 1$, so $g(x) = c q = c\,g(Z)$. Fix any seller $i < \ell$ and condition
on $M_i = 1$. Seller $i$ wins with probability at least $\psi(x - s_i)$ under uniform order
by~\eqref{eq:prefix-lower}, and at least $e^{-(x - s_i)}$ when all rivals in $D_x$ fail under
exogenous order. Hence $x_i^\lambda(D_x) \ge P_i A_\lambda(x - s_i)$. In $F$, for $i \in F$
with $i < \ell$, conditional winning probabilities are at most $1 - g(Z - s_i) / 2$ and $1$ in
the two branches. Combining both branches gives
$x_i^\lambda(F) \le P_i\big[1 - a_\lambda g(Z - s_i)\big]$. Since
$K_\lambda(x - s_i) \ge K_\lambda(x) = c$ and $g(x - s_i) \le c\,g(Z - s_i)$
by~\eqref{eq:prefix-identity}, we have
$A_\lambda(x - s_i) = K_\lambda(x - s_i) - a_\lambda g(x - s_i) \ge c\big[1 - a_\lambda g(Z - s_i)\big]$.
Meanwhile, $\pi_m^\lambda(D_x) = g(x) = c q \ge c\,\pi_m^\lambda(F)$ for $m \ge \ell$,
so~\eqref{eq:prefix-layers} gives $\mathrm{TOP}_w^\lambda \ge c\,\Phi_w^\lambda(F)$. For the
steerable benchmark $S_w$, using $D_y$ gives
$x_i^\lambda(D_y) \ge P_i A_\lambda(y - s_i) \ge P_i A_\lambda(y)$ for $i < \ell$ and
$\pi_m^\lambda(D_y) = g(y) = Q A_\lambda(y)$ for $m \ge \ell$, so~\eqref{eq:prefix-layers}
yields $\mathrm{TOP}_w^\lambda \ge A_\lambda(y)\,S_w$. We establish tightness of both bounds
next.
\end{proof}

\begin{proof}[Proof of tightness in Theorems~\ref{thm:prefix} and~\ref{thm:biased-order}]
We construct one market family proving tightness for~\eqref{eq:prefix-single}
and~\eqref{eq:prefix-joint} at $\lambda = 0$ and for~\eqref{eq:biased-bounds} across all
$\lambda \in [0, 1]$. Write each item as a pair $(\text{weight}, \text{fit probability})$.
Consider a high-weight rare item $H = (1 / p, p)$, an optional fallback item $B = (v, b)$, and
$m$ identical intermediate items $(v, h)$ with $h = g(d)$ for small $p, d > 0$. In the
deterministic exogenous order $\pi$, the $m$ intermediate items come first, followed by $H$,
and finally $B$. We verify strict optimality of the target subset at equal weights $v$ first,
and then perturb the intermediate weights to $v + \eta$ so they rank ahead of $B$.

Under the $\lambda$-biased free-search rule, displaying $H$, $B$, and $j \in \{0, \dots, m\}$
intermediate items yields base value $v$ on every sale plus an excess $(1 / p - v)$ whenever
$H$ wins. Its exact expected value is
\begin{equation}\label{eq:prefix-family}
\begin{aligned}
  V_j(b) &= v\big[1 - (1 - p)(1 - b)(1 - h)^j\big] \\
  &\quad + (1 - p v)\left[(1 - \lambda)\int_0^1 (1 - b u)(1 - h u)^j\,du + \lambda(1 - h)^j\right].
\end{aligned}
\end{equation}
Setting $b = 0$ omits $B$ and gives $V_j(0)$. By~\eqref{eq:prefix-binomial},
$d / g(d) = 1 + O(d)$, and $|\psi'| \le 1 / 2$, we have uniformly over all $j \ge 0$ as
$p, d \downarrow 0$ that
\[
V_j(0) = f_v(j d) + O(p + d), \qquad f_v(t) := A_\lambda(t) + v g(t).
\]
For any target $u > 0$, choose $v = \lambda + (1 - \lambda) D(u) > 0$. Differentiating gives
$f'_v(t) = e^{-t}\big[v - \lambda - (1 - \lambda) D(t)\big]$. Because $D(t)$ increases
strictly on $[0, \infty)$, $f_v(t)$ attains its global maximum over $[0, \infty)$ at $t = u$,
and is constant when $\lambda = 1$. In particular,
$v = \lim_{t \to \infty} f_v(t) \le f_v(u)$.

\emph{Tightness relative to $S_w$ at fixed $Q$.} Omit $B$ and choose $u = y$ from
Theorem~\ref{thm:biased-order}, so $g(y) = Q A_\lambda(y)$ and
$v = \lambda + (1 - \lambda) D(y)$. Notice that
$f_v(y) = A_\lambda(y) + v Q A_\lambda(y) = A_\lambda(y)(1 + v Q)$. When $Q < 1$, take
$0 < p < Q$ and set $d = \frac{1}{m}\log\frac{1 - p}{1 - Q}$, which fixes $q_N = Q$ for every
$m \ge 1$. As $p \downarrow 0$ and $m \to \infty$, we have
$S_w = 1 + (1 - p) v \frac{Q - p}{1 - p} \to 1 + v Q$. Meanwhile, every subset containing $H$
earns $V_j(0) \le f_v(y) + O(p + d)$, and every subset omitting $H$ earns at most
$v \le f_v(y)$. Thus
$\mathrm{TOP}_w^\lambda \le \mathrm{OPT}_w^\lambda \le f_v(y) + o(1) = A_\lambda(y) S_w + o(1)$.
When $Q = 1$, let $m d \to \infty$ with $p, d \downarrow 0$, and append at the end of $\pi$ an
extra item $Z = (\zeta, 1)$ with $\zeta \downarrow 0$. Then $q_N = 1$ holds in every finite
market, and appending $Z$ never lowers $S_w$. For any original subset $F$, adding $Z$ either
keeps the realized winner or awards the sale to $Z$, so
$\Phi_w^\lambda(F \cup \{Z\}) \le \Phi_w^\lambda(F) + \zeta$. Thus $\mathrm{OPT}_w^\lambda$
rises by at most $\zeta$, and the upper bound on $\mathrm{TOP}_w^\lambda$ still holds. This
establishes the tight ratio $A_\lambda(y)$, which equals $\psi(Q)$ at $\lambda = 0$.

\emph{Tightness relative to $\mathrm{OPT}_w^\lambda$ at fixed $q^* = q$.} Fix $q \in (0, 1]$,
take $0 < p < q$, set $b = (q - p) / (1 - p)$ so that $q_{\{H, B\}} = q$ identically, and set
$u = x$ from Theorem~\ref{thm:biased-order} with $v = \lambda + (1 - \lambda) D(x)$. Let
$p, d \downarrow 0$ with $m d \to \infty$. From~\eqref{eq:prefix-family} and
$g(x) = q K_\lambda(x)$, we obtain
\begin{equation}\label{eq:binding-pair}
V_0(b) \to 1 - a_\lambda q + v q, \qquad f_v(x) = A_\lambda(x) + v q K_\lambda(x) = K_\lambda(x)(1 - a_\lambda q + v q).
\end{equation}
Subsets omitting $B$ earn at most $f_v(x) + o(1)$, and subsets omitting $H$ earn at most
$v \le f_v(x)$. Because $K_\lambda(x) < 1$, both families are strictly worse than $\{H, B\}$
for small $p, d$. To rule out subsets $\{H, B\} \cup J$ containing $j + 1 \ge 1$ intermediate
items, subtract $V_j(b)$ from $V_{j+1}(b)$ in~\eqref{eq:prefix-family} and use
$(1 - h u)^j \ge (1 - h)^j$ on $[0, 1]$ to get
\begin{equation}\label{eq:fallback-increment}
\frac{V_{j+1}(b) - V_j(b)}{h(1 - h)^j} \le v(1 - q) - (1 - p v)\left[\lambda + (1 - \lambda)\left(\frac{1}{2} - \frac{b}{3}\right)\right].
\end{equation}
As shown in the preceding proof, the root $x$ satisfies $x \le z := 2 q / (2 - q)$. We claim
that $(1 - q) D(z) < 1 / 2 - q / 3$ for all $q \in (0, 1]$. This holds immediately at $q = 1$.
For $q \in (0, 1)$, substituting $q = 2 z / (2 + z)$ gives
$(1 / 2 - q / 3) / (1 - q) = (1 / 2 - z / 12) / (1 - z / 2) = \frac{1}{2} + \frac{z}{6} + \sum_{r=2}^\infty \frac{z^r}{3 \cdot 2^r}$.
Because $3 \cdot 2^r < (r + 2)!$ for all $r \ge 2$, this series strictly exceeds
$D(z) = \sum_{r=0}^\infty \frac{z^r}{(r + 2)!}$. Since $D(x) \le D(z)$ and $1 - q < 1$, the
right-hand side of~\eqref{eq:fallback-increment} converges as $p \downarrow 0$ to
$-\lambda q - (1 - \lambda)\big[1/2 - q/3 - (1 - q) D(x)\big] < 0$. Hence $\{H, B\}$ is the
unique optimal display with $q^* = q$ for small $p, d$. Now raise every intermediate item's
weight to $v + \eta$, letting $\eta \downarrow 0$ slowly enough to preserve strict optimality
of $\{H, B\}$. All $m$ intermediate items now rank ahead of $B$. Every prefix omitting $B$
earns at most $f_v(x) + o(1)$, while the full prefix $[m + 2]$ has $(1 - h)^m \to 0$ and earns
$v + o(1) \le f_v(x) + o(1)$ by~\eqref{eq:prefix-family}. Dividing by $V_0(b)$
in~\eqref{eq:binding-pair} yields
$\mathrm{TOP}_w^\lambda / \mathrm{OPT}_w^\lambda \to K_\lambda(x)$.

\emph{Tightness of the joint bound~\eqref{eq:prefix-joint} at $\lambda = 0$.} For $q = Q < 1$,
a single item with fit probability $Q$ achieves ratio $1 = C(Q, Q)$. For $0 < q < Q < 1$, take
$\lambda = 0$, $0 < p < q$, $b = (q - p) / (1 - p)$, and $d = T / m$, so $q_{\{H, B\}} = q$
and $q_N = Q$ hold identically. Set $v = D(k)$, where $k = \min\{T, 2 q / (2 - q)\}$. Since
$v = D(k) \le D(2 q / (2 - q))$, inequality~\eqref{eq:fallback-increment} again makes
$V_{j+1}(b) < V_j(b)$ for small $p, d$. All subsets omitting $B$ earn at most
$\max_{0 \le t \le T} f_v(t) + o(1) = f_v(k) + o(1)$, while $\{H, B\}$ tends to
$1 - q / 2 + v q$. Because $T > 0$ implies $C(q, Q) = f_v(k) / (1 - q / 2 + v q) < 1$,
$\{H, B\}$ is strictly optimal. Perturbing intermediate weights to $v + \eta$ with
$\eta \downarrow 0$ again places them ahead of $B$. Every proper prefix omitting $B$ earns at
most $f_v(k) + o(1)$. By~\eqref{eq:prefix-family} at $\lambda = 0$ and
$\int_0^1 (1 - q u) e^{-T u}\,du = \psi(T) - q e^{-T} D(T)$, the full prefix $[m + 2]$
converges to $f_v(T) + q e^{-T}\big(v - D(T)\big)$. Since $v = D(k) \le D(T)$ and
$f_v(T) \le f_v(k)$, this limit is at most $f_v(k)$. Dividing by $1 - q / 2 + v q$ proves
tightness of~\eqref{eq:prefix-joint}.
\end{proof}

\begin{proof}[Proof of Theorem~\ref{thm:exogenous-joint}]
Fix $\lambda = 1$ and $0 < q < Q < 1$, normalize positive weights so that
$\mathrm{TOP}_w^1 = 1$, and fix any comparison subset $F \subseteq N$ with $q_F = q$. Write
$a = (Q - q) / (1 - q) = q_{N \setminus F} \in (0, 1)$ and $b = a / (1 - a) > 0$. Because
$b q / (b + q) = a q / Q$ and $1 + a q / Q = (a + q) / Q$, the bound
$\Phi_w^1(F) \le (a + q) / Q$ is equivalent to $\Phi_w^1(F) - 1 \le b q / (b + q)$.

For each $s \in [0, 1]$, set $F_s = \{i \in F : w_i \ge 1 - s\}$, and let $q_s$,
$v_s = \Phi_w^1(F_s)$, and $S_s = \mathbb{E}[\max_{i \in F_s} w_i M_i]$ denote its sale
probability, exogenous-order value, and steerable-order value, respectively. Write
$L_s = S_s - v_s \ge 0$ and $L = L_1 = S_1 - v_1$. As $s$ increases on $[0, 1]$, items enter
$F_s$ in decreasing weight order, and $L_s$ is nondecreasing. Indeed, fix any realization of
$(M, \pi)$ and add a lower-weight item to $F_s$. If that item fails to fit, neither the
maximum weight nor the realized winner changes. If it fits after no earlier match, both rise
equally. If an earlier item already matched, the maximum stays fixed while the exogenous
winner's weight can only drop. Next consider the full prefix $N_0 = \{i \in N : w_i \ge 1\}$,
which has sale probability $Q_0 \le Q < 1$ and exogenous value at most $\mathrm{TOP}_w^1 = 1$.
Whenever $N_0$ has a match, the winner pays at least $1$. Moreover, each $i \in N_0$ wins an
extra $w_i - 1$ whenever $i$ fits and all rivals in $N_0$ fail, an event of probability at
least $P_i(1 - Q_0)$. These sole-match events are disjoint, so
$1 \ge Q_0 + (1 - Q_0)\sum_{i \in N_0} P_i(w_i - 1)$. Dividing by $1 - Q_0 > 0$ gives
$S_0 - q_0 \le \sum_{i \in F_0} P_i(w_i - 1) \le \sum_{i \in N_0} P_i(w_i - 1) \le 1$.

Next index the outside items $O = N \setminus F$ in decreasing weight order as
$i_1, \dots, i_r$. For each $i_\ell \in O$, set $u_{i_\ell} = \min\{1, w_{i_\ell}\}$ and
$\nu_{i_\ell} = P_{i_\ell} / \prod_{h=1}^\ell (1 - P_{i_h})$. Notice that
$\sum_{\ell=1}^r \nu_{i_\ell} = \frac{1}{\prod_{h=1}^r (1 - P_{i_h})} - 1 = \frac{1}{1 - a} - 1 = b$.
We claim that for every $s \in (0, 1]$,
\begin{equation}\label{eq:outside-mass}
v_s - 1 \le \sum_{i \in O:\, u_i \ge 1 - s} \nu_i\left[1 - u_i + (u_i - 1 + s)\frac{L}{s + L}\right].
\end{equation}
Because each bracket on the right is nonnegative for
$u_i \in [1 - s, 1]$,~\eqref{eq:outside-mass} holds immediately when $v_s < 1$. Assume
$v_s \ge 1$. Let $N_s = \{i \in N : w_i \ge 1 - s\} = F_s \cup O_s$, where
$O_s = \{i \in O : u_i \ge 1 - s\}$ because $1 - s < 1$. Since $N_s$ is a prefix of $N$, we
have $\Phi_w^1(N_s) \le 1$. Condition on the random subset $E_{\mathrm{out}} \subseteq O_s$ of
matching outside items, and write $\Pi_0 = \prod_{i \in O_s}(1 - P_i) > 0$. When
$E_{\mathrm{out}} = \emptyset$, the conditional value of $N_s$ equals $v_s$. When
$E_{\mathrm{out}} \ne \emptyset$, let $i^* \in E_{\mathrm{out}}$ be the last member of
$E_{\mathrm{out}}$ in decreasing weight order, so
$\Pr(E_{\mathrm{out}} \ne \emptyset,\ i^* = i) = \Pi_0 \nu_i$ for each $i \in O_s$, and
$\Pi_0\big(1 + \sum_{i \in O_s} \nu_i\big) = 1$. On $\{i^* = i\}$, every member of
$E_{\mathrm{out}}$ has weight at least $w_i \ge u_i$. Fix $E_{\mathrm{out}} \ne \emptyset$
with $\{i^* = i\}$ and fix a realized order $\pi$. Let $A_\pi \subseteq F_s$ denote the items
of $F_s$ preceding the $\pi$-first item of $E_{\mathrm{out}}$. For $z \in \mathbb{R}$, let
$K_\pi(z)$ be the expected return over $M_{F_s}$ from taking the $\pi$-first match in $A_\pi$
when $N_{A_\pi} > 0$ and taking $z$ when $N_{A_\pi} = 0$. Every item in $A_\pi \subseteq F_s$
has weight at least $1 - s$, so $K_\pi(1 - s) \ge 1 - s$. Under $F_s$ alone, when
$N_{A_\pi} = 0$, the remaining items $F_s \setminus A_\pi$ have independent matches with
expected maximum at most $S_s$, so $K_\pi(S_s) \ge v_s^\pi$, the conditional value of $F_s$
under $\pi$. Because $1 - s \le u_i \le 1 \le 1 + L_s \le v_s + L_s = S_s$, we have
$S_s - 1 + s \ge s + L_s > 0$. Since $\pi$ is independent of $E_{\mathrm{out}}$, interpolating
the affine function $K_\pi$ at $z = u_i$ and averaging over $\pi$ gives
\[
\mathbb{E}_\pi\big[K_\pi(u_i)\big] \ge u_i - (u_i - 1 + s)\frac{L_s}{S_s - 1 + s} \ge u_i - (u_i - 1 + s)\frac{L}{s + L}.
\]
Averaging over $E_{\mathrm{out}}$ in $1 \ge \Phi_w^1(N_s)$, subtracting
$1 = \Pi_0\big(1 + \sum_{i \in O_s} \nu_i\big)$, and dividing by $\Pi_0 > 0$
proves~\eqref{eq:outside-mass}.

Now set $h = b / (b + q) \in (0, 1)$, $t = h^2 \in (0, 1)$, and $k(s) = t / (1 - s)^2$ for
$s \in [0, 1 - t]$. Let $W = \max_{i \in F} w_i M_i$, setting $W = 0$ when $N_F = 0$. Direct
integration shows that
$W \le t\,\mathbf{1}_{\{W > 0\}} + t(W - 1)_+ + \int_0^{1-t} k(s) W \mathbf{1}_{\{W \ge 1 - s\}}\,ds$
for every $W \ge 0$, with equality whenever $W = 0$ or $W \ge t$. Taking expectations using
$\mathbb{E}[W] = S_1 = v_1 + L$, $\mathbb{E}[(W - 1)_+] = S_0 - q_0 \le 1$,
$\mathbb{E}[W \mathbf{1}_{\{W \ge 1 - s\}}] = S_s = v_s + L_s$,
$\int_0^{1-t} k(s)\,ds = 1 - t$, and $L_s \le L$ yields
\begin{equation}\label{eq:exog-avg}
v_1 - 1 \le t q - t L + \int_0^{1-t} k(s)(v_s - 1)\,ds.
\end{equation}
Substitute~\eqref{eq:outside-mass} into~\eqref{eq:exog-avg} and interchange sum and integral.
Any outside item with $u_i < t$ never satisfies $1 - s \le u_i$ on $[0, 1 - t]$ and
contributes $0$. For $u \in [t, 1]$, the ratio $(u - 1 + s) / (s + L)$ is nondecreasing on
$s \in (0, 1 - t]$ with $s \ge 1 - u$. Replace that ratio by $(u - t) / (1 - t + L)$, use
$\int_{1-u}^{1-t} k(s)\,ds = 1 - t / u$, and set $y = \sqrt{1 + L} \ge 1$. This bounds the
coefficient of $\nu_i$ by
\[
\frac{(1 - t)(u - t)(1 + L - u)}{u(1 - t + L)} \le (1 - t)\frac{y - h}{y + h} = (1 - h)^2 + \frac{2 h(1 - h) L}{(y + 1)(y + h)} \le (1 - h)^2 + \frac{t L}{b}.
\]
Here the first inequality uses $u + t(1 + L) / u \ge 2 h y$ by AM-GM, and the second uses
$(y + 1)(y + h) > 2$ and $h(1 - h) = q t / b \le t / b$. Summing over
$\sum_{i \in O} \nu_i = b$ cancels $-t L$ in~\eqref{eq:exog-avg} and gives
$v_1 - 1 \le t q + b(1 - h)^2 = b q / (b + q)$. Hence
$\mathrm{TOP}_w^1 / \Phi_w^1(F) = 1 / v_1 \ge Q / (a + q)$.

For tightness, take three items $H = (1 / p, p)$, $A = (a / Q + \eta, a)$, and
$B = \big(a / Q, (q - p) / (1 - p)\big)$ with exogenous order $(A, H, B)$, so
$q_{\{H, B\}} = q$ and $q_N = Q$ hold identically for $0 < p < q$. As $p, \eta \downarrow 0$,
the prefixes $\{H\}$, $\{H, A\}$, and $\{H, A, B\}$ converge to $1$, $1 - a + a^2 / Q < 1$,
and $1$. Meanwhile, $\{H, B\}$ converges to $1 + a q / Q = (a + q) / Q > 1$, and subsets
omitting $H$ earn at most $a / Q + \eta < 1$. Thus $\{H, B\}$ is strictly optimal and
$\mathrm{TOP}_w^1 / \mathrm{OPT}_w^1 \to Q / (a + q)$. Finally, when $q = Q < 1$, we have
$F^* = N$ and ratio $1$. For $0 < q < Q < 1$, the identity $(1 - a)(1 - q) = 1 - Q$ gives
$a + q \le 2 - 2\sqrt{1 - Q}$ by AM-GM, with equality at $a = q = 1 - \sqrt{1 - Q}$.
Consequently,
$\inf_{q_N = Q}(\mathrm{TOP}_w^1 / \mathrm{OPT}_w^1) = Q / \big(2 - 2\sqrt{1 - Q}\big) = \big(1 + \sqrt{1 - Q}\big) / 2$.
\end{proof}

\begin{proof}[Proof of Proposition~\ref{prop:biased-sparse}]
Fix $\lambda \in (0, 1]$, normalize positive weights so that $\sum_{i=1}^n P_i w_i = 1$, and
write $P = \sum_{i=1}^n P_i \le -\log(1 - Q) = Q + O(Q^2)$ as $Q \downarrow 0$. Let
$\Phi^\lambda$ denote display value under the $\lambda$-biased free-search rule, and set
$H = \{i \in N : w_i > 2\}$. For $Q < 1 / 3$ with $P < 1 / 2$, every optimal display $F^*$
contains $H$. Indeed, if $i \in H \setminus F^*$, adding $i$ to $F^*$ gains at least
$P_i(1 - P) w_i > P_i$ when $i$ fits alone. When $i$ fits alongside rivals, it displaces at
most $P_i \sum_{j \in F^*} P_j w_j \le P_i$ in expectation.

For each $i \in N \setminus H$, define
$d_i = \sum_{j \in H} P_j w_j \Pr(i \text{ precedes } j)$ under the $\lambda$-biased order. We
claim that uniformly over all subsets $T \subseteq N \setminus H$,
\begin{equation}\label{eq:sparse-expansion}
\Phi^\lambda(H \cup T) - \Phi^\lambda(H) = \sum_{i \in T} P_i(w_i - d_i) + O(P^2).
\end{equation}
Every item in $T$ has $w_i \le 2$. Ties between a fitting item in $T$ and another fitting item
anywhere in $N$ therefore alter
$\sum_{i \in T} x_i^\lambda(H \cup T) w_i - \sum_{i \in T} P_i w_i$ by at most
$\sum_{i \in T} 2 P_i(P - P_i) \le 2 P^2$. Meanwhile, fix a realized order and $j \in H$, and
let $z_j = \sum_{i \in T:\, i \text{ precedes } j} P_i \le P$. By inclusion-exclusion, at
least one such item in $T$ fits with probability in $[z_j - z_j^2 / 2, z_j]$, while earlier
items in $H$ all fail with probability in $[1 - P, 1]$. Hence the reduction in seller $j$'s
winning probability times $w_j$ differs from $P_j w_j z_j$ by at most
$\frac{3}{2} P_j w_j P^2$. Summing over $j \in H$ with $\sum_{j \in H} P_j w_j \le 1$ and
averaging over the search order proves~\eqref{eq:sparse-expansion}.

Write $W_H = \sum_{j \in H} P_j w_j \in [0, 1]$. Because
$\Pr(i \text{ precedes } j) \in [(1 - \lambda) / 2, (1 + \lambda) / 2]$, every $d_i$ lies in
$[l, u] := \big[(1 - \lambda) W_H / 2, (1 + \lambda) W_H / 2\big]$. If $W_H = 0$, then
$H = \emptyset$, $d_i = 0$ for all $i$, and the full prefix $N$ maximizes the linear term
in~\eqref{eq:sparse-expansion}. If $W_H > 0$, draw a threshold $\theta$ uniformly from
$[l, u] \subseteq [0, 1]$ and display the prefix $\{i \in N : w_i > \theta\}$, which always
contains $H$. Compare this random prefix against the unconstrained linear upper bound
$\sum_{i \notin H} P_i (w_i - d_i)_+$. An item $i \notin H$ with $w_i \notin (l, u)$ loses
$0$. Suppose $w_i \in (l, u)$. If $w_i \ge d_i$, item $i$ is excluded when $\theta \ge w_i$,
with probability $(u - w_i) / (u - l)$, losing at most $(w_i - l)(u - w_i) / (u - l)$. If
$w_i < d_i$, item $i$ is included when $\theta < w_i$, with probability $(w_i - l) / (u - l)$,
again losing at most $(u - w_i)(w_i - l) / (u - l)$. In both cases, item $i$'s expected linear
loss is at most
$P_i \frac{(w_i - l)(u - w_i)}{u - l} \le P_i \frac{u - l}{4} = P_i \frac{\lambda W_H}{4} \le \frac{\lambda P_i}{4}$.
Summing over $i \notin H$ gives
$\mathrm{OPT}_w^\lambda - \mathrm{TOP}_w^\lambda \le \frac{\lambda}{4} P + O(P^2) = \frac{\lambda Q}{4} + O(Q^2)$.
Because displaying $N$ earns at least $\sum_{i=1}^n P_i(1 - P) w_i = 1 - P$ from sole matches,
$\mathrm{OPT}_w^\lambda \ge 1 - O(Q)$, so
$1 - \mathrm{TOP}_w^\lambda / \mathrm{OPT}_w^\lambda \le \lambda Q / 4 + O(Q^2)$.

For the matching lower bound, take three sellers $H = (Q^{-3}, Q^3)$, $A = (1 / 2 + Q^2, h)$,
and $B = (1 / 2, h)$ with $(1 - Q^3)(1 - h)^2 = 1 - Q$ and deterministic exogenous order
$(A, H, B)$. Then $q_N = Q$ holds identically and $h = Q / 2 + O(Q^2)$. Here $A$ precedes $H$
with probability $(1 + \lambda) / 2$ while $B$ precedes $H$ with probability
$(1 - \lambda) / 2$. Relative to $\Phi^\lambda(\{H\}) = 1$, adding $A$ alone changes value by
$h\big(1/2 - (1 + \lambda)/2\big) + O(Q^2) = -\lambda Q / 4 + O(Q^2)$, adding $B$ alone
changes value by $h\big(1/2 - (1 - \lambda)/2\big) + O(Q^2) = +\lambda Q / 4 + O(Q^2)$, and
adding both $A$ and $B$ changes value by $O(Q^2)$. Because $w_H > w_A > w_B$, the three
nonempty prefixes earn at most $1 + O(Q^2)$, whereas $\{H, B\}$ earns
$1 + \lambda Q / 4 + O(Q^2)$. This gives
$1 - \mathrm{TOP}_w^\lambda / \mathrm{OPT}_w^\lambda = \lambda Q / 4 + O(Q^2)$.
\end{proof}

\Needspace{4\baselineskip}
\subsection{Proofs for Section 4.4}\label{app:neutral-eptas}

\begin{proof}[Proof of Theorem~\ref{thm:range}, parts 1 and 2]
Given $\varepsilon \in (0, 1)$, let $d \le \varepsilon / 256$ be the largest power of $2$ not
exceeding $\varepsilon / 256$, so $d \le 1 / 256$ and $d = \Theta(\varepsilon)$. Set
$\beta = 10 \log_2(1 / d) \ge 80$, $\delta = d^{10} = 2^{-\beta}$,
$B = \beta + 2 \le 1 / (2 d)$, $h = d / B$, $M = d^{-8} = (1 / \varepsilon)^{O(1)}$, and
$s_k = k h / M$ for $k \in \{0, \dots, M - 1\}$. For any subset $F \subseteq N$, define
$\mu(F) = \sum_{i \in F} P_i$, $c(F) = \int_0^1 \Gamma_F(u)\,du$, and
$y_i(F) = c(F \setminus \{i\})$ for $i \in F$, so $x_i(F) = P_i y_i(F)$. Using
$\Gamma_{F \setminus \{i\}}(u) - \Gamma_F(u) = P_i u \Gamma_{F \setminus \{i\}}(u) \le P_i u$
and Jensen's inequality on $(1 + N_{F \setminus \{i\}})^{-1}$ in~\eqref{eq:integral} gives
\begin{equation}\label{eq:scheme-center}
0 \le y_i(F) - c(F) \le \frac{P_i}{2}, \qquad y_i(F) \ge \frac{1}{1 + \mu(F)} \qquad \text{for all } i \in F.
\end{equation}

\emph{Step 1: Mass truncation.} Given any nonnegative weight vector $w \in \mathbb{R}_+^n$, if
$w = \mathbf{0}$, every shift returns $F_k(w) = \emptyset$ and~\eqref{eq:scheme-promise} holds
with equality. Assume henceforth that $w \ne \mathbf{0}$, and let
$F^* \subseteq \{i \in N : w_i > 0\}$ be an optimal positive-weight display attaining
$\mathrm{OPT}_w > 0$. Order $F^*$ in decreasing order of $w_i$ and retain items one by one
until cumulative mass $\mu$ first reaches $\beta - 1$, or until $F^*$ is exhausted. Let
$W \subseteq F^*$ denote this retained prefix. Because each added item has $P_i \le 1$, we
have $\mu(W) \le \beta = B - 2 < B - 1$. If $W = F^*$, then $\Phi_w(W) = \mathrm{OPT}_w$. If
$W \subsetneq F^*$, then $\mu(W) \ge \beta - 1$, so all items in $W$ fail simultaneously with
probability
$f = \prod_{i \in W}(1 - P_i) \le e^{-\mu(W)} \le e^{1 - \beta} < 2^{-\beta} = \delta$.
Whenever at least one item in $W$ fits, deleting the lower-weight items $F^* \setminus W$
weakly raises the realized average in~\eqref{eq:display}. Whenever all items in $W$ fail, the
realized average of $F^*$ cannot exceed $v_{\min} := \min_{i \in W} w_i$, whereas
$\Phi_w(W) \ge (1 - f) v_{\min}$. Hence
$\mathrm{OPT}_w \le \Phi_w(W) + f v_{\min} \le \Phi_w(W) / (1 - f)$, which gives
\begin{equation}\label{eq:scheme-truncation}
\Phi_w(W) \ge (1 - \delta)\,\mathrm{OPT}_w.
\end{equation}

\emph{Step 2: Additive state compression.} Set $J = 2\beta$, $\gamma = \delta / (16 B)$, and
$\xi = \big(\delta / (4 B J)\big)^2$. Partition any subset $F \subseteq N$ into
$F_> = \{i \in F : P_i > 1 / 2\}$ and $F_{\le} = F \setminus F_>$. Define the state
$\sigma(F)$ by recording the multiset of integers $\lfloor P_i / \gamma \rfloor$ for
$i \in F_>$, together with the $J$ integers
\begin{equation}\label{eq:scheme-coordinates}
\begin{aligned}
  U_1(F) &= \sum_{i \in F_{\le}} \left\lfloor \frac{n P_i}{\delta} \right\rfloor, \\
  U_j(F) &= \sum_{i \in F_{\le}} \left\lfloor \frac{P_i^j}{\xi} \right\rfloor \quad \text{for } 2 \le j \le J.
\end{aligned}
\end{equation}
Declare $\sigma(F)$ \emph{valid} if $|F_>| \le 2 B$,
$U_1(F) \le \lfloor n(B - 1) / \delta \rfloor$, and $U_j(F) \le \lfloor B / \xi \rfloor$ for
all $2 \le j \le J$, and discard all other states. Every subset with $\mu(F) \le B - 1$ has a
valid state, and every subset with a valid state satisfies $\mu(F_{\le}) < B - 1 + \delta < B$
and $\mu(F) = \mu(F_>) + \mu(F_{\le}) < 2 B + B = 3 B$. Moreover, valid state coordinates add
without capping, so $\sigma(F) = \sigma(F')$ and $i \in F \cap F'$ imply
$\sigma(F \setminus \{i\}) = \sigma(F' \setminus \{i\})$. The total number of valid states is
at most
$(2 B + 1)(1 + 1 / \gamma)^{2 B}(1 + n B / \delta)(1 + B / \xi)^{J - 1} = n\,2^{O(\beta^2)}$.

For any valid subset $G$ with state $\sigma$, compare
$-\log \Gamma_{G_{\le}}(u) = \sum_{i \in G_{\le}} \sum_{j=1}^\infty P_i^j u^j / j$ on
$u \in [0, 1]$ against
$A_\sigma(u) := \frac{\delta U_1}{n} u + \xi \sum_{j=2}^J \frac{U_j}{j} u^j$. Because rounding
loses nonnegative amounts, $-\log \Gamma_{G_{\le}}(u) \ge A_\sigma(u)$. The degree-$1$
rounding loss is below $\delta$. For each $2 \le j \le J$, each item $i \in G_{\le}$ loses at
most $\min\{P_i^j, \xi\} \le P_i \sqrt{\xi}$, summing over $G_{\le}$ and $j$ to at most
$J B \sqrt{\xi} = \delta / 4$. Since $P_i \le 1 / 2$ on $G_{\le}$, the tail $j \ge J + 1$ sums
to at most $2 \sum_{i \in G_{\le}} P_i^{J+1} < 2 B \cdot 2^{-J} = 2 B \delta^2 < \delta / 4$.
Hence $0 \le -\log \Gamma_{G_{\le}}(u) - A_\sigma(u) < 3\delta / 2$. Because
$z \mapsto e^{-z}$ is $1$-Lipschitz on $[0, \infty)$, any two valid sets $G, G'$ sharing state
$\sigma$ satisfy $|\Gamma_{G_{\le}}(u) - \Gamma_{G'_{\le}}(u)| < 3\delta / 2$. Pairing $G_>$
and $G'_>$ by bucket and telescoping gives
$|\Gamma_{G_>}(u) - \Gamma_{G'_>}(u)| < 2 B \gamma = \delta / 8$. Therefore
$|\Gamma_G(u) - \Gamma_{G'}(u)| < 13\delta / 8 < 2\delta$ for all $u \in [0, 1]$. Applying
this bound to $G = F \setminus \{i\}$ and $G' = F' \setminus \{i\}$ yields
\begin{equation}\label{eq:scheme-close}
\big|y_i(F) - y_i(F')\big| < 2\delta \qquad \text{whenever } \sigma(F) = \sigma(F') \text{ and } i \in F \cap F'.
\end{equation}

\emph{Step 3: Shifted-grid dynamic program and truthfulness.} Using only the public
probabilities $(P_1, \dots, P_n)$, run a reachability dynamic program for each seller
$i \in N$. Start from $\{i\}$, scan $N \setminus \{i\}$, and store one public reference subset
$R_{\sigma, i}$ with $\sigma(R_{\sigma, i}) = \sigma$ and $i \in R_{\sigma, i}$ for every
reachable valid state $\sigma$. Record $\widehat y_{\sigma i} = y_i(R_{\sigma, i})$. For each
shift $k \in \{0, \dots, M - 1\}$, define the shifted floor
$\ell_k(y) = s_k + h\big\lfloor (y - s_k) / h \big\rfloor$. Given nonnegative weights $w$, say
that seller $i$ \emph{passes the safety test} for $(\sigma, k)$ if $w_i > 0$, $R_{\sigma, i}$
exists, and
$\operatorname{dist}\big(\widehat y_{\sigma i},\ s_k + h \mathbb{Z}\big) > 4\delta$.
By~\eqref{eq:scheme-close}, passing this test guarantees
$|y_i(F) - \widehat y_{\sigma i}| < 2\delta$ and
$\ell_k(y_i(F)) = \ell_k(\widehat y_{\sigma i})$ for every subset $F$ with
$\sigma(F) = \sigma$ and $i \in F$. Equip subsets $F \subseteq N$ with the strict
lexicographic order $\succ_{\mathrm{lex}}$ on indicator vectors
$(\mathbf{1}_{\{1 \in F\}}, \dots, \mathbf{1}_{\{n \in F\}})$. Fix shift $k$ and a valid
target state $\sigma$, and run a layered dynamic program over sellers $1, \dots, n$ starting
from $\emptyset$. Admit seller $i$ only if $i$ passes the safety test for $(\sigma, k)$, add
fixed value $w_i P_i \ell_k(\widehat y_{\sigma i})$, and break ties at every partial state by
$\succ_{\mathrm{lex}}$. Write $E_+(w) = \{i \in N : w_i > 0\}$, and let $\mathcal{F}_k(E_+)$
denote the family of subsets $F \subseteq E_+$ with valid $\sigma(F)$ whose members all pass
the safety test for $(\sigma(F), k)$. Notice that $\mathcal{F}_k(E_+(w))$ depends on $w$ only
through its support $E_+(w)$. Because $\succ_{\mathrm{lex}}$ is preserved under appending any
common suffix, comparing all reachable target states and $\emptyset$ returns the unique
$\succ_{\mathrm{lex}}$-first maximizer $F_k(w)$ of
\begin{equation}\label{eq:scheme-grid}
\widetilde\Phi_{w,k}(F) := \sum_{i \in F} w_i P_i\,\ell_k(y_i(F)) \qquad \text{over } \mathcal{F}_k(E_+(w)).
\end{equation}
Since $0 \le y - \ell_k(y) < h$, every $F \in \mathcal{F}_k(E_+(w))$ satisfies
\begin{equation}\label{eq:scheme-grid-error}
0 \le \Phi_w(F) - \widetilde\Phi_{w,k}(F) \le h \sum_{i \in F} P_i w_i.
\end{equation}

To verify universal DSIC in part 2, fix shift $k$, rival reports $\hat r_{-i}$, and seller
$i$. Under $w_i(b) = \bar\phi_i(\lfloor b \rfloor_i)_+$ for $b \ge a_{i,1}$ and $0$ for
$b < a_{i,1}$, the weight $w_i(b)$ follows downward rounding and is nondecreasing and constant
on ironing blocks. When $w_i(b) = 0$, we have $i \notin E_+(w)$, so $i \notin F_k(w)$ and
$x_i(F_k(w)) = 0$. Now take $w'_i > w_i > 0$ with $w_{-i}$ fixed, so
$E_+(w'_i, w_{-i}) = E_+(w)$ and the feasible family $\mathcal{F}_k(E_+(w))$ is unchanged.
Write $F = F_k(w_i, w_{-i})$ and $F' = F_k(w'_i, w_{-i})$. Define the slope
$\alpha(S) = P_i \ell_k(y_i(S))$ when $i \in S$ and $\alpha(S) = 0$ when $i \notin S$. Every
valid set $S$ has $\mu(S) < 3 B$, so~\eqref{eq:scheme-center} gives
$y_i(S) > 1 / (1 + 3 B) > 1 / (256 B) \ge d / B = h$. Hence $\ell_k(y_i(S)) > y_i(S) - h > 0$
whenever $i \in S$. Adding the two optimality inequalities at $w_i$ and $w'_i$ gives
$(w'_i - w_i)(\alpha(F') - \alpha(F)) \ge 0$, so $\alpha(F') \ge \alpha(F)$. If
$\alpha(F') = \alpha(F)$, both $F$ and $F'$ share the same $w_{-i}$-intercept, so both
maximize $\widetilde\Phi$ at $w_i$ and at $w'_i$. Uniqueness under $\succ_{\mathrm{lex}}$ then
gives $F' = F$. If $\alpha(F') > \alpha(F)$, then $i \in F'$. If $i \notin F$, then
$x_i(F') > 0 = x_i(F)$. If $i \in F$, then $\ell_k(y_i(F')) > \ell_k(y_i(F))$ implies
$y_i(F') > y_i(F)$ and $x_i(F') > x_i(F)$. Thus $b \mapsto x_i(F_k(w(b, \hat r_{-i})))$ is
nondecreasing on $\mathbb{R}_+$ and constant on ironing blocks for every fixed $k$. By
Lemmas~\ref{lem:envelope} and~\ref{lem:ironing}, charging~\eqref{eq:envelope-commission} using
exact sale probabilities~\eqref{eq:integral} yields universal DSIC, ex post individual
rationality, and branch revenue $\mathbb{E}_r\big[\Phi_{w(r)}(F_k(w(r)))\big]$.

\emph{Step 4: Good-shift fraction and bit complexity.} Take any probability multiset $F$ of
total mass $\mu(F) \le \beta$. We apply this count both to $W$ here and to summary plans in
the proof of part 3 below. Call shift $k \in \{0, \dots, M - 1\}$ \emph{bad} for $F$ if
$s_k + h \mathbb{Z}$ comes within $10\delta$ of $c(F)$ or of any $y_i(F)$ for $i \in F$.
By~\eqref{eq:scheme-center}, $c(F)$ and all $y_i(F)$ with $P_i \le d^2 / B$ lie inside
$[c(F), c(F) + d^2 / (2 B)]$, so thickening by $10\delta$ produces one interval of length
$d^2 / (2 B) + 20\delta$. At most $\mu(F) / (d^2 / B) < B^2 / d^2$ items in $F$ satisfy
$P_i > d^2 / B$, each creating one bad interval of length $20\delta$. Modulo $h$, an interval
of length $l$ covers at most a fraction $l / h + 1 / M$ of the $M$ shifts $s_k$. Because
$h = d / B$, $M = d^{-8}$, $\delta = d^{10}$, and $d \le 1 / 256$, the fraction of bad shifts
is at most
\begin{equation}\label{eq:bad-shifts}
\begin{aligned}
  &\left(\frac{d^2 / (2 B) + 20\delta}{h} + \frac{1}{M}\right) + \frac{B^2}{d^2}\left(\frac{20\delta}{h} + \frac{1}{M}\right) \\
  &\qquad = \frac{d}{2} + \left(1 + \frac{B^2}{d^2}\right)(20 B d^9 + d^8) < d.
\end{aligned}
\end{equation}
For the witness $W$ of Step 1, $\mu(W) \le \beta < B - 1$ makes $\sigma(W)$ valid, and on
every non-bad shift $k$,~\eqref{eq:scheme-close} implies
$\operatorname{dist}(\widehat y_{\sigma(W), i}, s_k + h \mathbb{Z}) > 10\delta - 2\delta = 8\delta > 4\delta$
for all $i \in W$, so $W \in \mathcal{F}_k(E_+(w))$. On each such
shift,~\eqref{eq:scheme-center},~\eqref{eq:scheme-grid-error}, and $1 + \mu(W) < B$ give
$\sum_{i \in W} P_i w_i \le (1 + \mu(W))\Phi_w(W) < B\,\Phi_w(W)$, so
$\Phi_w(F_k(w)) \ge \widetilde\Phi_{w,k}(F_k(w)) \ge \widetilde\Phi_{w,k}(W) \ge (1 - h B)\Phi_w(W) = (1 - d)\Phi_w(W)$.
Because at least a $1 - d$ fraction of shifts are good and $\Phi_w(F_k(w)) \ge 0$ always,
averaging over $k$ and applying~\eqref{eq:scheme-truncation} yields
$\mathbb{E}_k[\Phi_w(F_k(w))] \ge (1 - d)^2 (1 - \delta)\mathrm{OPT}_w \ge (1 - 3 d)\mathrm{OPT}_w \ge (1 - \varepsilon)\mathrm{OPT}_w$.
This proves~\eqref{eq:scheme-promise} and part 1.

For bit complexity, write each rational $P_j = a_j / b_j$ in lowest terms. Expanding
$\prod_{j \in F \setminus \{i\}}(b_j - a_j u)$ and integrating term by term evaluates $x_i(F)$
and $y_i(F)$ over the common denominator $n! \prod_{j=1}^n b_j$. Evaluating $c(F)$ likewise
uses denominator $(n + 1)! \prod_{j=1}^n b_j$, and all numerators are at most
$(n + 1)! 2^n \prod_{j=1}^n b_j$ of bit length $O(n + |I| \log n) = |I|^{O(1)}$. Likewise, the
grid denominator $B M / d$, all state coordinates, and all rational ironed virtual profits
$\bar\phi_{i,k}$ have bit lengths polynomial in $|I|$ and $\beta = O(\log(1 / \varepsilon))$.
Running the reachability DP and the optimization DP across $M = d^{-8}$ shifts and
$n\,2^{O(\beta^2)}$ states therefore takes $2^{O(\log^2(1/\varepsilon))} |I|^{O(1)}$ bit
operations. Under downward rounding in part 2, locating each report $\hat r_i$ among
$a_{i,1} < \dots < a_{i,m_i}$ cancels $\hat r_i$ above $\lfloor \hat r_i \rfloor_i$
in~\eqref{eq:envelope-commission}. Computing all commissions~\eqref{eq:envelope-commission}
then evaluates $x_i(F_k(w(a_{i,\ell}, \hat r_{-i})))$ across at most
$\sum_{i=1}^n m_i = m \le |I|$ single-seller support substitutions at shift $k$, within
$T_\varepsilon$ bit operations.
\end{proof}

\Needspace{9\baselineskip}

\begin{proof}[Proof of Theorem~\ref{thm:range}, part 3]
Retain the parameters $d, \beta, \delta, B, h, M$ from the proof of parts 1 and 2. Taking
expectations over $r$ in~\eqref{eq:scheme-promise} and exchanging $\mathbb{E}_r$ with
$\mathbb{E}_k$ shows immediately that some shift achieves expected revenue at least
$(1 - \varepsilon) R_{\mathrm{neu}}$. To compute such a shift $k^\star$ from the priors in
$2^{\operatorname{poly}(1/\varepsilon)} |I|^{O(1)}$ bit operations before sellers report, we
proceed in six steps.

\emph{Step 1: Unique dyadic scale per positive-weight profile.} Write
$w_i = \bar\phi_i(r_i)_+$, $\mathrm{OPT} = \mathrm{OPT}_w$, and
$E(t) = \sum_{i=1}^n P_i(w_i - t)_+$. If $\bar\phi_{i,k} \le 0$ on every support point of
every seller, then $R_{\mathrm{neu}} = 0$ and $k^\star = 0$ suffices. Assume at least one
positive support weight exists. For each dyadic scale $D = 2^j$, define
$T_D = \min\big\{4 n,\ \sum_{i=1}^n \lfloor 4 n P_i(w_i / D - 1)_+ \rfloor\big\}$, and say
that profile $r$ \emph{passes} at scale $D$ if $T_D = 4 n$ and $T_{2 D} < 4 n$. Let $D = 2^j$
range from at most half the smallest positive $P_i \bar\phi_{i,k}$ up to at least the largest
$\bar\phi_{i,k}$, spanning $O(|I|)$ power-of-two scales. Every profile $r$ with
$w(r) \ne \mathbf{0}$ has $T_D = 4 n$ at the bottom scale and $T_D = 0$ at the top scale.
Monotonicity of $D \mapsto T_D$ therefore assigns each profile $r$ with $w(r) \ne \mathbf{0}$
a unique passing scale $D$, whereas profiles with $w(r) = \mathbf{0}$ have $T_D = 0$ at every
scale and $\mathrm{OPT}_{w(r)} = 0$. At its passing scale $D$, rounding loses less than $n$
across $n$ terms, so $E(D) \ge D$ and $E(2 D) < 5 D / 2$. Displaying $\{i : w_i > D\}$ with
joint failure probability $f$ earns at least $D(1 - f) + f E(D) \ge D$, while
$\mathrm{OPT} \le S_w \le 2 D + E(2 D) < 9 D / 2$. This gives
\begin{equation}\label{eq:dyadic-scale}
D \le \mathrm{OPT} \le S_w < \frac{9 D}{2}.
\end{equation}
Write $z_i = P_i w_i / D < 9 / 2$ and
$Z(F) = \sum_{i \in F} z_i \le 2 \mu(F) + E(2 D) / D < 2 \mu(F) + 5 / 2$.

\emph{Step 2: Profile summaries and exact tree distribution.} Set $\tau = d^{42}$ and
$K = B / \tau$, which is an integer since $\tau = 2^{-42 \log_2(1/d)}$. At each scale $D$,
summarize any profile $r$ by recording $(T_D, T_{2 D})$ alongside three groups of
positive-weight items:
\begin{enumerate}
\item
For items with $P_i > \tau$ and $w_i > 0$, bucket them by
$\bar P_i = d^{56}\lfloor P_i / d^{56} \rfloor \ge \tau$ and
$\bar z_i = (d / K)\lfloor K \min\{z_i, 5\} / d \rfloor$. Cap each bucket count at $K$.
Whenever $r$ passes at $D$, we have $z_i < 9 / 2 < 5$.
\item
For high-weight rare items $H = \{i : P_i \le \tau,\ w_i / D > d^{-16}\}$, record
\[
\widehat Z_H = \frac{d}{n}\min\big\{\lceil 3 n / d \rceil,\ \sum_{i \in H} \lfloor n z_i / d \rfloor\big\}.
\]
When $r$ passes at $D$, $(1 - 2 d^{16}) Z(H) \le E(2 D) / D < 5 / 2$ implies $Z(H) < 3$,
$\mu(H) < 3 d^{16}$, and $0 \le Z(H) - \widehat Z_H < d$.
\item
For the remaining positive-weight rare items with $P_i \le \tau$ and
$0 < w_i / D \le d^{-16}$, round $w_i / D$ down to $q_j \in (d / B)\mathbb{Z}_{\ge 0}$. This
forms $J_0 \le 1 + B d^{-17} \le d^{-18}$ buckets $G_j$ with true masses $m_j = \mu(G_j)$.
Estimate $\min\{B, m_j\}$ over sellers $1, \dots, n$ using a balanced binary tree of height
$L_0 = \lceil \log_2 n \rceil$. Set $a_0 = \tau / (8 n)$ and
$\eta = \tau / \big(8 B(L_0 + 1)\big)$, and define the geometric grid
$\mathcal{G} = \{0, B\} \cup \{a_0(1 + \eta)^s : s \in \mathbb{Z}_{\ge 0},\ a_0(1 + \eta)^s \le B\}$.
Round each leaf mass down to $\mathcal{G}$, and at each internal node sum child estimates, cap
at $B$, and round down to $\mathcal{G}$. Leaves below $a_0$ lose at most $n a_0 = \tau / 8$,
and each level loses at most factor $1 + \eta$ even with capping at $B$. Hence the root
estimate $\widehat m_j$ satisfies
\begin{equation}\label{eq:rare-mass}
0 \le \min\{B, m_j\} - \widehat m_j \le n a_0 + B(L_0 + 1)\eta = \frac{\tau}{4} < \tau.
\end{equation}
\end{enumerate}
Sellers are independent, and every summary coordinate merges bottom-up along this binary tree.
Propagating exact probability tables from leaves to root therefore computes the exact prior
probability $\Pr_D(\sigma)$ of every reachable summary $\sigma$ at scale $D$.

\emph{Step 3: Representative plan per passing summary.} Fix any summary $\sigma$ passing at
$D$, so $T_D = 4 n$ and $T_{2 D} < 4 n$. A \emph{plan} picks an integer count $a_b$ up to
bucket $b$'s capped count for each group-1 bucket $b$. It also picks a mass
$u_j \in \tau \mathbb{Z}_{\ge 0}$ with $u_j \le \widehat m_j$ for each group-3 bucket $j$,
subject to $\sum_b a_b \bar P_b + \sum_j u_j \le \beta$. Represent each $u_j$ by $u_j / \tau$
copies of probability $\tau$, define
$\widetilde\Gamma(t) = \prod_b (1 - \bar P_b t)^{a_b}\prod_j (1 - \tau t)^{u_j / \tau}$ and
$\widetilde c = \int_0^1 \widetilde\Gamma(t)\,dt$, and for $a_b > 0$ set
$\widetilde y_b = \int_0^1 \widetilde\Gamma(t) / (1 - \bar P_b t)\,dt$. Enumerate all plans
for $\sigma$ and choose the first plan in a fixed order maximizing
\begin{equation}\label{eq:representative-plan}
A = \sum_{b:\, a_b > 0} a_b \bar z_b \widetilde y_b + \widetilde c\left(\widehat Z_H + \sum_j q_j u_j\right).
\end{equation}
Denote this maximum value by $A_{\max}(\sigma)$.

\emph{Step 4: Bidirectional plan-display comparison.} Any collection $U$ of probabilities at
most $\tau$ satisfies
$\sup_{0 \le t \le 1} |\Gamma_U(t) - e^{-t \mu(U)}| \le \frac{1}{2}\sum_{i \in U} P_i^2 \le \tau \mu(U) / 2$
via $0 \le e^{-v} - (1 - v) \le v^2 / 2$. Compare any display $F$ and plan, each of mass below
$B$. Suppose their group-1 items are paired by bucket into at most $K$ pairs, since
$\bar P_b \ge \tau$, and their remaining rare-item masses differ by at most
$3 d^{16} + 2 J_0 \tau$. Pair group-1 factors directly, and compare rare-item products through
their exponentials. Using $K d^{56} = B d^{14} < d^{13}$ and $J_0 \tau \le d^{24}$, this
bounds the product difference uniformly on $[0, 1]$, before or after deleting one paired
group-1 factor, by
\begin{equation}\label{eq:planned-product}
K d^{56} + 3 d^{16} + 2 J_0 \tau + B \tau < d^{12}.
\end{equation}
Thus group-1 conditional probabilities $y_i(F)$ differ from $\widetilde y_b$ by less than
$d^{12}$. By~\eqref{eq:scheme-center}, every rare item $i \in F$ has $P_i \le \tau < d^{12}$
and
$|y_i(F) - \widetilde c| \le |y_i(F) - c(F)| + |c(F) - \widetilde c| < \tau / 2 + d^{12} < 2 d^{12}$.
Now fix any profile $r$ with passing summary $\sigma$ at scale $D$. First, map its truncated
witness $W$ from~\eqref{eq:scheme-truncation} to a feasible plan by keeping $W$'s group-1
counts and setting $u_j = \tau \lfloor \min\{\mu(W \cap G_j), \widehat m_j\} / \tau \rfloor$.
This rounding loses less than $2\tau$ per group-3 bucket by~\eqref{eq:rare-mass} and omits
$\mu(W \cap H) < 3 d^{16}$. Using~\eqref{eq:planned-product} and $Z(W) < 2 B + 5 / 2$ gives
$A_{\max}(\sigma) \ge \Phi_w(W) / D - 3 d - 2 d^8 - 2 d^{12}(2 B + 5 / 2) \ge \Phi_w(W) / D - 4 d$.
Second, realize $\sigma$'s optimal plan into an actual display $F \subseteq E_+(w)$ by picking
$a_b$ items in each group-1 bucket $b$ and adding all of $H$. In each $G_j$, include the
longest label-ordered prefix of mass at most $u_j$, which loses less than $\tau$ of mass
because $m_j \ge \widehat m_j \ge u_j$ and $P_i \le \tau$. Then
$\mu(F) \le \beta + K d^{56} + 3 d^{16} < \beta + 1 = B - 1$, so $\sigma(F)$ is valid,
and~\eqref{eq:planned-product} yields
$\Phi_w(F) / D \ge A_{\max}(\sigma) - d^8 - 2 d^{12}(2 B + 5 / 2) \ge A_{\max}(\sigma) - d$.
Combining both directions with~\eqref{eq:scheme-truncation} produces a valid display $F$
satisfying
\begin{equation}\label{eq:planned-value}
\Phi_w(F) \ge (1 - \delta)\,\mathrm{OPT} - 5 d D.
\end{equation}

\emph{Step 5: Selecting $k^\star$ via prior risk charges.} Fix a passing summary $\sigma$ and
its optimal plan. Call shift $k$ \emph{bad} for $\sigma$ if $s_k + h \mathbb{Z}$ comes within
$10\delta$ of $\widetilde c$ or of any $\widetilde y_b$ with $a_b > 0$. Because that plan's
probability multiset has mass at most $\beta$, inequality~\eqref{eq:bad-shifts} shows that
fewer than $d M$ shifts are bad for $\sigma$. When shift $k$ is not bad for $\sigma$, every
seller $i$ in the realized display $F$ of~\eqref{eq:planned-value} has
$|y_i(F) - \text{plan value}| < 2 d^{12} < \delta$ and
$|\widehat y_{\sigma(F), i} - y_i(F)| < 2\delta$ by~\eqref{eq:scheme-close}, so
$\operatorname{dist}(\widehat y_{\sigma(F), i}, s_k + h \mathbb{Z}) > 7\delta > 4\delta$. Thus
$F \in \mathcal{F}_k(E_+(w))$, and using $1 + \mu(F) < B$
with~\eqref{eq:scheme-grid-error},~\eqref{eq:dyadic-scale}, and~\eqref{eq:planned-value}
yields
$\Phi_w(F_k(w)) \ge (1 - d)\Phi_w(F) \ge (1 - d)\big[(1 - \delta)\mathrm{OPT} - 5 d D\big] \ge (1 - 7 d)\mathrm{OPT}$.
When shift $k$ is bad for $\sigma$, we have
$\Phi_w(F_k(w)) \ge 0 \ge (1 - 7 d)\mathrm{OPT} - 5 D$ by~\eqref{eq:dyadic-scale}. Before
sellers report, compute for each $k \in \{0, \dots, M - 1\}$ the prior risk charge
\begin{equation}\label{eq:prior-charge}
C_k = \sum_D \sum_{\sigma\ \text{passing at } D} 5 D\,\Pr_D(\sigma)\,\mathbf{1}_{\{k\ \text{bad for } \sigma\}}.
\end{equation}
Pick $k^\star \in \arg\min_{0 \le k < M} C_k$. Because each profile $r$ with
$w(r) \ne \mathbf{0}$ passes at a unique scale $D \le \mathrm{OPT}_{w(r)}$, while
$w(r) = \mathbf{0}$ contributes $0$, fewer than $d M$ bad shifts per passing summary give
$C_{k^\star} \le \frac{1}{M}\sum_{k=0}^{M-1} C_k \le 5 d\,\mathbb{E}_r[\mathrm{OPT}_{w(r)}] = 5 d\,R_{\mathrm{neu}}$.
Hence branch $F_{k^\star}$ is feasible and achieves expected revenue
$\mathbb{E}_r[\Phi_{w(r)}(F_{k^\star}(w(r)))] \ge (1 - 7 d) R_{\mathrm{neu}} - C_{k^\star} \ge (1 - 12 d) R_{\mathrm{neu}} \ge (1 - \varepsilon) R_{\mathrm{neu}}$.

\emph{Step 6: Preprocessing runtime.} There are $O(|I|)$ dyadic scales. At each scale,
$(T_D, T_{2 D}, \widehat Z_H)$ takes $\operatorname{poly}(n / d)$ values, and there are
$N_b = O(d^{-56} K / d) = (1 / d)^{O(1)}$ group-1 buckets with $K + 1$ counts each. In each of
the $J_0 \le d^{-18}$ group-3 buckets, the geometric grid $\mathcal{G}$ has size
$O\big(\frac{B(L_0 + 1)}{\tau}\log\frac{8 n B}{\tau}\big) = \operatorname{poly}(1 / d)\cdot O(\log^2 n)$.
Maximizing $(1 + t)^m e^{-t}$ over $t \ge 0$ gives
$(1 + \log n)^m \le 2^{O(m \log(m + 1))} n$. Both the number of summaries and its square for
binary-tree table merges are therefore at most
$2^{\operatorname{poly}(1/d)} \operatorname{poly}(n)$. Clear each seller's prior denominator
at the leaves. Every tree node's probability table then uses the product of its leaf
denominators, of bit length $O(|I|)$. Likewise, grid exponents in $\mathcal{G}$ and plan
degrees $\beta / \tau$ are $\operatorname{poly}(1 / d, \log n)$, so each arithmetic and
integration step takes $\operatorname{poly}(|I|, 1 / d)$ bit operations. Each passing summary
admits at most $(K + 1)^{N_b}(1 + B / \tau)^{J_0} = 2^{\operatorname{poly}(1/d)}$ candidate
plans. Evaluating all summaries and minimizing~\eqref{eq:prior-charge} across all $M$ shifts
therefore runs in $2^{\operatorname{poly}(1/\varepsilon)} |I|^{O(1)}$ bit operations. Online
after reports arrive, only the single branch $F_{k^\star}$ executes in $T_\varepsilon$ bit
operations.
\end{proof}

\Needspace{10\baselineskip}
\setcounter{equation}{0}
\renewcommand{\theequation}{\thesection.\arabic{equation}}
\renewcommand{\theHequation}{app.\thesection.\arabic{equation}}

\section{Proofs and Technical Details for Section 5}\label{app:outcomes}

\subsection{Proofs for Section 5.1}\label{subsec:app-sec51}

\begin{proof}[Proof of Proposition~\ref{prop:seesaw}]
Fix reports $\hat r \in \mathbb R_+^n$ and fit $M \in \{0, 1\}^n$. Both $A^0$ and
$\mathcal M_\varepsilon$ apply downward rounding and withhold sellers with
$\hat r_i < a_{i,1}$. Among eligible sellers, $A^0$ ranks those with
$\bar\phi_i(\hat r_i) > 0$ by decreasing $\bar\phi_i(\hat r_i)$ and label tie-breaking. By
Theorem~\ref{thm:both}, $\mathcal M_\varepsilon$ displays eligible sellers with
$s_i(\hat r_i) = 1 + \bar\phi_i(\hat r_i) > 0$ at indices
$z_i(\hat r_i) = \varepsilon s_i(\hat r_i)/[1 + s_i(\hat r_i)]$. Because
$s \mapsto s/(1 + s)$ increases strictly on $(0, \infty)$, the agent inspects
$\mathcal M_\varepsilon$'s list in the same order of $\bar\phi_i(\hat r_i)$ and label
tie-breaking. Thus $A^0$'s ordered list is a prefix of $\mathcal M_\varepsilon$'s ordered
list. Whenever $A^0$ makes a sale, its first fitting item is also first on
$\mathcal M_\varepsilon$'s list, preserving the winner.

Fix seller $i$ and $\hat r_{-i}$, and write $x_i^0(v)$ and $x_i^\varepsilon(v)$ for seller
$i$'s sale probabilities at report $v$. The prefix property gives
$x_i^\varepsilon(v) \ge x_i^0(v)$ for all $v \ge 0$, with equality whenever $A^0$ lists
seller $i$. At any report $b$ with $x_i^0(b) > 0$, seller $i$ is listed by $A^0$, so
$x_i^\varepsilon(b) = x_i^0(b)$ and~\eqref{eq:envelope-commission}
yields~\eqref{eq:comm-drop}. If $A^0$ lists seller $i$ with $x_i^0(b) = 0$, then
$x_i^\varepsilon(b) = 0$ as well and both commissions are $0$
under~\eqref{eq:envelope-commission}. At truthful reports, original winners earn weakly
higher utility, while each added sale earns nonnegative seller utility by ex post individual
rationality and adds $1 + r_i$ to welfare.

To compare expected revenues, write $Y = (1 + L)_+$. Since
$Y - L_+ = \min\{1, Y\} \le \mathbf 1_{\{L > -1\}}$, taking expectations gives
$V - S = \mathbb E[\min\{1, Y\}] \le \Pr(L > -1)$. Under $\mathcal M_\varepsilon$, trade
occurs whenever $L > -1$, so equality in~\eqref{eq:credit} at $t = 1$ gives
$R_S(\mathcal M_\varepsilon) = V - \Pr(L > -1) \le S$. Finally,~\eqref{eq:both-revenue}
gives $\Pi(\mathcal M_\varepsilon) = V - \varepsilon\,\mathbb E[Y/(1 + Y)]$. Because
$Y/(1 + Y) \le \min\{1, Y\}$, we obtain $\mathbb E[Y/(1 + Y)] \le V - S$,
proving~\eqref{eq:seesaw-gain}.
\end{proof}

\Needspace{3\baselineskip}

\begin{proof}[Proof of Theorem~\ref{thm:arbitrary-protection}]
Write $X_{i,k} = \bar\phi_{i,k}$ and $X_i = \bar\phi_i(r_i)$. Each pair $(i, k)$ indexes one
of the $m$ coordinates of an interim allocation vector. We first characterize the equality
conditions forced on $A$ by $R_S^A = S$, and then choose tie-breaking lotteries to dominate
$\bar x^A$.

\textbf{Equality at the benchmark.} Fix seller $i$ and a rival support profile $r_{-i}$.
Suppress $i$, and write $x_k = x(a_k)$, $U_k = U(a_k)$, and
$C_k = \sum_{\ell=1}^k f_\ell(\phi_\ell - X_\ell)$. By the proof of Lemma~\ref{lem:ironing},
$C_k \ge 0$ and $C_{m_i} = 0$. Combining~\eqref{eq:envelope-payment}
and~\eqref{eq:expected-rent-decomp} with summation by parts gives the exact gap
\begin{equation}\label{eq:comm-gap}
\begin{aligned}
  \sum_{k=1}^{m_i} f_k\big[X_k x_k - T(a_k)\big] &= \int_0^{a_1} x(v)\,dv + \sum_{k=1}^{m_i-1} \bar f_{k+1} \int_{a_k}^{a_{k+1}} \big[x(v) - x_k\big]\,dv \\
  &\quad + \sum_{k=1}^{m_i-1} C_k(x_{k+1} - x_k).
\end{aligned}
\end{equation}
Every term on the right-hand side is nonnegative by monotonicity. Under $A$,
summing~\eqref{eq:comm-gap} across sellers and averaging over priors gives $0$ because
$S = R_S^A \le \mathbb E[\sum_i X_i D_i^A] \le \mathbb E[L_+] = S$. Every rival support
profile has positive probability, so~\eqref{eq:comm-gap} vanishes at every rival support
profile. Whenever $C_k > 0$, we therefore have $x_{k+1} = x_k$. Vanishing of the integrals
implies $U_1 = 0$ and $U_{k+1} - U_k = (a_{k+1} - a_k) x_k$, so averaging over $r_{-i}$
gives
\begin{equation}\label{eq:interim-utility}
\bar U^A_{i,k} = \sum_{\ell=1}^{k-1} (a_{i,\ell+1} - a_{i,\ell}) \bar x^A_{i,\ell}.
\end{equation}
Moreover, $\sum_i X_i D_i^A \le L_+$ holds pointwise and binds in expectation. Almost
surely, $A$ sells to a highest-scoring fitting seller when $L > 0$, sells only at score $0$
if it sells when $L = 0$, and makes no sale when $L < 0$.

\textbf{Permissible priority rules.} In each seller's support, link consecutive types $k$
and $k + 1$ whenever $C_{i,k} > 0$. Linked types share the same ironed score because the
lower convex hull lies strictly below the $k$th cumulative point. Partition each support
into connected components under these links, keeping unlinked equal-score types separate. A
\emph{permissible priority rule} orders all groups by decreasing $X$, placing higher-index
groups of the same seller first within equal-$X$ ties. It retains groups with $X > -1$ and
awards the sale to the first fitting seller. At each report profile, every seller occupies
at most one active group.

Extend each permissible rule to all reports by downward rounding, withholding reports below
$a_{i,1}$. Raising a seller's report can only raise or preserve its group's priority against
fixed rivals, and linked types share identical allocations. Under
commissions~\eqref{eq:envelope-commission}, every term of~\eqref{eq:comm-gap} vanishes.
Thus~\eqref{eq:interim-utility} holds for every permissible rule and any lottery over them.
Every rule also selects a highest-scoring match whenever $L > -1$, giving $R_S + q = V$.

\textbf{Protecting one weighted sum.} Fix nonnegative weights $\omega_{i,k} \ge 0$ and
consider $\sum_{i,k} f_{i,k} \omega_{i,k} \bar x_{i,k}$. First replace $\omega_{i,k}$ on
each linked group by its $f$-weighted average, leaving $A$'s value unchanged because
$\bar x^A$ is constant on linked groups. Within each seller's run of groups sharing score
$X$, merge adjacent blocks $B$ and $C$, listed in increasing type order, whenever their
$f$-weighted averages satisfy $\omega_B > \omega_C$. Monotonicity gives
$\bar x_C^A \ge \bar x_B^A$, so pooling $B$ and $C$ raises $A$'s objective by
\begin{equation}\label{eq:pooling-gain}
\frac{f_B f_C}{f_B + f_C}(\omega_B - \omega_C)(\bar x_C^A - \bar x_B^A) \ge 0.
\end{equation}
Repeat until the pooled weights $\widetilde\omega_{i,k} \ge 0$ are nondecreasing across
every equal-$X$ run of each seller.

Break ties in $X$ by decreasing $\widetilde\omega$, then by seller label, and finally by
placing higher types of the same seller first. Because $\widetilde\omega$ is nondecreasing
on each seller's equal-$X$ runs, this defines a permissible rule $D$. Whenever $A$ sells,
$D$ picks a fitting seller attaining $L$ with the largest $\widetilde\omega$, and added
sales have $\widetilde\omega \ge 0$. Hence $D$ weakly exceeds $A$ under $\widetilde\omega$.
Pooled groups of the same seller share identical $X$ and $\widetilde\omega$, occupy adjacent
slots with no rival between them, and thus share identical $\bar x^D_{i,k}$. Undoing the
averaging therefore leaves $D$'s value unchanged, while~\eqref{eq:pooling-gain} shows that
$D$ weakly beats $A$ at the original weights $\omega$.

\textbf{Protecting all coordinates.} Let $\mathcal P \subset \mathbb R^m$ be the convex hull
of interim vectors of the finitely many permissible rules. Because $\mathcal P$ is compact,
$\mathcal P - \mathbb R_+^m$ is closed and convex. If
$\bar x^A \notin \mathcal P - \mathbb R_+^m$, strict separation gives $v \in \mathbb R^m$
with $v \cdot \bar x^A > \sup_{x \in \mathcal P - \mathbb R_+^m} v \cdot x$. Finiteness
forces $v \ge 0$, and setting $\omega_{i,k} = v_{i,k}/f_{i,k}$ contradicts the single-sum
step. Some lottery therefore achieves $\bar x \ge \bar x^A$. Both vectors place total
$f$-weighted mass $\Pr(L > 0)$ on coordinates with $X_{i,k} > 0$, and every $f_{i,k} > 0$,
forcing equality on every coordinate with $X_{i,k} > 0$. Identity~\eqref{eq:interim-utility}
gives utility protection, and weights $1 + a_{i,k}$ give $W \ge W^A$.

Every permissible branch $D$ vanishes on $X_{i,k} \le -1$ and satisfies the nontrivial
affine identity
\begin{equation}\label{eq:interim-mass}
\sum_{(i,k):\,X_{i,k} > -1} f_{i,k} \bar x^D_{i,k} = \Pr(L > -1) = q^-.
\end{equation}
At least one coordinate has $X_{i,k} > -1$ since $\mathbb E[X_i] = a_{i,1} \ge 0$.
Carathéodory's theorem in dimension at most $m - 1$ represents $\bar x$ using at most $m$
branches. For one nonnegative linear combination of sales and
utilities,~\eqref{eq:interim-utility} rewrites it in sales alone, and one branch attains at
least the lottery mean.

\textbf{Implementing the order.} On a branch with $H$ retained groups, rank them
$j = 1, \dots, H$ from lowest priority to highest. Assign group $j$ index
$z_j = \varepsilon j / (H + 1)$ and upfront fee $c_i = P_i(1 - z_j)$, extending withheld
reports by $P_i$. Each item's fee uses only its own report and the announced branch, falling
weakly with its report. Lemmas~\ref{lem:search} and~\ref{lem:envelope} give branchwise DSIC,
ex post individual rationality, $R_S + q^- = V$, and $U_B \le \varepsilon q^-$. Nonnegative
commissions imply $q^- \le V$, so $\Pi = V - U_B \ge (1 - \varepsilon)V$, and announcing the
draw before reports preserves incentives.
\end{proof}

\Needspace{14\baselineskip}

\begin{proposition}[Protection cost $2/27$]\label{prop:protection-cost}
There is a three-seller market with $V = 255/27$ and a feasible zero-fee optimum $A$ earning
$S = 228/27$. Either restriction below lowers the revenue supremum to $253/27$:
\begin{enumerate}
\item
For every seller, support type, and fixed rival support profile, expected utility is at
least its value under $A$, allowing randomized mechanisms.
\item
The allocation is deterministic given reports and fit, and every support type has interim
utility at least its value under $A$.
\end{enumerate}

Requiring the corresponding sale probabilities to be protected as well leaves both suprema
at $253/27$.
\end{proposition}

\begin{proof}
Let $n = 3$ with $P_1 = P_2 = P_3 = 1$, and draw each profit independently and uniformly
from $\{4, 5, 12\}$. Raw virtual profits are $(2, -2, 12)$ and ironed virtual profits are
$(0, 0, 12)$. If any seller reports $12$, $A$ displays only the first such seller by label.
On $\{4, 5\}^3$, encode $4$ by $0$ and $5$ by $1$, and award both endpoints of the three
disjoint cube edges below to the indicated winners.
\begin{equation}\label{eq:protection-edges}
\begin{array}{c|ccc}\text{Edge} & (100, 110) & (010, 011) & (001, 101) \\ \hline \text{Winner} & 2 & 3 & 1\end{array}
\end{equation}
Make no sale at $000$ and $111$, round off-support reports down with no sale if any report
lies below $4$, and charge~\eqref{eq:envelope-commission}. At fixed rival reports, each
seller's sale probability agrees at $4$ and $5$ and rises weakly at $12$. Thus $A$ is
feasible, sells on $25$ profiles for $S = 228/27$, and gives each type $5$ interim utility
$1/9$, while $V = (19 \times 13 + 8)/27 = 255/27$.

\textbf{Decomposing the loss.} For any feasible mechanism, $27(V - \Pi)$ decomposes into
three nonnegative parts. The first two are $27 U_B$ and the sum over profiles of the
expected shortfall in combined score below $(1 + L)_+$. The third sums three times the
commission gap~\eqref{eq:comm-gap} over all sellers and rival profiles. At fixed rival
reports, write $x_a$ and $U_a$ for a seller's sale probability and utility at
$a \in \{4, 5, 12\}$. Multiplying~\eqref{eq:comm-gap} by $3$ gives
\begin{equation}\label{eq:cube-gap}
\begin{aligned}
  \Delta &= 12 x_{12} - \sum_{a \in \{4,5,12\}} (a x_a - U_a) \\
  &= 2(x_5 - x_4) + U_4 + (U_5 - x_4) + (U_{12} - x_4 - 7 x_5) \ge 0,
\end{aligned}
\end{equation}
which is termwise nonnegative by monotonicity and Lemma~\ref{lem:envelope}. When both rivals
report in $\{4, 5\}$,~\eqref{eq:cube-gap} corresponds to the cube edge along the seller's
coordinate.

\textbf{Case 1: Protection at fixed rival reports.} On each designated edge
in~\eqref{eq:protection-edges}, its winner pays $4$ at both endpoints under $A$, earning
$U_5^A = 1$. Thus $U_5 \ge 1$ and DSIC gives $U_{12} \ge U_5 + 7 x_5 \ge 1 + 7 x_5$,
so~\eqref{eq:cube-gap} gives $\Delta \ge 2(x_5 - x_4) + 2(1 - x_4) \ge 2 - x_4 - x_5$.
Across the six designated vertices, these three gaps cover all probability assigned outside
the designated winners. Next consider the six cube edges incident to $000$ or $111$. Each
connects $000$ or $111$ to a distinct designated vertex $v$ along some seller $i$'s
coordinate, where $i$ is not $v$'s designated winner. Along that edge, seller $i$'s sale
probability at $000$ or $111$ is at most its probability at $v$ plus $x_5 - x_4$. The values
at $v$ are covered by the three designated-edge gaps, and the increments $x_5 - x_4$ are
covered by $\Delta$ on the six incident edges. Together with unsold losses of $1$ per unsold
unit at $000$ and $111$, this proves $27(V - \Pi) \ge 2$.

\textbf{Case 2: Deterministic allocation with interim protection.} Suppose the allocation is
deterministic and $27(V - \Pi) < 2$. Any profile with a $12$ must sell to a $12$, since any
other outcome loses at least $12$ in combined score. On every edge of $\{4, 5\}^3$, we have
$x_4, x_5 \in \{0, 1\}$, and $x_5 - x_4 = 1$ costs $2$ in~\eqref{eq:cube-gap}, forcing
$x_4 = x_5$. Sold vertices of $\{4, 5\}^3$ are thus partitioned into disjoint complete edges
along their winners' coordinates. Fewer than two vertices can go unsold, and the unsold
count is even, so all eight vertices form a four-edge perfect matching. Each seller's type
$5$ must earn positive interim utility, requiring that seller to win at least one edge of
$\{4, 5\}^3$. All three coordinate directions must therefore appear. Cutting the cube
perpendicular to any direction leaves four vertices per side. Internal edges use vertices in
pairs, so an even number of matching edges crosses the cut. Three directions would require
at least six edges, contradicting four. Finally, keeping $A$ and charging request fee
$1 - \varepsilon$ on its sole displayed item preserves every seller outcome and sends
revenue to $S + 25/27 = 253/27$.
\end{proof}

\Needspace{10\baselineskip}
\subsection{Proofs for Section 5.2}\label{subsec:app-sec52}

\begin{proof}[Proof of Theorem~\ref{thm:protected-frontier}]
For any feasible mechanism with $U_B \ge u$, inequality~\eqref{eq:frontier-upper} gives
$\Pi \le J(t) - t u$ for all $t \ge 1$, and~\eqref{eq:rb-bound} gives $U_B \le q \le Q$. By
Lemma~\ref{prop:curve}, $t \mapsto J(t) - t u$ is convex and piecewise linear on
$[1, \infty)$. For $t$ above all finite values of $-L$, its slope is $Q - u \ge 0$ whenever
$u \le Q$, so a finite $t \ge 1$ attains the minimum. When $0 \le u \le q^+$, the right
slope at $t = 1$ is $q^+ - u \ge 0$, giving minimum $V - u$. When $q^+ < u \le Q$, let
$t > 1$ be the first finite support value of $-L$ with $\Pr(L \ge -t) \ge u$. Then
\begin{equation}\label{eq:frontier-slopes}
\Pr(L > -t) < u \le \Pr(L \ge -t), \qquad \Pr(L = -t) > 0,
\end{equation}
so the left and right slopes of $J(t) - t u$ straddle zero and $t$ minimizes the upper
bound.

\textbf{The original list.} Note that $q^- > 0$ holds in every market since
$\mathbb E[X_i] \ge 0$ and $P_i > 0$. For $0 < u \le q^-$, take the at most $m$-branch
lottery of Theorem~\ref{thm:arbitrary-protection} with $\varepsilon = u/2 \in (0, 1)$, so
initial agent surplus satisfies $u_0 \le \varepsilon q^- < u$. Across all branches, apply
\begin{equation}\label{eq:frontier-scale}
z_i' = (1 - \theta) z_i + \theta, \qquad \theta = \frac{u - u_0}{q^- - u_0}, \qquad c_i' = P_i(1 - z_i').
\end{equation}
For $\theta < 1$, orders, allocations, and commissions stay unchanged, while at $\theta = 1$
free search follows the same branch orders. Equation~\eqref{eq:agent-pay-surplus} gives
$U_B = (1 - \theta) u_0 + \theta q^- = u$, and $R_S + q^- = V$ gives $\Pi = V - u$. Letting
$\varepsilon \downarrow 0$ approaches $(V, 0)$ at $u = 0$, where Corollary~\ref{cor:attain}
rules out exact attainment by upfront fees.

\textbf{Extending the list and bounding total branches.} Set $t = 1$ for $q^- < u \le q^+$
and use~\eqref{eq:frontier-slopes} for $q^+ < u \le Q$, so $\Pr(L = -t) > 0$. On each branch
of Theorem~\ref{thm:arbitrary-protection}, make requests free, keep its order on $X_i > -1$,
and append eligible sellers with $-t < X_i \le -1$ by decreasing $X_i$ and label
tie-breaking. Then append the entire eligible group with $X_i = -t$ in label order with
report-independent probability
\begin{equation}\label{eq:critical-draw}
\rho = \frac{u - \Pr(L > -t)}{\Pr(L = -t)}.
\end{equation}
The two lists trade with probabilities $\Pr(L > -t)$ and $\Pr(L \ge -t)$, giving
$U_B = q = u$. On each deterministic extension, higher reports only move a seller forward or
admit it, and linked types stay together, so~\eqref{eq:comm-gap} vanishes under downward
rounding and~\eqref{eq:envelope-commission}. Each extension selects a highest-scoring match
whenever $L > -t$ and otherwise sells only at $-t$, contributing zero to $J(t)$. Hence
$R_S + t q = J(t)$ branch by branch, giving $\Pi = J(t) - t u$, while preserving original
sales and weakly raising all $\bar x_{i,k}$ and $\bar U_{i,k}$. Finally, whenever some
fitting seller has $X_i > -1$, one such seller wins before any appended seller, so every
deterministic extended branch still satisfies~\eqref{eq:interim-mass}. Carathéodory's
theorem therefore represents $\bar x$ on at most $m$ deterministic extended branches. This
representation preserves all $\bar U_{i,k}$ via~\eqref{eq:interim-utility}, together with
$q = u$, $U_B = u$, and $\Pi = J(t) - t u$.
\end{proof}

\Needspace{8\baselineskip}

\begin{proof}[Proof of Corollary~\ref{cor:joint-gains}]
In Theorem~\ref{thm:arbitrary-protection}'s proof, $A$ sells almost surely when $L > 0$,
never sells when $L < 0$, and may sell only when $L \ge 0$. Hence
$q_A = \Pr(L > 0) + \Pr(L = 0, \sum_i D_i^A = 1)$. Subtracting $q_A$ from
$V - S = \mathbb E[\min\{1, (1 + L)_+\}]$ yields~\eqref{eq:gain-split} and implies
$q_A \le V - S \le q^-$. On $[0, q^-]$, Theorem~\ref{thm:protected-frontier} gives
$\mathcal R_A(u) = V - u$, so the platform and agent gains are $V - S - u$ and $u - q_A$.
Both are nonnegative precisely on $[q_A, V - S]$ and strictly positive precisely on
$(q_A, V - S)$. For $u < q_A$, agent surplus drops below $q_A$. For $u > V - S$,
inequality~\eqref{eq:joint} forces $\Pi \le V - u < S$. Setting $u = q_A$ gives supremum
$V - q_A$, approached as $u \downarrow 0$ when $q_A = 0$.
\end{proof}

\Needspace{9\baselineskip}

\begin{proof}[Proof of Proposition~\ref{prop:participation-timing}]
\textbf{Exit during search.} Subtracting $b$ from every terminal agent payoff normalizes
exit to $0$ and a match before fees to $v = 1 - b > 0$. Optimal search requires incremental
surplus $v q - R_B \ge 0$, so Lemma~\ref{prop:curve} gives $\Pi \le R_S + v q \le J(v)$ even
under history-dependent fees. Conversely, replacing $1$ by $v$ in Lemma~\ref{lem:search}
gives indices $z_i = v - c_i / P_i$. Apply downward rounding, retain eligible sellers with
$s_i = v + \bar\phi_i(\hat r_i) > 0$, set $z_i = \varepsilon v s_i / (1 + s_i)$ with
$c_i = P_i(v - z_i)$, and charge~\eqref{eq:envelope-commission}. Then $R_S + v q = J(v)$ and
incremental agent surplus is at most $\varepsilon v q$, sending $\Pi$ to $J(1 - b)$ as
$\varepsilon \downarrow 0$. Under ex ante commitment before offers, participation simply
requires $U_B \ge b$, so Theorem~\ref{thm:protected-frontier} gives the second claim.

\textbf{Entry after observing the offer.} For any accepted upfront offer, let $F$ be the
ordered list the agent would inspect along the path of successive failures. Its conditional
surplus $u_F$ satisfies $b \le u_F \le q_F$, with $u_F > b$ under strict entry,
and~\eqref{eq:agent-pay-surplus} gives conditional request payments $q_F - u_F \le q_F - b$.
Rejected offers give zero. Applying~\eqref{eq:commission-bound} ex ante and bounding each
accepted offer's conditional contribution by
$q_F - b + \sum_{i \in F} \bar\phi_i(r_i) x_i(F)$ yields the upper bound
in~\eqref{eq:entry-menu}. Conversely, fix a nonempty list $F = (i_1, \dots, i_s)$, write
$x_j = x_{i_j}(F)$, and for any $u_F \in (0, q_F)$ set
\begin{equation}\label{eq:entry-indices}
\bar j = \frac{\sum_{\ell=1}^s \ell x_\ell}{q_F}, \qquad z_{i_j} = \frac{u_F}{q_F} + \kappa(\bar j - j), \qquad c_{i_j} = P_{i_j}(1 - z_{i_j}).
\end{equation}
Small $\kappa > 0$ keeps $z_{i_1} > \dots > z_{i_s}$ in $(0, 1)$ with
$\sum_{j=1}^s x_j z_{i_j} = u_F$, inducing order $F$ and conditional surplus $u_F$. Under
weak entry, take $u_F = b$ when $0 < b < q_F$ and free search along $F$ when $q_F = b > 0$.
Under strict entry or $b = 0$, take $u_F = b + \varepsilon(q_F - b)$ for $q_F > b$. Putting
these report-independent offers and no service into a finite menu, applying
Lemma~\ref{lem:menu} with~\eqref{eq:envelope-commission}, and letting
$\varepsilon \downarrow 0$ attains~\eqref{eq:entry-menu}.

\textbf{NP-hardness of choosing the list.} Fix any subset of sellers. Swapping adjacent
items $i$ and $j$ leaves $q_F$ unchanged and changes the objective by
$h P_i P_j(\bar\phi_i - \bar\phi_j)$, so decreasing $\bar\phi_i$ is optimal. We reduce from
Subset Sum with positive integers $a_1, \dots, a_n$, sum $A$, and target $1 \le T \le A$ in
\citet{garey1979}. Set $d = 1/(8 A^2)$ and $b = \frac{1}{2} + \frac{d}{2}(T - \frac{1}{2})$.
Create item $0$ with $P_0 = 1/2$ and known profit $3$, plus items $1, \dots, n$ with
$P_i = d a_i$ and profit uniform on $\{0, 2\}$. At the all-zero report profile for items
$1, \dots, n$, combined scores are $4$ for item $0$ and $-1$ for each $i \ge 1$. Items
$1, \dots, n$ alone match with probability at most $d A < b$, so every feasible list
contains item $0$. By the adjacent-swap argument, an optimal list places item $0$ first. For
a tail subset $I \subseteq \{1, \dots, n\}$ with $s_I = \sum_{i \in I} a_i$ and
$q_I = 1 - \prod_{i \in I}(1 - d a_i)$, Bonferroni's bounds give
\begin{equation}\label{eq:subset-sum-bonf}
d s_I - \frac{d}{16} = d s_I - \frac{d^2 A^2}{2} \le q_I \le d s_I.
\end{equation}
The list $(0, I)$ trades with probability $(1 + q_I)/2$, clearing $b$ if and only if
$s_I \ge T$, and then strictly. Its objective is $2 - q_I/2 - b$. If some subset has
$s_I = T$, this reaches at least $2 - d T / 2 - b > 0$. If every feasible tail has
$s_I \ge T + 1$, then $q_I \ge d(T + 1) - d/16 > d T$, keeping the maximum strictly below
$2 - d T / 2 - b$. Polynomial encoding length establishes NP-hardness.
\end{proof}

\Needspace{11\baselineskip}
\subsection{Proofs for Section 5.3}\label{subsec:app-sec53}

\begin{proof}[Proof of the tightness claims in Theorem~\ref{thm:welfare}]
Take one seller with $P_1 = 1$ and write $R = 1 + \bar r$. When $R = 1$, zero profit gives
$V = W^{\mathrm{FB}} = 1$. Assume $R > 1$, fix an integer $K \ge 1$, and set $a = R^{1/K}$,
$v_j = a^j$ for $0 \le j \le K$, and $\xi = (a - 1)/2 > 0$. Assign $1 + r_1$ tail
probabilities
\begin{equation}\label{eq:equal-revenue-grid}
G_j = \Pr(1 + r_1 \ge v_j) = \frac{1}{v_j} \quad \text{for } 0 \le j < K, \qquad G_K = \frac{1 + \xi}{R}.
\end{equation}
Because $1 + \xi < a$, the tail probabilities decrease strictly. Let $f_j$, $\phi_j$, and
$x_j$ denote the point mass, raw virtual profit, and sale probability at $r_1 = v_j - 1$.
By~\eqref{eq:virtual-profit}, $f_j(1 + \phi_j) = v_j G_j - v_{j+1} G_{j+1}$ for
$0 \le j < K$ and $f_K(1 + \phi_K) = v_K G_K = 1 + \xi$. All terms with $j < K - 1$ cancel,
while $f_{K-1}(1 + \phi_{K-1}) = -\xi$. Combining~\eqref{eq:rb-bound} and the unironed bound
in~\eqref{eq:commission-bound} gives
\begin{equation}\label{eq:welfare-tight}
\Pi \le \sum_{j=0}^K f_j(1 + \phi_j) x_j = (1 + \xi) x_K - \xi x_{K-1} \le 1 + \xi - \xi x_{K-1}.
\end{equation}
Serving only type $K$ at commission $R - 1$ and request fee $1 - \varepsilon$ yields revenue
$(1 + \xi)(1 - \varepsilon / R)$. Letting $\varepsilon \downarrow 0$ and
applying~\eqref{eq:welfare-tight} gives $V = 1 + \xi$. Whenever $\Pi \ge V - \eta_0$,
monotonicity and~\eqref{eq:welfare-tight} force $x_j \le x_{K-1} \le \eta_0 / \xi$ for all
$j < K$. Because type $K$ contributes $1 + \xi$ to $W^{\mathrm{FB}}$, we obtain
\[
W \le 1 + \xi + \frac{\eta_0}{\xi} W^{\mathrm{FB}}, \qquad W^{\mathrm{FB}} = 1 + \sum_{j=1}^K (v_j - v_{j-1}) G_j = 1 + (K + \xi)\left(1 - \frac{1}{a}\right).
\]
As $K \to \infty$, we have $\xi \to 0$ and $W^{\mathrm{FB}} \to 1 + \ln R$. Pick $K$ so that
$(1 + \xi)/W^{\mathrm{FB}} \le (1 + \delta/2)/(1 + \ln R)$, and set
$\eta_0 = \xi \delta / [2(1 + \ln R)]$. Then every feasible mechanism with
$\Pi \ge V - \eta_0$ has $W \le (1 + \delta) W^{\mathrm{FB}} / (1 + \ln R)$.

\textbf{Commissions alone.} For $\bar r > 0$, choose
$0 < p < \min\{1, \delta\}/(1 + \bar r)$. Let $r_1$ equal $\bar r$ with probability $p$ and
$p \bar r / 2$ with probability $1 - p$. Its virtual profits are
$\phi_{\mathrm{low}} = -p \bar r / [2(1 - p)] \in (-1, 0)$ and
$\phi_{\mathrm{high}} = \bar r > 0$. Every zero-fee revenue maximizer must serve only the
high type, achieving welfare $p(1 + \bar r) < \delta W^{\mathrm{FB}}$ since
$W^{\mathrm{FB}} \ge 1$. Both combined scores are positive, so $\mathcal M_\varepsilon$
always trades and attains $W^{\mathrm{FB}}$.
\end{proof}

\Needspace{13\baselineskip}
\subsection{Proofs for Section 5.4}\label{subsec:app-sec54}

\begin{proof}[Proof of Theorem~\ref{thm:objectives}]
Write $G = \mathbb E[\sum_{i=1}^n r_i D_i] = R_S + U_S$ for expected seller gross profit.
Separating the buyer and seller sides in~\eqref{eq:weighted-objective} gives
\begin{equation}\label{eq:weighted-account}
\begin{aligned}
  \alpha R_B + \beta U_B &= \beta q + (\alpha - \beta) R_B \le b q, \\
  \alpha R_S + \gamma U_S &= \min\{\alpha, \gamma\} G + (\alpha - \gamma)_+ R_S + (\gamma - \alpha)_+ U_S.
\end{aligned}
\end{equation}
By~\eqref{eq:rb-bound}, the first line holds with $b = \max\{\alpha, \beta\}$ under
two-sided pricing and with $b = \beta$ under free search. In the second line, apply the raw
virtual-profit bound in~\eqref{eq:commission-bound} to $R_S$ and~\eqref{eq:rent-score} to
$U_S$. Combining~\eqref{eq:weighted-account} with~\eqref{eq:weighted-score} and
applying~\eqref{eq:ironing-general} conditional on rival reports yields
\begin{equation}\label{eq:weighted-bound}
\mathcal W_{\alpha,\beta,\gamma} \le \mathbb E\!\left[\sum_{i=1}^n d_i(b) D_i\right] \le \mathbb E\!\left[\sum_{i=1}^n \bar d_i(b) D_i\right].
\end{equation}
With at most one winner among fitting items, the right-hand side is at most
$\mathbb E[Y_{\bar d(b)}]$. Under neutral free search, conditioning on $r$ bounds every
display lottery by $\max_{F \subseteq N} \Phi_{\bar d(\beta)}(F)$. Averaging over $r$ gives
the third bound in~\eqref{eq:weighted-optima}.

\textbf{Attaining the bounds.} If $\alpha \ge \gamma$, apply downward rounding and exclude
reports below $a_{i,1}$, so the first inequality in~\eqref{eq:commission-bound} binds
under~\eqref{eq:envelope-commission}. If $\alpha < \gamma$, assign every report $v \ge 0$
the allocation of
$\lceil v \rceil_i = \min(\{a_{i,k} : a_{i,k} \ge v\} \cup \{a_{i,m_i}\})$, so every
integral in~\eqref{eq:expected-rent-decomp} equals $(a_{i,k} - a_{i,k-1}) x_k$
and~\eqref{eq:rent-score} binds under~\eqref{eq:envelope-commission}. Under directed order,
rank eligible sellers with $\bar d_i(b) > 0$ by decreasing $\bar d_i(b)$ and label
tie-breaking. Each seller's allocation is monotone and constant on ironing blocks of
$\bar d_i(b)$, so~\eqref{eq:envelope-commission} implements it
and~\eqref{eq:ironing-general} binds. Free search attains $b = \beta$ for the free regime
and also for two-sided pricing when $\alpha \le \beta$. When $\alpha > \beta$, set
$b = \alpha$ and charge displayed items simple fees $c_i = P_i(1 - z_i)$ with
$z_i = \varepsilon \bar d_i(\alpha)/[1 + \bar d_i(\alpha)]$. Only the gap
$(\alpha - \beta) U_B = (\alpha - \beta)\varepsilon\,\mathbb E[Y_{\bar d(\alpha)}/(1 + Y_{\bar d(\alpha)})]$
remains, which vanishes as $\varepsilon \downarrow 0$. Under neutral display, choose a
subset of eligible sellers maximizing $\Phi_{\bar d(\beta)}(F)$ with fixed tie-breaking. For
two eligible reports of seller $i$ with scores $s < s'$ and maximizers $F, F'$, adding the
optimality inequalities gives $(s' - s)[x_i(F') - x_i(F)] \ge 0$. Monotonicity and block
constancy follow, so~\eqref{eq:envelope-commission} attains the third line
of~\eqref{eq:weighted-optima}.

\textbf{Strict improvement.} When $\alpha \le \beta$, the first two lines
of~\eqref{eq:weighted-optima} agree. When $\alpha > \beta$, adding $\alpha - \beta > 0$ to
every raw score shifts every ironed score by $\alpha - \beta$, so
$\bar d_{i,k}(\alpha) = \bar d_{i,k}(\beta) + \alpha - \beta$. Because
$\mathbb E[\phi_i] = a_{i,1} \ge 0$ and $\chi_{i,k} \ge 0$, every seller has
$\mathbb E[\bar d_i(\beta)] = \mathbb E[d_i(\beta)] \ge 0$. Thus a nonnegative free-search
score and an independent match for that seller co-occur with positive probability. On that
event, $Y_{\bar d(\alpha)}$ strictly exceeds $Y_{\bar d(\beta)}$, while
$Y_{\bar d(\alpha)} \ge Y_{\bar d(\beta)}$ holds everywhere.
\end{proof}

\Needspace{10\baselineskip}
\setcounter{equation}{0}
\renewcommand{\theequation}{\thesection.\arabic{equation}}
\renewcommand{\theHequation}{app.\thesection.\arabic{equation}}

\section{Proofs and Technical Details for Section 6}\label{app:extensions}

\subsection{Proofs for Section 6.1}\label{subsec:app-sec61}

\begin{proof}[Proof of Theorem~\ref{thm:private-opt}]
\textbf{Buyer envelope.} Fix any feasible mechanism, including history-dependent mechanisms.
For each $v \ge 0$, let $q(v)$ and $p(v)$ denote trade probability and expected request
payments under optimal search, averaging over seller types, fit, and randomization. Write
$U(v) = v q(v) - p(v)$. Because $v$ is independent of pre-search platform information, a
buyer of value $v$ can copy the contingent policy of value $w$ for payoff $v q(w) - p(w)$.
For $v > w \ge 0$, this gives $(v - w) q(w) \le U(v) - U(w) \le (v - w) q(v)$, so $q$ is
nondecreasing. Since $U(0) = 0$, integration gives $U(v) = \int_0^v q(w)\,dw$. For
$u \in (0, Q)$, define
\[
t_u = \inf\big\{v \ge 0 : q(v) > u\big\}, \qquad d_u = \Pr\big(q(v) > u\big), \qquad \inf \emptyset = \infty.
\]
Monotonicity implies $\Pr(v > t_u) \le d_u \le \Pr(v \ge t_u)$. Substituting
$q(v) = \int_0^Q \mathbf 1_{\{q(v) > u\}}\,du$ into $U(v)$ and $p(v)$ and integrating over
$v$ gives
\begin{equation}\label{eq:buyer-layer-decomp}
U_B = \int_0^Q B_G(t_u)\,du, \qquad R_B = \int_0^Q t_u d_u\,du.
\end{equation}
Infinite cutoffs contribute zero to both integrals, while finite cutoffs satisfy
$v \mathbf 1_{\{q(v) > u\}} - (v - t_u)_+ = t_u \mathbf 1_{\{q(v) > u\}}$ everywhere.

\textbf{Assigning seller scores to layers.} Sort the finite values of $L$ in decreasing
order. Give each value an interval in $(0, Q)$ of length equal to its probability, and
denote this step function by $\ell(u)$. Independence gives $L$ the same distribution at
every $v$, and any sale contributes at most $L$ in ironed virtual profit. Taking the highest
values of $L$ first bounds conditional virtual surplus by $\int_0^{q(v)} \ell(u)\,du$.
Applying~\eqref{eq:commission-bound} to seller allocations averaged over $v$ gives
$R_S \le \mathbb E_v[\int_0^{q(v)} \ell(u)\,du] = \int_0^Q \ell(u) d_u\,du$. Combining
with~\eqref{eq:buyer-layer-decomp} yields
\begin{equation}\label{eq:VG-layer-cap}
\Pi \le \int_0^Q \big(t_u + \ell(u)\big) d_u\,du \le \int_0^Q H_G\big(\ell(u)\big)\,du = V_G,
\end{equation}
using $d_u \le \Pr(v \ge t_u)$ on nonnegative margins and $H_G(l) \ge 0$ on negative
margins.

\textbf{Monotone cutoffs and upfront prices.} Write $D(t) = \Pr(v \ge t)$. Integrability
gives $t D(t) \to 0$ as $t \to \infty$. Because $D$ is left-continuous with downward right
jumps, $(t + l) D(t)$ is upper semicontinuous where $t + l > 0$, ensuring a largest finite
maximizer $t_{\max}(l)$ whenever $H_G(l) > 0$. For $l_1 < l_2$ with positive optima at
$t_1, t_2$, adding the optimality inequalities gives $(l_2 - l_1)[D(t_2) - D(t_1)] \ge 0$,
and equal positive demand favors the higher price, so $t_{\max}(l)$ is nonincreasing. For
the finitely many seller scores with $H_G(l) > 0$, choose $b_l > 0$ strictly decreasing in
$l$, all below the smallest positive finite $t_{\max}(l)$ if one exists. Round reports down,
withhold ineligible sellers and scores with $H_G(l) = 0$,
charge~\eqref{eq:envelope-commission}, and set
\begin{equation}\label{eq:private-upfront-fees}
\begin{aligned}
  t_\varepsilon(l) &= (1 - \varepsilon) t_{\max}(l) + \varepsilon b_l, \\
  c_i(\hat r_i) &= P_i t_\varepsilon\big(\bar\phi_i(\hat r_i)\big),\qquad \varepsilon \in (0, 1),
\end{aligned}
\end{equation}
breaking ties by label. Each fee is simple, and a higher report expands buyer demand and
moves the item earlier. Allocations averaged over $v$ are monotone and constant on ironing
blocks, so Lemmas~\ref{lem:envelope} and~\ref{lem:ironing} ensure feasibility and exact
virtual commission revenue. Given $(r, M)$ with $H_G(L) > 0$, the top fitting item sells if
and only if $v > t_\varepsilon(L)$. Averaging over fit in~\eqref{eq:reach-fit} and
applying~\eqref{eq:commission-bound} at equality writes expected revenue as the expectation
over $L$ of $(t_\varepsilon(L) + L)\Pr(v > t_\varepsilon(L))$ on active scores, and zero
otherwise. Expected buyer surplus is likewise the expectation over $L$ of
$B_G(t_\varepsilon(L))$ on active scores. Positive cutoffs approach their limits from below
and zero cutoffs from above, sending $\Pi \to V_G$ and
$U_B \to \mathbb E[B_G(t_{\max}(L))]$.
\end{proof}

\Needspace{8\baselineskip}

\begin{proof}[Proof of Theorem~\ref{thm:uniform-timing-private}]
Order items so that $P_1 \ge \dots \ge P_n$. Write $X_i = \bar\phi_i(r_i)$,
$U_j = \prod_{i \le j}(1 - P_i)$ with $U_0 = 1$, $b_j = P_j U_{j-1}$, and
$Q_j = 1 - U_j = \sum_{i \le j} b_i$. Since $v > 0$ almost surely and
$\mathbb E[v] < \infty$, we have $0 < T = H_G(0) \le \mathbb E[v] < \infty$ and
$t_0 := t_{\max}(0) > 0$.

\textbf{Pre-report bound and tightness.} On a fixed prefix $[j]$, let the uniform fee
approach $P_j t_0 > 0$ from below with zero commissions. Every buyer with $v \ge t_0$
inspects $[j]$ until a match or exhaustion, taking $\sum_{i=1}^j U_{i-1}$ expected checks
conditional on $v \ge t_0$. Thus
\begin{equation}\label{eq:private-prefix-test}
R_{\mathrm{post}} \ge R_{\mathrm{pre}} \ge T P_j \sum_{i=1}^j U_{i-1} \ge T j b_j.
\end{equation}
Since $H_G(l) \le T + l_+$ for finite $l$, we have $V_G \le T Q + S$. Free search earns
$S \le R_{\mathrm{pre}}$, and dividing~\eqref{eq:private-prefix-test} by $j$ and summing
gives $T Q \le H_n R_{\mathrm{pre}}$, proving $V_G \le (1 + H_n) R_{\mathrm{pre}}$. For
tightness, take $\epsilon, \delta, \lambda \in (0, 1)$, set $P_i = \epsilon / i$, and let
$v$ equal $\delta$ or $1/\delta$ with probabilities $1 - \delta$ and $\delta$, giving
$T = 1$. Give sellers $1, \dots, n - 1$ zero profit, and let seller $n$ earn $n$ or
$n/\lambda$ with probabilities $1 - \lambda$ and $\lambda$, giving virtual profits $0$ and
$n/\lambda$. Pricing at $1/\delta$ on ordinary matches and at $0$ when seller $n$ is high
and fits gives
\begin{equation}\label{eq:pre-tight-VG}
V_G \ge Q + \lambda P_n\left(\frac{n}{\lambda} - 1\right) = Q + \epsilon - \lambda P_n.
\end{equation}
For any pre-report fee $c \ge \epsilon \delta$, only the high buyer searches and any
inspected item satisfies $i < \epsilon/(c \delta)$. Expected request fees are then at most
$\epsilon$, and expected seller virtual surplus is at most $\delta \epsilon$. For
$0 \le c < \epsilon \delta$, request fees are at most $n \epsilon \delta$ and seller virtual
surplus is at most $\epsilon$. Averaging over any pre-report fee lottery
via~\eqref{eq:commission-bound} gives $R_{\mathrm{pre}} \le \epsilon(1 + n \delta)$. Since
$Q = \epsilon H_n + O_n(\epsilon^2)$, sending $\lambda, \delta, \epsilon \downarrow 0$
yields $1 + H_n$.

\textbf{Post-report bound and tightness.} Normalize monetary units by $T > 0$ so $T = 1$,
and write $H$ for $H_G$. Given $X = (X_1, \dots, X_n)$, let $z = z(X)$ be the supremum of
expected request revenue plus seller virtual surplus over uniform-fee displays.
Lemma~\ref{lem:menu} gives $R := R_{\mathrm{post}} = \mathbb E_X[z]$. Single-item offers and
steerable free search give
\begin{equation}\label{eq:post-basic-tests}
z \ge P_i H(X_i) \quad \text{for all } i \in N, \qquad z \ge \mathbb E_M[L_+].
\end{equation}
At $n = 1$, averaging the first inequality gives $R = V_G$. Assume $n \ge 2$, set
$r_0 = n - 1$, and write $U = U_{r_0}$. Put $w_i = (H(X_i) - 1)_+$, $W = \mathbb E_M[Y_w]$,
and $G_- = \mathbb E_M[\mathbf 1_{\{L > -\infty\}}(1 - H(L))_+]$. Then
$\mathbb E_M[H(L)] = Q + W - G_-$, and $w_i \le (X_i)_+$ gives $W \le z$. On the disjoint
events where only item $1$ or only item $n$ fits, all other items fail with probability at
least $U$, so~\eqref{eq:post-basic-tests} gives
\begin{equation}\label{eq:Gminus-bound}
G_- \ge U\big[(P_1 - z)_+ + (P_n - z)_+\big].
\end{equation}
Set $I = \{i \ge 2 : X_i > 0\}$, $W_I = \mathbb E_M[Y_w(I)]$, and
$d = \min\{Q_{r_0}, \sum_{j=2}^{r_0} P_j / j\}$, with empty sums zero. We claim
\begin{equation}\label{eq:WI-bound}
U W_I \le U(z - P_n)_+ + d z.
\end{equation}
If $I = \emptyset$,~\eqref{eq:WI-bound} is immediate. Otherwise order $I$ by decreasing
$P_i$. Let $h_i$ be each item's reach probability when all of $I$ is searched, averaging
over tie-breaking, and let $h_*$ be the last slot's reach probability. Put
$D = \sum_{i \in I} h_i \ge 1$, $B = \sum_{i \in I} h_i P_i X_i$, $y = B/(P_n D)$,
$Z = \max_{i \in I} M_i X_i$, and $S_I = \mathbb E_M[Z]$, so $h_* S_I \le B \le S_I \le z$.
For $t > 0$, a uniform fee approaching $P_n t$ from below makes $I$ searchable by buyers
with $v \ge t$, while at $t = 0$ steerable free search along $I$ serves all buyers. Other
buyers contribute nonnegatively since $X_i > 0$ on $I$, so optimizing over $t \ge 0$ gives
$z \ge P_n D H(y)$. Because $H$ is a supremum of affine functions with slopes in $[0, 1]$,
the function $g(x) = 1 + x - H(x)$ is nonnegative, nondecreasing, and concave on
$[0, \infty)$ with $g(0) = 0$. Setting $A = \max\{y, \max_{i \in I} X_i\}$ gives
$S_I \ge P_n A$, so concavity yields $\mathbb E_M[g(Z)] \ge S_I g(A)/A \ge P_n g(y)$.
Because $H(x) \ge H(0) = 1$ on $[0, \infty)$, we have $(H(x) - 1)_+ = x - g(x)$ and
$W_I = S_I - \mathbb E_M[g(Z)]$. Thus
$W_I \le S_I - P_n - B/D + z/D \le z - P_n + (1 - h_*) z / D$. For $k = |I|$, we have
$D \ge k U$ and $1 - h_* \le \min\{Q_{r_0}, \sum_{j=2}^k P_j\}$, so $U(1 - h_*)/D \le d$,
proving~\eqref{eq:WI-bound}.

Finally, average $W \le z$ and $W \le W_I + (z - P_1)_+$ with weights $1 - U$ and $U$.
Applying~\eqref{eq:Gminus-bound} and~\eqref{eq:WI-bound} gives
$W - G_- \le z - U P_n + U(z - P_1) + d z$. Since $Q = Q_{r_0} + U P_n$, averaging over $X$
yields $V_G \le Q_{r_0} + (1 + d) R + U(R - P_1)$. Inequality~\eqref{eq:private-prefix-test}
gives $R \ge P_1$ and $R - j b_j \ge P_j \sum_{i=1}^j (U_{i-1} - U_{j-1}) \ge P_1 P_j$ for
$j \ge 2$. Dividing by $j$ and summing up to $r_0$ gives
$H_{r_0} R - Q_{r_0} \ge R - P_1 + P_1 \sum_{j=2}^{r_0} P_j / j \ge U(R - P_1) + d R$,
proving $V_G \le (1 + H_{n-1}) R$. Setting $v = 1$ surely gives tightness via
Section~\ref{sec:uniform}.
\end{proof}

\Needspace{10\baselineskip}

\begin{proof}[Proof of Theorem~\ref{thm:screening-thresholds} and Corollary~\ref{cor:min-buyer-rent}]
\textbf{Minimum rent~\eqref{eq:min-buyer-rent}.} Fix a finite score $l$ with $H_G(l) > 0$
and $\eta > 0$. Consider any layer $(t, d)$ with $\Pr(v > t) \le d \le \Pr(v \ge t)$ and
\begin{equation}\label{eq:rent-shortfall-layer}
B_G(t) \le B_G\big(t_{\max}(l)\big) - \eta.
\end{equation}
We claim $(t + l) d$ falls below $H_G(l)$ by a positive constant uniform over such layers.
Otherwise take a sequence satisfying~\eqref{eq:rent-shortfall-layer} with
$(t + l) d \to H_G(l)$. Vanishing tail revenue keeps $t$ bounded, and along a convergent
subsequence $t \to t'$ and $d \to d'$, one-sided limits give
$0 < H_G(l) = (t' + l) d' \le (t' + l)\Pr(v \ge t') \le H_G(l)$. Hence $t' \le t_{\max}(l)$,
contradicting continuity of $B_G$ and~\eqref{eq:rent-shortfall-layer}. Because $L$ has
finitely many finite values, the total measure of layers
satisfying~\eqref{eq:rent-shortfall-layer} vanishes as $\Pi^j \to V_G$
by~\eqref{eq:VG-layer-cap}. Integrating~\eqref{eq:buyer-layer-decomp} and letting
$\eta \downarrow 0$ proves~\eqref{eq:min-buyer-rent}, attained
by~\eqref{eq:private-upfront-fees}.

\textbf{Seller protection.} Clearly $T \ge v_*$. If $T = v_*$, then $v_* > 0$, and for
$l > 0$ we have $(t + l)\Pr(v \ge t) \le T + l$ with equality at $t = v_*$, forcing
$t_{\max}(l) = v_*$. Every positive score in~\eqref{eq:private-upfront-fees} gets cutoff
below $v_*$ and keeps its $A^0$ position. Every original sale is
preserved,~\eqref{eq:comm-drop} weakly lowers commissions, and added sales raise welfare by
$v + r_i > 0$. Conversely, if $T > v_*$, choose $c \in (v_*, T)$ and $a > 0$ with
$c + 3 a < T$. Take one always-fitting seller with equiprobable profits $2 a$ and $3 a$,
giving scores $a$ and $3 a$ and free-search high-type rent $a$. In~\eqref{eq:VG-layer-cap},
layers with $t_u \le c$ lose at least $T - c - 3 a > 0$, so trade with $v \le c$ vanishes at
optimal revenue and $x_{\mathrm{low}} \le \Pr(v > c) + o(1)$. The commission
gap~\eqref{eq:comm-gap} equals
$(U_{\mathrm{low}} + U_{\mathrm{high}} - a x_{\mathrm{low}})/2$ and must also vanish,
forcing $\limsup U_{\mathrm{high}} \le a \Pr(v > c) < a$.

\textbf{Buyer surplus.} Under $T = v_*$, positive-score layers contribute
$(\mathbb E[v] - v_*)\Pr(L > 0)$ to~\eqref{eq:min-buyer-rent}, and subtracting from
$\mathbb E[v]\Pr(L > 0)$ gives~\eqref{eq:market-both-prot}, proving
Corollary~\ref{cor:min-buyer-rent} via~\eqref{eq:private-upfront-fees}. If $v^* < \infty$
and $v^* \Pr(v = v^*) = T$ also hold, then for $l \le 0$ any price with positive demand
sells at least $\Pr(v = v^*)$, capping return at $T + l \Pr(v = v^*)$. Pricing at $v^*$ or
withholding leaves zero limiting buyer rent, so~\eqref{eq:market-both-prot} holds in every
market. Conversely, if the top condition fails, then $t_{\max}(0) < v^*$. Pick
$c \in (t_{\max}(0), v^*)$, put $\Delta = T - \sup_{t \ge c} t \Pr(v \ge t) > 0$, and take
$a \in (0, \Delta)$. Give one always-fitting seller profit $0$ with probability $1 - \eta$
and $a(1 - \eta)/\eta$ with probability $\eta$, so $\phi_{\mathrm{low}} = -a$. Since
$H_G(-a) \ge T - a > T - \Delta$, we have $t_{\max}(-a) < c$. By~\eqref{eq:min-buyer-rent},
limiting buyer surplus is at least $(1 - \eta) B_G(c) > \eta \mathbb E[v]$ for small $\eta$.
This contradiction completes Theorem~\ref{thm:screening-thresholds}.
\end{proof}

\Needspace{4\baselineskip}
\subsection{Proofs for Section 6.2}\label{subsec:app-sec62}

\begin{proof}[Proof of Theorem~\ref{thm:inspection-costs}]
Let $I_i \in \{0, 1\}$ indicate inspection of item $i$, and write $X_i = \bar\phi_i(r_i)$.
Reaching item $i$ precedes realizing $M_i$, so $\mathbb E[D_i] = P_i \mathbb E[I_i]$.
Accounting for real costs in~\eqref{eq:outcomes} and applying~\eqref{eq:commission-bound}
gives
\begin{equation}\label{eq:cost-accounting}
\begin{aligned}
  \Pi_\kappa &= R_B + R_S - \mathbb E\!\left[\sum_{i=1}^n \kappa_i^P I_i\right], \\
  U_B^\kappa &= \mathbb E\!\left[\sum_{i=1}^n a_i D_i\right] - R_B, \\
  \Pi_\kappa + U_B^\kappa &\le \mathbb E\!\left[\sum_{i=1}^n (X_i + a_i - \ell_i) D_i\right], \\
  W_\kappa &= \mathbb E\!\left[\sum_{i=1}^n (r_i + a_i - \ell_i) D_i\right].
\end{aligned}
\end{equation}
Stopping immediately gives $U_B^\kappa \ge 0$. Under nonnegative upfront fees, items outside
$G_\kappa$ have nonpositive indices and are never inspected, yielding both upper bounds
in~\eqref{eq:cost-opt}. When every $a_i > 0$ or subsidies are allowed, the same bounds hold
over $N$ for any search schedule.

For revenue, round reports down and retain eligible items in $G_\kappa$ with
$s = s_i(\hat r_i) > 0$. For welfare, use
$s = \lfloor \hat r_i \rfloor_i + a_i - \ell_i > 0$ instead. Assign each retained item
\begin{equation}\label{eq:cost-upfront-fees}
z_i = \varepsilon \frac{s}{1 + s}, \qquad c_i = P_i(a_i - z_i),
\end{equation}
choosing $0 < \varepsilon < \min_{i \in G_\kappa} a_i$ when $G_\kappa \ne \emptyset$, and
charge~\eqref{eq:envelope-commission}. Under subsidies, apply~\eqref{eq:cost-upfront-fees}
across $N$ with $\varepsilon \in (0, 1)$, so $\kappa_i^A + c_i = P_i(1 - z_i) \ge 0$. Both
allocation rules are monotone, and the revenue rule is also constant on ironing blocks of
virtual profit. Net revenue therefore approaches its bound as $\varepsilon \downarrow 0$,
while net welfare attains its bound directly.

\textbf{Common $a_i = a > 0$ on $G_\kappa$.} At zero fees, steerable free search ranks
positive scores $d_i = X_i - \ell_i$ on $G_\kappa$ to earn
$S_\kappa = \mathbb E[Y_d(G_\kappa)]$. Adding $a$ preserves that order as a prefix and
appends items with $-a < d_i \le 0$, so~\eqref{eq:comm-drop} weakly lowers commissions on
original sales. On any ironing block $\{h, \dots, k\}$, telescoping
$\sum_{j=h}^k f_j \phi_j = a_h \bar f_h - a_{k+1} \bar f_{k+1} \le a_h(\bar f_h - \bar f_{k+1})$
shows $X_i \le r_i$ on the support. Each added winner therefore contributes
$r_i + a - \ell_i \ge d_i + a > 0$ to $W_\kappa$ in~\eqref{eq:cost-accounting}, while
setting $z_i = \varepsilon a s_i / (a + s_i)$ gives
$\Pi_\kappa - S_\kappa \ge (1 - \varepsilon)(V_\kappa^{\mathrm{st}} - S_\kappa)$.
\end{proof}

\Needspace{9\baselineskip}

\begin{proof}[Proof of Proposition~\ref{prop:sponsorship}]
Given reports and the fixed offer, let $\tilde x_i$ be item $i$'s sale probability.
Equation~\eqref{eq:reach-fit} gives
\begin{equation}\label{eq:sponsorship-equiv}
\mathbb E\big[b_i I_i + \tau_i D_i\big] = \left(\tau_i + \frac{b_i}{P_i}\right) \tilde x_i.
\end{equation}
A risk-neutral seller thus keeps the same expected utility at every report. Under direct
sponsorship $b_i$, cutting the platform's fee to $c_i - b_i$ keeps the agent's net payment
fixed and offsets lost request receipts via~\eqref{eq:sponsorship-equiv}. A failed check
when $P_i < 1$, however, leaves the seller zero profit from which to pay $b_i > 0$.
Advancing subsidies via the platform and charging $\tilde\tau_i$
in~\eqref{eq:envelope-commission} only upon sale preserves ex post seller individual
rationality. To finance~\eqref{eq:cost-upfront-fees} in expectation via sponsorship
$b_i = (-c_i)_+$ and residual commission $\tilde\tau_i - b_i / P_i \ge 0$, take $z_i < a_i$
when $a_i > 0$. When $a_i \le 0$ and item $i$ has positive sale probability, let
$r_i^{\min}$ be its lowest admitted support profit. Because $X_i \le r_i$, we have
$r_i^{\min} > \ell_i - a_i$, so $\tilde\tau_i \ge r_i^{\min}$. Choosing $\varepsilon$ small
enough that $z_i < r_i^{\min} + a_i$ across all such items and support types ensures
$b_i / P_i = z_i - a_i < \tilde\tau_i$. Items with zero sale probability need no
sponsorship.
\end{proof}

\Needspace{3\baselineskip}

\begin{proposition}[Public lists and random continuations]\label{prop:lists-trees}
Under sequential disclosure with nonnegative fees, the agent may quit at any step and
continues only for strictly positive expected gain. Using $a_i$ and $s_i$
in~\eqref{eq:cost-scores}:
\begin{enumerate}
\item
For a duplicate-free list $F = (i_1, \dots, i_k)$ discarding unreachable suffixes, write
$H_{rt} = \prod_{j=r}^{t-1}(1 - P_{i_j})$, $B_r(F) = \sum_{t=r}^k H_{rt} P_{i_t} a_{i_t}$,
and $C(F) = \sum_{t=1}^k H_{1t} P_{i_t} s_{i_t}$. Fully revealed schedules achieve supremum
\begin{equation}\label{eq:public-list-opt}
V_\kappa^{\mathrm{list}} = \mathbb E_r\!\left[\max\!\left(\{0\} \cup \big\{C(F) : B_r(F) > 0 \text{ for every reachable } r\big\}\right)\right],
\end{equation}
and optimizing the inner problem in~\eqref{eq:public-list-opt} is NP-hard even with known
profits.
\item
For committed random continuations revealed after failures, define
$\mathcal D(\emptyset) = \{(0, 0)\}$, $B_i(b) = P_i a_i + (1 - P_i) b$,
$C_i(w) = P_i s_i + (1 - P_i) w$, and
$\mathcal D_i(S) = \{(B_i(b), C_i(w)) : (b, w) \in \mathcal D(S \setminus \{i\}),\ B_i(b) > 0\}$.
Then
\begin{equation}\label{eq:random-tree-opt}
\begin{aligned}
  \mathcal D(S) &= \operatorname{conv}\!\left(\{(0, 0)\} \cup \bigcup_{i \in S} \mathcal D_i(S)\right), \\
  V_\kappa^{\mathrm{tree}} &= \mathbb E_r\!\left[\sup_{(b, w) \in \mathcal D(N)} w\right].
\end{aligned}
\end{equation}
\end{enumerate}
\end{proposition}

\begin{proof}
Along any deterministic schedule revealed before search, the failure path forms a pruned
list $F$. Nonnegative fees require $B_r(F) > 0$ at every reachable step, and pre-search
lotteries merely average list values. Conversely, charging $B_1(F) - \eta$ at step $1$ for
$\eta \in (0, B_1(F))$ and making later steps free induces every check by backward
induction. For random continuations on $S$, checking root item $i$ requires $B_i(b) > 0$ for
the unresolved continuation $(b, w) \in \mathcal D(S \setminus \{i\})$, and mixing root
actions gives the convex hull in~\eqref{eq:random-tree-opt}. Charging $B_i(b) - \eta$ only
at the realized root action and keeping continuation trees free preserves all continuation
incentives. In both classes, offer feasibility depends only on $(P, a)$, while net buyer
receipts and sale probabilities are report-independent constants per offer.
Inequality~\eqref{eq:cost-accounting} gives the upper bounds, and applying
Lemma~\ref{lem:menu} with~\eqref{eq:envelope-commission} to a finite menu of $\eta$-optimal
offers across support profiles attains both suprema as $\eta \downarrow 0$.

To prove NP-hardness of public lists, reduce from Subset Sum with positive integers
$w_1, \dots, w_n$, sum $A$, and target $1 \le T \le A$ in \citet{garey1979}. Set
$d = 1/(8 A^2)$ and $\alpha = 1/[d(T + 1/2)] - 1 > 0$. Give $n$ ordinary items
$P_i = d w_i$, $\kappa_i^A = P_i(1 + \alpha)$, $\kappa_i^P = 0$, and known profit
$2 + \alpha$, so $a_i = -\alpha$ and $s_i = 2$. Add item $n + 1$ with $P_{n+1} = 1$, zero
costs, and zero profit, so $a_{n+1} = s_{n+1} = 1$. Every nonempty pruned feasible list ends
at item $n + 1$. For preceding items $I$ with $A_I = \sum_{i \in I} w_i$ and
$q_I = 1 - \prod_{i \in I}(1 - d w_i)$, the first suffix has the smallest buyer value
$1 - (1 + \alpha) q_I$, so feasibility holds if and only if $q_I < d(T + 1/2)$.
By~\eqref{eq:subset-sum-bonf}, $d A_I - d/16 \le q_I \le d A_I$, making feasibility
equivalent to $A_I \le T$. Its value is $1 + q_I$, reaching $1 + d(T - 1/2)$ if and only if
some subset has $A_I = T$.
\end{proof}

\Needspace{4\baselineskip}
\subsection{Proofs for Section 6.3}\label{subsec:app-sec63}

\begin{proof}[Proof of Proposition~\ref{prop:strict-order-cost}]
Keeping $z_k > 0$ requires $c_k < \underline p_k$, and keeping item $i$ ahead of item
$i + 1$ across independent intervals in~\eqref{eq:est-intervals} requires
$c_i / \underline p_i < c_{i+1} / \overline p_{i+1}$. Transitivity makes these adjacent
tests sufficient, and working backward gives~\eqref{eq:strict-order-fees}, approached by
$c_i = (1 - \eta)^{k + 1 - i} c_i^*$ as $\eta \downarrow 0$. Apply this rule with
$\eta = \delta$ to the positive combined scores $s_i = 1 + \bar\phi_i > 0$ of
Theorem~\ref{thm:both}. With all reports available, order the current displayed items so
$K \le n$. For own-report fees, pre-order all distinct positive seller-score pairs across
supports so $K \le m$, making each realized list a subsequence and lowering fees at higher
reports. Both rules preserve Theorem~\ref{thm:both}'s allocation,
so~\eqref{eq:envelope-commission} ensures DSIC and $R_S + q = V(P)$. Each winning index is
at most $1 - [(1 - \delta)\rho]^K \le 3 K \delta$, giving
$V(P) - \Pi(P) = U_B \le 3 K \delta q \le 3 K \delta V(P)$.
\end{proof}

\Needspace{8\baselineskip}

\begin{proof}[Proof of Theorem~\ref{thm:sharp-est-loss}]
Write $s_i = 1 + \bar\phi_i$. For the upper-bound constructions here and in
Proposition~\ref{prop:est-only}, round reports down, withhold ineligible sellers, and
display precisely the items with $s_i > 0$.

\textbf{Upper bounds.} Set $\tau = \delta^{2/3}$ and $\xi = \log(1/\rho)/\tau$. For
all-report pricing, list currently displayed items in decreasing score order with label
tie-breaking and set $f_i = 1$. For own-report pricing, pre-order all distinct positive
seller-score pairs across priors, pooling equal-score types of one seller. Set $f_i$ to that
group's prior mass, so at most one position per seller is active. In both cases, write
$a_i = f_i P_i$, $b_i = f_i \widehat P_i$, and $T_i = \sum_{j < i} b_j + b_i / 2$, and set
\begin{equation}\label{eq:smoothed-fees}
d_i = \log(1 + s_i) + e^{-T_i / 3}, \qquad c_i = \underline p_i e^{-\tau d_i}.
\end{equation}
Every displayed item has $z_i > 0$ since $c_i < \underline p_i$, and ranking by $z_i$
matches ranking by
\begin{equation}\label{eq:log-index-order}
-\log\frac{c_i}{P_i} = \tau d_i + \log\frac{P_i}{\underline p_i}, \qquad 0 \le \log\frac{P_i}{\underline p_i} \le \tau \xi.
\end{equation}
Under own-report pricing, a higher positive score raises $d_i$ with rival keys fixed. Under
all-report pricing, seller $i$'s center moves weakly left, overtaken centers move right, and
other centers stay fixed. Predecessors under~\eqref{eq:log-index-order} can therefore only
shrink as a report rises, and allocations stay constant on ironing blocks. True-probability
commissions~\eqref{eq:envelope-commission} then ensure DSIC, ex post individual rationality,
and equality in~\eqref{eq:commission-bound}.

Call position $i$ \emph{successful} if it is active and fits. This event has probability
$a_i$, conditioning on reports in the all-report rule and including type draws in the
own-report rule. The first successful position $i$ is the ideal winner. If a later $j > i$
displaces $i$,~\eqref{eq:log-index-order} implies $d_i - d_j \le \xi$, giving
\begin{equation}\label{eq:reversal-gaps}
s_i - s_j \le (1 + s_i)(1 - e^{-\xi}) \le \xi(1 + s_i), \qquad e^{-T_i / 3} - e^{-T_j / 3} \le \xi.
\end{equation}
View positions as contiguous intervals of length $b_j$ centered at $T_j$, and put
$K_i = \xi e^{T_i / 3}$. When $K_i < 1/2$, any displacing $j > i$ satisfies
$T_j - T_i \le -3 \log(1 - K_i) \le 6 K_i$, so its left edge lies at or right of $T_i$ and
its half-width is at most $6 K_i$. Displacing intervals thus have total estimated length at
most $12 K_i$ and total true mass at most $12 K_i / (1 - \delta) \le 16 K_i$. For $i$ and
$j$ from distinct sellers, earlier positions from remaining sellers have true mass at least
$T_i / (1 + \delta) - 5/2$. Independence across sellers therefore bounds the probability
that $i$ is ideal and $j$ succeeds by
\begin{equation}\label{eq:ideal-displace-pair}
a_i a_j \exp\!\left(\frac{5}{2} - \frac{T_i}{1 + \delta}\right).
\end{equation}
Omitting $j$ bounds $\Pr(i \text{ is ideal})$ without $a_j$, so using $16 K_i \ge 1$ when
$K_i \ge 1/2$ bounds $\Pr(i \text{ is ideal and displaced})$ by
$16 K_i a_i \exp(5/2 - T_i/(1 + \delta))$ everywhere. Using~\eqref{eq:reversal-gaps} and
$1/(1 + \delta) - 1/3 \ge 1/3$, the expected score loss is at most
\begin{equation}\label{eq:score-loss-sum}
16 e^{5/2} \xi^2 \sum_i a_i (1 + s_i) e^{-T_i / 3}.
\end{equation}
Put $A_j = \sum_{i \le j} a_i$ with $A_0 = 0$, and let $Q_j \ge 1 - e^{-A_j}$ be the
probability of at least one success up to $j$. Because $T_i \ge 3 A_{i-1} / 4$ and
$a_i \le 1$, we have
$\sum_{i \le j} a_i e^{-T_i / 3} \le e^{1/4} \int_0^{A_j} e^{-t/4}\,dt \le 4 e^{1/4} Q_j$.
Summation by parts bounds the sum in~\eqref{eq:score-loss-sum} by $4 e^{1/4}$ times the
ideal winner's expected weight $1 + s_i$, which averages to at most $Q + V(P)$. Selecting
one fitting item independently of profits shows $V(P) \ge Q$. Moreover,
$1 - c_i / P_i \le 2 \delta + \tau(1 + s_i)$ gives
$U_B \le (2 \delta + \tau) Q + \tau V(P)$, yielding relative loss
$O(\delta + \tau + \xi^2) = O(\delta^{2/3})$. Set $K = n$ for all-report pricing and $K = m$
for own-report pricing. Selecting Proposition~\ref{prop:strict-order-cost} before reports if
$K \delta \le \delta^{2/3}$ and~\eqref{eq:smoothed-fees} otherwise proves both upper bounds
in~\eqref{eq:sharp-est-loss}.

\textbf{Matching lower bounds.} All constructions below have $s_i > 0$ and $V(P) \le 2$. At
fixed $P$,~\eqref{eq:agent-pay-surplus} and~\eqref{eq:commission-bound} imply
\begin{equation}\label{eq:est-shortfall-lb}
V(P) - \Pi(P) \ge \mathbb E\!\left[Y_s - \sum_{i=1}^n s_i D_i + \sum_{i=1}^n z_i D_i\right], \qquad z_i = 1 - \frac{c_i}{P_i}.
\end{equation}
Specify a prior over compatible environments $P$ independent of the platform's seed, and
condition on the seed inside the right-hand side of~\eqref{eq:est-shortfall-lb}. For
all-report fees, put $k = \lfloor \min\{n, \delta^{-1/3}\} \rfloor$ and first assume
$k \ge 4$. Give $k$ sellers $\widehat P_i = 1/k$ and known profits with
$s_i = 2 - (i - 1)/k$, drawing each $P_i$ independently and equiprobably from
$l = 1/[k(1 + \delta)]$ and $u = 1/[k(1 - \delta)]$. Give any extra sellers zero profits and
total fit probability below $1/4$, intersecting all events below with their failure. Fix the
seed. Omitting any of the $k$ items or setting $c_i \ge l$ loses $\Omega(1/k)$ when
$P_i = l$ and item $i$ fits alone, so assume all $k$ items have $c_i < l$. Call
$i < j \le k$ \emph{vulnerable} if $c_i > \rho c_j$. When $P_i = l$, $P_j = u$, and only
$\{i, j\}$ fit, item $j$ precedes $i$ and loses $s_i - s_j \ge 1/k$. Those double-match
events are disjoint across pairs and each has probability $\Omega(k^{-2})$, so at least
$k/4$ vulnerable pairs cost $\Omega(k^{-2}) \ge \Omega(k \delta)$. Otherwise deleting all
vulnerable endpoints leaves at least $k/2$ positions with adjacent fees obeying
$c_i \le \rho c_j$. The first $\lfloor k/4 \rfloor$ remaining items have
$c_i \le l \rho^{\lfloor k/4 \rfloor}$ and leave index at least
\begin{equation}\label{eq:compounded-index-lb}
1 - \rho^{\lfloor k/4 \rfloor} = \Omega(k \delta)
\end{equation}
on their disjoint sole-match events of constant total probability, giving
$\Omega(k \delta)$.

For own-report fees, put $k = \lfloor \min\{m/2, \delta^{-1/3}\} \rfloor$ and first assume
$k \ge 4$. Use two sellers with $\widehat P_1 = \widehat P_2 = 1/2$, drawing $P_1, P_2$
independently and equiprobably from $l = 1/[2(1 + \delta)]$ and $u = 1/[2(1 - \delta)]$, and
give each seller $k$ equiprobable profits
\begin{equation}\label{eq:two-seller-grid}
a_j = \frac{k + j - 2}{2 k}, \qquad \phi_j = a_j - \frac{k - j}{2 k} = \frac{j - 1}{k}, \qquad 1 \le j \le k.
\end{equation}
Pick one type at each level $j = k, \dots, 1$, alternating between the two sellers to form
$k$ positions with pairwise score gaps at least $1/k$. Given the seed, each position carries
a single fee across rival reports. Any fee at least $l$ loses $\Omega(1/k)$ on a sole match
at $l$. Each vulnerable cross-seller pair specifies a distinct profile of probability
$1/k^2$. It costs $\Omega(1/k)$ conditional on that profile, whether both items are
displayed or one is withheld. Thus at least $k/8$ vulnerable pairs cost
$\Omega(k^{-2}) \ge \Omega(k \delta)$. With fewer than $k/8$ such pairs, deleting their
endpoints and keeping one position per same-seller run leaves an alternating subsequence of
length at least $k/2$. Its first $\lfloor k/4 \rfloor$ positions have disjoint sole-match
events of constant total probability, losing $\Omega(k \delta)$
via~\eqref{eq:compounded-index-lb} when displayed or their full score when withheld. When
$k < 4$, one zero-profit seller with $\widehat P_1 = 1/2$ and $P_1 \in \{l, u\}$ gives
$\Omega(\delta)$, padding extra negligible items as above when $n$ is fixed.
\end{proof}

\Needspace{3\baselineskip}

\begin{proof}[Proof of Proposition~\ref{prop:est-only}]
Choose Proposition~\ref{prop:strict-order-cost}'s rule with $\eta = \delta$ when
$n \delta \le \delta^{2/3}$ and the all-report rule~\eqref{eq:smoothed-fees} otherwise. At
any report profile, write $x_i$ for true sale probability under $P$ and $\widehat x_i$ for
sale probability under $\widehat P$ at the same fees. Every report profile, including
deviations, satisfies
\begin{equation}\label{eq:xhat-error}
|x_i - \widehat x_i| \le B, \qquad B = \begin{cases} 2 \delta, & \text{if } n \delta \le \delta^{2/3},\\ \min\big\{1,\ 2 \delta + 10^6 \xi^2\big\}, & \text{if } n \delta > \delta^{2/3}.\end{cases}
\end{equation}
Under $\widehat P$, search follows the intended order because
$\log(\widehat P_j / \underline p_j) = \log(1 + \delta)$ for all $j$. At a fixed order,
replacing $\widehat P$ by $P$ changes $P_i$ by at most $\delta$ and changes predecessor
failure products by at most
$\sum_{j \prec i} |P_j - \widehat P_j| \prod_{\ell \prec j}(1 - P_\ell) \le \delta$. Summing
both terms gives $2 \delta$.

In the second branch, hold $P$ fixed and let $J_i$ be the set of displayed rivals whose
order relative to $i$ flips. If $J_i$ is nonempty, every $j \in J_i$ satisfies
$|e^{-T_i / 3} - e^{-T_j / 3}| \le \xi$. When $K_i = \xi e^{T_i / 3} < 1/2$, we get
$|T_j - T_i| \le 6 K_i$, so disjoint intervals of lengths $\widehat P_j$ place $i$ and all
$j \in J_i$ inside $[T_i - 12 K_i, T_i + 12 K_i]$. Thus $P_i \le 16 K_i$,
$\sum_{j \in J_i} P_j \le 32 K_i$, and common predecessors ahead of these intervals have
estimated mass at least $(T_i - 12 K_i)_+$. Changing $i$'s sale requires $i$ to fit, common
predecessors to fail, and some $j \in J_i$ to fit, which has probability at most
$512 K_i^2 \exp(-(T_i - 12 K_i)_+/(1 + \delta)) \le 512 e^6 \xi^2 < 10^6 \xi^2$ since
$2/3 \le 1/(1 + \delta) \le 1$ and $12 K_i < 6$. When $K_i \ge 1/2$ and $\xi < 1/3$, items
with center below $t_0 = 3 \log(1/(3 \xi))$ are common predecessors of estimated mass at
least $t_0 - 1/2$, failing with probability at most
$e^{1/2}(3 \xi)^{3/(1+\delta)} \le 9 e^{1/2} \xi^2$. For $\xi \ge 1/3$, the bound $1$
suffices, proving~\eqref{eq:xhat-error}.

Fix rival reports and suppress $i$. Both $x(b)$ and $\widehat x(b)$ are nondecreasing. At
report $b$, set
\begin{equation}\label{eq:conservative-comm}
d(b) = \big(\widehat x(b) - B\big)_+, \qquad e(b) = \min\big\{1,\ \widehat x(b) + B\big\}, \qquad \tau(b) = b - \frac{\int_0^b d(a)\,da}{e(b)},
\end{equation}
charging $0$ if $e(b) = 0$. Since $0 \le d \le x \le e$ and $d$ is nondecreasing,
$0 \le \tau(b) \le b$. Write $T^*(b) = b x(b) - \int_0^b x(a)\,da$ for the true envelope
payment. When $e(b) > 0$,
\begin{equation}\label{eq:comm-overpay}
\begin{aligned}
  x(b) \tau(b) - T^*(b) &= \int_0^b \big[x(a) - d(a)\big]\,da \\
  &\quad + \left(1 - \frac{x(b)}{e(b)}\right) \int_0^b d(a)\,da \in [0,\ 4 b B],
\end{aligned}
\end{equation}
using $x - d \le 2 B$, $\int_0^b d(a)\,da \le b e(b)$, and $e - x \le 2 B$, while $e(b) = 0$
makes both payments zero. Every report pays at least $T^*(b)$, so truthful reports earn at
least the true-envelope revenue, proving~\eqref{eq:est-only-rev}. Because $T^*$ is DSIC and
truth overpays $T^*(r_i)$ by at most $4 r_i B$, any deviation gains at most $4 r_i B$,
giving $8 r_i \delta$ when $n \delta \le \delta^{2/3}$ and $O(r_i \delta^{2/3})$ otherwise.
\end{proof}

\end{document}